\documentclass[11pt,a4paper]{article}
\usepackage[utf8]{inputenc}
\usepackage[T1]{fontenc}
\usepackage{lmodern}
\usepackage{float,placeins}
\usepackage{jheppub}
\usepackage{etoolbox,booktabs,tabularx,array,mathtools,tikz,adjustbox,multirow}
\makeatletter\newcommand{\captionof}[1]{\def\@captype{#1}\caption}\makeatother
\usetikzlibrary{arrows.meta,positioning,calc,fit,decorations.markings}
\definecolor{gaugeink}{HTML}{234D61}
\definecolor{flink}{HTML}{186960}
\definecolor{linkink}{HTML}{204E70}
\hypersetup{bookmarksdepth=2,colorlinks=true,linkcolor=linkink,citecolor=linkink,urlcolor=linkink,pdftitle={N=1 Lagrangians with supersymmetry enhancement for D-type conformal matter on a torus},pdfauthor={Sergio Benvenuti}}
\title{{\boldmath$\mathcal N=1$} Lagrangians with supersymmetry enhancement\\ for D-type conformal matter on a torus}
\author{Sergio Benvenuti}
\affiliation{INFN, Sezione di Trieste, Via Valerio 2, 34127 Trieste, Italy}
\emailAdd{benve79@gmail.com}
\abstract{Compactifying six-dimensional minimal D-type conformal matter on a
torus, with or without a Stiefel--Whitney twist, and turning on mass
deformations gives eleven infinite families of four-dimensional $\cN=2$
superconformal field theories, with one member at every Coulomb rank. We
give $\cN=1$ Lagrangians with supersymmetry enhancement for all eleven
families, eight of which are new. The Lagrangians are related by mass
deformations, Higgs branch flows and a folding construction. At arbitrary
rank, we reproduce the expected central charges and identify the extra
supercurrents. We also check the Schur indices against independent class
$\mathcal S$ computations. For two twisted families,
we show that conformally gauging the instanton symmetry leads, through a
sequence of $\cN=1$ dualities, to $\cN=2$ conformal orthogonal SQCD.}
\patchcmd{\maketitle}{\LARGE\flushleft}{\LARGE\raggedright}{}{}
\toccontinuousfalse
\newcommand{\cT}{\mathcal T}

\newcommand{\cE}{\mathcal E}
\newcommand{\Ea}{\cT_n[D_{2n+6}]}
\newcommand{\Eb}{\cT_n[D_{2n+4}\,A_1]}
\newcommand{\Ec}{\cT_n[D_{2n+3}\,U_1]}
\newcommand{\Et}{\cT_n[A_{2n+5}]}
\newcommand{\Eu}{\cT_n[A_{2n+3}\,A_1]}
\newcommand{\Ca}{\cT_n[C_{2n+3}]}
\newcommand{\Cb}{\cT_n[C_{2n+1}\,A_1]}
\newcommand{\Cc}{\cT_n[C_{2n}\,U_1]}
\newcommand{\Ta}{\cT_n[C_{2n+2}]}
\newcommand{\Tb}{\cT_n[C_{2n}\,A_1]}
\newcommand{\Tc}{\cT_n[C_{2n-1}\,U_1]}
\newcommand{\SU}{\mathrm{SU}}\newcommand{\Sp}{\mathrm{USp}}\newcommand{\SO}{\mathrm{SO}}\newcommand{\U}{\mathrm U}
\newcommand{\usp}{\mathfrak{usp}}\newcommand{\su}{\mathfrak{su}}\newcommand{\so}{\mathfrak{so}}
\newcommand{\ue}{\mathfrak u(1)}\newcommand{\spin}{\mathrm{Spin}}
\newcommand{\cN}{\mathcal N}
\newcommand{\Tr}{\operatorname{Tr}}\newcommand{\tr}{\operatorname{tr}}\newcommand{\adj}{\operatorname{adj}}
\newcommand{\Pf}{\operatorname{Pf}}\newcommand{\PE}{\operatorname{PE}}\newcommand{\Sym}{\operatorname{Sym}}
\newcommand{\fund}{\square}\newcommand{\tens}{\mathsf T}\newcommand{\mi}{\mathrm{i}}
\newcommand{\rsc}{R_{\mathrm{sc}}}\newcommand{\xsu}{\SU(2)_{\rm fake}}
\newcommand{\Mpm}{M_{+},M_0,M_{-}}\newcommand{\fk}{\mathfrak f}
\newcommand{\rank}{\operatorname{rank}}\newcommand{\arx}[1]{\href{https://arxiv.org/abs/#1}{\texttt{arXiv:#1}}}

\newcolumntype{L}{>{\raggedright\arraybackslash}X}
\newcommand{\tabstyle}{\small\renewcommand{\arraystretch}{1.22}\setlength{\tabcolsep}{5pt}}
\definecolor{goldink}{HTML}{936317}
\definecolor{gblue}{HTML}{2A578F}
\definecolor{spink}{HTML}{317868}
\tikzset{
  coloredge/.style={draw=black!83,line width=.67pt},
  e/.style={coloredge},
  ed/.style={coloredge,-{Stealth[length=3.4pt,width=3.4pt]}},
  ff/.style={draw=flink,line width=.82pt},
  fa/.style={ff,-{Stealth[length=3.4pt,width=3.4pt]}},
  suq/.style={circle,draw=gblue,double=white,double distance=1.35pt,fill=gblue!7,
    line width=.65pt,minimum size=8.6mm,inner sep=1.6pt},
  spq/.style={circle,draw=spink,fill=spink!9,line width=.85pt,minimum size=8.6mm,inner sep=2pt},
  qbox/.style={rectangle,draw=goldink,fill=yellow!9,minimum height=5.1mm,line width=.72pt,inner sep=2.5pt},
  labelq/.style={fill=white,inner sep=.65pt,font=\footnotesize},
  un/.style={circle,draw=black!85,fill=white,line width=.65pt,minimum size=5.7mm,inner sep=1pt},
  outtensor/.style={postaction={decorate},decoration={markings,
    mark=at position .30 with {\arrow{Stealth[length=2.5pt,width=2.5pt]}},
    mark=at position .70 with {\arrowreversed{Stealth[length=2.5pt,width=2.5pt]}}}},
  intensor/.style={postaction={decorate},decoration={markings,
    mark=at position .26 with {\arrowreversed{Stealth[length=2.5pt,width=2.5pt]}},
    mark=at position .74 with {\arrow{Stealth[length=2.5pt,width=2.5pt]}}}},
  arr/.style={-{Stealth[length=5pt]},line width=.75pt,draw=black!78}}
\tikzset{orthnew/.style={},orthlabel/.style={},orthnode/.style={},orthrank/.style={}}
\newif\ifrankexample
\newcommand{\instantonMzero}{M_0}
\newcommand{\EQ}[1]{%
\begin{tikzpicture}[x=1.03cm,y=1cm,font=\footnotesize,baseline=(Z.center)]
\ifcase#1\def\cn{2n+1}\def\fn{2n+3}\def\hn{2n}\or
  \def\cn{2n+3}\def\fn{2n+4}\def\hn{2n}\or
  \def\cn{2n+5}\def\fn{2n+6}\def\hn{2n+2}\or
  \def\cn{2n+5}\def\fn{2n+6}\def\hn{2n+2}\fi
\ifrankexample\def\cn{7}\def\fn{8}\def\hn{4}\fi
\node[suq,orthrank](Z) at (0,0){$\cn$};
\node[qbox,orthrank](F) at (0,2.1){$\fn$};
\node[spq](H) at (2.12,0){$\hn$};
\node[qbox](o) at (-2.77,0){$1$};
\ifnum#1=0
  \node[qbox](U) at (0,-2.08){$1_d$};
  \node[qbox](I) at (-2.77,1.66){$1$};
  \node[labelq,left=2pt of I]{$m$};
\else
  \node[suq,minimum size=7.1mm,orthnode](U) at (0,-2.08){$2$};
  \node[qbox](L) at (-1.47,-1.05){$2_{\rm fake}$};
  \node[qbox,orthnode](I) at (-2.77,1.66){$1$};
  \ifnum#1=1\node[labelq,orthlabel,left=2pt of I,align=right,font=\scriptsize]{$M_+$\\$\instantonMzero$\\$M_-$};
  \else\node[labelq,orthlabel,left=2pt of I]{$M$};\fi
  \draw[ed,orthnew](L.34) to[bend left=12]node[labelq,orthlabel,pos=.46,above left,inner sep=0pt]{$C$}(Z.210);
  \draw[ed,orthnew](L.12) to[bend right=12]node[labelq,orthlabel,pos=.57,below right,inner sep=0pt]{$C_d$}(Z.229);
  \draw[fa,orthnew](F.221)--node[labelq,orthlabel,pos=.53,left]{$R$}(L.75);
  \ifnum#1=1\draw[e,orthnew](L)--node[labelq,orthlabel,below left]{$R_d$}(U.150);\fi
  \ifnum#1=3\draw[e,orthnew](L)--node[labelq,orthlabel,below left]{$R_d$}(U.150);\fi
\fi
\draw[ed,preaction={draw=white,line width=2.5pt,-}](o)--node[labelq,above,pos=.40]{$D$}(Z);
\draw[ed](Z)--node[labelq,right]{$Q$}(F);
\draw[ed](Z)--node[labelq,right,pos=.66]{$Q_d$}(U);
\draw[ed](H.157) to[bend right=10]node[labelq,above]{$\Phi$}(Z.24);
\draw[ed](H.203) to[bend left=10]node[labelq,below]{$\widehat{\Phi}$}(Z.336);
\draw[e,outtensor](Z.300) .. controls +(.35,-.67) and +(.80,-.37) .. (Z.324);
\node[labelq] at (.99,-.86){$A$};
\draw[fa](F.195)--node[labelq,pos=.49,above left]{$P$}(o.58);
\draw[ed](F)--node[labelq,above right]{$S$}(H);
\draw[e](H)--node[labelq,below right]{$S_d$}(U);
\ifnum#1=0
 \draw[ff](o)--node[labelq,below left]{$P_d$}(U);
\else
 \draw[e](o.263) .. controls +(.08,-1.03) and +(-1.15,-.09) ..node[labelq,pos=.49,below left]{$P_d$}(U.185);
\fi
\end{tikzpicture}}
\newcommand{\TwoNode}[1]{%
\begin{tikzpicture}[x=1cm,y=1cm,font=\footnotesize,baseline=(N1.center)]
\node[suq](N1) at (-1.25,0){$n{+}2$};
\node[suq](N2) at (1.25,0){$n{+}2$};
\node[qbox](o1) at (-2.95,0){$1$};
\node[qbox](o2) at (2.95,0){$1$};
\draw[ed](o1)--node[labelq,above]{$C_L$}(N1);
\draw[ed](o2)--node[labelq,above]{$C_R$}(N2);
\ifnum#1=0
 \node[qbox](F) at (0,2.0){$2n{+}5$};
 \draw[e,intensor](N1.30) to[bend left=28]node[labelq,above]{$\widehat{\Phi}$}(N2.150);
 \draw[e,intensor](N1.330) to[bend right=28]node[labelq,below]{$\Phi$}(N2.210);
\else
 \node[qbox](F) at (0,2.0){$2n{+}4$};
 \node[qbox](S) at (0,-2.0){$1_\star$};
 \draw[e,intensor](N1.30) to[bend left=28]node[labelq,above]{$\widehat{\Phi}$}(N2.150);
 \draw[e,intensor](N1.330) to[bend right=28]node[labelq,below]{$\Phi$}(N2.210);
 \draw[ed](N1)--node[labelq,below left]{$Q_L^\star$}(S);
 \draw[e,outtensor](N2)--node[labelq,below right]{$Q_{R\star}$}(S);
 \draw[fa](S.west) to[bend left=22]node[labelq,below left]{$P_{L\star}$}(o1.south);
 \draw[fa](o2.south) to[bend left=22]node[labelq,below right]{$P_R^\star$}(S.east);
\fi
\draw[ed](N1)--node[labelq,above left]{$Q_L$}(F);
\draw[e,outtensor](N2)--node[labelq,above right]{$Q_R$}(F);
\draw[fa](F.west) to[bend right=22]node[labelq,above left]{$P_L$}(o1.north);
\draw[fa](o2.north) to[bend right=22]node[labelq,above right]{$P_R$}(F.east);
\end{tikzpicture}}
\newcommand{\TwoNodeFlow}[1]{%
\begin{tikzpicture}[x=1cm,y=1cm,font=\footnotesize,baseline=(N1.center)]
\ifcase#1
 \node[suq](N1) at (-1.25,0){$n{+}2$};
 \node[suq](N2) at (1.25,0){$n{+}2$};
 \node[qbox](o1) at (-2.95,0){$1$};
 \node[qbox](o2) at (2.95,0){$1$};
 \node[qbox](F) at (0,2.0){$2n{+}4$};
 \node[qbox](S) at (0,-2.0){$1_\star$};
 \draw[ed](o1)--node[labelq,above]{$C_L$}(N1);
 \draw[ed](o2)--node[labelq,above]{$C_R$}(N2);
 \draw[e,intensor](N1.30) to[bend left=28]node[labelq,above]{$\widehat{\Phi}$}(N2.150);
 \draw[e,intensor](N1.330) to[bend right=28]node[labelq,below]{$\Phi$}(N2.210);
 \draw[ed](N1)--node[labelq,above left]{$Q_L$}(F);
 \draw[e,outtensor](N2)--node[labelq,above right]{$Q_R$}(F);
 \draw[ed](N1)--node[labelq,below left]{$Q_L^\star$}(S);
 \draw[e,outtensor](N2)--node[labelq,below right]{$Q_{R\star}$}(S);
 \draw[fa](F.west) to[bend right=22]node[labelq,above left]{$P_L$}(o1.north);
 \draw[fa](o2.north) to[bend right=22]node[labelq,above right]{$P_R$}(F.east);
 \draw[fa,draw=irred,line width=1.1pt](S.west) to[bend left=22]node[labelq,below left,text=irred]{$\lambda_LP_{L\star}$}(o1.south);
 \draw[fa,draw=irred,line width=1.1pt](o2.south) to[bend left=22]node[labelq,below right,text=irred]{$\lambda_RP_R^\star$}(S.east);
\or
 \node[suq](N1) at (-1.15,0){$n{+}1$};
 \node[suq](N2) at (1.15,0){$n{+}1$};
 \node[qbox](F) at (0,1.85){$2n{+}4$};
 \draw[e,intensor](N1.30) to[bend left=28]node[labelq,above]{$\widehat{\Phi}_\perp$}(N2.150);
 \draw[e,intensor](N1.330) to[bend right=28]node[labelq,below]{$\Phi_\perp$}(N2.210);
 \draw[ed](N1)--node[labelq,above left]{$Q_L$}(F);
 \draw[e,outtensor](N2)--node[labelq,above right]{$Q_R$}(F);
\or
 \node[suq](N1) at (0,0){$n{+}1$};
 \node[qbox](F) at (0,1.85){$2n{+}4$};
 \draw[ed](N1.115) to[bend left=14]node[labelq,left]{$Q_L$}(F.235);
 \draw[ed](F.305) to[bend left=14]node[labelq,right]{$Q_R$}(N1.65);
 \draw[e](N1.235) .. controls +(-.55,-.80) and +(.55,-.80) .. (N1.305);
 \node[labelq] at (0,-1.02){$\Phi_{\rm adj}$};
\fi
\end{tikzpicture}}
\newcommand{\QSO}{%
\begin{tikzpicture}[x=1.03cm,y=1cm,font=\footnotesize,baseline=(Z.center)]
\node[suq](Z) at (0,0){$M{+}F$};
\node[qbox](F) at (0,2.1){$M{+}4$};
\node[qbox](H) at (2.25,0){$M$};
\node[qbox](o) at (-2.6,0){$F_{\rm fake}$};
\draw[ed](o)--node[labelq,above,pos=.42]{$D$}(Z);
\draw[ed](Z)--node[labelq,right]{$Q$}(F);
\draw[e,intensor](H.160) to[bend right=12]node[labelq,above]{$\Phi$}(Z.22);
\draw[ed](H.200) to[bend left=12]node[labelq,below]{$\widehat{\Phi}$}(Z.338);
\draw[e,outtensor](F.east) to[bend left=8]node[labelq,above right]{$S$}(H.north);
\draw[e,outtensor](Z.250) .. controls +(-.30,-.78) and +(.30,-.78) .. (Z.290);
\node[labelq] at (.48,-.88){$A$};
\draw[fa](F.west) to[bend right=10]node[labelq,above left]{$P$}(o.north);
\draw[ff,intensor](o.200) .. controls +(-.75,-.30) and +(-.75,.30) .. (o.160);
\node[labelq] at (-3.78,0){$G$};
\end{tikzpicture}}
\newcommand{\TwoNodeStar}{\TwoNodeSplit{2n{+}4}{4n{+}6}}
\newcommand{\TwoNodeSplit}[2]{%
\begin{tikzpicture}[x=1cm,y=1cm,font=\footnotesize,baseline=(N1.center)]
\node[suq](N1) at (-1.12,0){$#1$};
\node[suq](N2) at (1.12,0){$#1$};
\node[qbox](o1) at (-2.62,0){$1$};
\node[qbox](o2) at (2.62,0){$1$};
\draw[ed](o1)--node[labelq,above]{$C_L$}(N1);
\draw[ed](o2)--node[labelq,above]{$C_R$}(N2);
\node[qbox](F) at (0,2.0){$#2$};
\node[qbox](S) at (0,-2.0){$3_\star$};
\draw[e,intensor](N1.30) to[bend left=28]node[labelq,above]{$\widehat{\Phi}$}(N2.150);
\draw[e,intensor](N1.330) to[bend right=28]node[labelq,below]{$\Phi$}(N2.210);
\draw[ed](N1)--node[labelq,below left]{$Q_L^\star$}(S);
\draw[e,outtensor](N2)--node[labelq,below right]{$Q_{R\star}$}(S);
\draw[fa](S.west) to[bend left=22]node[labelq,below left]{$P_{L\star}$}(o1.south);
\draw[fa](o2.south) to[bend left=22]node[labelq,below right]{$P_R^\star$}(S.east);
\draw[ed](N1)--node[labelq,above left]{$Q_L$}(F);
\draw[e,outtensor](N2)--node[labelq,above right]{$Q_R$}(F);
\draw[fa](F.west) to[bend right=22]node[labelq,above left]{$P_L$}(o1.north);
\draw[fa](o2.north) to[bend right=22]node[labelq,above right]{$P_R$}(F.east);
\end{tikzpicture}}
\tikzset{foldstep/.style={-{Stealth[length=2.6mm]},draw=massblue,line width=1pt},
 foldtext/.style={align=center,font=\scriptsize,text=massblue,inner sep=2pt},
 foldtitle/.style={font=\small\bfseries,inner sep=1pt},
 foldW/.style={font=\footnotesize,inner sep=1pt}}
\newcommand{\FoldFigure}{%
\begin{tikzpicture}[x=1cm,y=1cm,
  guide/.style={font=\small\sffamily\bfseries,text=massblue,anchor=west,inner sep=0pt}]
 \draw[ruleink] (0,0)--(15.15,0) (0,-14.32)--(15.15,-14.32);
 \node[guide] at (.16,-.51) {Mass and folding};
 \node[anchor=west,font=\small,inner sep=0pt] at (.16,-1.23)
   {$\delta W=m(M^1{}_1+M^2{}_2-M^3{}_3+\det \widehat{\Phi})$};
 \draw[ruleink!80] (.16,-1.77)--(7.6,-1.77);
 \node[anchor=north west,font=\small,inner sep=0pt] at (.2,-2.14)
   {$\begin{aligned}
      \widehat{\Phi}&\longmapsto S, &\Phi&\longmapsto A\\[3pt]
      Q_L&\longmapsto Q, &Q_R&\longmapsto JQ\\[3pt]
      Q_L^\star,Q_{R\star}&\longmapsto Q_\star, &C_{L,R}&\longmapsto C\\[3pt]
      P_{L\star},P_R^\star&\longmapsto P_\star, &P_{L,R}&\longmapsto P
     \end{aligned}$};
 \node[guide] at (.16,-4.95) {Higgs flow};
 \node[anchor=west,font=\small,inner sep=0pt] at (.16,-5.64)
  {$P_{\star+}=1,\quad P_{\star0}=0,\quad P_{\star-}=\sigma$};
 \node[anchor=west,font=\small,inner sep=0pt] at (.16,-6.27)
  {Integrate out $C$ and $Q_{\star-}$.};
 \draw[ruleink!80] (.16,-6.9)--(7.6,-6.9);
 \node[foldtitle] at (3.17,-7.54){$\cT_{2n+2}[A_{4n+9}]$};
 \node (L) at (3.17,-10.27) {\TwoNodeStar};
 \node[foldW,anchor=north] at (3.17,-12.68){$\begin{aligned}
   W={}&\Phi(Q_LQ_R+Q_L^\star Q_{R\star})+\epsilon_L\epsilon_R\,\Phi\widehat{\Phi}^{2n+3}\\
       &+P_LC_LQ_L+P_RC_RQ_R\\
       &+P_{L\star}C_LQ_L^\star+P_R^\star C_RQ_{R\star}\end{aligned}$};
 \node[foldtitle] at (11.98,-7.54){$\cT_{n+1}[C_{2n+3}\,A_1]$};
 \node (B) at (11.98,-10.27) {\TQ{1}{2n{+}4}{4n{+}6}};
 \node[foldW,anchor=north] at (11.98,-12.68){$\begin{aligned}
   W={}&AQQJ+S^{ab}Q^u_{\star a}Q^v_{\star b}\delta_{uv}\\
       &+PCQ+P_\star CQ_\star+\det S\end{aligned}$};
 \node[foldtitle] at (11.98,-.40){$\cT_n[C_{2n+3}]$};
 \node (T) at (11.98,-2.86) {\TQ{2}{2n{+}4}{4n{+}6}};
 \node[foldW,anchor=north] at (11.98,-5.2){$\begin{aligned}
   W={}&AQQJ+Q_{\star0}^{\tens}SQ_{\star0}+\det S\\
       &+PQ^{\tens}SQ_{\star+}+\sigma Q_{\star+}^{\tens}SQ_{\star+}\end{aligned}$};
 \draw[foldstep] (6.38,-10.27) --node[foldtext,above,font=\footnotesize] {mass and fold} (9.67,-10.27);
 \draw[foldstep] (11.98,-7.12) --node[foldtext,right=4pt,font=\footnotesize]{Higgs} (11.98,-6.32);
\end{tikzpicture}}
\newcommand{\TQ}[3]{\begin{tikzpicture}[x=1cm,y=1cm,font=\small,baseline=(G.center)]
\node[suq](G) at (0,0){$#2$};
\node[qbox](F) at (0,1.66){$\Sp(#3)$};
\draw[ed](G)--node[labelq,right]{$Q$}(F);
\draw[e,intensor](G.55) .. controls +(.52,.62) and +(.88,.12) .. (G.12);
\node[labelq] at (1.13,.66){$S$};
\draw[e,intensor](G.348) .. controls +(.88,-.12) and +(.52,-.62) .. (G.305);
\node[labelq] at (1.13,-.66){$A$};
\ifcase#1
 \node[qbox](Y) at (0,-1.66){$\SO(2)_I$};
 \draw[ed](G)--node[labelq,right]{$Q_\star$}(Y);
 \draw[ff](Y.315) .. controls +(.60,-.41) and +(.58,.42) .. (Y.45);
 \node[labelq] at (1.02,-1.66){$\phi$};
\or
 \node[qbox](Y) at (0,-1.66){$\SO(3)_I$};
 \node[qbox](o) at (-2.05,0){$1$};
 \draw[ed](o)--node[labelq,above]{$C$}(G);
 \draw[ed](G)--node[labelq,right]{$Q_\star$}(Y);
 \draw[ff](F.west) to[bend right=26]node[labelq,above left]{$P$}(o.north);
 \draw[ff](Y.west) to[bend left=26]node[labelq,below left]{$P_\star$}(o.south);
\or
 \node[qbox](Yp) at (-.68,-1.66){$1$};
 \node[qbox](Y) at (.68,-1.66){$1$};
 \draw[ed](G.246)--node[labelq,left,pos=.56]{$Q_{\star+}$}(Yp.north);
 \draw[ed](G.294)--node[labelq,right,pos=.56]{$Q_{\star0}$}(Y.north);
 \draw[ff](F.west) .. controls +(-1.8,-.3) and +(-1.35,.45) .. node[labelq,left]{$P$}(Yp.west);
 \draw[ff](Yp.240) .. controls +(-.32,-.42) and +(.32,-.42) .. (Yp.300);
 \node[labelq,anchor=west] at (-.44,-2.12){$\sigma$};
\fi
\end{tikzpicture}}

\newcommand{\wehigh}{\begin{aligned}
  W={}&A(\widehat{\Phi}\Phi+C_dC)\\&+Q\Phi S+QCR+Q_d\widehat{\Phi} S_d\\&+PDQ+P_dDQ_d\\
      &+Q_dC_dR_d+MR_d^2\\&+(Q_dC)^2 .
\end{aligned}}
\newcommand{\wemid}{\begin{aligned}
  W={}&A(\widehat{\Phi}\Phi+C_dC)\\&+Q\Phi S+QCR+Q_d\widehat{\Phi} S_d\\&+PDQ+P_dDQ_d\\&+Q_dC_dR_d\\
      &+M_+R_d^2\\&+M_0R_d(Q_dC)\\&+M_-(Q_dC)^2 .
\end{aligned}}
\newcommand{\welow}{\begin{aligned}
 W={}&A\widehat{\Phi}\Phi+Q\Phi S+Q_d\widehat{\Phi} S_d\\&+PDQ+P_dDQ_d\\&+m\,\epsilon_cD(\widehat{\Phi}\widehat{\Phi})^n .
\end{aligned}}
\newcommand{\wthigh}{\begin{aligned} W={}&AQQJ+Q_{\star0}^{\tens}SQ_{\star0}\\
 &+PQ^{\tens}SQ_{\star+}\\&+\sigma Q_{\star+}^{\tens}SQ_{\star+}+\det S .\end{aligned}}
\newcommand{\wtmid}{\begin{aligned} W={}&A^{ab}Q_{ai}Q_{bj}J^{ij}\\
 &+S^{ab}Q^u_{\star a}Q^v_{\star b}\delta_{uv}\\&+P^iC^aQ_{ai}+P_{\star u}C^aQ^u_{\star a}\\&+\det S .\end{aligned}}
\newcommand{\wtlow}{\begin{aligned} W={}&AQQJ+S^{ab}Q^u_{\star a}Q^v_{\star b}\delta_{uv}\\&+\phi\det S .\end{aligned}}

\newcommand{\sixmirror}[1]{%
\begin{tikzpicture}[x=.69cm,y=.73cm,font=\scriptsize]
\node[un](g) at (0,0){6};
\foreach \x/\v in {1/5,2/4,3/3,4/2,5/1}{\node[un](a\x) at (\x,0){\v};}
\draw[e](g)--(a1);\foreach \a/\b in {1/2,2/3,3/4,4/5}{\draw[e](a\a)--(a\b);}
\node[un](l) at (-.65,1.05){3};\draw[e](g)--(l);
\node[un](b) at (-.65,-1.05){4};\node[un](c) at (-1.71,-1.05){2};
\draw[e](g)--(b)--(c);
\ifnum#1=1\node[un](d) at (-2.77,-1.05){1};\draw[e](c)--(d);\fi
\end{tikzpicture}}

\newcommand{\SymLightQuiver}{%
\begin{tikzpicture}[x=1cm,y=1cm,font=\footnotesize,baseline=(c.center)]
 \node[spq](H) at (0,0){$2n$};
 \node[qbox](F) at (0,1.95){$2n{+}4$};
 \node[qbox,draw=irred](L) at (2.05,0){$2_{\rm fake}$};
 \coordinate (c) at (0,.9);
 \draw[ed](H.115) to[bend left=16]node[labelq,left]{$q$}(F.235);
 \draw[ed](F.305) to[bend left=16]node[labelq,right]{$S$}(H.65);
 \draw[e,draw=irred](H)--node[labelq,above,text=irred]{$L$}(L);
 \draw[e](H.235) .. controls +(-.55,-.80) and +(.55,-.80) .. (H.305);
 \node[labelq] at (0,-1.02){$\Phi_{\rm adj}$};
\end{tikzpicture}}
\newcommand{\QSOchain}[1]{%
\begin{tikzpicture}[x=.8cm,y=.8cm,font=\footnotesize,baseline=(Z.center)]
\ifnum#1<2
 \ifnum#1=0\def\pr{}\node[suq](Z) at (0,0){$M{+}F$};\node[qbox](o) at (-2.6,0){$F$};
 \else\def\pr{'}\node[suq](Z) at (0,0){$M{+}F'$};\node[qbox](o) at (-2.6,0){$F'$};\fi
 \node[qbox](F) at (0,2.1){$M{+}4$};
 \node[qbox](H) at (2.25,0){$M$};
 \draw[ed](o)--node[labelq,above,pos=.42]{$D\pr$}(Z);
 \draw[ed](Z)--node[labelq,right]{$Q\pr$}(F);
 \draw[e,intensor](H.160) to[bend right=12]node[labelq,above]{$\Phi\pr$}(Z.22);
 \draw[ed](H.200) to[bend left=12]node[labelq,below]{$\widehat{\Phi}\pr$}(Z.338);
 \draw[e,outtensor](F.east) to[bend left=8]node[labelq,above right]{$S\pr$}(H.north);
 \draw[e,outtensor](Z.250) .. controls +(-.30,-.78) and +(.30,-.78) .. (Z.290);
 \node[labelq] at (.48,-.88){$A\pr$};
 \draw[fa](F.west) to[bend right=10]node[labelq,above left]{$P\pr$}(o.north);
 \draw[ff,intensor](o.200) .. controls +(-.75,-.30) and +(-.75,.30) .. (o.160);
 \node[labelq,left] at ([xshift=-.42cm]o.west){$G\pr$};
\else
 \ifnum#1=2\def\pr{}\node[suq](Z) at (0,0){$M{+}F$};\else\def\pr{'}\node[suq](Z) at (0,0){$M{+}F'$};\fi
 \node[spq](U) at (0,-1.85){$s$};
 \node[qbox](J) at (0,2.1){$|J|$};
 \node[qbox](H) at (2.25,0){$M$};
 \node[qbox](o) at (-2.6,0){$F$};
 \node[qbox](I) at (-2.6,-1.85){$|I|$};
 \node[qbox](Fp) at (2.25,-1.85){$F'$};
 \draw[ed](Z)--node[labelq,right]{$Q_J\pr$}(J);
 \draw[e,intensor](H.160) to[bend right=12]node[labelq,above]{$\Phi\pr$}(Z.22);
 \draw[ed](H.200) to[bend left=12]node[labelq,below]{$\widehat{\Phi}\pr$}(Z.338);
 \draw[e,outtensor](J.east) to[bend left=8]node[labelq,above right]{$S_J\pr$}(H.north);
 \draw[ed](U)--node[labelq,above]{$Y$}(I);
 \draw[fa](I.north)--node[labelq,left]{$P_I$}(o.south);
 \draw[ff,intensor](o.200) .. controls +(-.75,-.30) and +(-.75,.30) .. (o.160);
 \node[labelq,left] at ([xshift=-.42cm]o.west){$G$};
 \draw[ff,outtensor](I.200) .. controls +(-.75,-.30) and +(-.75,.30) .. (I.160);
 \node[labelq,left] at ([xshift=-.42cm]I.west){$\eta$};
 \draw[fa](I.south east) to[bend right=28]node[labelq,above,pos=.3]{$\xi$}(Fp.south west);
 \draw[ff,intensor](Fp.340) .. controls +(.75,-.30) and +(.75,.30) .. (Fp.20);
 \node[labelq,right] at ([xshift=.42cm]Fp.east){$\chi$};
 \draw[e,outtensor](I.south) .. controls (-2.6,-3.75) and (4.0,-3.75) .. (4.0,-1.25)
   .. controls (4.0,-.30) and (3.2,0) .. (H.east);
 \node[labelq,right] at (3.88,-2.45){$S_I$};
 \ifnum#1=2
  \draw[ed](Z)--node[labelq,left]{$Z$}(U);
  \draw[ed](o)--node[labelq,above,pos=.42]{$D$}(Z);
  \draw[ed](Fp)--node[labelq,above]{$V$}(U);
  \draw[e,intensor](Fp.north west)--node[labelq,right,pos=.3]{$\Psi$}(Z.315);
  \draw[fa](J.west) to[bend right=10]node[labelq,above left]{$P_J$}(o.north);
 \else
  \draw[ed](Z)--node[labelq,left]{$z$}(U);
  \draw[e,intensor](o)--node[labelq,above,pos=.42]{$\tilde D$}(Z);
  \draw[ed](o.south east)--node[labelq,below left,pos=.5]{$E$}(U.north west);
  \draw[ed](Fp.north west)--node[labelq,right,pos=.3]{$D'$}(Z.315);
  \draw[fa,preaction={draw=white,line width=2.4pt,-}](J.north east) .. controls (4.6,2.7) and (3.6,-.9) .. node[labelq,right,pos=.4]{$P'_J$}(Fp.north east);
 \fi
\fi
\end{tikzpicture}}
\newcommand{\SphereBase}{%
 \shade[ball color=gray!8,opacity=.9] (0,0) circle (1.45);
 \draw[thin] (0,0) circle (1.45);
 \draw[thin,gray] (-1.45,0) arc (180:360:1.45 and .38);
 \draw[thin,gray,dashed] (1.45,0) arc (0:180:1.45 and .38);}
\newcommand{\TrinionSphere}[1]{%
\begin{tikzpicture}[x=1cm,y=1cm,font=\footnotesize,
  puncture label/.style={inner sep=0pt,outer sep=0pt},
  leader/.style={thin,draw=black!65}]
\useasboundingbox (-3.54,-1.47) rectangle (3.54,2.00);
\SphereBase
\coordinate (p1) at (0,.94);
\coordinate (p2) at (-.82,-.60);
\coordinate (p3) at ( .82,-.60);
\ifnum#1=1
 \def\partA{[5,3]}\def\partB{[1^6]}\def\partC{[1^6]}
 \draw[thick,dashed,irred] (p2) .. controls (-.3,-.95) and (.3,-.95) .. (p3);
 \node[irred,font=\scriptsize] at (0,-1.13){twist line};
\else
 \def\partA{[1^6]}\def\partB{[3^2]}\def\partC{[2^2,1^2]}
\fi
\draw[leader] (p1)--(0,1.58) (p2)--(-1.54,-.60) (p3)--(1.54,-.60);
\foreach \p in {p1,p2,p3} \fill (\p) circle (1.6pt);
\node[puncture label,anchor=south] at (0,1.67) {$\rho_1=\partA$};
\node[puncture label,anchor=east] at (-1.63,-.60) {$\rho_2=\partB$};
\node[puncture label,anchor=west] at (1.63,-.60) {$\rho_3=\partC$};
\end{tikzpicture}}
\definecolor{soink}{HTML}{6E3F8A}
\tikzset{soq/.style={circle,draw=soink,fill=soink!8,line width=.85pt,minimum size=8.6mm,inner sep=1.4pt}}
\newcommand{\ConfGauge}[1]{\begin{tikzpicture}[x=1cm,y=1cm,font=\small,baseline=(current bounding box.center)]
\ifnum#1<2
\node[suq](G) at (0,0){$H{+}1$};
\node[qbox](F) at (0,1.66){$\Sp(2H)$};
\node[qbox](o) at (-1.45,0){$1$};
\draw[ed](G)--node[labelq,right]{$Q$}(F);
\draw[ed](o)--node[labelq,above]{$C$}(G);
\draw[fa](F.west) to[bend right=30]node[labelq,above left]{$P$}(o.north);
\draw[e,intensor](G.348) .. controls +(.88,-.12) and +(.52,-.62) .. (G.305);
\node[labelq] at (1.13,-.66){$A$};
\fi
\ifcase#1
 \node[soq](Y) at (0,-1.75){$3$};
 \draw[e,intensor](G.55) .. controls +(.52,.62) and +(.88,.12) .. (G.12);
 \node[labelq] at (1.13,.66){$S$};
 \draw[ed](G)--node[labelq,right]{$Q_\star$}(Y);
 \draw[fa,draw=irred](Y.west) to[bend left=30]node[labelq,below left,text=irred]{$P_\star$}(o.south);
 \draw[e,draw=irred](Y.235) .. controls +(-.55,-.80) and +(.55,-.80) .. (Y.305);
 \node[labelq,text=irred] at (.78,-2.48){$\Phi_I$};
\or
 \node[soq](Y) at (0,-1.75){$H{+}2$};
 \draw[ed](Y)--node[labelq,right]{$y$}(G);
\or
 \node[qbox](F) at (0,1.66){$\Sp(2H)$};
 \node[soq](Y) at (0,-1.75){$H{+}2$};
 \draw[e](Y)--node[labelq,right]{$M$}(F);
 \draw[e](Y.235) .. controls +(-.55,-.80) and +(.55,-.80) .. (Y.305);
 \node[labelq] at (.70,-2.48){$\Psi$};
\fi
\end{tikzpicture}}
\newcommand{\ConfGaugeArrow}[2]{\raisebox{.2cm}{\begin{tabular}{@{}c@{}}{\small #1}\\{\small #2}\\[1pt]$\xrightarrow{\hspace{1.9cm}}$\end{tabular}}}
\newcommand{\ConfGaugeFigure}{%
\begin{tabular}{@{}c@{\hspace{2pt}}c@{\hspace{2pt}}c@{\hspace{2pt}}c@{\hspace{2pt}}c@{}}
\ConfGauge{0} & \ConfGaugeArrow{duality of the}{$\SO(3)$ node \cite{IS}} &
\ConfGauge{1} & \ConfGaugeArrow{s-confinement of}{the $\SU(H{+}1)$ node} & \ConfGauge{2}\\[14pt]
{\small$\begin{aligned}W={}&AQQJ+SQ_\star Q_\star+PCQ\\&+P_\star CQ_\star+\det S+\textcolor{irred}{\Phi_I\cdot P_\star}\end{aligned}$} & &
{\small$\begin{aligned}W={}&AQQJ+PCQ\\&+\det(yy^{\tens})\end{aligned}$} & &
{\small$W=\Psi MMJ$}
\end{tabular}}
\tikzset{phiframe/.style={draw=black!45,densely dashed,rounded corners=2pt,inner sep=2.2pt}}
\newcommand{\SconfStep}[1]{\begin{tikzpicture}[x=.78cm,y=.86cm,font=\scriptsize,baseline=(current bounding box.center),
  suq/.append style={minimum size=7mm},spq/.append style={minimum size=7mm},soq/.append style={minimum size=6.4mm,inner sep=.8pt},
  qbox/.append style={minimum height=4.1mm,inner sep=1.5pt}]
\node[qbox](Fq) at (0,1.75){$\Sp(2H)$};
\ifnum#1<3
 \node[soq](Y) at (-2.13,.46){\fontsize{7.3}{8}\selectfont$H{+}2$};
 \node[qbox](O) at (-2.13,-.58){$1$};
 \node[phiframe,fit=(Y)(O)](P){};
 \node[qbox](K) at (1.75,0){$K$};
 \draw[ff](K.30) .. controls +(.55,.35) and +(.55,-.35) .. (K.330);
 \node[labelq] at (2.62,0){$T$};
\fi
\ifnum#1>0\ifnum#1<3
 \draw[fa](P.north) to[bend left=24]node[labelq,above left]{$\mathcal M$}(Fq.west);
\fi\fi
\ifcase#1
 \node[suq](G) at (0,0){$H{+}1$};
 \node[spq](H) at (0,-2.25){\fontsize{7.3}{8}\selectfont$H{+}K{-}3$};
 \draw[ed](P)--node[labelq,above]{$\Phi$}(G);
 \draw[ed](G)--node[labelq,right]{$Q$}(Fq);
 \draw[ed](G)--node[labelq,above]{$U$}(K);
 \draw[ed](H)--node[labelq,right]{$X$}(G);
 \draw[e](H) to[bend right=25]node[labelq,below right]{$V$}(K);
\or
 \node[suq](G) at (0,0){\fontsize{7.3}{8}\selectfont$H{+}K{-}1$};
 \node[spq](H) at (0,-2.25){\fontsize{7.3}{8}\selectfont$H{+}K{-}3$};
 \draw[ed](G)--node[labelq,above]{$\varphi$}(P);
 \draw[ed](Fq)--node[labelq,right]{$q$}(G);
 \draw[ed](K)--node[labelq,above]{$u$}(G);
 \draw[ed](G)--node[labelq,right]{$x$}(H);
 \draw[fa](P.south) .. controls (-2.0,-4.1) and (1.75,-4.1) .. node[labelq,below,pos=.5]{$\mathcal M'$}(K.south);
\or
 \node[spq](G) at (0,0){\fontsize{7.3}{8}\selectfont$H{+}K{-}1$};
 \draw[e](G)--node[labelq,above]{$\varphi$}(P);
 \draw[e](K)--node[labelq,above]{$u$}(G);
 \draw[fa](P.south) .. controls (-2.0,-1.75) and (1.75,-1.75) .. node[labelq,below,pos=.5]{$\mathcal M'$}(K.south);
\or
 \node[soq](Y) at (0,-1.5){\fontsize{7.3}{8}\selectfont$H{+}2$};
 \node[qbox](O) at (-1.25,.1){$1$};
 \draw[e](Y)--node[labelq,right]{$M$}(Fq);
 \draw[fa](O)--node[labelq,above left]{$N$}(Fq);
 \draw[e](O)--node[labelq,below left]{$v$}(Y);
 \draw[e](Y.235) .. controls +(-.5,-.75) and +(.5,-.75) .. (Y.305);
 \node[labelq] at (.62,-2.2){$\Psi$};
\fi
\end{tikzpicture}}
\newcommand{\SconfArrow}{\raisebox{.05cm}{\color{massblue}$\rightarrow$}}
\newcommand{\SconfSequence}{%
\begin{tabular}{@{}c@{\hspace{1pt}}c@{\hspace{1pt}}c@{\hspace{1pt}}c@{\hspace{1pt}}c@{\hspace{1pt}}c@{\hspace{1pt}}c@{}}
\SconfStep{0} & \SconfArrow & \SconfStep{1} & \SconfArrow & \SconfStep{2} & \SconfArrow & \SconfStep{3}\\[4pt]
{\scriptsize$\begin{aligned}W={}&XXQQJ\\&+XVU+VVT\end{aligned}$} & &
{\scriptsize$\begin{aligned}W={}&\mathcal M\varphi q+\mathcal M'\varphi u\\&+xxqqJ+T\,xxuu\end{aligned}$} & &
{\scriptsize$\begin{aligned}W={}&\varphi\varphi\mathcal M\mathcal MJ\\&+\mathcal M'\varphi u+T\,uu\end{aligned}$} & &
{\scriptsize$\begin{aligned}W={}&\Psi MMJ\\&+vMNJ\end{aligned}$}
\end{tabular}}

\definecolor{massblue}{HTML}{245470}
\definecolor{massteal}{HTML}{20655D}
\definecolor{massgray}{HTML}{59656D}
\tikzset{
 massnode/.style={rounded corners=2pt,draw=massblue,line width=.7pt,
   fill=massblue!4,align=center,inner xsep=4pt,inner ysep=4pt,font=\small},
 massflow/.style={-{Stealth[length=2mm]},draw=massblue,line width=.86pt},
 massedge/.style={-{Stealth[length=1.6mm]},draw=massgray,densely dashed,line width=.72pt},
 boundary/.style={rounded corners=2pt,minimum height=1.89cm,draw=massgray!75,fill=massgray!3,align=center,inner sep=3pt,font=\scriptsize},
 twistednode/.style={massnode,draw=massteal,fill=massteal!5,minimum width=3.45cm},
 twistarrow/.style={massflow,draw=massteal}}
\newcommand{\dd}{\textcolor{massgray}{5d:}}
\newcommand{\fd}{\textcolor{massgray}{4d:}}
\newcommand{\fivefour}[3]{\begin{tabular}{@{}c@{}}\dd\ #1\\#2\fd\ #3\end{tabular}}
\newcommand{\sutwo}[2]{[#1]{-}\SU(2)^n\ifx\relax#2\relax\else{-}[#2]\fi}
\newcommand{\untwisteddiamond}{%
\begin{tikzpicture}[x=1cm,y=1cm]
 \node[massnode] (H) at (.6,0) {\fivefour{$\SU(n+1)_{1/2}+(2n+5)\mathrm F$}{$=\Sp(2n)+(2n+5)\mathrm F$\\$=\sutwo{4}{3}$\\[1pt]}{$\Ea$\\[-1pt]{\scriptsize\color{massgray}Lagrangian: fig.~\ref{fig:E8}}}};
 \node[massnode] (M) at (-2.3,-3.2) {\fivefour{$\SU(n+1)_1+(2n+4)\mathrm F$}{$=\Sp(2n)+(2n+4)\mathrm F$\\$=\sutwo{4}{2}$\\[1pt]}{$\Eb$\\[-1pt]{\scriptsize\color{massgray}Lagrangian: fig.~\ref{fig:E7}}}};
 \node[massnode] (T) at (3.5,-3.2) {\fivefour{$\SU(n+1)_0+(2n+4)\mathrm F$}{$=\sutwo{3}{3}$\\[1pt]}{$\Et$\\[-1pt]{\scriptsize\color{massgray}Lagrangian: fig.~\ref{fig:tildeR}}}};
 \node[massnode] (G) at (-4.4,-6.5) {\fivefour{$\SU(n+1)_{3/2}+(2n+3)\mathrm F$}{$=\Sp(2n)+(2n+3)\mathrm F$\\$=\sutwo{4}{1}$\\[1pt]}{$\Ec=R_{2,2n+1}$\\[-1pt]{\scriptsize\color{massgray}Lagrangian: fig.~\ref{fig:E6}}}};
 \node[massnode] (R) at (1.2,-6.5) {\fivefour{$\SU(n+1)_{1/2}+(2n+3)\mathrm F$}{$=\sutwo{3}{2}$\\[1pt]}{$\Eu=R_{0,n+2}$\\[-1pt]{\scriptsize\color{massgray}Lagrangian: fig.~\ref{fig:Rzero}}}};
 \foreach \i/\j in {H/M,H/T,M/G,M/R,T/R}{\draw[massflow](\i)--(\j);}
 \node[boundary](b2) at (-5.62,-9.75){\fivefour{$\SU(n+1)_2+(2n+2)\mathrm F$}{$=\Sp(2n)+(2n+2)\mathrm F$\\$=\sutwo{4}{}$\\}{$\Sp(2n)+(2n+2)\mathrm F$}};
 \node[boundary](b1) at (-1.45,-9.75){\fivefour{$\SU(n+1)_1+(2n+2)\mathrm F$}{$=\sutwo{3}{1}$\\}{$\SU(n+1)+(2n+2)\mathrm F$}};
 \node[boundary](b0) at (2.72,-9.75){\fivefour{$\SU(n+1)_0+(2n+2)\mathrm F$}{$=\sutwo{2}{2}$\\}{$[1]{-}\SU(2){-}$\\$\cT_{n-1}[A_{2n+1}\,A_1]$}};
 \foreach \i/\j in {G/b2,G/b1,R/b1,R/b0}{\draw[massedge](\i)--(\j);}
\end{tikzpicture}}
\newcommand{\sutwoe}[2]{[#1]{-}\SU(2)^{#2}{-}[#1]}
\tikzset{foldarrow/.style={-{Stealth[length=2mm]},draw=massblue,line width=.9pt,rounded corners=2pt},
 foldlabel/.style={align=center,font=\scriptsize,text=massblue,inner sep=1.5pt}}
\newcommand{\twistedlattice}{%
\begin{tikzpicture}[x=1cm,y=1cm]
 \node[text=massteal,font=\small\bfseries,align=center] at (-2.6,1.26){Odd twisted sequence};
 \node[text=massteal,font=\small\bfseries,align=center] at (2.6,1.26){Even twisted sequence};
 \node[twistednode] (OC) at (-2.6,0) {\fivefour{$\SU(2n+1)_0+(4n+4)\mathrm F$}{$=\sutwoe{3}{2n}$\\[1pt]}{$\Ca$\\[-1pt]{\scriptsize\color{massgray}Lagrangian: fig.~\ref{fig:C}}}};
 \node[twistednode] (OB) at (-2.6,-2.75) {\fivefour{$\SU(2n+1)_0+(4n+2)\mathrm F$}{$=\sutwoe{2}{2n}$\\[1pt]}{$\Cb$\\[-1pt]{\scriptsize\color{massgray}Lagrangian: fig.~\ref{fig:B}}}};
 \node[twistednode] (OA) at (-2.6,-5.5) {\fivefour{$\SU(2n+1)_0+4n\,\mathrm F$}{$=\sutwoe{1}{2n}$\\[1pt]}{$\Cc=R_{2,2n}$\\[-1pt]{\scriptsize\color{massgray}Lagrangian: GHLS2, fig.~\ref{fig:A}}}};
 \node[boundary,minimum width=3.2cm] (OG) at (-2.6,-7.75){4d: $\SO(2n+1)$\\ with $2n$ vector hypers};
 \node[twistednode] (EC) at (2.6,0) {\fivefour{$\SU(2n)_0+(4n+2)\mathrm F$}{$=\sutwoe{3}{2n-1}$\\[1pt]}{$\Ta$\\[-1pt]{\scriptsize\color{massgray}Lagrangian: fig.~\ref{fig:Cprime}}}};
 \node[twistednode] (EB) at (2.6,-2.75) {\fivefour{$\SU(2n)_0+4n\,\mathrm F$}{$=\sutwoe{2}{2n-1}$\\[1pt]}{$\Tb$\\[-1pt]{\scriptsize\color{massgray}Lagrangian: fig.~\ref{fig:Bprime}}}};
 \node[twistednode] (EA) at (2.6,-5.5) {\fivefour{$\SU(2n)_0+(4n-2)\mathrm F$}{$=\sutwoe{1}{2n-1}$\\[1pt]}{$\Tc$\\[-1pt]{\scriptsize\color{massgray}Lagrangian: fig.~\ref{fig:Aprime}}}};
 \node[boundary,minimum width=3.2cm] (EG) at (2.6,-7.75){4d: $\SO(2n)$\\ with $2n-1$ vector hypers};
 \foreach \i/\j in {OC/OB,OB/OA,EC/EB,EB/EA}{\draw[twistarrow](\i)--node[right=2pt,font=\scriptsize,text=massteal]{$-2\,\mathrm F$}(\j);}
 \foreach \i/\j in {OA/OG,EA/EG}{\draw[massedge](\i)--(\j);}
\end{tikzpicture}}

\tikzset{
 famnew/.style={rounded corners=2pt,draw=massblue,line width=.9pt,fill=massblue!5,align=center,inner xsep=3pt,inner ysep=2.5pt,font=\footnotesize,minimum width=3.05cm},
 fammass/.style={famnew,densely dashed},
 famflow/.style={-{Stealth[length=1.8mm]},draw=massgray,line width=.8pt},
 famflowL/.style={-{Stealth[length=2.9mm,width=2.5mm]},draw=uvblue,line width=1.95pt}}
\newcommand{\famnode}[3]{\begin{tabular}{@{}c@{}}$#1$\\[-1pt]{\scriptsize\color{massgray}$#2$}\\[-1.5pt]{\scriptsize\color{massblue}fig.~\ref{#3}}\end{tabular}}
\newcommand{\famnodeG}[3]{\begin{tabular}{@{}c@{}}$#1$\\[-1pt]{\scriptsize\color{massgray}$#2$}\\[-1.5pt]{\scriptsize\color{massblue}fig.~\ref{#3}, ref.~\cite{GHLS}}\end{tabular}}
\newcommand{\introfamilies}{%
\begin{tikzpicture}[x=1cm,y=1cm]
 \node[font=\footnotesize\sffamily\bfseries] at (2.2,1.55){Untwisted};
 \node[font=\footnotesize\sffamily] at (0,.88){Orthogonal};
 \node[font=\footnotesize\sffamily] at (4.4,-.88){Unitary};
 \node[famnew] (H) at (0,0) {\famnode{\Ea}{\SU(n+1)_{1/2}+(2n+5)\mathrm F}{fig:E8}};
 \node[famnew] (M) at (0,-1.82) {\famnode{\Eb}{\SU(n+1)_1+(2n+4)\mathrm F}{fig:E7}};
 \node[famnew] (G) at (0,-3.64) {\famnodeG{\Ec}{\SU(n+1)_{3/2}+(2n+3)\mathrm F}{fig:E6}};
 \node[famnew] (T) at (4.4,-1.82) {\famnode{\Et}{\SU(n+1)_0+(2n+4)\mathrm F}{fig:tildeR}};
 \node[fammass] (R) at (4.4,-3.64) {\famnode{\Eu}{\SU(n+1)_{1/2}+(2n+3)\mathrm F}{fig:Rzero}};
 \foreach \i/\j in {H/M,H/T,M/G,M/R}{\draw[famflow](\i)--(\j);}
 \draw[famflowL](T)--(R);
 \begin{scope}[xshift=9.6cm]
 \node[font=\footnotesize\sffamily\bfseries] at (1.95,1.55){Twisted};
 \node[famnew] (OC) at (0,0) {\famnode{\Ca}{\SU(2n+1)_0+(4n+4)\mathrm F}{fig:C}};
 \node[famnew] (OB) at (0,-1.82) {\famnode{\Cb}{\SU(2n+1)_0+(4n+2)\mathrm F}{fig:B}};
 \node[famnew] (OA) at (0,-3.64) {\famnodeG{\Cc}{\SU(2n+1)_0+4n\,\mathrm F}{fig:A}};
 \node[famnew] (EC) at (3.9,0) {\famnode{\Ta}{\SU(2n)_0+(4n+2)\mathrm F}{fig:Cprime}};
 \node[famnew] (EB) at (3.9,-1.82) {\famnode{\Tb}{\SU(2n)_0+4n\,\mathrm F}{fig:Bprime}};
 \node[famnew] (EA) at (3.9,-3.64) {\famnode{\Tc}{\SU(2n)_0+(4n-2)\mathrm F}{fig:Aprime}};
 \foreach \i/\j in {OC/OB,EC/EB}{\draw[famflow](\i)--(\j);}
 \foreach \i/\j in {OB/OA,EB/EA}{\draw[famflowL](\i)--(\j);}
 \end{scope}
\end{tikzpicture}}

\definecolor{uvblue}{HTML}{20549A}
\definecolor{irred}{HTML}{9F293C}
\definecolor{punctink}{HTML}{53426F}
\definecolor{ruleink}{HTML}{B5BFC1}
\newcommand{\cardhead}[1]{{\sffamily\bfseries\fontsize{8.8}{10.2}\selectfont #1}}
\newcommand{\wdisplay}[2]{\refstepcounter{equation}\label{#1}\wrepeat{#1}{#2}}
\newcommand{\wrepeat}[2]{\cardhead{Superpotential}\enspace{\scriptsize\eqref{#1}}\par\vspace{2pt}
  \(\displaystyle #2\)}
\newcommand{\flines}[1]{\(\begin{gathered}#1\end{gathered}\)}
\newcommand{\symflow}[2]{{\color{uvblue}\cardhead{UV}\enspace$\mathcal N=1$\par
  \vspace{1.5pt}#1\par}\vspace{3pt}
  {\color{black!63}$\big\downarrow$}\par\vspace{3pt}
  {\color{irred}\cardhead{IR}\enspace$\irsusy$\par\vspace{1.5pt}#2\par}}
\newcommand{\irsusy}{\mathcal N=2}\newcommand{\cardBRhead}{Deformations}
\newcommand{\rankone}[1]{\par{\fontsize{8}{9.5}\selectfont $n=1\quad #1$}}
\newcommand{\defline}[2]{{\fontsize{8.4}{10.4}\selectfont \mbox{$\delta W=#1$}\hspace{.5em}\mbox{$\to$\enspace #2}\par}\vspace{1.2pt}}
\newcommand{\defnote}[1]{{\fontsize{7.9}{9.6}\selectfont\color{black!72}#1\par}}
\newcommand{\ringrow}[2]{\par\noindent\begin{minipage}[t]{21.5mm}\sffamily\bfseries\fontsize{8.3}{10}\selectfont\strut #1\end{minipage}%
  \begin{minipage}[t]{\dimexpr\linewidth-22mm\relax}\raggedright\fontsize{9}{11}\selectfont #2\end{minipage}\par\vspace{1.8pt}}

\newcommand{\cardfived}{}
\newcommand{\fivedS}[1]{from 5d $#1$ on $S^1$}
\newcommand{\fivedT}[1]{from 5d $#1$ on $S^1$ with charge-conjugation twist}
\newcommand{\cardMQname}{Magnetic quiver}
\newcommand{\mirrorcard}{\renewcommand{\cardMQname}{3d mirror}\theorycard}
\newcommand{\theorycard}[8]{\begingroup\noindent
  {\color{ruleink}\hrule height .55pt}\vspace{3pt}
  {\large $#1$}\ifx\cardfived\empty\else\hfill{\small\color{black!72}\cardfived}\fi\par\vspace{3pt}
  \noindent\begin{minipage}[c]{.31\linewidth}\raggedright\fontsize{8.9}{10.7}\selectfont
       #3\end{minipage}\hfill
  \begin{minipage}[c]{.35\linewidth}\centering
       \adjustbox{max width=\linewidth}{#2}\end{minipage}\hfill
  \begin{minipage}[c]{.30\linewidth}\centering\fontsize{9}{10.7}\selectfont
       \symflow{#4}{#5}%
       \if\relax\detokenize{#8}\relax\else\par\vspace{6pt}{\cardhead{\cardMQname}\par}\vspace{3pt}%
       \adjustbox{max width=\linewidth}{#8}\fi\end{minipage}\par\vspace{4pt}
  {\color{ruleink!70}\hrule height .35pt}\vspace{3pt}
  \noindent\begin{minipage}[t]{.56\linewidth}
    {\cardhead{Chiral-ring generators}\par}\vspace{2pt}#7
  \end{minipage}\hfill
  \begin{minipage}[t]{.425\linewidth}\raggedleft
    {\cardhead{\cardBRhead}\par}\vspace{2pt}#6
  \end{minipage}\par
  \vspace{1pt}{\color{ruleink}\hrule height .55pt}\endgroup}
\newcommand{\casimirrow}[2]{\ringrow{Coulomb}{$#1$,\quad $#2$.}}
\newcommand{\higgsrow}[1]{\ringrow{Higgs}{#1}}
\newcommand{\mmrow}[1]{\ringrow{Moment maps}{#1}}
\newcommand{\orthmm}{(Q\widehat{\Phi})(Q\widehat{\Phi}),\ (Q\widehat{\Phi})S,\ SS}
\makeatletter
\newcommand{\partlabel}[2]{{\protected@edef\@currentlabel{\thefigure#1}\label{#2}}}
\makeatother

\tikzset{
  mq/.style={draw=black!85,fill=white,line width=.5pt,rounded corners=1.75mm,
    minimum height=3.5mm,minimum width=3.5mm,inner xsep=1pt,inner ysep=0pt,
    text height=1.55ex,text depth=.3ex,font=\scriptsize},
  mqe/.style={draw=black!85,line width=.5pt},
  mqdots/.style={inner xsep=1.4pt,inner ysep=0pt,minimum height=3.5mm,font=\scriptsize},
  mqbox/.style={draw=black!85,line width=.5pt,inner sep=.8pt}}
\newcommand{\mqgap}{1.1mm}
\newcommand{\mqchain}[5]{%
  \foreach \lb [count=\i] in {#5}{%
    \pgfmathtruncatemacro\mqj{\i-1}%
    \ifnum\i=1 \edef\mqpv{#1}\edef\mqpos{#2}\else\edef\mqpv{#4\mqj}\edef\mqpos{#3}\fi
    \ifdefstring{\lb}{dots}%
      {\edef\mqdo{\noexpand\node[mqdots,\mqpos\space of \mqpv](#4\i){$\noexpand\cdots$};}}%
      {\edef\mqdo{\noexpand\node[mq,\mqpos\space of \mqpv](#4\i){$\lb$};}}%
    \mqdo\draw[mqe](\mqpv)--(#4\i);}}
\newcommand{\mqdbl}[3]{\draw[mqe,double=white,double distance=1.2pt](#1)--(#2);
  \path (#1.east)--(#2.west) coordinate[pos=.5](mqm);
  \if<#3\draw[mqe]($(mqm)+(.045,.07)$)--($(mqm)+(-.03,0)$)--($(mqm)+(.045,-.07)$);
  \else\draw[mqe]($(mqm)+(-.045,.07)$)--($(mqm)+(.03,0)$)--($(mqm)+(-.045,-.07)$);\fi}
\newcommand{\mqstar}[4]{\begin{tikzpicture}[baseline=(c.base)]
  \node[mq](c){$#1$};
  \mqchain{c}{right=\mqgap}{right=\mqgap}{r}{#2}
  \mqchain{c}{above=.7mm}{above=.7mm}{u}{#3}
  \mqchain{c}{below=.7mm}{below=.7mm}{d}{#4}
  \end{tikzpicture}}
\newcommand{\mqfold}[3]{\begin{tikzpicture}[baseline=(c.base)]
  \node[mq](c){$#1$};
  \mqchain{c}{above right=.9mm and \mqgap}{right=\mqgap}{a}{#2}
  \mqchain{c}{below right=.9mm and \mqgap}{right=\mqgap}{b}{#2}
  \mqchain{c}{left=\mqgap}{left=\mqgap}{u}{#3}
  \end{tikzpicture}}
\newcommand{\mqtw}[3]{\begin{tikzpicture}[baseline=(k.base)]
  \node[mq](t0){$1$};
  \mqchain{t0}{right=\mqgap}{right=\mqgap}{t}{#1}
  \node[mq,right=2.6mm of t\mqlast](k){$#2$};
  \node[mqbox,fit=(k)](box){};
  \mqdbl{t\mqlast}{box}{<}
  \ifcase#3
    \node[mq,above right=.3mm and 1.3mm of box](v){$1$};
    \node[mq,below right=.3mm and 1.3mm of box](w){$1$};
    \draw[mqe](box)--(v)--(w)--(box);
  \or
    \node[mq,right=\mqgap of box](v){$2$};\draw[mqe](box)--(v);
    \node[mq,right=2.6mm of v](w){$1$};\mqdbl{v}{w}{>}
  \or
    \node[mq,right=\mqgap of box](v){$2$};\draw[mqe](box)--(v);
  \fi
  \end{tikzpicture}}
\newcommand{\mqlast}{4}

\newcommand{\CompareOrth}{%
 \begin{minipage}{\linewidth}\centering
 \begin{tabular}{@{}c@{\hspace{.065\linewidth}}c@{}}
 $\Ec$ \quad (GHLS1)&$\Eb$\\[4pt]
 \resizebox{.419\linewidth}{!}{\EQ{0}}&
 \resizebox{.445\linewidth}{!}{{\tikzset{
   orthrank/.style={text=irred},orthnode/.style={draw=irred,fill=irred!5,text=irred},
   orthnew/.style={draw=irred,line width=.91pt},
   orthlabel/.style={text=irred}}\EQ{1}}}
 \end{tabular}
 \end{minipage}}
\newcommand{\HiggsOrth}{%
 \begin{minipage}{\linewidth}\centering\rankexampletrue
 \begin{tabular}{@{}c@{\hspace{2pt}}c@{\hspace{2pt}}c@{}}
 $\cT_2[D_8\,A_1]$ && $\cT_1[D_8]=E_8$\\[3pt]
 \raisebox{-.5\height}{\resizebox{.367\linewidth}{!}{\EQ{1}}}&
 {\color{massblue}$\xrightarrow{\ \langle M_-\rangle=1\ }$}&
 \raisebox{-.5\height}{\resizebox{.345\linewidth}{!}{\EQ{3}}}\\[4pt]
 {\color{irred}\footnotesize$\begin{gathered}M_+R_d^2+M_0R_d\cdot(Q_dC)\\{}+M_-(Q_dC)^2\end{gathered}$}&&
 {\color{irred}\footnotesize$MR_d^2+(Q_dC)^2$}\\[4pt]
 $\Delta=4,6$&&$\Delta=6$
 \end{tabular}
 \end{minipage}}
\newcommand{\GHLSflow}{%
 \begin{minipage}{\linewidth}\centering
 \begin{tabular}{@{}c@{\quad}c@{\quad}c@{}}
 $\Cb$&&$\Cc$ \ (GHLS2)\\[4pt]
 \raisebox{-.5\height}{\scalebox{1.045}{\TQ{1}{2n{+}2}{4n{+}2}}}&
 {\color{massblue}$\xrightarrow[\ \langle CQ_1\rangle=\nu\ ]{\ -\nu P^1+\lambda Q_1^\tens S Q_{\star0}\ }$}&
 \raisebox{-.5\height}{\scalebox{1.045}{\TQ{0}{2n{+}1}{4n}}}
 \end{tabular}
 \end{minipage}}

\newcommand{\FoldExample}{%
 \begin{tikzpicture}[x=1cm,y=1cm,font=\small,
  fhead/.style={anchor=west,font=\sffamily\bfseries\small,text=massblue,inner sep=0pt},
  faxis/.style={draw=irred,line width=.9pt,densely dashed},
  fbox/.style={qbox,minimum width=6.4mm,minimum height=6.4mm},
  farr/.style={massflow,line width=.85pt},
  ftxt/.style={font=\footnotesize,text=massblue,align=center},
  fmag/.style={un,minimum size=5.8mm,inner sep=0pt}]
 \draw[ruleink] (0,0)--(15.1,0) (0,-2.62)--(15.1,-2.62)
    (0,-5.7)--(15.1,-5.7) (0,-11.9)--(15.1,-11.9);
 \node[fhead] at (.1,-.38){5d circle reduction};
 \node[fhead] at (.1,-3.01){3d mirror};
 \node[fhead] at (8.97,-3.01){Magnetic quiver};
 \node[fhead] at (.1,-6.10){4d $\boldsymbol{\mathcal N=1}$ Lagrangians};
 \begin{scope}[shift={(3.05,-1.47)}]
 \draw[faxis] (0,.82)--(0,-.8);
 \node[fbox](fl) at (-2.28,0){$3$};
 \node[suq](gl) at (-.83,0){$2$};
 \node[suq](gr) at (.83,0){$2$};
 \node[fbox](fr) at (2.28,0){$3$};
 \draw[e] (fl)--(gl)--(gr)--(fr);
 \end{scope}
 \draw[farr] (6.24,-1.37)--node[ftxt,above,sloped=false,pos=.52,yshift=2.5pt]{untwisted} (10.4,-.79);
 \draw[farr] (6.24,-1.56)--node[ftxt,below,pos=.52,yshift=-2pt]{reflection twist} (10.4,-2.01);
 \node at (12.65,-.79){$\cT_2[A_9]$};
 \node at (12.65,-2.01){$\cT_1[C_5]$};
 \begin{scope}[shift={(5.89,-4.36)},xscale=-1]
 \node[fmag](v) at (0,0){$2$};
 \node[fmag](m) at (1.01,0){$5$};
 \draw[e](v)--(m);
 \draw[faxis] (1.52,0)--(5.48,0);
 \foreach \h/\k in {1/u,-1/d}{
   \foreach \j/\r in {1/4,2/3,3/2,4/1}{
     \node[fmag](\k\j) at (1.26+.99*\j,.61*\h){$\r$};
     \ifnum\j=1 \draw[e](m)--(\k1);
     \else\pgfmathtruncatemacro{\pr}{\j-1}\draw[e](\k\pr)--(\k\j);\fi
   }}
 \end{scope}
 \draw[farr] (6.53,-4.36)--node[ftxt,above]{identify tails}(8.68,-4.36);
 \begin{scope}[shift={(9.25,-4.36)}]
   \foreach \l/\r in {1/1,2/2,3/3,4/4,5/5,6/2}
    {\node[fmag](t\l) at ({1.03*(\l-1)},0){$\r$};}
   \node[mqbox,fit=(t5)](bx){};
   \draw[e](t1)--(t2) (t2)--(t3) (t3)--(t4) (bx)--(t6);
   \mqdbl{t4}{bx}{<}
 \end{scope}
 \node at (2.84,-6.8){$\cT_4[A_{13}]$};
 \node at (9.13,-6.77){$\cT_2[C_5\,A_1]$};
 \node at (13.58,-6.77){$\cT_1[C_5]$};
 \node[inner sep=0pt] at (2.84,-9.41){\scalebox{.93}{\TwoNodeSplit{6}{10}}};
 \node[inner sep=0pt] at (8.96,-9.41){\scalebox{.93}{\TQ{1}{6}{10}}};
 \node[inner sep=0pt] at (13.56,-9.41){\scalebox{.93}{\TQ{2}{6}{10}}};
 \draw[farr] (5.69,-9.41)--node[ftxt,above]{mass}node[ftxt,below]{and fold}(7.11,-9.41);
 \draw[farr] (10.82,-9.41)--node[ftxt,above]{Higgs}(12,-9.41);
 \end{tikzpicture}}

\newcommand{\TubeParent}{%
\begin{tikzpicture}[x=1cm,y=1cm,font=\footnotesize,
 tg/.style={suq,minimum size=7.8mm,inner sep=1pt},
 tf/.style={qbox,minimum size=5.1mm,inner sep=1pt}]
 \node[tg](l) at (-1.42,0){$3_L$};
 \node[tg](r) at (1.42,0){$3_R$};
 \node[tf](ol) at (-3.29,0){$1$};
 \node[tf](or) at (3.29,0){$1$};
 \node[tf](a) at (0,1.56){$6$};
 \node[tf](s) at (0,-1.56){$1_\star$};
 \draw[ed](ol)--node[labelq,above]{$C_L$}(l);
 \draw[ed](or)--node[labelq,above]{$C_R$}(r);
 \draw[e,intensor](l.30) to[bend left=22]node[labelq,above]{$\widehat\Phi$}(r.150);
 \draw[e,intensor](l.330) to[bend right=22]node[labelq,below]{$\Phi$}(r.210);
 \draw[ed](l)--node[labelq,above left]{$Q_L$}(a);
 \draw[e,outtensor](r)--node[labelq,above right]{$Q_R$}(a);
 \draw[ed](l)--node[labelq,below left]{$Q_L^\star$}(s);
 \draw[e,outtensor](r)--node[labelq,below right]{$Q_{R\star}$}(s);
 \draw[fa](a.west) to[out=180,in=90]node[labelq,above left,text=flink]{$P_L$}(ol.north);
 \draw[fa](or.north) to[out=90,in=0]node[labelq,above right,text=flink]{$P_R$}(a.east);
 \draw[fa](s.west) to[out=180,in=270]node[labelq,below left,text=flink]{$P_{L\star}$}(ol.south);
 \draw[fa](or.south) to[out=270,in=0]node[labelq,below right,text=flink]{$P_R^\star$}(s.east);
\end{tikzpicture}}

\newcommand{\TubeFour}[1]{%
\ifnum#1=1\def\theight{1cm}\else\def\theight{.94cm}\fi
\begin{tikzpicture}[x=1cm,y=\theight,font=\footnotesize,
 tg/.style={suq,minimum size=7.8mm,inner sep=1pt},
 tf/.style={qbox,minimum size=6.2mm,inner sep=1pt},
 tocn/.style={qbox,minimum size=5.1mm,inner sep=1pt},
 tlabel/.style={labelq,inner sep=.65pt},
 tflip/.style={ff,-{Stealth[length=3pt,width=3pt]}},
 tmass/.style={ed,draw=irred,line width=.78pt}]
\node[tg](g) at (0,0){$2_L$};
\node[tg](k) at (3.30,0){$3_R$};
\node[tocn](m) at (6.34,0){$1$};
\node[tf](a) at (1.65,1.62){$3_A$};
\node[tf](b) at (1.65,-1.62){$3_B$};
\draw[ed](g) --node[tlabel,above left,pos=.48]{$Q_{L,A}$}(a);
\draw[ed](g) --node[tlabel,below left,pos=.48]{$Q_{L,B}$}(b);
\draw[e,outtensor](a) --node[tlabel,above right]{$Q_{R,A}$}(k);
\draw[e,outtensor](b) --node[tlabel,below right]{$Q_{R,B}$}(k);
\draw[ed](g.35) to[bend left=12] node[tlabel,above]{$\widehat\Phi$}(k.145);
\draw[ed](g.325) to[bend right=12] node[tlabel,below]{$\Phi$}(k.215);
\draw[fa](m.105) to[out=125,in=0]node[tlabel,above,text=flink,pos=.54]{$P_{R,A}$}(a.east);
\draw[fa](m.255) to[out=235,in=0]node[tlabel,below,text=flink,pos=.54]{$P_{R,B}$}(b.east);
\node[tocn](z) at (-.04,1.62){$1$};
\draw[tflip](z.217) .. controls +(-.81,-.50) and +(-.81,.50) ..node[tlabel,left,text=flink]{$S_3$}(z.143);
\ifnum#1=1
 \draw[ed](m.139) to[bend right=29] node[tlabel,above,pos=.55]{$C_R$}(k.46);
 \draw[ed](m.221) to[bend left=29] node[tlabel,below,pos=.55]{$\Phi_3$}(k.314);
 \draw[tmass](m.162) to[bend right=6] node[tlabel,above,text=irred]{$\widehat\Phi_3$}(k.15);
 \draw[tmass](k.345) to[bend right=6] node[tlabel,below,text=irred]{$Q_{R\star}$}(m.198);
 \node[tocn](z2) at (-.04,-1.62){$1$};
 \draw[tflip,draw=irred](z2.217) .. controls +(-.81,-.50) and +(-.81,.50) ..node[tlabel,left,text=irred]{$S_2$}(z2.143);
 \draw[tflip,draw=irred](z2.321) .. controls +(.60,-.41) and +(.60,.41) ..node[tlabel,right,text=irred]{$P_R^\star$}(z2.39);
\else
 \draw[ed](m.148) to[bend right=14] node[tlabel,above]{$C_R$}(k.35);
 \draw[ed](m.212) to[bend left=14] node[tlabel,below]{$\Phi_3$}(k.325);
\fi
\end{tikzpicture}}

\newcommand{\TubeSphere}{%
\begin{tikzpicture}[x=.65cm,y=.65cm,font=\footnotesize,
 flead/.style={draw=punctink!85,line width=.53pt}]
\SphereBase
\foreach \p/\lr/\ang in {-1/A/east,1/B/west}{
  \coordinate (P\lr) at ({.88*\p},.21);
  \draw[flead] (P\lr)--({1.73*\p},.21);
  \fill[punctink] (P\lr) circle (1.8pt);
  \node[anchor=\ang,inner sep=1.8pt,outer sep=0pt,text=punctink]
       at ({1.73*\p},.21) {$\SU(3)_{\lr}^{+}$};}
\end{tikzpicture}}

\newcommand{\TubeMirror}{%
\begin{tikzpicture}[x=1cm,y=1cm,font=\footnotesize,
 leg/.style={un,draw=gblue,fill=gblue!6,minimum size=6.8mm},
 tc/.style={leg,draw=goldink,fill=goldink!7,minimum size=7.6mm,line width=.8pt},
 ta/.style={draw=flink,line width=.78pt,-{Stealth[length=3.5pt,width=3.5pt]}}]
\node[tc](c) at (0,0){$3$};
\foreach \j/\k in {A/-1,B/1}{
 \node[leg](\j2) at ({1.40*\k},0){$2$};
 \node[leg](\j1) at ({2.71*\k},0){$1$};
 \draw[e](\j1)--(\j2)--(c);
 \foreach \i in {1,2}{
  \draw[ta] (\j\i.129) to[out=125,in=55,looseness=5.05]
      node[midway,above,inner sep=1pt,text=flink]{$\phi_{\j,\i}$} (\j\i.51);
 }}
\node[font=\footnotesize,inner sep=1pt] at (0,-.7){$/\U(1)_{\rm diag}$};
\end{tikzpicture}}

\newcommand{\TubeBar}{\par{\color{ruleink}\hrule height .55pt}}
\newcommand{\TubeLine}{\par\vspace{3pt}{\color{ruleink!78}\hrule height .35pt}\vspace{4pt}}
\newcommand{\TubeIntermediate}{%
 \TubeBar\vspace{4pt}
 \noindent\begin{minipage}[c]{.50\linewidth}\centering
   \adjustbox{max width=.99\linewidth}{\TubeParent}
 \end{minipage}\hfill
 \begin{minipage}[c]{.482\linewidth}\raggedright
  \cardhead{The $E_6$ theory before the deformation}\par\vspace{4pt}
  {\fontsize{9.35}{11.4}\selectfont
  \(\displaystyle\begin{aligned}
    W_{E_6}={}&\Phi Q_L Q_R+\widehat\Phi Q_L^\star Q_{R\star}\\
    &+\epsilon_L\epsilon_R\,\Phi\widehat\Phi^{\,2}\\
    &+P_L C_L Q_L+P_{L\star} C_L Q_L^\star\\
    &+P_R C_R Q_R+P_R^\star C_R Q_{R\star}.
  \end{aligned}\)}
 \end{minipage}
 \TubeLine
 \noindent\begin{minipage}[c]{.50\linewidth}\centering
   \adjustbox{trim=0 7.5pt 0 7.5pt,max width=.99\linewidth}{\TubeFour{1}}
 \end{minipage}\hfill
 \begin{minipage}[c]{.482\linewidth}\raggedright
  \cardhead{After Higgsing $\SU(3)_L$ to $\SU(2)_L$}\par\vspace{3pt}
  {\fontsize{9.35}{11.4}\selectfont
  \(\displaystyle\begin{aligned}
    W_{\rm int}={}&\sum_{i=A,B}(\Phi Q_{L,i}+C_R P_{R,i})Q_{R,i}\\
     &+\Phi_3\widehat\Phi^{\,2}+\det Q_{R,B}+S_3\det Q_{R,A}\\
     &+{\color{irred}\widehat\Phi_3(v Q_{R\star}+\Phi\widehat\Phi)}\\
     &+{\color{irred}P_R^\star(S_2+C_R Q_{R\star})}.
   \end{aligned}\)}
 \end{minipage}
 \par\vspace{4pt}\TubeBar}

\newcommand{\TubeFinal}{%
 \TubeBar\vspace{4pt}
 \noindent\begin{minipage}[c]{.50\linewidth}\centering
   \adjustbox{max width=.99\linewidth}{\TubeFour{0}}
 \end{minipage}\hfill
 \begin{minipage}[c]{.482\linewidth}\raggedright
  \cardhead{Superpotential}\hfill{\footnotesize$\cN=1$ in 4d}\par\vspace{2pt}
  {\fontsize{9.35}{11.4}\selectfont
    \(\displaystyle\begin{aligned}
     W={}&\sum_{i=A,B}(\Phi Q_{L,i}+C_R P_{R,i})Q_{R,i}\\
        &+\Phi_3\widehat\Phi^{\,2}+\det Q_{R,B}+S_3\det Q_{R,A}.
    \end{aligned}\)}\par\vspace{7pt}
    \cardhead{IR flavor symmetry}\par\vspace{3pt}
    {\small$\SU(3)_A\times\SU(3)_B\times\U(1)_{\mathcal F}\times\U(1)_{\mathcal J}$}
 \end{minipage}
 \TubeLine
 \noindent\begin{minipage}[c]{.672\linewidth}\raggedright
   \cardhead{Chiral-ring generators}\par\vspace{3pt}
   {\fontsize{9.2}{11.6}\selectfont
   \begin{tabular}{@{}l@{\hspace{8pt}}l@{\hspace{8pt}}l@{}}
   Moment maps & $\mu_i=(Q_{L,i}\widehat\Phi Q_{R,i})_0,\quad i=A,B$ & $1.64$\\
   Bifundamentals & $Q_{L,B}\widehat\Phi Q_{R,A},\quad\epsilon_R Q_{R,A}^{\,2}Q_{R,B}$ & $1.28$\\
   Singlets & $S_2\sim C_R\Phi\widehat\Phi,\quad S_3,\quad U_2\sim C_R\Phi^2$ & $0.723,\ 1.09,\ 1.09$
   \end{tabular}}
 \end{minipage}\hfill
 \begin{minipage}[c]{.319\linewidth}\centering
   \adjustbox{max width=\linewidth}{\TubeSphere}\par\vspace{1pt}
   {\footnotesize $A_2\,,\quad \mathfrak z=+1$}
 \end{minipage}
 \par\vspace{2pt}
 {\fontsize{8.85}{10.7}\selectfont\setlength{\tabcolsep}{2pt}
 \noindent\begin{tabular*}{\linewidth}{@{\extracolsep{\fill}}l*{11}{c}@{}}
 \noalign{\color{ruleink!78}\hrule height .35pt\vspace{2pt}}
 \strut\textsf{\textbf{Scalar charges}} & $\Phi$ & $\widehat\Phi$ & $C_R$ & $\Phi_3$ & $Q_{L,A}$ & $Q_{L,B}$ & $Q_{R,A}$ & $Q_{R,B}$ & $P_{R,A}$ & $P_{R,B}$ & $S_3$\\[-1pt]
 $3R_0$&4&1&1&4&3&0&$-1$&2&6&3&9\\
 $3\mathcal F$&$-4$&$-1$&$-1$&2&1&4&3&0&$-2$&1&$-9$\\
 $Z$&1&1&$-2$&$-2$&$-1$&$-1$&0&0&2&2&0\\
 $\rsc$&0.482&0.121&0.121&1.76&1.21&0.851&0.305&0.667&1.57&1.21&1.09\\
 \end{tabular*}}
 \TubeLine
 \noindent\begin{minipage}[c]{.424\linewidth}\centering
   \adjustbox{max width=\linewidth}{\TubeMirror}
 \end{minipage}\hfill
 \begin{minipage}[c]{.557\linewidth}\raggedright
   \cardhead{3d mirror}\enspace{\small$\cN=2$}\par\vspace{3pt}
   {\fontsize{9.4}{11.4}\selectfont
    \(\displaystyle\begin{aligned}
    W_{\rm mir}=\sum_{\alpha=A,B}\Tr\big[&
      \phi_{\alpha,1}\widetilde q_{\alpha,1}q_{\alpha,1}\\[-2pt]
      &+\phi_{\alpha,2}(\widetilde q_{\alpha,2}q_{\alpha,2}
                        -q_{\alpha,1}\widetilde q_{\alpha,1})\big].
    \end{aligned}\)}
 \end{minipage}
 \par\vspace{4pt}\TubeBar}

\hypersetup{hypertexnames=false}
\begin{document}
\maketitle
\thispagestyle{empty}
\clearpage
\pagenumbering{arabic}
\begingroup
\linespread{1.0}\selectfont
\addtolength{\textheight}{24pt}
\addtolength{\footskip}{-17pt}
\setlength{\intextsep}{7pt plus 2pt minus 1pt}
\setlength{\textfloatsep}{10pt plus 2pt minus 2pt}
\setlength{\floatsep}{8pt plus 2pt minus 1pt}
\setlength{\abovedisplayskip}{8pt plus 2pt minus 2pt}
\setlength{\belowdisplayskip}{8pt plus 2pt minus 2pt}
\section{Introduction and summary}\label{sec:intro}

Higher-dimensional constructions often explain relations between
four-dimensional $\cN=2$ superconformal field theories (SCFTs).
A mass flow between two isolated fixed points, for instance, can arise
by integrating out a single hypermultiplet in five dimensions.

Many of these SCFTs have no known $\cN=2$ Lagrangian in four dimensions.
An $\cN=1$ Lagrangian that flows to the SCFT gives the superconformal
index~\cite{KMMR,Romelsberger,DO} with all flavor fugacities. It is useful
for two more reasons.

First, we can study dynamical questions about the SCFT using the well-known
results on the infrared dynamics of theories with four supercharges, for
example dualities~\cite{SeibergDual,IntPou} and the deconfinement of tensor
matter~\cite{Berkooz,Pouliot,LST}. In this paper we identify in this way the
operators that trigger mass deformations and Higgs branch flows, and we
derive a duality between $\cN=2$ theories from a sequence of $\cN=1$
dualities (section~\ref{sec:tconfgauging}).

Second, we can reduce the Lagrangian to lower dimensions, or place it on
nontrivial manifolds, and study the dynamics and the partition functions.

We distinguish three types of $\cN=1$ descriptions.

\smallskip
For many Argyres--Douglas theories~\cite{AD,APSW} an $\cN=1$
\emph{UV Lagrangian} flows directly to the $\cN=2$ fixed
point~\cite{MS1,MS2,AMSnonprincipal,ASS,BG,BGstab,BGseq,Giacomelli,CGS,MNS,CMNS,ChoSong,LRSW}.
The $R_{2,k}$ theories~\cite{oldE6,GHLS,AW} and a rank-one $\cN=3$
S-fold~\cite{Jiang} provide further examples of supersymmetry enhancement.

\smallskip
Other constructions involve \emph{gauging an emergent symmetry}.
For $E_6$ and $E_7$~\cite{MN6,MN78} one gauges an $\SU(2)$ that
appears at strong coupling~\cite{GRW,oldE7}. Further examples are the
constructions of $D_{3z+1}[\su(3)]$ for $z>1$ in~\cite{LRSW}
and of the frozen $IV^*_{Q=1}$ theory in~\cite{Jiang}.

\smallskip
Finally, a weakly coupled $\cN=1$ gauge theory and the SCFT of
interest may lie at different points of the same \emph{conformal
manifold}~\cite{RZconf,RZgauged,ZN3}. For related constructions
with $\cN=4$ and $\cN=2$ theories see refs.~\cite{KLLS,BBS}.

\subsection*{The theories we study}
We study eleven infinite families of $\cN=2$ SCFTs, each with a member
at every Coulomb rank. We propose new $\cN=1$ UV Lagrangians for eight
and extend a known quiver to a ninth. All eleven descend from minimal
$(D_k,D_k)$ conformal matter, the 6d $(1,0)$ theory of one M5-brane
probing a $D_k$ singularity~\cite{DHTV}.

Compactifications on Riemann surfaces with flux give many $\cN=1$ SCFTs
with known Lagrangians~\cite{RVZ,KRVZ,KRVZD,KRVZADE}. Here we compactify
on a torus without flux to preserve $\cN=2$ supersymmetry~\cite{OSSTY,OSSTYII,DVX,OTZ}.
A nontrivial order-two Stiefel--Whitney class for the flavor
symmetry~\cite{OTZ,HLLZZ} corresponds to a charge-conjugation twist in
the circle reduction from five dimensions~\cite{OTZ,FHMZ,Zafrir}.
Figure~\ref{fig:introfamilies} shows the mass flows between the eleven
families $\cT_n[\fk]$, where $n$ is the Coulomb rank and $\fk$ the
flavor algebra at generic rank.

\begin{figure}[t]
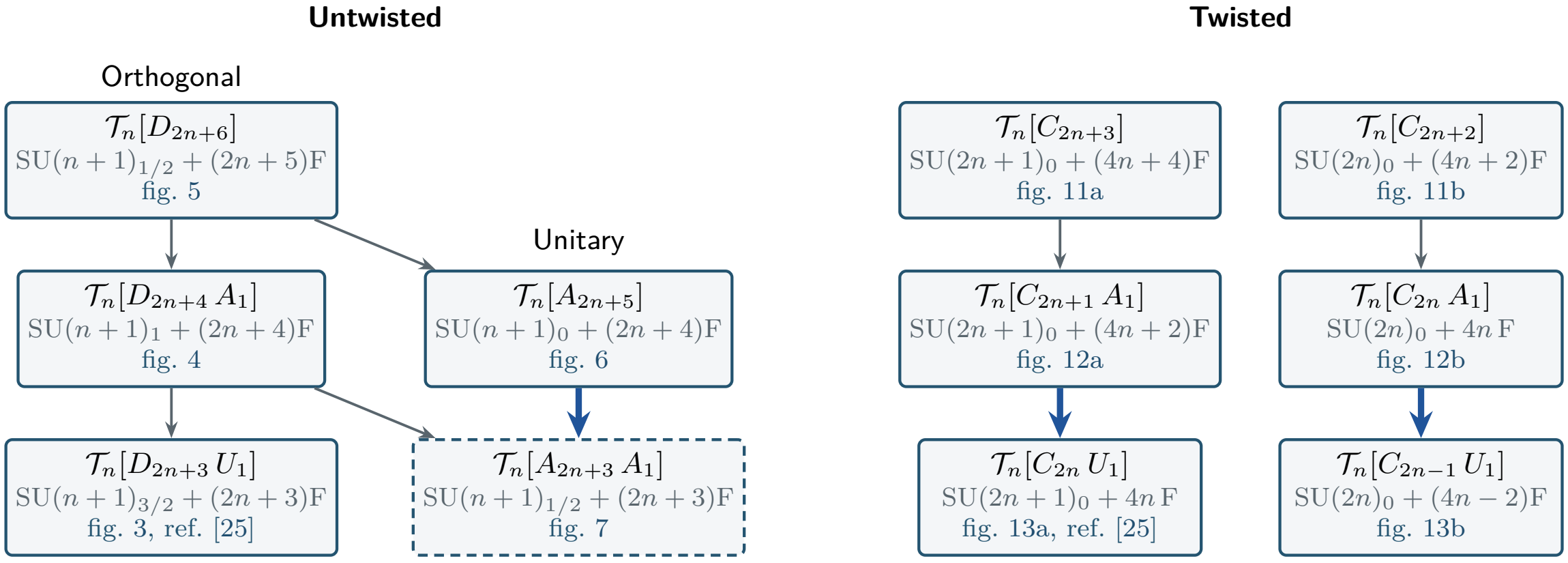
\centering
\adjustbox{max width=\linewidth}{\introfamilies}
\caption{The eleven families and their 5d $\SU$ phases. Arrows are
$\cN=2$ masses at fixed rank~\cite{SWflows}. We follow the three thick
arrows between UV quivers. In the unitary case we identify the mass
(section~\ref{sec:twonodemass}) and use the deformed quiver of $\Et$
for the dashed box. The two masses in the isolated twisted SCFTs remain
to be identified (section~\ref{sec:tghls}).}\label{fig:introfamilies}
\end{figure}

\begingroup
\linespread{0.985}\selectfont

For the five untwisted families $k=n+3$ and the first factor of $\fk$
is of type $D$ or $A$. For the six twisted families $k=2n+3$ or
$2n+2$ and the first factor is of type $C$.
We often refer to the top, middle and bottom rows of
figure~\ref{fig:introfamilies}. In the three middle-row theories
with an $A_1$ factor at level eight, we call this factor the
\emph{instanton symmetry} $\SU(2)_I$, in reference to the instanton
charge in five dimensions.

The simplest untwisted example is $k=4$, for which the
six-dimensional theory is the E-string theory. Its torus
compactification gives the rank-one $E_8$ Minahan--Nemeschansky
(MN) theory. Successive mass deformations lead to the $E_7$ and
$E_6$ MN theories~\cite{SWflows}. The known Lagrangians for
$E_6$~\cite{oldE6,GHLS} suggest looking for a similar description
of the other two theories. A useful observation is that this problem simplifies
if we consider higher-rank theories as well.

The two quivers for $E_7$ proposed in the
companion letter~\cite{letter} illustrate this point. The $\SU(5)\times\Sp(2)\times\SU(2)$
and $\SU(3)\times\SU(3)$ gauge theories flow to the same fixed point
at rank one, but their natural higher-rank extensions describe
different SCFTs.

Here are three examples of the quivers we find: the two extensions
at rank $m$ and a twisted quiver at rank $n$.
\begin{equation}\label{eq:introquivers}
 \vcenter{\hbox{\resizebox{.922\linewidth}{!}{
\begin{tikzpicture}[x=1mm,y=1mm,font=\footnotesize,
  isuq/.style={suq,inner sep=1.36pt,minimum size=7.6mm,double distance=1.15pt},
  ispq/.style={spq,inner sep=1.1pt,minimum size=8.7mm},
  ibox/.style={qbox,minimum height=5.1mm,minimum width=5.2mm,inner sep=2pt},
  iname/.style={font=\normalsize,inner sep=0pt,anchor=base},
  itensor/.style={inner sep=.4pt,font=\scriptsize}]
\node[iname] at (-1,23.2) {$\cT_m[D_{2m+4}\,A_1]$};
\node[isuq](Z) at (0,0) {$2m{+}3$};
\node[ibox](F) at (0,15.3) {$2m{+}4$};
\node[ispq](H) at (17.7,0) {$2m$};
\node[ibox](o) at (-21,0) {$1$};
\node[isuq](U) at (0,-16.3) {$2$};
\node[ibox](L) at (-13,-9.6) {$2_{\rm fake}$};
\node[ibox](I) at (-17.9,15.3) {$1$};
\node[anchor=east,inner sep=.5pt,font=\scriptsize] at (I.west) {$3{\times}$};
\draw[ed](L.34) to[bend left=12] (Z.208);
\draw[ed](L.6) to[bend right=12] (Z.233);
\draw[fa](F.220)--(L.80);
\draw[e](L)--(U.150);
\draw[ed,preaction={draw=white,line width=2.65pt,-}](o)--(Z);
\draw[ed](Z)--(F);
\draw[ed](Z)--(U);
\draw[ed](H.157) to[bend right=10] node[itensor,above]{$\Phi$} (Z.24);
\draw[ed](H.203) to[bend left=10] node[itensor,below]{$\widehat{\Phi}$} (Z.336);
\draw[e,outtensor](Z.297) .. controls +(3.8,-7.2) and +(7.5,-3.6) .. (Z.325);
\node[itensor] at (4.4,-9.6) {$A$};
\draw[fa](F.195)--(o.58);
\draw[ed](F)--(H);
\draw[e](H)--(U);
\draw[e](o.263) .. controls +(0,-12.1) and +(-11,-.8) .. (U.185);
\begin{scope}[xshift=54mm]
\node[iname] at (0,23.2) {$\cT_m[A_{2m+5}]$};
\node[isuq](N1) at (-8.9,-4.2) {$m{+}2$};
\node[isuq](N2) at (8.9,-4.2) {$m{+}2$};
\node[ibox](o1) at (-21.4,-4.2) {$1$};
\node[ibox](o2) at (21.4,-4.2) {$1$};
\node[ibox](FU) at (0,15.3) {$2m{+}5$};
\draw[ed](o1)--(N1);
\draw[ed](o2)--(N2);
\draw[e,intensor](N1.30) to[bend left=28] node[itensor,above]{$\widehat{\Phi}$} (N2.150);
\draw[e,intensor](N1.330) to[bend right=28] node[itensor,below]{$\Phi$} (N2.210);
\draw[ed](N1)--(FU);
\draw[e,outtensor](N2)--(FU);
\draw[fa](FU.west) to[bend right=22] (o1.north);
\draw[fa](o2.north) to[bend right=22] (FU.east);
\end{scope}
\draw[massflow] (81.3,-1) -- node[above=1pt,font=\small,text=massblue] {fold}
  node[below=1pt,font=\scriptsize,text=massblue] {then Higgs} (97.5,-1);
\begin{scope}[xshift=118mm]
\node[iname] at (0,23.2) {$\Ca$};
\node[isuq](G) at (0,0) {$2n{+}4$};
\node[ibox](FT) at (0,15.3) {$\Sp(4n{+}6)$};
\node[ibox](Y) at (0,-16.3) {$1$};
\draw[ed](G)--(FT);
\draw[e,intensor](G.55) .. controls +(5.2,6.2) and +(8.8,1.2) .. (G.12);
\node[itensor] at (12.0,6.9) {$S$};
\draw[e,intensor](G.348) .. controls +(8.8,-1.2) and +(5.2,-6.2) .. (G.305);
\node[itensor] at (12.0,-6.9) {$A$};
\draw[ed](G.256) to[bend right=14] (Y.118);
\draw[ed](G.284) to[bend left=14] (Y.62);
\draw[fa](FT.west) .. controls +(-13.7,-3.7) and +(-17.2,3.8) .. (Y.west);
\draw[ff](Y.315) .. controls +(5.2,-3.6) and +(5.2,3.6) .. (Y.45);
\end{scope}
\end{tikzpicture}%
}}}
\end{equation}
The figures of sections~\ref{sec:partI} and~\ref{sec:partII} give the
complete Lagrangians. We explain below how the three quivers are related,
and we give the graphical conventions at the end of this section.

Table~\ref{tab:summary} lists the Coulomb spectra and the corresponding
quivers. Two quivers are due to Garc\'ia Etxebarria, Heidenreich,
Lotito and Sorout (GHLS)~\cite{GHLS}. We call the two-node quiver for
$R_{2,2n+1}=\Ec$ GHLS1 and the $\SU(2n+1)$ quiver for $R_{2,2n}=\Cc$
GHLS2. For $\Tc$ we propose extending GHLS2 to $\SU(2n)$.

\begin{table}[t]\centering\footnotesize
\renewcommand{\arraystretch}{1.29}\setlength{\tabcolsep}{3.45pt}
\resizebox{\linewidth}{!}{\begin{tabular}{@{}llllccc@{}}
\toprule
 & \multicolumn{1}{c}{UV description} & \multicolumn{4}{c}{IR SCFT} & \\
\cmidrule(r){2-2}\cmidrule(lr){3-6}
Family & Gauge group & Flavor symmetry & Coulomb dims. & $n{=}1$ & No.~\cite{MZ} & Fig.\\\midrule
$\Ea$ & $\SU(2n{+}5){\times}\Sp(2n{+}2){\times}\SU(2)$ & $\so(4n{+}12)_{4n+8}$ & $6,8,\ldots,2n{+}4$ & $E_8$ & 2 & \ref{fig:E8}\\
$\Eb$ & $\SU(2n{+}3){\times}\Sp(2n){\times}\SU(2)$ & $\so(4n{+}8)_{4n+4}{\oplus}\su(2)_8$ & $4,6,\ldots,2n{+}2$ & $E_7$ & 5 & \ref{fig:E7}\\
$\Ec$ & $\SU(2n{+}1){\times}\Sp(2n)$ \cite{GHLS} & $\so(4n{+}6)_{4n+2}{\oplus}\ue$ & $3,5,\ldots,2n{+}1$ & $E_6$ & 8 & \ref{fig:E6}\\
$\Et$ & $\SU(n{+}2){\times}\SU(n{+}2)$ & $\su(2n{+}6)_{2n+6}$ & $4,5,\ldots,n{+}3$ & $E_7$ & 6 & \ref{fig:tildeR}\\
$\Eu$ & $\SU(n{+}2)^2$ + mass & $\su(2n{+}4)_{2n+4}{\oplus}\su(2)_6$ & $3,4,\ldots,n{+}2$ & $E_6$ & 9 & \ref{fig:Rzero}\\\midrule
$\Ca$ & $\SU(2n{+}4)$ & $\usp(4n{+}6)_{2n+5}$ & $6,8,\ldots,2n{+}4$ & $C_5$ & 39 & \ref{fig:C}\\
$\Cb$ & $\SU(2n{+}2)$ & $\usp(4n{+}2)_{2n+3}{\oplus}\su(2)_8$ & $4,6,\ldots,2n{+}2$ & $C_3{\times}A_1$ & 40 & \ref{fig:B}\\
$\Cc$ & $\SU(2n{+}1)$ \cite{GHLS} & $\usp(4n)_{2n+2}{\oplus}\ue$ & $3,5,\ldots,2n{+}1$ & $C_2{\times}U_1$ & 42 & \ref{fig:A}\\
$\Ta$ & $\SU(2n+3)$ & $\usp(4n{+}4)_{2n+4}$ & $6,\ldots,2n{+}2;\ n{+}2$ & $E_6$ & 22 & \ref{fig:Cprime}\\
$\Tb$ & $\SU(2n{+}1)$ & $\usp(4n)_{2n+2}{\oplus}\su(2)_8$ & $4,\ldots,2n;\ n{+}1$ & SQCD & 25 & \ref{fig:Bprime}\\
$\Tc$ & $\SU(2n)$ & $\usp(4n{-}2)_{2n+1}{\oplus}\ue$ & $3,\ldots,2n{-}1;\ n{+}\tfrac12$ & $H_2$ & 29 & \ref{fig:Aprime}\\\bottomrule
\end{tabular}}
\caption{Gauge groups, flavor symmetries at generic rank and dimensions
of Coulomb branch generators. The last three columns give the rank-one
SCFT, the catalogue number at $n=2$ in ref.~\cite{MZ} and the figure with the
Lagrangian. In the last three rows only the generator after the semicolon
is present at $n=1$. At rank one, $E_n$ denotes an MN theory. The flavor
symmetries of $C_5$, $C_3{\times}A_1$ and $C_2{\times}U_1$ are
$\usp(10)_7$, $\usp(6)_5\oplus\su(2)_8$ and $\usp(4)_4\oplus\ue$,
respectively. The last is the Argyres--Wittig theory~\cite{AW}.
SQCD denotes $\SU(2)$ with four flavors and $H_2$ the Argyres--Douglas
theory with $\su(3)$ flavor symmetry.}
\label{tab:summary}
\end{table}

\subsection*{Construction of the Lagrangians}

Starting from the four families in the middle row of
figure~\ref{fig:introfamilies}, we obtain three more by Higgsing
and a fourth by a mass deformation.

\paragraph{The unitary families.}
A computer search for $\cN=1$ gauge theories with supersymmetry
enhancement led us to the $\SU(3)\times\SU(3)$ quiver for $E_7$
presented in ref.~\cite{letter}. With the higher-dimensional origin of the
theory in mind, a natural guess is to increase the ranks of the
gauge and flavor groups while keeping the structure of the quiver
unchanged. This leads to an $\SU(n+2)\times\SU(n+2)$ Lagrangian
for $\Et$. Two different $\cN=2$ mass deformations yield the
second unitary family $\Eu$ (section~\ref{sec:unitary}) and
infrared-free $\cN=2$ $\SU(n+1)$ SQCD with $2n+4$ flavors
(appendix~\ref{sec:twonodeflow}).

\paragraph{Folding.}
Remarkably, the reflection of the middle quiver in~\eqref{eq:introquivers}
allows us to construct $\cN=1$ Lagrangians for twisted compactifications.
The idea comes from the duality frame in which the 5d SCFT is described
by a linear quiver of $\SU(2)$ gauge groups. Charge conjugation acts
by reflection of this quiver and exchanges two identical tails of the
3d mirror.

While the length of the five-dimensional quiver grows with the
rank, the four-dimensional $\cN=1$ quiver always has just two
gauge nodes. Folding identifies these nodes and produces a
Lagrangian with a single special unitary gauge group.\footnote{We expect
the folding to have an interpretation in terms of orientifolds. Studying
it is beyond the scope of this paper.} The prescription
determines both the matter content and the superpotential. For even
and odd numbers of colors in the four-dimensional quiver we obtain
$\Cb$ and $\Tb$, respectively (section~\ref{sec:folding} and
figure~\ref{fig:foldsteps}).

\paragraph{The orthogonal families.}
Our construction of the orthogonal series was guided by three
dimensions. On a circle these SCFTs have 3d $\cN=4$ mirror quivers.
A real mass for the axial symmetry breaks $\cN=4$ to $\cN=2$ and leads
to several vacua. We studied the planarized vacua of the mirrors, using
the planar abelian duals of
refs.~\cite{Planar,planarQCD,planarUnitary,planarSymplectic}.
The light fields and the superpotentials at these vacua gave valuable
clues about the four-dimensional quivers. We do not present this analysis
here. The examples of $\cN=1$ gauge theories with exceptional flavor
symmetry~\cite{RSZ1,HPS,KRVZ,PRSZ,HRSS} were a second guide.

Together they suggested how to construct a Lagrangian for $\Eb$, with
instanton symmetry $\SU(2)_I$, in close analogy with GHLS1. Both quivers
contain the deconfined orientifold sector $\mathfrak q_{SO}$
\cite{qSO,GHLS}, reviewed in appendix~\ref{app:qso}. The new
quiver has an additional $\SU(2)$ gauge node
(section~\ref{sec:umid}). Only the Cartan subgroup of the instanton
symmetry is manifest in the Lagrangian.

\paragraph{Higgs branch flows.}
In the orthogonal family $\Eb$ and in both folded families, the
moment map of the instanton symmetry is a triplet of elementary
gauge singlets. Giving it a nilpotent vev lowers the Coulomb rank
by one while leaving the gauge group of the Lagrangian unchanged.
This yields the three families in the top row of
figure~\ref{fig:introfamilies} (sections~\ref{sec:uparent}
and~\ref{sec:tslices}),
\begin{equation}
\begin{gathered}
 \cT_{n+1}[D_{2n+6}\,A_1]\to\Ea,\\
 \cT_{n+1}[C_{2n+3}\,A_1]\to\Ca,\qquad
 \cT_{n+1}[C_{2n+2}\,A_1]\to\Ta .
\end{gathered}
\end{equation}
At $n=1$ the first flow removes the Coulomb branch generator of
dimension four. The surviving generator of dimension six is that
of the $E_8$ MN theory.

The mass deformations in figure~\ref{fig:introfamilies} preserve the
rank~\cite{SWflows}. We can follow the three thick arrows directly in
the Lagrangians. Deriving the unitary quivers from the orthogonal
ones in this way remains an open problem.

\subsection*{Applications and tests of the Lagrangians}

\paragraph{Conformal gauging.}
Argyres and Seiberg~\cite{AS} showed that an $\cN=2$ conformal gauge
theory at infinite coupling can have a dual description, in which a
subgroup of the flavor symmetry of an isolated SCFT is weakly gauged.
Our families give new examples. Four of the eleven have an $A_1$ flavor
factor at generic rank, and gauging it with an $\cN=2$ vector multiplet
gives a dual description of conformal $\SU$, $\Sp$ or $\SO$ SQCD
(table~\ref{tab:gaugeclose} and section~\ref{sec:gaugeIR}).

Since one side of such a duality has no $\cN=2$ Lagrangian, the evidence
usually comes from protected quantities. With an $\cN=1$ Lagrangian we can
do more. In the two folded quivers the instanton symmetry is manifest, so
we can gauge it in the Lagrangian. A sequence of $\cN=1$ infrared
dualities then leads to the fields and the superpotential of orthogonal
SQCD~\cite{Zafrir}, at arbitrary rank (section~\ref{sec:tconfgauging}
and figure~\ref{fig:conf}). Infrared dualities of theories with four
supercharges thus give a statement about $\cN=2$ theories.

\paragraph{Holomorphic symmetries.}
A common feature of $\cN=1$ descriptions of strongly coupled SCFTs
is that only part of the infrared flavor symmetry is manifest
\cite{DG,RZexc,KRVZ,RZE8,RSZ1,RSZ2,SZ,HPS}. In the orthogonal
families, for instance, the Lagrangian makes only a
$\mathfrak u(N)$ subalgebra of $\so(2N)$ manifest. To understand
how the remaining generators act, we look for holomorphic
transformations that preserve the superpotential, allowing the
K\"ahler potential to vary.

In the $E_8$ example the baryons fall into four $\U(8)$
multiplets of dimensions $8$, $56$, $56$ and $8$. The holomorphic
transformations act nonlinearly on the elementary fields, but
their action on the baryons has a simple interpretation. They
map each multiplet into the next, precisely as the raising
operators of $\so(16)$ act on a chiral spinor. The four multiplets
thus account for the $\mathbf{128}$ which combines with the
$\mathbf{120}$ moment maps to fill out the adjoint of $E_8$.

These transformations also give explicit candidates for the
missing flavor currents. Invariance of the superpotential,
together with the absence of a generalized Konishi
anomaly~\cite{CDSW}, implies the appropriate shortening condition.
For this argument to establish the enhancement, the corresponding
operators must survive as nonzero primaries in the infrared
(section~\ref{sec:uhidden}). The argument is independent of
supersymmetry enhancement.

\paragraph{The extra supercurrents.}
In section~\ref{sec:usupercurrent} we identify the extra supercurrents
associated with the four additional supercharges in all eleven
families. The starting point is the spinor of dimension $\tfrac52$
at the bottom of the multiplet containing the conserved spin-$\tfrac32$
current~\cite{CDImult}. We find three expressions for this spinor,
one for each of the orthogonal, unitary and twisted series, valid at
arbitrary rank. In each case the shortening condition follows from a
cancellation between a term involving a covariant derivative and one
involving a gauge field strength. The folding that relates the unitary
and twisted Lagrangians also maps one spinor into the other.

The index alone does not identify the supercurrent, because descendants
of other operators have the same quantum numbers. For instance, in the
rank-two theory with $\Sp(14)$ flavor symmetry the relevant coefficient
of the index is $106$, and the derivatives of the $105$ moment maps
account for all contributions but one. At arbitrary rank we do the same
counting in the cohomology of $\bar Q$~\cite{SemiChiralBGK}. Once the
derivatives are removed, a single class is left at tree level, represented
by a descendant of the spinor above. This implies an extra supercurrent~\cite{Evtikhiev},
under the assumptions stated in section~\ref{sec:usupercurrent}.

This suggests using shortening already in the search for new
Lagrangians.

\paragraph{Further checks and appendices.}
We match anomalies at arbitrary rank and Schur indices through $q^8$
at ranks one and two (section~\ref{sec:udata}). Appendix~\ref{app:irdata}
describes the SCFTs in class $\mathcal S$, with mass flows
from Seiberg--Witten curves in appendices~\ref{app:unitarygauge}
and~\ref{app:orthflows}. Appendix~\ref{app:index} gives the index calculations,
including the supercurrent complex in~\ref{app:complex}.
Appendix~\ref{app:qsoF} relates different Lagrangians for $\mathfrak q_{SO}$.
Appendices~\ref{app:coulomb} and~\ref{app:chiral} discuss Coulomb multiplets
and quantum effects in the chiral ring.

\subsection*{Conventions}\label{sec:conventions}
We use $A_k=\su(k+1)$, $C_k=\usp(2k)$, $D_k=\so(2k)$ and $U_1=\ue$.
Juxtaposition denotes a direct sum. Distinct labels can describe the same
SCFT at low rank. For example, $\cT_1[D_6\,A_1]$ and $\cT_1[A_7]$
both give the $E_7$ MN theory. The rank-$n$ MN theories $\cE_n[E_N\,A_1]$ overlap
with our families only at $n=1$.

\paragraph{Quivers.}
In the 4d Lagrangians, double, green and purple circles denote $\SU$,
$\Sp$ and $\SO$ gauge groups. Boxes are flavor groups or multiplicity
spaces. The labels give the dimensions of the defining representations.
Each link is a chiral multiplet. At a complex node an arrowhead denotes
a fundamental and a tail an antifundamental. Two heads pointing outwards
(inwards) denote two fundamental (antifundamental) indices. We may omit
arrows for real or pseudoreal representations. A loop labeled $S$ or
$A$ is a symmetric or antisymmetric tensor. A subscript $d$ distinguishes
an independent field in the lower half of a quiver. In~\eqref{eq:introquivers},
$3\times1$ denotes three gauge singlets forming the moment map of $\SU(2)_I$,
and the box $2_{\rm fake}$ a UV flavor symmetry $\SU(2)$ that we expect to
act trivially in the IR.

Green links between boxes and isolated boxes $1$ denote gauge singlets.
A flipper $F$ coupled through $W=F\mathcal O$ imposes $\mathcal O=0$
by its F-term. Red highlights changes between quivers. The figures
for each family give the manifest UV symmetry, the proposed IR symmetry
with its levels and the rank-one specialization. We show the 3d mirror
for untwisted families and the non-simply-laced magnetic quiver for
twisted families. Both encode the Higgs branch (appendix~\ref{app:magnetic}).
In mass flows,
$G$--$[k]$ denotes infrared-free $\cN=2$ gauge theory with $k$ full
hypermultiplets in the defining representation of $G$.
We contract symplectic indices, including those
of $\SU(2)\simeq\Sp(2)$, with the antisymmetric form $J$, explicit only
for the symplectic flavor groups in sections~\ref{sec:partII} and~\ref{sec:gauging}. We denote
the $\SU$ color epsilon tensor by $\epsilon_c$ and set all superpotential
couplings to one by field redefinitions.

\paragraph{R-symmetry.} We normalize the Cartan generators of the
infrared $\U(1)_r\times\SU(2)_R$ so that $(r,I_3)=(2\Delta,0)$ for
a Coulomb branch operator and $(0,\Delta/2)$ for a Higgs branch
operator of dimension $\Delta$. In particular a moment map has $(0,1)$.
Both charges are free of gauge anomalies and each superpotential term
at the fixed point has $r=2I_3=2$. The superconformal R-charge of the manifest
$\cN=1$ subalgebra is
\begin{equation}
 \rsc=\tfrac13\,(r+4I_3).
\end{equation}
The combination $F_t=I_3-r/2$ commutes with the manifest supercharge
and generates a $\U(1)_t$ flavor symmetry that can mix with the
R-symmetry. The 't~Hooft anomalies of the elementary fields satisfy
the $\cN=2$ relations. We obtain $\rsc$ by $a$-maximization~\cite{IW}
up to mixing with a symmetry acting trivially in the IR
(section~\ref{sec:twonodemass}). Gauge-variant elementary fields may have negative R-charge.
\par\endgroup

\section{Untwisted compactification}\label{sec:partI}

\subsubsection*{The RG web of the SCFTs at fixed rank}\label{sec:diamond}

Consider minimal $(D_{n+3},D_{n+3})$ conformal matter, the 6d $(1,0)$
SCFT on a single M5-brane probing a $D_{n+3}$ singularity. On its tensor
branch there is one tensor multiplet and a $\usp(2n-2)$ vector multiplet.
After compactification on $T^2$ the tensor scalar and the Cartan of
$\usp(2n-2)$ provide $1+(n-1)=n$ Coulomb branch parameters, so the
resulting four-dimensional theories have rank $n$. Compactification with
trivial flavor holonomies preserves the $\so(4n+12)$ flavor symmetry of
the 6d theory and gives the 4d $\cN=2$ SCFT that we call $\Ea$
\cite{OSSTY,OSSTYII,smallE8}.

It is convenient to pass through five dimensions. On a circle, the 6d
theory has a Kaluza--Klein description as the 5d gauge theory
$\SU(n+1)_0+(2n+6)\mathrm F$ \cite{HKLTY}, where $\mathrm F$ denotes a
full fundamental hypermultiplet and the subscript is the Chern--Simons
level $\kappa$. Decoupling one flavor with a large mass gives a genuine 5d
SCFT, with gauge theory phase $\SU(n+1)_{1/2}+(2n+5)\mathrm F$; its
reduction on a circle gives again $\Ea$. Further 5d mass deformations,
followed by the reduction on an untwisted circle, give the five
interacting families of figure~\ref{fig:diamond} \cite{FHMZ,MZ,SSZ}.
Each box groups dual gauge theory descriptions of a single 5d
fixed point, reached at $1/g^2=0$. We use $[a]{-}\SU(2)^n{-}[b]$
for a chain with $a$ and $b$ fundamental hypermultiplets at the two
ends \cite{BZlift,BB24}. The symplectic phases follow from
ref.~\cite{GK}. The line labeled 4d identifies the theory at the most
singular point of the Coulomb branch after compactification
\cite{tink}. Its flavor levels and Coulomb spectrum are in
table~\ref{tab:summary}.
\begin{figure}[htbp]
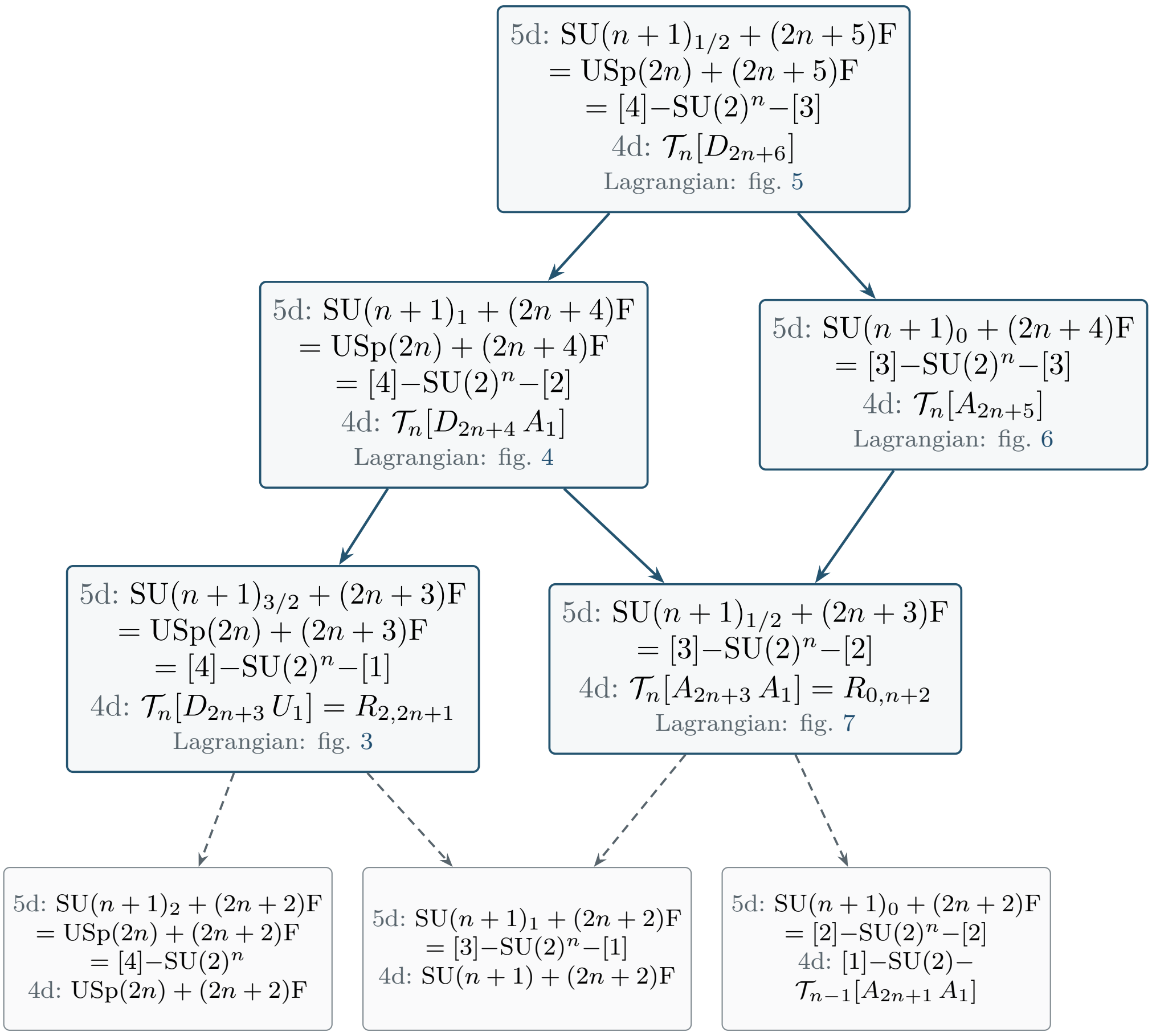
\centering
\untwisteddiamond
\caption{Untwisted reductions for $n>1$. Integrating out one
5d hypermultiplet shifts $\kappa$ by $\pm\tfrac12$. We identify charge
conjugate phases. Solid arrows connect the five isolated families,
while dashed arrows give conformal gauge theories at $N_f=2n+2$.
At rank $n-1$, the first two rows of table~\ref{tab:gaugeclose}
explain the bottom row here. The center and right boxes give dual 4d
descriptions of the unitary gauging. The left box gives the symplectic
SQCD dual of the $A_1$ gauging of $\cT_{n-1}[D_{2n+2}\,A_1]$.}\label{fig:diamond}
\end{figure}

Two paths lead to $\Eu$. We can start from
$\SU(n+1)_1+(2n+4)\mathrm F$ with the sign of the mass that lowers the
level to $\tfrac12$, or from $\SU(n+1)_0+(2n+4)\mathrm F$ with either sign,
the two choices being related by charge conjugation. The other sign at
level one raises the level to $\tfrac32$ and gives $\Ec$, described by
GHLS1 \cite{GHLS}. We call $\Ea$, $\Eb$ and $\Ec$, whose flavor
symmetry contains an orthogonal factor, the \emph{orthogonal families},
and $\Et$ and $\Eu$ the \emph{unitary families}.

The 5d SCFTs of the orthogonal families also have a symplectic gauge
theory phase. Indeed, 5d $\SU(N)_\kappa$ with $N_f$ flavors and
$\kappa=N+2-N_f/2$ is dual to $\Sp(2N-2)$ with $N_f$ flavors \cite{GK}.
With $N=n+1$ the condition $\kappa=n+3-N_f/2$ holds for the Kaluza--Klein
theory, which is therefore also described by $\Sp(2n)+(2n+6)\mathrm F$,
for the three boxes on the left edge of figure~\ref{fig:diamond}, and for
the box with $|\kappa|=2$ in its bottom row. Thus the three orthogonal families
are circle reductions of the 5d SCFTs with gauge theory phase
$\Sp(2n)+(2n+j-3)\mathrm F$, for $j=8,7,6$, and reduce at $n=1$ to the
$E_j$ MN theories~\cite{BBT}. For $n>1$ they differ from the rank-$n$ $E_j$ MN theories
$\cE_n[E_j\,A_1]$, whose 5d description contains in addition a
hypermultiplet in the antisymmetric representation \cite{BZlift}. The families $\Eu$ and
$\Ec$ also have the class $\mathcal S$ names $R_{0,n+2}$ and $R_{2,2n+1}$
\cite{tink}.

At $n=1$ the 5d gauge group is $\SU(2)$, which has no continuous
Chern--Simons level, and the diagram collapses. The three orthogonal
families give the $E_8$, $E_7$ and $E_6$ MN theories \cite{MN6,MN78}, while
the unitary families give $\cT_1[A_7]=E_7$ and $\cT_1[A_5\,A_1]=E_6$. The
two boxes in the second row of figure~\ref{fig:diamond}, and the two boxes
in the third row, describe different SCFTs only from rank two on. This is
why the figure is drawn for $n>1$, where the gauge group $\SU(n+1)$ has at
least three colors.

\subsection{Lagrangians for the three orthogonal families}\label{sec:untwisted}

We would like to extend the known Lagrangian of $\Ec$ (GHLS1)
to the two families above it in figure~\ref{fig:diamond}. We first
explain the mechanism that gives the orthogonal symmetry in GHLS1.
It suggests a three-node quiver for $\Eb$, from which we will obtain
$\Ea$ by giving a vev to a gauge singlet. At rank one these last two
quivers describe the $E_7$ and $E_8$ MN theories of ref.~\cite{letter}.

\subsubsection{GHLS1 for \texorpdfstring{$\Ec$}{T\_n[D(2n+3) U1]}}\label{sec:uend}

We start from GHLS1, the quiver of GHLS for $\Ec$, drawn in figure~\ref{fig:E6}
with its superpotential, chiral ring generators and mass deformations;
the charges are in table~\ref{tab:chEc}. At $n=1$ it is a Lagrangian for
the $E_6$ MN theory. An earlier Lagrangian for $E_6$ is an $\SU(4)$ gauge
theory that flows to the SCFT together with free chiral fields, and its
$\SU(2n+2)$ generalizations flow to $R_{2,2n+1}=\Ec$ together with free
fields \cite{oldE6}. Since the other two orthogonal quivers are built on
GHLS1, we use it to explain how their orthogonal flavor symmetry
arises.

\begin{figure}[!htbp]\centering
\renewcommand{\cardfived}{\fivedS{\SU(n+1)_{3/2}+(2n+3)\mathrm F=\Sp(2n)+(2n+3)\mathrm F}}\mirrorcard{\Ec}{\EQ{0}}
{\wdisplay{eq:w6}{\welow}}
{\flines{\SU(2n+3)_f\times\U(1)_O\\{}\times\U(1)_z\times\U(1)_t}}
{\flines{\spin(4n+6)_{4n+2}\\{}\times\U(1)_{z,16}}\rankone{(E_6)_6}}
{\defline{m}{$\cN=2$ $\Sp(2n)$--$[2n{+}3]$}
 \defline{m_H\tr K+m_z m}{$\cN=2$ $\SU(n{+}1)$--$[2n{+}3]$}
 \defnote{$K^i{}_j=(Q^i\widehat{\Phi})S_j$,\quad $m_z=(-1)^n\,m_H/2$}}
{\mmrow{$\orthmm$ for $\so(4n+6)$; $m$ for $\U(1)_z$.}\higgsrow{Two spinors of $\spin(4n+6)$ at $\Delta=n+1$. $z=+1$: $\epsilon_c A^{n-k}Q^{2k+1}$ and $P_d$. $z=-1$: $\epsilon_c A^{n-k}Q^{2k}Q_d$ and $P$. Here $0\leq k\leq n$.}\casimirrow{\epsilon_c D(\Phi\Phi)^j(\widehat{\Phi}\widehat{\Phi})^{n-j}}{\Delta=2j+1,\quad 1\leq j\leq n}}
{\mqstar{2n{+}1}{2n,2n{-}1,dots,2,1}{n{+}1,1}{n{+}1,1}}
\caption{GHLS1, the two-node GHLS quiver for $\Ec=R_{2,2n+1}$, charge conjugate to
\cite[eq.~(3.22)]{GHLS}.}\label{fig:E6}
\par\vspace{12pt}\begin{minipage}{\linewidth}\centering\small\renewcommand{\arraystretch}{1.22}
\begin{tabular}{@{}llccccc@{}}\toprule
Field & Representation & $r$ & $2I_3$ & $R$ & $q_O$ & $q_z$\\\midrule
$A$ & $\wedge^2\bar c$ & $0$ & $\tfrac{2 n + 2}{2 n + 1}$ & $\tfrac{4 n + 4}{3 \left(2 n + 1\right)}$ & $-\tfrac{2 n + 3}{2 n + 1}$ & $\tfrac{2}{2 n + 1}$\\
$\Phi$ & $c\,h$ & $2$ & $\tfrac{n}{2 n + 1}$ & $\tfrac{6 n + 2}{3 \left(2 n + 1\right)}$ & $\tfrac{2 n + 3}{2 \left(2 n + 1\right)}$ & $-\tfrac{1}{2 n + 1}$\\
$\widehat{\Phi}$ & $c\,h$ & $0$ & $\tfrac{n}{2 n + 1}$ & $\tfrac{2 n}{3 \left(2 n + 1\right)}$ & $\tfrac{2 n + 3}{2 \left(2 n + 1\right)}$ & $-\tfrac{1}{2 n + 1}$\\
$Q$ & $\bar c\,f$ & $0$ & $\tfrac{n + 1}{2 n + 1}$ & $\tfrac{2 n + 2}{3 \left(2 n + 1\right)}$ & $\tfrac{2 n - 1}{2 \left(2 n + 1\right)}$ & $\tfrac{1}{2 n + 1}$\\
$Q_d$ & $\bar c$ & $0$ & $\tfrac{n + 1}{2 n + 1}$ & $\tfrac{2 n + 2}{3 \left(2 n + 1\right)}$ & $-\tfrac{2 n + 3}{2 \left(2 n + 1\right)}$ & $-\tfrac{4 n + 1}{2 n + 1}$\\
$D$ & $c$ & $2$ & $-\tfrac{2 n^{2}}{2 n + 1}$ & $-\tfrac{2 \left(2 n^{2} - 2 n - 1\right)}{3 \left(2 n + 1\right)}$ & $-\tfrac{n \left(2 n + 3\right)}{2 n + 1}$ & $\tfrac{2 n}{2 n + 1}$\\
$S$ & $h\,\bar f$ & $0$ & $1$ & $\tfrac{2}{3}$ & $-1$ & $0$\\
$S_d$ & $h$ & $2$ & $1$ & $\tfrac{4}{3}$ & $0$ & $2$\\
$P$ & $\bar f$ & $0$ & $n + 1$ & $\tfrac{2 n + 2}{3}$ & $\tfrac{2 n + 1}{2}$ & $-1$\\
$P_d$ & $\mathbf 1$ & $0$ & $n + 1$ & $\tfrac{2 n + 2}{3}$ & $\tfrac{2 n + 3}{2}$ & $1$\\
$m$ & $\mathbf 1$ & $0$ & $2$ & $\tfrac{4}{3}$ & $0$ & $0$\\
\bottomrule\end{tabular}
\captionof{table}{Charges of the scalars in GHLS1, for $\Ec$, with
$c,h,f$ the defining representations of $\SU(2n+1)_c$, $\Sp(2n)$ and
$\SU(2n+3)_f$. The abelian charges are normalized so that $Q\widehat{\Phi}$ has
$q_O=1$ and the two spinors of the Higgs branch have $q_z=\pm1$; in this
normalization $k_z=16$ and $k_O=4(2n+1)(2n+3)$.}\label{tab:chEc}
\end{minipage}
\end{figure}

In the three orthogonal quivers only $\su(N)\oplus\mathfrak u(1)_O$ of
the flavor symmetry $\so(2N)$ is manifest, with $N=2n+3$, $2n+4$ and $2n+6$
for $\Ec$, $\Eb$ and $\Ea$. The key observation is that the
composites $Q\widehat{\Phi}$ and the fields $S$ give $2N$ fundamentals of the
symplectic node, whose invariant bilinears are antisymmetric in the flavor
indices and fill the adjoint of $\so(2N)$. As in the orientifold sectors
of ref.~\cite{qSO}, baryons, together with some of the flippers, complete
the spinor representations (appendix~\ref{app:qso}). At $n=1$ they have
dimension two and complete the adjoint of $E_6$, $E_7$ and $E_8$; for
$n>1$ they are Higgs branch generators of dimension $n+1$.

\subsubsection{Extending GHLS1 to \texorpdfstring{$\Eb$}{T\_n[D(2n+4) A1]}}\label{sec:umid}

What would we like to change in GHLS1? At rank one the two
flavor symmetries we have in mind are particularly instructive.
Under $\so(10)\oplus\ue$ and $\so(12)\oplus\su(2)_I$ their
adjoints decompose as
\[
 \begin{aligned}
 E_6:\quad\mathbf{78}&=\mathbf{45}_0+\mathbf1_0+
      \mathbf{16}_{+1}+\overline{\mathbf{16}}_{-1},\\
 E_7:\quad\mathbf{133}&=(\mathbf{66},\mathbf1)+(\mathbf1,\mathbf3)
                     +(\mathbf{32},\mathbf2).
 \end{aligned}
\]
At higher rank the spinors have dimension $n+1$, but the pattern
is the same. We want to enlarge the orthogonal group while keeping
the mechanism that produces its moment maps. We also want the two
spinors to form a doublet of $\SU(2)_I$. This requires a triplet
of moment maps in place of the single abelian moment map of GHLS1.

The comparison below shows our proposal. We highlight the new gauge
node, the ranks that change, the additional matter and the three singlets in red. The full
Lagrangians are in figures~\ref{fig:E6} and~\ref{fig:E7}, with charges
in tables~\ref{tab:chEc} and~\ref{tab:Echarge}.
\par\smallskip\noindent\CompareOrth\par\smallskip

\paragraph{Keeping the orthogonal symmetry.}
We need $2n+4$ ordinary flavors to form the vector of $\so(4n+8)$
from $Q\widehat{\Phi}$ and $S$. We can keep the orientifold construction
of appendix~\ref{app:qso} by taking $M=2n+2$ and $F=1$ there.
The color group becomes $\SU(2n+3)$. We gauge the same $\Sp(2n)$
as in GHLS1, so two components of the $\SU(2n+2)$ multiplets
remain. These are the fields $C,C_d$ accompanying $\Phi,\widehat{\Phi}$ and
$R$ accompanying $S$. This explains both the doublets of the
manifest flavor group $\xsu$ and the couplings $AC_dC$ and
$QCR$ alongside $A\widehat{\Phi}\Phi$ and $Q\Phi S$.

\paragraph{Realizing the instanton symmetry.}
The orientifold sector now has $2n+6$ flavors. After setting aside
the $2n+4$ ordinary ones we are left with a pair. Our proposal is to
gauge the $\SU(2)_g$ rotating this pair. Thus $Q_d,S_d,P_d$ become
doublets, and the partner of $S_d$ couples through $Q_dC_dR_d$.
The three-dimensional analysis mentioned in the introduction
helped us arrive at this choice. At $n=1$, $S$ and $S_d$ give the
familiar $6+2$ split of the fundamentals of the symplectic node
\cite{RSZ1}.

There are now two objects, $R_d$ and $Q_dC$, that are doublets of
both $\SU(2)_g$ and $\xsu$. Contracting the two doublet indices
of each kind gives three symmetric bilinears. We flip them with
three singlets,
\[
 W_{\rm flip}=M_+R_d^2+M_0 R_d\cdot(Q_dC)+M_-(Q_dC)^2 .
\]
These singlets supply the moment map of the instanton symmetry
$\SU(2)_I$. Only its Cartan is manifest. We will see in
section~\ref{sec:uhidden} how a holomorphic transformation relates
the two spinors and acts on the three singlets as a raising operator.
Of the three $\SU(2)$'s in the construction, $\SU(2)_g$ is
gauged, $\xsu$ acts trivially in the proposed IR theory
(section~\ref{sec:fake}), and $\SU(2)_I$ emerges at strong coupling.
We discuss the relevance of the flips in appendix~\ref{app:singlets}.

In GHLS1 the abelian moment map $m$ also flips the baryon
$\epsilon_c D(\widehat{\Phi}\widehat{\Phi})^n$. Why is there no analogous flip here?
The baryon $u_0=\epsilon_c DC^2(\widehat{\Phi}\widehat{\Phi})^n$ would have Coulomb
dimension two. The quantum constraint of $\SU(2)_g$ excludes a
branch with $\langle u_0\rangle\ne0$, although it still allows a
nilpotent operator in the chiral ring (appendix~\ref{app:u0}).
 
\begin{figure}[!htbp]\centering
\renewcommand{\cardfived}{\fivedS{\SU(n+1)_1+(2n+4)\mathrm F=\Sp(2n)+(2n+4)\mathrm F}}\mirrorcard{\Eb}{\EQ{1}}
{\wdisplay{eq:w7}{\wemid}}
{\flines{\SU(2n+4)_f\times\U(1)_O\\{}\times\U(1)_I\times\SU(2)_{\rm fake}\\{}\times\U(1)_t}}
{\flines{\spin(4n+8)_{4n+4}\\{}\times\SU(2)_{I,8}}\rankone{(E_7)_8}}
{\defline{m_HK^1{}_1+m_IM_0}{$\Ec$}
 \defline{\tr(\Sigma K)}{$\Eu$}
 \defline{M_0}{$\cN=2$ $\Sp(2n)$--$[2n{+}4]$}
 \defline{m_H\tr(\Sigma'K)+m'_IM_0}{$\cN=2$ $\SU(n{+}1)$--$[2n{+}4]$}
 \defnote{$K^i{}_j=(Q^i\widehat{\Phi})S_j$,\quad $m_I=\pm m_H$,\quad $m'_I=\pm2m_H$,\\
 $\Sigma=\operatorname{diag}(\mathbf 1_{2n+3},(-1)^{n+1})$,\quad $\Sigma'=\operatorname{diag}(\mathbf 1_{2n+3},(-1)^n)$}}
{\mmrow{$\orthmm$ for $\so(4n+8)$; $M_+,M_0,M_-$ for $\su(2)_I$.}\higgsrow{Spinor doublet of $\spin(4n+8)\times\SU(2)_I$ at $\Delta=n+1$. $I=-1$: $\epsilon_c A^{n+1-k}Q^{2k+1}$ ($0\leq k\leq n+1$). $I=+1$: $\epsilon_c A^{n-k}Q^{2k+1}Q_d^2$ ($0\leq k\leq n$) and $P$.}\casimirrow{\epsilon_c DC^2(\Phi\Phi)^j(\widehat{\Phi}\widehat{\Phi})^{n-j}}{\Delta=2j+2,\quad 1\leq j\leq n}}
{\mqstar{2n{+}2}{2n{+}1,2n,dots,2,1}{n{+}2,2,1}{n{+}1}}
\caption{Lagrangian for $\Eb$. At $n=1$ it reduces to the Lagrangian for
the $E_7$ MN theory of ref.~\cite{letter}. Only the Cartan $\U(1)_I$ of the
instanton symmetry $\SU(2)_I$ is manifest.}\label{fig:E7}
\par\vspace{6pt}\begin{minipage}{\linewidth}\centering\small\renewcommand{\arraystretch}{1.12}
\begin{tabular}{@{}llccccc@{}}\toprule
Field & Representation & $r$ & $2I_3$ & $R$ & $q_O$ & $q_I$\\\midrule
$A$ & $\wedge^2\bar c$ & $0$ & $\tfrac{2 n + 2}{2 n + 3}$ & $\tfrac{4 n + 4}{3 \left(2 n + 3\right)}$ & $-\tfrac{2 n + 4}{2 n + 3}$ & $-\tfrac{2}{2 n + 3}$\\
$\Phi$ & $c\,h$ & $2$ & $\tfrac{n + 2}{2 n + 3}$ & $\tfrac{6 n + 10}{3 \left(2 n + 3\right)}$ & $\tfrac{n + 2}{2 n + 3}$ & $\tfrac{1}{2 n + 3}$\\
$\widehat{\Phi}$ & $c\,h$ & $0$ & $\tfrac{n + 2}{2 n + 3}$ & $\tfrac{2 n + 4}{3 \left(2 n + 3\right)}$ & $\tfrac{n + 2}{2 n + 3}$ & $\tfrac{1}{2 n + 3}$\\
$C$ & $c\,\ell$ & $1$ & $-\tfrac{n + 1}{2 n + 3}$ & $\tfrac{1}{3 \left(2 n + 3\right)}$ & $\tfrac{n + 2}{2 n + 3}$ & $\tfrac{1}{2 n + 3}$\\
$C_d$ & $c\,\ell$ & $1$ & $\tfrac{3 n + 5}{2 n + 3}$ & $\tfrac{8 n + 13}{3 \left(2 n + 3\right)}$ & $\tfrac{n + 2}{2 n + 3}$ & $\tfrac{1}{2 n + 3}$\\
$Q$ & $\bar c\,f$ & $0$ & $\tfrac{n + 1}{2 n + 3}$ & $\tfrac{2 n + 2}{3 \left(2 n + 3\right)}$ & $\tfrac{n + 1}{2 n + 3}$ & $-\tfrac{1}{2 n + 3}$\\
$Q_d$ & $\bar c\,u$ & $0$ & $\tfrac{n + 1}{2 n + 3}$ & $\tfrac{2 n + 2}{3 \left(2 n + 3\right)}$ & $-\tfrac{n + 2}{2 n + 3}$ & $\tfrac{2 n + 2}{2 n + 3}$\\
$D$ & $c$ & $2$ & $-\tfrac{2 \left(n^{2} + n - 1\right)}{2 n + 3}$ & $-\tfrac{2 \left(2 n^{2} - 5\right)}{3 \left(2 n + 3\right)}$ & $-\tfrac{2 \left(n + 1\right) \left(n + 2\right)}{2 n + 3}$ & $-\tfrac{2 n + 2}{2 n + 3}$\\
$S$ & $h\,\bar f$ & $0$ & $1$ & $\tfrac{2}{3}$ & $-1$ & $0$\\
$R$ & $\bar f\,\ell$ & $1$ & $2$ & $\tfrac{5}{3}$ & $-1$ & $0$\\
$S_d$ & $h\,u$ & $2$ & $1$ & $\tfrac{4}{3}$ & $0$ & $-1$\\
$R_d$ & $u\,\ell$ & $1$ & $0$ & $\tfrac{1}{3}$ & $0$ & $-1$\\
$P$ & $\bar f$ & $0$ & $n + 1$ & $\tfrac{2 n + 2}{3}$ & $n + 1$ & $1$\\
$P_d$ & $u$ & $0$ & $n + 1$ & $\tfrac{2 n + 2}{3}$ & $n + 2$ & $0$\\
$M_\pm$ & $\mathbf 1$ & $0$ & $2$ & $\tfrac{4}{3}$ & $0$ & $\pm2$\\
$M_0$ & $\mathbf 1$ & $0$ & $2$ & $\tfrac{4}{3}$ & $0$ & $0$\\
\bottomrule\end{tabular}
\captionof{table}{Charges of the scalars in the Lagrangian for $\Eb$, with $c,h,u,f,\ell$
the defining representations of $\SU(2n+3)_c$, $\Sp(2n)$, $\SU(2)_g$,
$\SU(2n+4)_f$ and $\SU(2)_{\rm fake}$, and $q_I=2t_3^I$. Along the mass
deformation $\tr(\Sigma K)$ the preserved R-charge is $R_m=2I_3$
\cite[sec.~4.1]{CDIdef}.}\label{tab:Echarge}
\end{minipage}
\end{figure}

\subsubsection{Obtaining \texorpdfstring{$\Ea$}{T\_n[D(2n+6)]} from a Higgs branch flow}\label{sec:uparent}

The triplet of elementary singlets makes a Higgs branch flow of
the SCFT particularly simple in the quiver. The first example
already gives the Lagrangian for the $E_8$ MN theory. We show in red the terms in the superpotential
that change along the flow.
\par\smallskip\noindent\HiggsOrth\par\smallskip

Both quivers have gauge group $\SU(7)\times\Sp(4)\times\SU(2)$.
Before giving the vev the Coulomb branch is generated by
$\epsilon_cDC^2(\Phi\Phi)(\widehat{\Phi}\widehat{\Phi})$ and $\epsilon_cDC^2(\Phi\Phi)^2$ of dimensions
four and six. Only the latter survives. In class $\mathcal S$ the
same flow closes one puncture of an $A_5$ trinion from $[2,2,1,1]$
to $[2,2,2]$, removing the parameter of degree four
(appendix~\ref{sec:fixtures}). The fate of the dimension-four
baryon in the Lagrangian is discussed in appendix~\ref{app:coulomb}.

At arbitrary rank we start with figure~\ref{fig:E7} at rank $n+1$
and give a vev to the lowest-weight component $M_-$. In units
of this vev, $M_-(Q_dC)^2$ produces the quartic $(Q_dC)^2$
of~\eqref{eq:w8}. The doublet $R_d$ stays massless and the surviving
flipper is $M=M_+$. We identify $M$ with the quadratic invariant of
the $\so(4n+12)$ moment map in the infrared Higgs chiral ring
(section~\ref{sec:moment-slice}). The unbroken charge $2I_3+q_I$ gives
table~\ref{tab:chEa} from table~\ref{tab:Echarge}.

We expect the fluctuation of $M_-$ and the field $M_0$ to form a free
hypermultiplet. For $M_0$ this is easier to see if we give the
vev to $M_+$ instead. A field redefinition then removes $M_0$
from $W$ (appendix~\ref{app:oppvev}). The two choices of vev are
related by a Weyl reflection of the emergent $\SU(2)_I$, so we
expect the same decoupling in the IR of both quivers.
For the interacting theories we obtain
\begin{equation}
 \cT_{n+1}[D_{2n+6}\,A_1]\longrightarrow\Ea,\qquad
 (n_v,n_h)_{\cT_{n+1}[D_{2n+6}\,A_1]}-(n_v,n_h)_{\Ea}=(7,8).
 \label{eq:drop}
\end{equation}
Thus we lose one Coulomb branch generator with no change in the
gauge group. The baryons in figure~\ref{fig:E8} now give the
entire chiral spinor of dimension $n+1$. The flipper $P$ has
$2I_3=n+3$ and drops out of this representation.

\begin{figure}[!htbp]\centering
\renewcommand{\cardfived}{\fivedS{\SU(n+1)_{1/2}+(2n+5)\mathrm F=\Sp(2n)+(2n+5)\mathrm F}}\mirrorcard{\Ea}{\EQ{3}}
{\wdisplay{eq:w8}{\wehigh}}
{\flines{\SU(2n+6)_f\times\U(1)_O\\[-2pt]{}\times\SU(2)_{\rm fake}\times\U(1)_t}}
{\flines{\spin(4n+12)_{4n+8}}\rankone{(E_8)_{12}}}
{\defline{K^1{}_1-K^2{}_2}{$\Eb$}
 \defline{\tr(\Sigma K)}{$\Et$}
 \defline{K^1{}_1}{$\cN=2$ $\Sp(2n)$--$[2n{+}5]$}
 \defline{\tr(\Sigma'K)}{$\cN=2$ $\SU(n{+}1)$--$[2n{+}5]$}
 \defnote{$K^i{}_j=(Q^i\widehat{\Phi})S_j$,\quad $\Sigma=\operatorname{diag}(\mathbf 1_{2n+5},(-1)^n)$,\\
 $\Sigma'=\operatorname{diag}(\mathbf 1_{2n+5},3(-1)^{n+1})$}}
{\mmrow{$\orthmm$, in the adjoint of $\so(4n+12)$.}\higgsrow{Chiral spinor of $\spin(4n+12)$ at $\Delta=n+1$: the baryons $\epsilon_c A^{n+2-k}Q^{2k+1}$ ($0\leq k\leq n+2$).}\casimirrow{\epsilon_c DC^2(\Phi\Phi)^{j+1}(\widehat{\Phi}\widehat{\Phi})^{n-j}}{\Delta=2j+4,\quad 1\leq j\leq n}}
{\mqstar{2n{+}4}{2n{+}3,2n{+}2,dots,2,1}{n{+}3,2}{n{+}2}}
\caption{Lagrangian for $\Ea$, obtained from $\cT_{n+1}[D_{2n+6}\,A_1]$
by the vev of $M_-$. At $n=1$ it is the Lagrangian for the $E_8$ MN theory
of ref.~\cite{letter}, where the $\mathbf{120}$ moment maps and the
$\mathbf{128}$ baryons fill the adjoint of $E_8$.}\label{fig:E8}
\par\vspace{12pt}\begin{minipage}{\linewidth}\centering\small\renewcommand{\arraystretch}{1.22}
\begin{tabular}{@{}llcccc@{}}\toprule
Field & Representation & $r$ & $2I_3$ & $R$ & $q_O$\\\midrule
$A$ & $\wedge^2\bar c$ & $0$ & $\tfrac{2 \left(n + 1\right)}{2 n + 5}$ & $\tfrac{4 \left(n + 1\right)}{3 \left(2 n + 5\right)}$ & $-\tfrac{2 \left(n + 3\right)}{2 n + 5}$\\
$\Phi$ & $c\,h$ & $2$ & $\tfrac{n + 4}{2 n + 5}$ & $\tfrac{2 \left(n + 3\right)}{2 n + 5}$ & $\tfrac{n + 3}{2 n + 5}$\\
$\widehat{\Phi}$ & $c\,h$ & $0$ & $\tfrac{n + 4}{2 n + 5}$ & $\tfrac{2 \left(n + 4\right)}{3 \left(2 n + 5\right)}$ & $\tfrac{n + 3}{2 n + 5}$\\
$C$ & $c\,\ell$ & $1$ & $-\tfrac{n + 1}{2 n + 5}$ & $\tfrac{1}{2 n + 5}$ & $\tfrac{n + 3}{2 n + 5}$\\
$C_d$ & $c\,\ell$ & $1$ & $\tfrac{3 \left(n + 3\right)}{2 n + 5}$ & $\tfrac{8 n + 23}{3 \left(2 n + 5\right)}$ & $\tfrac{n + 3}{2 n + 5}$\\
$Q$ & $\bar c\,f$ & $0$ & $\tfrac{n + 1}{2 n + 5}$ & $\tfrac{2 \left(n + 1\right)}{3 \left(2 n + 5\right)}$ & $\tfrac{n + 2}{2 n + 5}$\\
$Q_d$ & $\bar c\,u$ & $0$ & $\tfrac{3 \left(n + 2\right)}{2 n + 5}$ & $\tfrac{2 \left(n + 2\right)}{2 n + 5}$ & $-\tfrac{n + 3}{2 n + 5}$\\
$D$ & $c$ & $2$ & $-\tfrac{2 \left(n + 1\right) \left(n + 3\right)}{2 n + 5}$ & $-\tfrac{2 \left(2 n^{2} + 6 n + 1\right)}{3 \left(2 n + 5\right)}$ & $-\tfrac{2 \left(n + 2\right) \left(n + 3\right)}{2 n + 5}$\\
$S$ & $h\,\bar f$ & $0$ & $1$ & $\tfrac{2}{3}$ & $-1$\\
$R$ & $\bar f\,\ell$ & $1$ & $2$ & $\tfrac{5}{3}$ & $-1$\\
$S_d$ & $h\,u$ & $2$ & $0$ & $\tfrac{2}{3}$ & $0$\\
$R_d$ & $u\,\ell$ & $1$ & $-1$ & $-\tfrac{1}{3}$ & $0$\\
$P$ & $\bar f$ & $0$ & $n + 3$ & $\tfrac{2 \left(n + 3\right)}{3}$ & $n + 2$\\
$P_d$ & $u$ & $0$ & $n + 2$ & $\tfrac{2 \left(n + 2\right)}{3}$ & $n + 3$\\
$M$ & $\mathbf 1$ & $0$ & $4$ & $\tfrac{8}{3}$ & $0$\\
\bottomrule\end{tabular}
\captionof{table}{Charges of the scalars in the Lagrangian for $\Ea$. Here $c,h,u,f,\ell$
denote the defining representations of $\SU(2n+5)_c$, $\Sp(2n+2)$,
$\SU(2)_g$, $\SU(2n+6)_f$ and $\SU(2)_{\rm fake}$, and $R=\rsc$. The
fermions have $r-1$. Along the mass deformation
$\tr(\Sigma K)$ the preserved R-charge is $R_m=2I_3$
\cite[sec.~4.1]{CDIdef}. At $n=1$ they are the charges of the Lagrangian
of ref.~\cite{letter}.}\label{tab:chEa}
\end{minipage}
\end{figure}

\subsubsection{Mass flows}\label{sec:uquiverflows}

\paragraph{From $\Ea$ to $\Eb$.} The mass of equal magnitude on two
rotation planes of $\so(4n+12)$ preserves $\so(4n+8)\oplus\su(2)$
at the interacting point. The type-$D$ curve fixes the endpoint (appendix~\ref{app:orthflows}). A microscopic derivation
would have to reduce both the color and the symplectic ranks. It
would be interesting to look for it in a dual frame obtained by
deconfining the antisymmetric tensor
\cite{Berkooz,Pouliot,LST,BBconf,BBseq,BBS,AMM,PSrank}.

\paragraph{Mass flows from $\Eb$.} Two $\cN=2$ mass deformations of $\Eb$
lead to interacting SCFTs at the same rank, and correspond to the two
arrows leaving the middle left box of figure~\ref{fig:diamond}. For the first arrow we turn on a mass $m_H$ on one rotation plane of $\so(4n+8)$ and a mass $m_I$
in the Cartan of $\su(2)_I$. In compatible normalizations,\footnote{Here
and in the figures a state with weights $w_i$ under the Cartan generators
has mass $\sum_im_iw_i$, where the rotation planes of an orthogonal
algebra have vector weights $\pm1$, the doublet of $\su(2)_I$ has
$\pm\tfrac12$, and $\U(1)_z$ is normalized as in table~\ref{tab:chEc}.
Deformations without a mass parameter are written with unit
coefficients.} the rays
$m_H=\pm m_I$ retain the interacting SCFT $\Ec$, while for $m_H\neq\pm
m_I$ one reaches a symplectic gauge theory chamber
(appendix~\ref{app:orthflows}). For $m_H=0$, the quantum constraint of
$\SU(2)_g$ opens a patch with most of the expected symplectic SQCD
spectrum. Two extra fundamentals remain massless at tree level,
so the vacuum identification is tentative (appendix~\ref{sec:symflow}).
The second arrow corresponds to equal masses in magnitude on all
$2n+4$ rotation planes. It leads to $\Eu$, for which we give a direct
construction using the unitary quivers in section~\ref{sec:unitary}.

\paragraph{What happens to $\xsu$?}\label{sec:fake}
A check on our proposed R-symmetry comes from the two flavor groups
of the three-node quiver. In $\Eb$ we find
$\Tr[\rsc(t^3_{\rm fake})^2]=0$, whereas
$\Tr[\rsc(t_3^I)^2]=-4/3$. The current two-point function is
proportional to this anomaly \cite{Positivity}. With this exact
R-symmetry, unitarity therefore requires $\xsu$ to act trivially in
the IR, even on a possible free sector. This is a nontrivial requirement
since there are charged classical flat directions
(appendix~\ref{app:flatfake}). In section~\ref{sec:uindex} we test
the disappearance of the $\xsu$ fugacity directly in the index.

\subsubsection{Hidden flavor currents}\label{sec:uhidden}

In the three orthogonal quivers only $\su(N)\oplus\mathfrak u(1)_O$ of
$\so(2N)$ is manifest. The Lagrangians nevertheless contain candidates
for the missing flavor currents. The superpotential of the three families
is invariant under the holomorphic shifts
\begin{equation}
 A\to A+\epsilon_{ij}Q^iQ^j,\qquad
 S_i\to S_i-\epsilon_{ij}\,(Q^j\widehat{\Phi}),\qquad
 R_i\to R_i-\epsilon_{ij}\,(Q^jC_d),                        \label{eq:shift}
\end{equation}
with $\epsilon_{ij}$ antisymmetric and color and symplectic indices
contracted as in the superpotential. For $\Ec$ the last shift is absent.
The parameter has $q_O=-2$ and no other charge. The invariance holds
off shell: the variation of $A(\widehat{\Phi}\Phi+C_dC)$ cancels
the variations of $Q\Phi S$ and of $QCR$. With the kinetic terms normalized
so that $\bar D^2\bar X=\partial W/\partial X$, a variation $\delta X$
that does not depend on $X$ gives
$\bar D^2(\bar X\cdot\delta X)=(\partial_XW)\cdot\delta X$, without a
generalized Konishi anomaly \cite{CDSW}. Summed over the shifted fields,
these terms add up to the variation of $W$, which vanishes, so
\begin{equation}
 \mathcal J^{ij}=\bar A\,Q^iQ^j-\bar S^{[i}\,(Q^{j]}\widehat{\Phi})
 -\bar R^{[i}\,(Q^{j]}C_d)                                   \label{eq:Jhidden}
\end{equation}
obeys $\bar D^2\mathcal J^{ij}=0$ on shell. It has $\rsc=0$ and $q_O=2$,
and it transforms in the antisymmetric tensor of the manifest unitary
flavor group. A scalar primary with $\rsc=0$ and this shortening has
$\Delta=2$ and is the bottom component of a conserved current multiplet.
Together with their conjugates, the operators $\mathcal J^{ij}$ are
candidates for the currents that complete $\mathfrak u(N)$ to $\so(2N)$.
On the baryons the shift of $A$ acts as
$\epsilon_cA^kQ^m\to\epsilon_cA^{k-1}Q^{m+2}$, as expected for the
action of these generators on the spinor. For $\Eb$ there is one more
shift of this type,
\begin{equation}
\begin{aligned}
 &A\to A+\epsilon\,Q_dQ_d,\qquad S_d\to S_d-\epsilon\,Q_d\Phi,\qquad
 R_d\to R_d-\epsilon\,Q_dC,\\
 &M_0\to M_0+2\epsilon M_+,\qquad M_-\to M_-+\epsilon M_0+\epsilon^2M_+,
\end{aligned}                                              \label{eq:shiftI}
\end{equation}
which gives in the same way a candidate for the raising current of
$\SU(2)_I$. It maps the baryons with $I=-1$ to those with $I=+1$.
The invariance of the superpotential under these shifts is an exact
identity, which holds term by term for every $n$. The shifts~\eqref{eq:shift} are also symmetries
of the Lagrangian of the orientifold sector $\mathfrak q_{SO}$ of
refs.~\cite{qSO,GHLS}, an $\cN=1$ SCFT without enhanced supersymmetry,
where they give candidates for the currents of its emergent orthogonal
symmetry (appendix~\ref{app:qso}).

\subsection{Lagrangians for the two unitary families}\label{sec:unitary}

The unitary families $\Et$ and $\Eu$ are reached from $\Ea$ and $\Eb$ by
an $\cN=2$ mass deformation with masses of equal magnitude in all rotation
planes of the orthogonal flavor symmetry (figure~\ref{fig:diamond}). Their
class $\mathcal S$ realizations are spheres of type $A_{n+2}$ and
$A_{n+1}$ with two full punctures and the puncture $[n+1,2]$ or $[n,1,1]$
(table~\ref{tab:classS}) \cite{tink,oldE7}. For $\Et$ we propose a
two-node quiver with gauge group $\SU(n+2)\times\SU(n+2)$ and ultraviolet
flavor symmetry $\U(2n+5)\times\U(1)_t$
(figure~\ref{fig:tildeR}). We found the first case, with gauge group
$\SU(3)\times\SU(3)$ for the $E_7$ MN theory, with a computer search for
$\cN=1$ quivers with supersymmetry enhancement, and then generalized it
to every rank.\footnote{For $\Et$ one could also use the
quiver of $\Ea$ in figure~\ref{fig:E8}, with an $\cN=2$ mass of equal
magnitude in all $2n+6$ rotation planes of $\so(4n+12)$, whose centralizer
is $\mathfrak u(2n+6)$.} For $\Eu$ we use the same quiver with an $\cN=2$
mass term turned on (figure~\ref{fig:Rzero}). After a linear redefinition
of the two bifundamentals the infrared superpotential can be written
explicitly. An earlier $\cN=1$ description of $\Eu=R_{0,n+2}$ uses
an emergent symmetry. Ref.~\cite{oldE7} obtains $R_{0,N}$, which appears in the S-dual of
$\SU(N)$ with $2N$ flavors, by generalizing the construction of
ref.~\cite{GRW} for $E_6=R_{0,3}$, in which an $\SU(2)$ flavor symmetry
that emerges at strong coupling is gauged. The anomalies and the indices
of both Lagrangians are discussed with the other tests in
section~\ref{sec:udata}.

\subsubsection{A two-node quiver for \texorpdfstring{$\Et$}{T\_n[A(2n+5)]}}\label{sec:twonode}

Figure~\ref{fig:tildeR} and table~\ref{tab:chTwo} give the quiver
and charges for $\Et$. We label the two gauge nodes $L,R$ from left
to right. At $n=1$ this gives the $\SU(3)_L\times\SU(3)_R$ Lagrangian
for the $E_7$ MN theory. One can narrow the search at rank one
by requiring the antibaryons $Q_L^3,Q_R^3$ to be moment maps.
This fixes $R(Q_L)=R(Q_R)=4/9$. The first two terms of
\eqref{eq:unitupper} then fix $R(\Phi)=10/9$ and $R(\widehat{\Phi})=4/9$.

\begin{figure}[!htbp]\centering
\renewcommand{\cardfived}{\fivedS{\SU(n+1)_0+(2n+4)\mathrm F}}\mirrorcard{\Et}{\TwoNode{0}}
{\wdisplay{eq:unitupper}{\begin{aligned}
 W={}&\Phi Q_LQ_R+\epsilon_L\epsilon_R\,\Phi\widehat{\Phi}^{n+1}\\
 &+P_LC_LQ_L+P_RC_RQ_R .
\end{aligned}}}
{\flines{\U(2n+5)\times\U(1)_t}}
{\flines{\SU(2n+6)_{2n+6}}\rankone{(E_7)_8}}
{\defline{Q_L^\star \widehat{\Phi} Q_{R\star}}{$\Eu$}
 \defline{P_{L\star}+P_R^\star}{$\cN=2$ $\SU(n{+}1)$--$[2n{+}4]$}
 \defnote{$\star$: one fixed index of $\U(2n+5)$;\quad
 appendix~\ref{sec:twonodeflow}}}
{\mmrow{$Q_L\widehat{\Phi} Q_R$ (traceless), $\epsilon_L\epsilon_R\widehat{\Phi}^{n+2}$, $P_L$, $P_R$.}\higgsrow{Antibaryons $\epsilon_LQ_L^{n+2}$, $\epsilon_RQ_R^{n+2}$, in $\wedge^{n+3}\mathbf{(2n+6)}$, at $\Delta=n+1$.}\casimirrow{\epsilon_L\epsilon_RC_LC_R\widehat{\Phi}^{n+1-j}\Phi^{\,j}}{\Delta=j+2,\quad 2\leq j\leq n+1}}
{\mqfold{n{+}3}{n{+}2,n{+}1,dots,2,1}{2}}
\caption{Lagrangian for $\Et$. At $n=1$ the $\mathbf{63}$ moment maps of
$\su(8)$ and the $\mathbf{35}+\overline{\mathbf{35}}$ antibaryons fill the
adjoint $\mathbf{133}$ of $E_7$.}\label{fig:tildeR}
\end{figure}

\begin{table}[htbp]\centering\tabstyle
\begin{tabular}{@{}llcccc@{}}\toprule
Field & Representation & $r$ & $2I_3$ & $R$ & $G$\\\midrule
$\widehat{\Phi}$ & $c_L\,c_R$ & $0$ & $\tfrac{2}{n+2}$ & $\tfrac{4}{3(n+2)}$ & $0$\\
$\Phi$ & $c_L\,c_R$ & $2$ & $\tfrac{2}{n+2}$ & $\tfrac23+\tfrac{4}{3(n+2)}$ & $0$\\
$C_L$, $C_R$ & $c_L$, $c_R$ & $2$ & $-\tfrac{n+1}{n+2}$ & $\tfrac{2}{3(n+2)}$ & $\pm(2n+5)$\\
$Q_L$, $Q_R$ & $\bar c_L\,f$, $\bar c_R\,\bar f$ & $0$ & $\tfrac{n+1}{n+2}$ & $\tfrac{2(n+1)}{3(n+2)}$ & $\mp1$\\
$P_L$, $P_R$ & $\bar f$, $f$ & $0$ & $2$ & $\tfrac43$ & $\mp(2n+4)$\\\bottomrule
\end{tabular}
\caption{Charges of the scalars of the two-node quiver for $\Et$. Here
$c_L$, $c_R$ and $f$ are the defining representations of
$\SU(n+2)_L$, $\SU(n+2)_R$ and $\SU(2n+5)$, and $R=(r+4I_3)/3$. The
fermions have $r-1$ and $2I_3-1$, the gauginos $r=2I_3=1$.}\label{tab:chTwo}
\end{table}

\paragraph{Chiral ring.}
How can the manifest $\mathfrak u(2n+5)$ enhance to
$\su(2n+6)$? We first look for the missing moment maps. We will
then identify the $n$ Coulomb branch generators among the baryons.
The operators with $(r,2I_3)=(0,2)$ are the
traceless part of the meson $Q_L\widehat{\Phi} Q_R$, the singlet
$\epsilon_L\epsilon_R\widehat{\Phi}^{n+2}$ and the flippers $P_L$, $P_R$;
the trace of the meson is proportional to $\epsilon_L\epsilon_R\widehat{\Phi}^{n+2}$
by the F-term of $\Phi$. With the charges $G$ they fill the adjoint of
$\su(2n+6)$,
\begin{equation}
 \su(2n+6)\to\su(2n+5)_0\oplus\mathfrak u(1)_0\oplus
 (\mathbf{2n{+}5})_{2n+4}\oplus(\overline{\mathbf{2n{+}5}})_{-2n-4}.
\end{equation}
The antibaryons $\epsilon_LQ_L^{n+2}$ and
$\epsilon_RQ_R^{n+2}$ have $\Delta=n+1$ and transform in
$\wedge^{n+2}$ of $\SU(2n+5)$ and its conjugate, which together form
$\wedge^{n+3}\mathbf{(2n+6)}$. At $n=1$ this is the $\mathbf{70}$ at
$\Delta=2$ that completes the $\mathbf{63}$ to the adjoint of $E_7$. The
mixed baryons
\begin{equation}
 U_j=\epsilon_L\epsilon_R\,C_LC_R\,\widehat{\Phi}^{n+1-j}\Phi^{\,j},\qquad
 0\le j\le n+1,
\end{equation}
have $(r,2I_3)=(4+2j,0)$, hence $\Delta=j+2$. The F-term of $\Phi$
expresses $U_0$ through $(C_LQ_L)(C_RQ_R)$, which
vanishes by the F-terms of the flippers, and the F-term of $\widehat{\Phi}$,
contracted with $C_LC_R$, removes $U_1$. The remaining $U_2,\ldots,U_{n+1}$
are the $n$ Coulomb branch generators, of dimensions $4,\ldots,n+3$.

\paragraph{Relevance of the baryonic term.}
Can we reach the superpotential in figure~\ref{fig:tildeR} starting
from free fields? The only interaction whose degree grows with rank
is the baryon. We therefore ask whether it becomes relevant once
the cubic couplings are turned on. For $n\ge2$ the term
$\epsilon_L\epsilon_R\Phi\widehat{\Phi}^{n+1}$ has degree $n+2$. At the fixed point
with only the cubic terms of~\eqref{eq:unitupper}, a-maximization gives
$\rsc(\epsilon_L\epsilon_R\Phi\widehat{\Phi}^{n+1})<\tfrac74$, with values $1.287$
and $1.341$ at $n=2$ and $n=3$; no gauge-invariant operator crosses the
unitarity bound in the region of the trial charges. So the term is
relevant there, and we assume that the flow it triggers ends at $\Et$.

\paragraph{Higgs flow.}
A useful check on the rank dependence of the proposal is to move
along the minimal nilpotent orbit of $\su(2n+6)$. We expect to
recover precisely the same quiver with one fewer color at each node.
A vev for one off-diagonal component of the meson
$Q_L\widehat{\Phi} Q_R$, with flavor indices $1$ and $2$, is
realized by equal vevs of $\widehat{\Phi}^{n+2,n+2}$, of the last color component of
$Q_L$ with flavor index $1$ and of that of $Q_R$
with flavor index $2$. It breaks both nodes to $\SU(n+1)$ and leaves the
quiver of rank $n-1$, with $\epsilon_L\epsilon_R\Phi\widehat{\Phi}^{n+1}$ replaced by
$\epsilon_L\epsilon_R\Phi\widehat{\Phi}^n$. The difference in the number of chiral
fields, minus the fields eaten by the Higgs mechanism and those that
become massive, leaves $2n+5$ hypermultiplets, the quaternionic dimension
of the minimal nilpotent orbit of $\su(2n+6)$. This is the Higgs branch
flow from $\Et$ at rank $n$ to $\Et$ at rank $n-1$; at $n=2$ it ends on the
$E_7$ quiver.

\subsubsection{The mass deformation to \texorpdfstring{$\Eu$}{T\_n[A(2n+3) A1]}}\label{sec:twonodemass}

In five dimensions we can reach the second unitary family by
integrating out one flavor (figure~\ref{fig:diamond}). In four
dimensions the corresponding mass couples to a component of the
$\su(2n+6)$ moment map. Since only $\mathfrak u(2n+5)$ is manifest,
we first identify the mass matrix and then show how a change of
variables gives the superpotential of figure~\ref{fig:Rzero}.

We single out one of the $2n+5$ flavors, denoted by $\star$, and add
\begin{equation}
 \delta W=m\,Q_L^\star \widehat{\Phi} Q_{R\star}.
\end{equation}
To identify this mass in the enhanced flavor algebra, let
$M=Q_L\widehat{\Phi} Q_R$; the F-term of $\Phi$ gives
$\tr M=-(n+2)\,\epsilon_L\epsilon_R\widehat{\Phi}^{n+2}$, with the baryonic term
normalized as the derivative of $\epsilon_L\epsilon_R\widehat{\Phi}^{n+2}$ along
$\Phi$. The traceless $\su(2n+6)$ moment map then has the diagonal blocks
$M+\tfrac12\epsilon_L\epsilon_R\widehat{\Phi}^{n+2}\mathbf1_{2n+5}$ and
$-\tfrac12\epsilon_L\epsilon_R\widehat{\Phi}^{n+2}$, so that $M^\star{}_\star$ is
the sum of the diagonal components $\star$ and $2n+6$. The deformation is
therefore the $\cN=2$ mass $\operatorname{diag}(\mathbf1_{2n+4},-n-2,-n-2)$,
up to normalization, whose centralizer is
$\su(2n+4)\oplus\su(2)\oplus\mathfrak u(1)$. To separate the two cubic couplings we keep $\Phi$ fixed and
use $\widehat{\Phi}_{\rm new}=\Phi+m\,\widehat{\Phi}_{\rm old}$
as the second bifundamental. Dropping the subscript and setting
$m=1$, we obtain
\begin{equation}
\begin{aligned}
 W_{\rm deformed}={}&\Phi Q_LQ_R+\widehat{\Phi} Q_L^\star Q_{R\star}
 +\epsilon_L\epsilon_R\,\Phi(\widehat{\Phi}-\Phi)^{n+1}\\
 &+P_LC_LQ_L+P_{L\star}C_LQ_L^\star+P_RC_RQ_R+P_R^\star C_RQ_{R\star} ,
\end{aligned}\label{eq:wdefunit}
\end{equation}
where from now on $Q_L$ and $Q_R$ denote the $2n+4$ ordinary flavors and
$\star$ the remaining one.
Keeping only the term of $\epsilon_L\epsilon_R\Phi(\widehat{\Phi}-\Phi)^{n+1}$ linear in
$\Phi$, a-maximization gives
\begin{equation}
 \rsc(\widehat{\Phi})=\frac{4}{3(n+2)},\qquad \rsc(\Phi)=\frac{4}{3(n+2)}+\frac23,
\end{equation}
so $\epsilon_L\epsilon_R\Phi\widehat{\Phi}^{n+1}$ has $\rsc=2$, and each further
replacement of $\widehat{\Phi}$ by $\Phi$ raises $\rsc$ by $\tfrac23$. Thus only $\epsilon_L\epsilon_R\Phi\widehat{\Phi}^{n+1}$ survives at the
fixed point. The infrared superpotential is~\eqref{eq:wdefunit} with $(\widehat{\Phi}-\Phi)^{n+1}$ replaced by
$\widehat{\Phi}^{n+1}$, which is the superpotential~\eqref{eq:unitmid} of
figure~\ref{fig:Rzero}. The charges of the infrared $\cN=2$ symmetries are
in table~\ref{tab:chTwoDef}.
\begin{figure}[!htbp]\centering
\renewcommand{\cardfived}{\fivedS{\SU(n+1)_{1/2}+(2n+3)\mathrm F}}\mirrorcard{\Eu}{\TwoNode{1}}
{\wdisplay{eq:unitmid}{\begin{aligned}
 W={}&\Phi Q_LQ_R+\widehat{\Phi} Q_L^\star Q_{R\star}\\
 &+\epsilon_L\epsilon_R\,\Phi\widehat{\Phi}^{n+1}\\
 &+P_LC_LQ_L+P_{L\star}C_LQ_L^\star\\
 &+P_RC_RQ_R+P_R^\star C_RQ_{R\star} .
\end{aligned}}}
{\flines{\SU(2n+4)\times\U(1)_{T_3}\\{}\times\U(1)_\star\times\U(1)_t}}
{\flines{\SU(2n+4)_{2n+4}\\{}\times\SU(2)_6}\rankone{(E_6)_6}}
{\defnote{$(m_1,\ldots,m_{2n+4})=m(1,\ldots,1,-2n-3)$\\
 $\SU(2)$ doublet masses $\pm(n+2)m$\\[2pt]
 $\longrightarrow\ \cN=2$ $\SU(n{+}1)$--$[2n{+}3]$
 \ (appendix~\ref{app:unitarygauge})}}
{\mmrow{$Q_L\widehat{\Phi} Q_R$ (traceless); $P_{L\star}$, $\epsilon_L\epsilon_R\widehat{\Phi}^{n+2}$, $P_R^\star$ for $\su(2)$.}\higgsrow{$\epsilon_LQ_L^{n+2}$, $\epsilon_RQ_R^{n+2}$, in $(\wedge^{n+2}\mathbf{(2n+4)},\mathbf2)$, at $\Delta=n+1$.}\casimirrow{\epsilon_L\epsilon_RC_LC_R\widehat{\Phi}^{n+1-j}\Phi^{\,j}}{\Delta=j+1,\quad 2\leq j\leq n+1}}
{\mqfold{n{+}2}{n{+}1,n,dots,2,1}{2,1}}
\caption{Lagrangian for $\Eu=R_{0,n+2}$, obtained from the quiver of
figure~\ref{fig:tildeR} with the mass term $Q_L^\star \widehat{\Phi} Q_{R\star}$
(section~\ref{sec:twonodemass}). The superpotential is the one at the
fixed point, where the charges of table~\ref{tab:chTwoDef} hold. Here
$Q_L$ and $Q_R$ denote the $2n+4$ ordinary flavors and $\star$ the
remaining one. At $n=1$ it gives the $E_6$ MN
theory.}\label{fig:Rzero}
\end{figure}

\begin{table}[htbp]\centering\tabstyle\setlength{\tabcolsep}{6pt}
\begin{tabular}{@{}llccccc@{}}\toprule
Field & Representation & $r$ & $2I_3$ & $\rsc$ & $T_3$ & $X_\star$\\\midrule
$\widehat{\Phi}$ & $c_L\,c_R$ & $0$ & $\tfrac{2}{n+2}$ & $\tfrac{4}{3(n+2)}$ & $0$ & $0$\\
$\Phi$ & $c_L\,c_R$ & $2$ & $\tfrac{2}{n+2}$ & $\tfrac23+\tfrac{4}{3(n+2)}$ & $0$ & $0$\\
$C_L$, $C_R$ & $c_L$, $c_R$ & $1$ & $-\tfrac{n+1}{n+2}$ & $-\tfrac{n}{3(n+2)}$ & $\mp\tfrac{n+3}{2n+4}$ & $\mp1$\\
$Q_L$, $Q_R$ & $\bar c_L\,f'$, $\bar c_R\,\bar f'$ & $0$ & $\tfrac{n+1}{n+2}$ & $\tfrac{2(n+1)}{3(n+2)}$ & $\pm\tfrac{1}{2n+4}$ & $0$\\
$Q_L^\star$, $Q_{R\star}$ & $\bar c_L$, $\bar c_R$ & $1$ & $\tfrac{n+1}{n+2}$ & $\tfrac{3n+4}{3(n+2)}$ & $\mp\tfrac{n+1}{2n+4}$ & $\pm1$\\
$P_L$, $P_R$ & $\bar f'$, $f'$ & $1$ & $2$ & $\tfrac53$ & $\pm\tfrac12$ & $\pm1$\\
$P_{L\star}$, $P_R^\star$ & $\mathbf1$ & $0$ & $2$ & $\tfrac43$ & $\pm1$ & $0$\\\bottomrule
\end{tabular}
\caption{Scalar charges for~\eqref{eq:unitmid}. The upper sign is for the
left node and the lower for the right. The representation $f'$ is the
fundamental of $\SU(2n+4)$. We choose the representative of $\rsc$ invariant
under the exchange of the two nodes.}\label{tab:chTwoDef}
\end{table}

\paragraph{Which abelian symmetries survive?}
The two abelian flavor generators $T_3$ and $X_\star$ in
table~\ref{tab:chTwoDef} preserve the full deformation~\eqref{eq:wdefunit}.
The additional $\U(1)_t$ is restored when the irrelevant terms drop out.
The flippers $P_{L\star},P_R^\star$ have $T_3=\pm1$ and the ordinary
antibaryons have $T_3=\pm\tfrac12$. This is the Cartan of the
$\SU(2)$ factor, with $-2\Tr(rT_3^2)=6$.

The remaining generator is $X_\star=\operatorname{diag}(-\mathbf1_{2n+4},n+2,n+2)/(n+3)$
in the $\su(2n+6)$ basis. It gives $P_L,P_R$ charges $\pm1$ and leaves
$P_{L\star},P_R^\star$ neutral.
All fields charged under $X_\star$ have $r=1$, so $\Tr(rX_\star^2)=0$.
On each side $C,Q^\star,P$ cancel in $\Tr(\rsc X_\star^2)$.
All anomalies involving $X_\star$ vanish, including $\Tr X_\star^3$.
Thus $a(\rsc+sX_\star)$ is constant and $-3\Tr[(\rsc+sX_\star)X_\star^2]=0$
for every $s$. Without accidental mixing, positivity of the current
two-point function forces $\U(1)_\star$ to act trivially in the
IR~\cite{IW,Positivity}. Its fugacity drops out of the Schur index
through $q^8$ at $n=1,2$ (eq.~\eqref{eq:starSchur}). At $n=1$ the sphere
free energy gives an independent test (appendix~\ref{app:e6sphere}).

\paragraph{Chiral ring of $\Eu$.}
The baryons $U_j=\epsilon_L\epsilon_RC_LC_R\widehat{\Phi}^{n+1-j}\Phi^{\,j}$
have $(r,2I_3)=(2j+2,0)$ and $\Delta=j+1$. Contracting the $\Phi,\widehat{\Phi}$
F-terms with $C_LC_R$ expresses $U_0,U_1$ through flipped mesons, so both vanish.
The dimensions of $U_2,\ldots,U_{n+1}$ are $3,\ldots,n+2$, one lower than
in $\Et$. The two $\star$ flippers and $\epsilon_L\epsilon_R\widehat{\Phi}^{n+2}$
have $(r,2I_3)=(0,2)$ and form the $\su(2)$ moment map. The $\Phi$ F-term
relates the last component to $\Tr(Q_L\widehat{\Phi} Q_R)$.
The antibaryons give
$(\wedge^{n+2}\mathbf{(2n+4)},\mathbf2)$ at $\Delta=n+1$.\footnote{At $n=1$
these antibaryons become $E_6$ moment maps and figure~\ref{fig:Rzero}
gives a UV Lagrangian for the $E_6$ MN theory with manifest $\SU(6)$
flavor symmetry. This lets us construct the unit-flux $\SU(3)$ tube of
Lee et al.~\cite[footnote~7]{LRSW} with both maximal puncture symmetries
manifest (appendix~\ref{app:tube}).}

\paragraph{The other mass deformation.}
Sourcing the two off-diagonal moment maps $P_{L\star},P_R^\star$
gives a mass proportional to $\operatorname{diag}(\mathbf0_{2n+4},1,-1)$.
The flipper equations now force meson vevs and the two nodes
break to a diagonal $\SU(n+1)$. The light fields give infrared-free
$\cN=2$ SQCD with $2n+4$ flavors, including $\SU(2)$ with six flavors
for $E_7$. We derive this flow in appendix~\ref{sec:twonodeflow}.

\section{Twisted compactification}\label{sec:partII}

\subsubsection*{The RG web of the SCFTs at fixed rank}\label{sec:twistorigin}

We now compactify minimal conformal matter on $T^2$ with a nontrivial
Stiefel--Whitney class for the flavor symmetry. This means that the two
torus holonomies are chosen so that their lifts commute only up to a
nontrivial element of order two in the center of the flavor group. We take
the background that preserves a symplectic flavor symmetry \cite{OTZ}. In
the 5d gauge theory descriptions, the remaining circle carries a
charge-conjugation twist \cite{Zafrir,MZ}.

In contrast to the untwisted case, at fixed four-dimensional rank $n$ the
twisted families descend from two different 6d theories, listed in
table~\ref{tab:torus}. The part of the tensor branch gauge algebra that is
invariant under the twist has rank $n-1$, and the tensor multiplet
provides the remaining Coulomb branch parameter.
\begin{table}[htbp]\centering\tabstyle
\begin{tabular}{@{}llll@{}}\toprule
5d gauge group & Minimal 6d conformal matter & Invariant algebra & 4d SCFT\\\midrule
$\SU(2n+1)_0$ & $(D_{2n+3},D_{2n+3})$ & $\so(2n-1)$ & $\Ca$\\
$\SU(2n)_0$, $n\ge2$ & $(D_{2n+2},D_{2n+2})$ & $\so(2n-2)$ & $\Ta$\\\bottomrule
\end{tabular}
\caption{The two twisted torus compactifications at fixed four-dimensional
rank $n$. At $n=1$ the second row is exceptional. We use its
interacting sector, the $E_6$ MN theory, as the definition of $\cT_1[C_4]$.}\label{tab:torus}
\end{table}
\begin{figure}[!htbp]
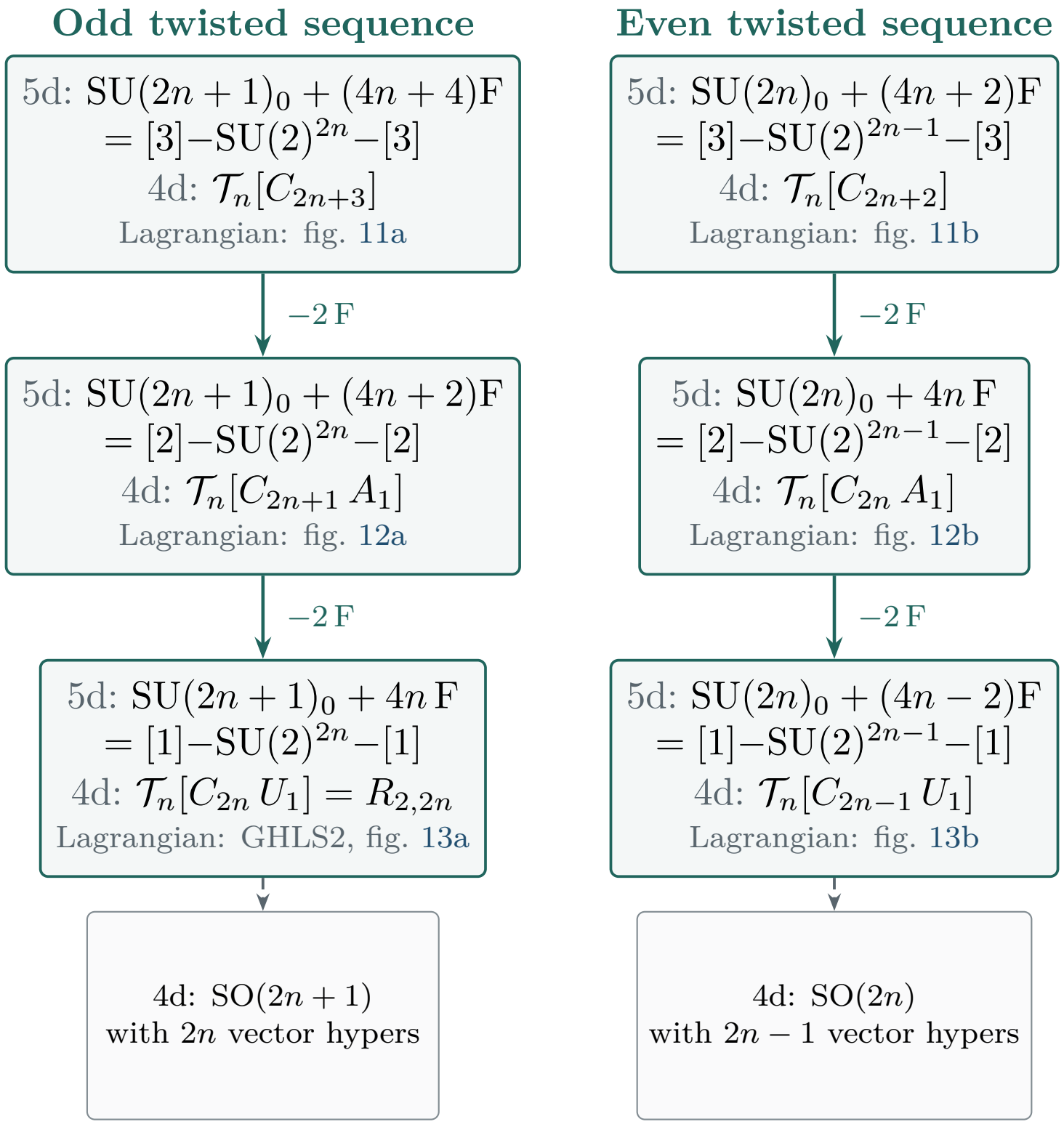
\centering\twistedlattice
\caption{Twisted circle reductions at rank $n>1$. Each box gives
two 5d phases of the same SCFT \cite{BZlift,BB24} and the resulting
4d theory. Each solid arrow integrates out one flavor at each end of
the linear quiver, with opposite masses \cite{Zafrir,MZ,MQ}. The
dashed arrows are 4d masses for the abelian flavor symmetry.}\label{fig:twisted5}
\end{figure}

The twist exchanges the ends of the linear quiver. The two
opposite mass shifts cancel in the Chern--Simons level, so the
vertical flows in figure~\ref{fig:twisted5} keep it at zero.
We call the two sequences odd and even according to the number
of 5d colors. At rank two they start with $\SU(5)_0$ and $\SU(4)_0$
and have $12,10,8$ and $10,8,6$ flavors, respectively. All six
SCFTs are distinct \cite{MZ}. At rank one the even sequence has
a 5d $\SU(2)$ phase, for which the choice of UV completion replaces
the Chern--Simons level (table~\ref{tab:summary}).

\paragraph{Folding in five dimensions.}
We can see the effect of the twist most directly at the top of
either sequence. The 5d SCFT with gauge theory phase $\SU(m+1)_0$
and $2m+4$ flavors also has the description $[3]-\SU(2)^m-[3]$.
Reflection pairs the $i$-th node with the $(m+1-i)$-th one, leaving
$\lceil m/2\rceil$ independent Coulomb parameters. Thus the same
5d theory gives two different 4d SCFTs, according to the choice
of boundary condition on the circle,
\begin{equation}
 \cT_m[A_{2m+5}]\quad\longleftrightarrow\quad\cT_{\lceil m/2\rceil}[C_{m+3}],
 \label{eq:foldpair}
\end{equation}
that is $\Ca$ for $m=2n$ and $\Ta$ for $m=2n-1$. At $m=1$ the pair is
formed by the $E_7$ and the $E_6$ MN theories. The other two theories of
each twisted sequence are the twisted reductions of the 5d SCFTs with one
and two pairs of flavors removed.

\paragraph{Folding of the magnetic quivers.}
The same reflection exchanges two identical tails of the 3d
mirror, as illustrated in figure~\ref{fig:foldexample}. We can test the
identification by counting the ranks. With $p=m+3$, the central
$\U(p)$ in figure~\ref{fig:tildeR} has two tails
$\U(p-1)-\cdots-\U(1)$ and a short $\U(2)$ arm. Identifying the tails
doubles the edge between $\U(p)$ and $\U(p-1)$ and leaves the short
arm unchanged (figures~\ref{fig:C} and~\ref{fig:Cprime}).
Summing the ranks and subtracting one gives
\begin{equation}
 d_H^{\rm untw}=p^2+1,\qquad d_H^{\rm tw}=\tfrac12p(p+1)+1 .
\end{equation}
These dimensions agree with $n_h-n_v$ of the two families and differ by the sum of the
ranks of one tail. A discrete gauging in four dimensions would instead
preserve the dimension of the Higgs branch. At $m=2$ the flavor symmetry
$\su(10)_{10}$ of $\cT_2[A_9]$ becomes $\usp(10)_7$ in $\cT_1[C_5]$. The
antibaryons of $\cT_2[A_9]$ at $\Delta=3$ transform in
$\wedge^5\mathbf{10}=\mathbf{132}\oplus\mathbf{110}\oplus\mathbf{10}$ of
$\usp(10)$, and the baryons of $\cT_1[C_5]$ are the
$\wedge^5_0\mathbf{10}=\mathbf{132}$,
again at $\Delta=3$. The Coulomb spectra are $(4,5)$ for
$\cT_2[A_9]$ and $(6)$ for $\cT_1[C_5]$. Projection onto the
invariant Coulomb operators would miss the dimension-six generator.

\paragraph{The rank-one $C_5$ theory.}
Figure~\ref{fig:foldexample} illustrates an important distinction.
The two circle reductions and the quivers in the second row use $m=2$.
To obtain the 4d $\cN=1$ Lagrangian we need a single $\SU(6)$ after
folding, so we start with two $\SU(6)$ nodes at $m=4$.
\begin{figure}[H]
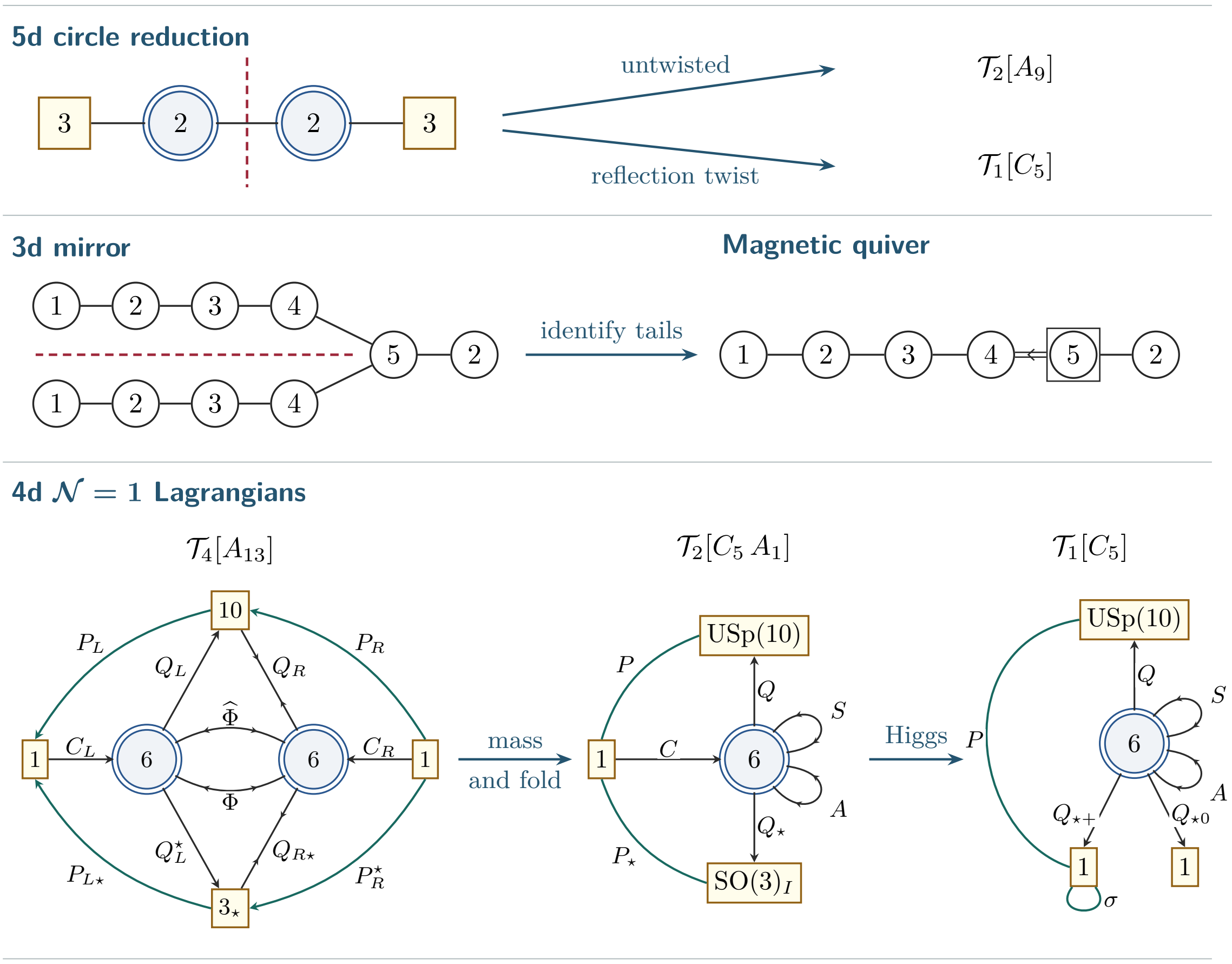
\centering
\resizebox{.995\linewidth}{!}{\FoldExample}
\caption{Three applications of reflection symmetry for $\cT_1[C_5]$.
The dashed axes exchange the two 5d gauge nodes and the two long
tails of the 3d mirror. In the last row the mass and folding
give a rank-two theory. Higgsing then lowers its rank to one.}
\label{fig:foldexample}
\end{figure}

\subsection{Folding the unitary families}\label{sec:folding}

Our starting point is the reflection of the two-node quiver.
The example in figure~\ref{fig:foldexample} suggests two steps. We first
use this reflection to construct a single-node Lagrangian with an
instanton symmetry $\SU(2)_I$. We can then give its moment map a
vev, just as in the orthogonal quiver of section~\ref{sec:uparent}.

Figure~\ref{fig:foldsteps} shows how to choose the starting rank.
The quiver of
$\cT_{2n+2}[A_{4n+9}]$, with gauge group $\SU(2n+4)^2$, deformed by an
$\cN=2$ mass and restricted to the folded fields, gives the Lagrangian of
$\cT_{n+1}[C_{2n+3}\,A_1]$, and a Higgs branch flow then gives that of
$\cT_n[C_{2n+3}]$; both have gauge group $\SU(2n+4)$. For the even twisted
sequence the same steps start from $\cT_{2n+1}[A_{4n+7}]$, with gauge group
$\SU(2n+3)^2$, and give $\cT_{n+1}[C_{2n+2}\,A_1]$ and $\cT_n[C_{2n+2}]$.
For $\Cc$ we use GHLS2 and for $\Tc$ our extension to $\SU(2n)$.
We keep the field names of the unfolded quivers. $Q$ and $Q_\star$ are antifundamentals, $C$ is a fundamental, and
$P$ and $P_\star$ are flippers. The two bifundamentals $\widehat{\Phi}$ and $\Phi$
become the two-index tensors $S$ and $A$.

\begin{figure}[!htbp]
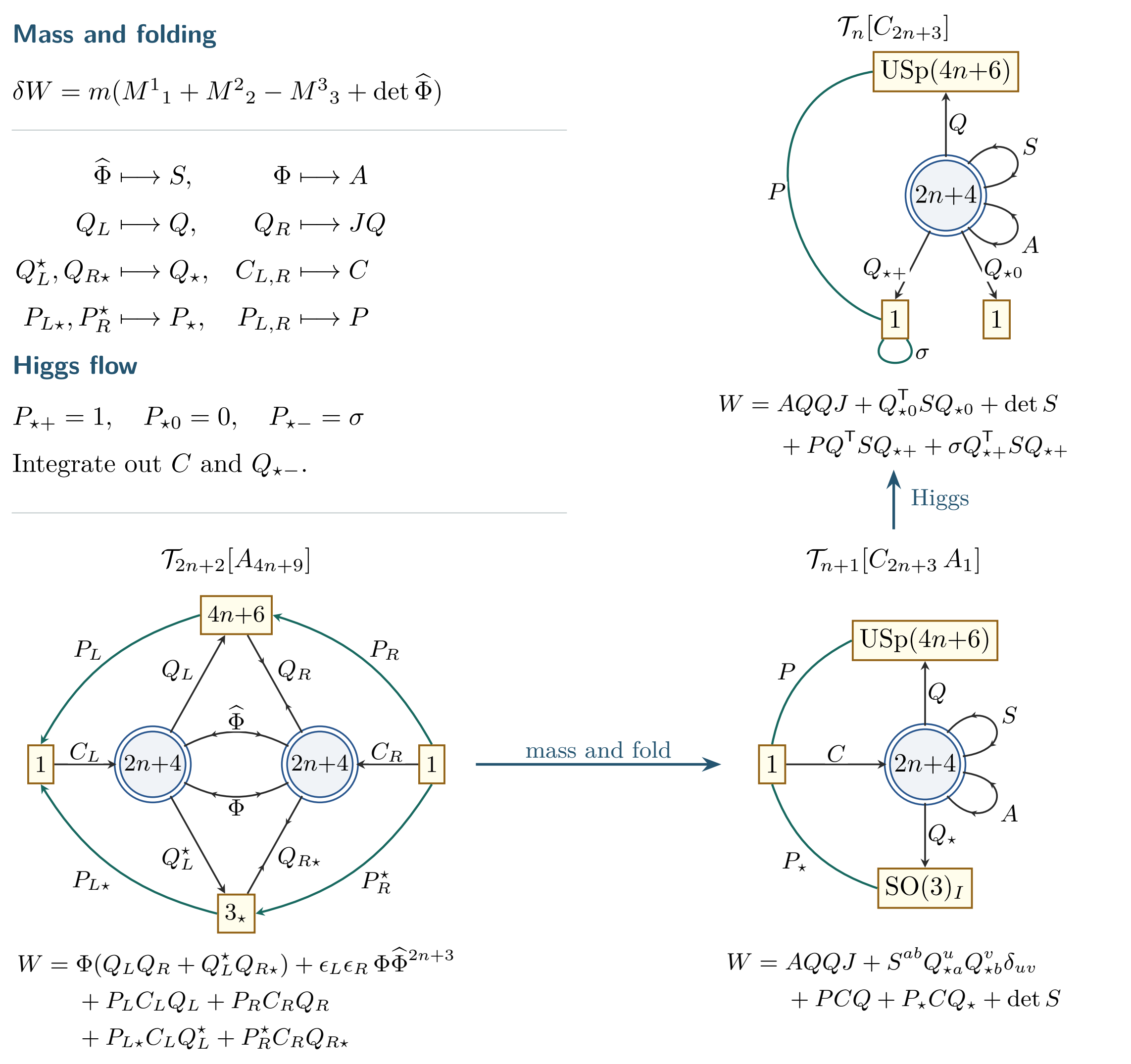
\centering
\resizebox{\linewidth}{!}{\FoldFigure}
\caption{Folding the two-node quiver of $\cT_{2n+2}[A_{4n+9}]$ (left). The
horizontal arrow adds the $\cN=2$ mass~\eqref{eq:hmass} and restricts
the fields as in~\eqref{eq:foldmap}. This gives
$\cT_{n+1}[C_{2n+3}\,A_1]$. The vertical arrow is the Higgs flow
of section~\ref{sec:tslices} to $\cT_n[C_{2n+3}]$, with the gauge
group unchanged. For the even twisted sequence
replace $2n+4\to2n+3$, $4n+6\to4n+4$ and $C_{2n+3}\to C_{2n+2}$.}\label{fig:foldsteps}
\end{figure}

\paragraph{Folding the matter and the interactions.}
The bifundamentals should become two-index tensors. To decide which
symmetry to assign to each tensor we require that the cubic coupling
survive and that the meson become a symplectic moment map.
We split the $4n+9$ antifundamentals of each
node of $\cT_{2n+2}[A_{4n+9}]$ into $4n+6$ flavors $Q_L$, $Q_R$ and three
flavors $Q_L^\star$, $Q_{R\star}$, denoted by $\star$ as in
figure~\ref{fig:Rzero}; the flippers split accordingly into $P_L$, $P_R$
and $P_{L\star}$, $P_R^\star$. The bifundamentals are fundamentals of
both nodes, so once the two color spaces are identified the exchange of
the nodes acts on them by transposition. Folding keeps the symmetric part
of $\widehat{\Phi}$ and the antisymmetric part of $\Phi$, and identifies the matter of
the two nodes,
\begin{equation}
 \begin{gathered}
 \widehat{\Phi}\to S=S^{\tens},\qquad \Phi\to A=-A^{\tens},\qquad
 Q_L,\,Q_R\to Q,\,JQ,\qquad Q_L^\star,\,Q_{R\star}\to Q_\star,\\
 C_L,\,C_R\to C,\qquad P_L,\,P_R\to P,\qquad P_{L\star},\,P_R^\star\to P_\star .
 \end{gathered}\label{eq:foldmap}
\end{equation}
The flavors $Q$ are identified with the symplectic form $J$, so that
$\SU(4n+6)$ becomes $\Sp(4n+6)$, and the three flavors $\star$ with
$\delta$, so that $\U(3)$ becomes $\mathrm O(3)$, whose identity component
is the instanton symmetry $\SO(3)_I$. On the bifundamentals the folding
involution is the exchange $\tau$ of section~\ref{sec:usupercurrent},
which transposes $\widehat{\Phi}$ and $\Phi$, combined with the sign flip of $\Phi$. The
cubic couplings and the mesons fold as
\begin{equation}
 \begin{gathered}
 \Phi Q_LQ_R\to AQQJ,\qquad P_LC_LQ_L\to PCQ,\qquad P_{L\star}C_LQ_L^\star\to P_\star CQ_\star,\\
 Q_L\widehat{\Phi} Q_R\to Q^{\tens}SQ,\qquad Q_L^\star \widehat{\Phi} Q_{R\star}\to Q_\star^{\tens}SQ_\star .
 \end{gathered}
\end{equation}
The meson $Q^{\tens}SQ$ is symmetric in its two flavor indices, as
required for the moment map of $\usp(4n+6)$. The parities of $\widehat{\Phi}$ and
$\Phi$ are fixed by the couplings: with a symmetric $\Phi$ the fold of
$\Phi Q_LQ_R$ would vanish by the antisymmetry of $J$. The mixed baryons
$U_j$ of section~\ref{sec:twonode} are, up to normalization, the
coefficients of $z^j$ in $\epsilon_L\epsilon_RC_LC_R(\widehat{\Phi}+z\Phi)^{2n+3}$,
which becomes $C^{\tens}\adj(S+zA)\,C$. This is even in $z$ by
transposition, and only even powers of $A$ appear in the Coulomb branch
generators of the twisted quivers (section~\ref{sec:toperators}).

The map~\eqref{eq:foldmap} resembles an orientifold projection, and we
expect the folding to have an interpretation in terms of orientifolds.
Studying it is beyond the scope of this paper.

\paragraph{Folding the extra supercurrent.}
The same rule also determines an operator involving derivatives and
gauge field strengths. Applied to the unitary spinor~\eqref{eq:Kun}
of section~\ref{sec:usupercurrent}, it gives precisely the twisted
spinor~\eqref{eq:Ktw}, up to normalization. The two derivative terms
add by antisymmetry of $J$. Identifying the two field strengths gives
$\mathcal W_\alpha S-S\mathcal W_\alpha^\tens$, whose two terms also
add when contracted with $\bar A$. Thus the prescription relates
the candidates for the extra supercurrent in the two theories.

\paragraph{The $\cN=2$ mass.} We still need to account for the difference
between the 5d matter contents on the two sides of the lower arrow
in figure~\ref{fig:foldsteps}. The 5d SCFTs of $\cT_{2n+2}[A_{4n+9}]$ and of
$\cT_{n+1}[C_{2n+3}\,A_1]$ are $\SU(2n+3)_0$ with $4n+8$ and $4n+6$
fundamentals, which differ by the mass of one pair of flavors, and each unitary node of the two
4d Lagrangians has $2n+4$ colors. In four dimensions, let
$M=Q_L\widehat{\Phi} Q_R$ be the meson of figure~\ref{fig:tildeR}, including all
$4n+9$ flavors, and $D=\det \widehat{\Phi}$, normalized so that the F-term of $\Phi$
gives $\tr M=-(2n+4)D$. The moment map of the enhanced $\su(4n+10)$ has
the diagonal blocks $M+\tfrac12D\,\mathbf 1$ on the manifest flavors and
$-\tfrac12D$ along the remaining direction. The $\cN=2$ mass
\begin{equation}
 \delta W=m\big(M^{1}{}_{1}+M^{2}{}_{2}-M^{3}{}_{3}+D\big),
 \label{eq:hmass}
\end{equation}
where $M^u{}_u$ are the diagonal components of $M$ along the three
flavors $\star$, corresponds to the traceless mass matrix
\begin{equation}
 h=m\,\mathrm{diag}\big(0,\ldots,0,\,1,\,1,\,-1,\,-1\big),
\end{equation}
with zeros along the flavors $Q$ and last entry along the direction that
is not manifest. The matrix $h$ lies in $\usp(4n+10)$ for a symplectic
form that pairs the two eigenspaces with opposite eigenvalues, and its
centralizer in $\Sp(4n+10)$ is $\Sp(4n+6)\times\U(2)$. Its semisimple part
is the flavor symmetry $\usp(4n+6)\oplus\su(2)$ of
$\cT_{n+1}[C_{2n+3}\,A_1]$: the three flavors $\star$ of the Lagrangian
and the direction that is not manifest form the two eigenspaces, which
the twist exchanges. On the fields of~\eqref{eq:foldmap} the
superpotential of figure~\ref{fig:tildeR} plus~\eqref{eq:hmass} becomes
\begin{equation}
 AQQJ+m\,S^{ab}\big(Q^1_{\star a}Q^1_{\star b}+Q^2_{\star a}Q^2_{\star b}-Q^3_{\star a}Q^3_{\star b}\big)
 +m\det S+PCQ+P_\star CQ_\star ,
 \label{eq:wbrestr}
\end{equation}
which is the superpotential~\eqref{eq:wb} after $Q^3_\star\to\mi
Q^3_\star$, the corresponding rescaling of $P_\star^3$, and rescalings of
the couplings. The charges $2I_3$ of table~\ref{tab:chTwo} at rank $2n+2$
coincide field by field with those of figure~\ref{tab:midcharge} at rank
$n+1$. The charges $r$ do not: inserted in the two-node quiver, the
$r$-charges of $\cT_{n+1}[C_{2n+3}\,A_1]$ give $\Tr r\,\SU(2n+4)^2=2$ on
each node.

\paragraph{What the folding establishes.}
Equation~\eqref{eq:wbrestr} gives a prescription for constructing
a new superpotential. It does not describe an RG flow or a consistent
truncation. For example, take $A$ arbitrary, $Q^1_\star=v$,
$Q^2_\star=\mi v$ and all other fields zero. The folded F-terms
vanish since $\sum_u Q^u_\star Q^{u\tens}_\star=0$, while the
$Q_L^{\star1}$ equation of the two-node theory contains $Av$,
generically nonzero. The obstruction comes from terms odd under the
folding involution, as we explain in appendix~\ref{app:foldodd}.

\subsection{Lagrangians for the six twisted families}\label{sec:twisted}

Figures~\ref{fig:Cpage}--\ref{fig:Apage} pair the two quivers
in each row of figure~\ref{fig:twisted5}. The middle row is a useful
starting point for reading them. The triplet $P_\star$ is the moment
map of the instanton symmetry. Giving it a nilpotent vev takes us
to the row above at one lower rank. A second deformation leads
to the bottom row at the same rank. Appendix~\ref{app:magnetic}
explains the boxed nodes and double edges of the magnetic quivers.

The symplectic form $J$ contracts the ordinary flavors $Q$.
We write $\omega_j=\wedge^j_0\fund$ for the traceless part of the
$j$-th exterior power of the symplectic fundamental. In contractions
with two color epsilon tensors we put one index of each two-index
tensor on each epsilon and split the two copies of $C$ or
$SQ_{\star+}$ between them. For instance, the coefficient of
$z^k$ in $\det(S+zA)$ for $\Cb$ is proportional to
$\epsilon_c\epsilon_c S^{2n+2-k}A^k$.

\begin{figure}[p]\centering
\scalebox{.92}{\begin{minipage}{\linewidth}
\renewcommand{\cardfived}{\fivedT{\SU(2n+1)_0+(4n+4)\mathrm F}}\theorycard{\textup{(a)}\enspace\Ca}{\TQ{2}{2n+4}{4n+6}}
{\wdisplay{eq:wc}{\wthigh}}
{\flines{\Sp(4n+6)\times\U(1)_t}}
{\flines{\Sp(4n+6)_{2n+5}}}
{\defline{\mu_1+\mu_2}{$\Cb$}
 \defline{\mu_1}{$\cN=2$ $\SO(2n{+}1)$--$[2n{+}2]$}
 \defnote{$\mu_i=Q_i^{\tens}SQ_{\bar\imath}$}}
{\mmrow{$Q^{\tens}SQ$.}\higgsrow{Baryon $\epsilon_c Q^{2n+3}Q_{\star+}$, in $\omega_{2n+3}$, at $\Delta=2n+1$.}\casimirrow{\epsilon_c\epsilon_c(SQ_{\star+})^2S^{2n+1-2j}A^{2j+2}}{\Delta=2j+4,\quad 1\leq j\leq n}}
{\mqtw{2,dots,2n{+}1,2n{+}2}{2n{+}3}{2}}
\end{minipage}}
\par\vspace{5pt}
\scalebox{.92}{\begin{minipage}{\linewidth}
\renewcommand{\cardfived}{\fivedT{\SU(2n)_0+(4n+2)\mathrm F}}\theorycard{\textup{(b)}\enspace\Ta}{\TQ{2}{2n+3}{4n+4}}
{\wrepeat{eq:wc}{\wthigh}}
{\flines{\Sp(4n+4)\times\U(1)_t}}
{\flines{\Sp(4n+4)_{2n+4}}\rankone{(E_6)_6}}
{\defline{\mu_1+\mu_2}{$\Tb$}
 \defline{\mu_1}{$\cN=2$ $\SO(2n)$--$[2n{+}1]$}
 \defnote{$\mu_i=Q_i^{\tens}SQ_{\bar\imath}$}}
{\mmrow{$Q^{\tens}SQ$.}\higgsrow{Baryon $\epsilon_c Q^{2n+2}Q_{\star+}$, in $\omega_{2n+2}$, at $\Delta=2n$.}\casimirrow{\epsilon_c\epsilon_c(SQ_{\star+})^2S^{2n-2j}A^{2j+2}}{\Delta=2j+4,\quad 1\leq j<n}\ringrow{}{The primitive baryon $\epsilon_c A^{n+1}(SQ_{\star+})$ has $\Delta=n+2$.}}
{\mqtw{2,dots,2n,2n{+}1}{2n{+}2}{2}}
\end{minipage}}
\par\vspace{5pt}
{\cardhead{(c)\enspace Charges of the scalars}\par}\vspace{3pt}
{\footnotesize\renewcommand{\arraystretch}{1.12}
\begin{tabular}{@{}llcc@{}}\toprule
Field & Representation & $(r,2I_3)$ in $\Ca$ & $(r,2I_3)$ in $\Ta$\\\midrule
$A$ & $\wedge^2 c$ & $\big(\tfrac{2n+5}{n+2},\,\tfrac{1}{n+2}\big)$ & $\big(\tfrac{4n+8}{2n+3},\,\tfrac{2}{2n+3}\big)$\\
$S$ & $\mathrm S^2 c$ & $\big(\tfrac{1}{n+2},\,\tfrac{1}{n+2}\big)$ & $\big(\tfrac{2}{2n+3},\,\tfrac{2}{2n+3}\big)$\\
$Q$ & $\bar c\,s$ & $\big(-\tfrac{1}{2n+4},\,\tfrac{2n+3}{2n+4}\big)$ & $\big(-\tfrac{1}{2n+3},\,\tfrac{2n+2}{2n+3}\big)$\\
$Q_{\star0}$ & $\bar c$ & $\big(\tfrac{2n+3}{2n+4},\,\tfrac{2n+3}{2n+4}\big)$ & $\big(\tfrac{2n+2}{2n+3},\,\tfrac{2n+2}{2n+3}\big)$\\
$Q_{\star+}$ & $\bar c$ & $\big(\tfrac{2n+3}{2n+4},\,-\tfrac{2n+5}{2n+4}\big)$ & $\big(\tfrac{2n+2}{2n+3},\,-\tfrac{2n+4}{2n+3}\big)$\\
$P$ & $s$ & $\big(1,\,2\big)$ & $\big(1,\,2\big)$\\
$\sigma$ & $\mathbf 1$ & $\big(0,\,4\big)$ & $\big(0,\,4\big)$\\
\bottomrule\end{tabular}}
\caption{\textup{(a)} Lagrangian for $\Ca$. At $n=1$ the SCFT is the rank-one
theory with $\usp(10)_7$ flavor symmetry. \textup{(b)} Lagrangian for $\Ta$,
whose origin from the torus compactification is discussed in
ref.~\cite{OTZ}. At $n=1$ the $\mathbf{36}$ moment maps of $\usp(8)$ and the
$\mathbf{42}$ baryons fill the adjoint of $E_6$. The two lower boxes descend from $\SO(3)_I$ in
figure~\ref{fig:Bpage}, with $\sigma=P_{\star-}$.
\textup{(c)} Charges of
the scalars in the two Lagrangians, with gauge groups $\SU(2n+4)$ and
$\SU(2n+3)$. Here $c$ and $s$ denote the defining representations of the
gauge group and of the symplectic flavor group, and the $\cN=1$ R-charge
is $R=\tfrac13r+\tfrac23(2I_3)$.}\label{fig:Cpage}\partlabel{a}{fig:C}\partlabel{b}{fig:Cprime}\partlabel{c}{tab:chpar}
\end{figure}

Two features of the middle row will be important for the
conformal gauging in section~\ref{sec:tconfgauging}. The instanton
symmetry acts on vectors of $\SO(3)_I$ and has level $k_I=8$
in the normalization $T(\mathbf2)=1/2$ of $\su(2)$.\footnote{In
$\Cb$ the baryon with $2n+1$ symplectic indices detects the center
of $\Sp(4n+2)$. The group acting faithfully on local operators is
$\Sp(4n+2)\times\SO(3)_I$. A dynamical gauging also requires a
choice of line operators \cite{AST}.}
The coupling $\det S$ removes an abelian symmetry before gauging
(appendix~\ref{app:foldrelevance}). After gauging, the $S$ equation
identifies the quadratic Casimir of the new node.

\begin{figure}[p]\centering
\scalebox{.92}{\begin{minipage}{\linewidth}
\renewcommand{\cardfived}{\fivedT{\SU(2n+1)_0+(4n+2)\mathrm F}}\theorycard{\textup{(a)}\enspace\Cb}{\TQ{1}{2n+2}{4n+2}}
{\wdisplay{eq:wb}{\wtmid}}
{\flines{\Sp(4n+2)\times \SO(3)_I\\{}\times\U(1)_t}}
{\flines{\Sp(4n+2)_{2n+3}\\{}\times \SO(3)_{I,8}}}
{\defline{-P^1+Q_1^{\tens}SQ_{\star0}}{$\Cc$}
 \defline{P_{\star0}}{$\cN=2$ $\SO(2n{+}1)$--$[2n{+}1]$}
 \defnote{$P^1$ flips $CQ_1$; section~\ref{sec:tghls}}}
{\mmrow{$Q^{\tens}SQ$ for $\usp(4n+2)$; $P_\star^u$ for $\so(3)_I$.}\higgsrow{Baryon $\epsilon_c Q^{2n+1}Q_\star^u$, in $(\omega_{2n+1},\mathbf3)$, at $\Delta=2n+1$.}\casimirrow{\epsilon_c\epsilon_c C^2S^{2n+1-2j}A^{2j}}{\Delta=2j+2,\quad 1\leq j\leq n}}
{\mqtw{2,dots,2n{-}1,2n}{2n{+}1}{1}}
\end{minipage}}
\par\vspace{5pt}
\scalebox{.92}{\begin{minipage}{\linewidth}
\renewcommand{\cardfived}{\fivedT{\SU(2n)_0+4n\,\mathrm F}}\theorycard{\textup{(b)}\enspace\Tb}{\TQ{1}{2n+1}{4n}}
{\wrepeat{eq:wb}{\wtmid}}
{\flines{\Sp(4n)\times \SO(3)_I\\{}\times\U(1)_t}}
{\flines{\Sp(4n)_{2n+2}\\{}\times \SO(3)_{I,8}}\rankone{\spin(8)_4}}
{\defline{-P^1+Q_1^{\tens}SQ_{\star0}}{$\Tc$}
 \defline{P_{\star0}}{$\cN=2$ $\SO(2n)$--$[2n]$}
 \defnote{$P^1$ flips $CQ_1$; section~\ref{sec:tghls}}}
{\mmrow{$Q^{\tens}SQ$ for $\usp(4n)$; $P_\star^u$ for $\so(3)_I$.}\higgsrow{Baryon $\epsilon_c Q^{2n}Q_\star^u$, in $(\omega_{2n},\mathbf3)$, at $\Delta=2n$.}\casimirrow{\epsilon_c\epsilon_c C^2S^{2n-2j}A^{2j}}{\Delta=2j+2,\quad 1\leq j<n}\ringrow{}{The primitive baryon $\epsilon_c A^n C$ has $\Delta=n+1$.}}
{\mqtw{2,dots,2n{-}2,2n{-}1}{2n}{1}}
\end{minipage}}
\par\vspace{5pt}
{\cardhead{(c)\enspace Charges of the scalars}\par}\vspace{3pt}
{\footnotesize\renewcommand{\arraystretch}{1.12}
\begin{tabular}{@{}llcc@{}}\toprule
Field & Representation & $(r,2I_3)$ in $\Cb$ & $(r,2I_3)$ in $\Tb$\\\midrule
$A$ & $\wedge^2 c$ & $\big(\tfrac{2n+3}{n+1},\,\tfrac{1}{n+1}\big)$ & $\big(\tfrac{4n+4}{2n+1},\,\tfrac{2}{2n+1}\big)$\\
$S$ & $\mathrm S^2 c$ & $\big(\tfrac{1}{n+1},\,\tfrac{1}{n+1}\big)$ & $\big(\tfrac{2}{2n+1},\,\tfrac{2}{2n+1}\big)$\\
$Q$ & $\bar c\,s$ & $\big(-\tfrac{1}{2n+2},\,\tfrac{2n+1}{2n+2}\big)$ & $\big(-\tfrac{1}{2n+1},\,\tfrac{2n}{2n+1}\big)$\\
$Q_\star$ & $\bar c\,\mathbf 3$ & $\big(\tfrac{2n+1}{2n+2},\,\tfrac{2n+1}{2n+2}\big)$ & $\big(\tfrac{2n}{2n+1},\,\tfrac{2n}{2n+1}\big)$\\
$C$ & $c$ & $\big(\tfrac{2n+3}{2n+2},\,-\tfrac{2n+1}{2n+2}\big)$ & $\big(\tfrac{2n+2}{2n+1},\,-\tfrac{2n}{2n+1}\big)$\\
$P$ & $s$ & $\big(1,\,2\big)$ & $\big(1,\,2\big)$\\
$P_\star$ & $\mathbf 3$ & $\big(0,\,2\big)$ & $\big(0,\,2\big)$\\
\bottomrule\end{tabular}}
\caption{\textup{(a)} Lagrangian for $\Cb$. At $n=1$ the SCFT is the rank-one
theory with $\usp(6)_5\oplus\su(2)_8$ flavor symmetry. The singlets $P$ and
$P_\star$ are drawn as links between flavor boxes. \textup{(b)} Lagrangian
for $\Tb$. At $n=1$ the SCFT is conformal $\SU(2)$ SQCD with four flavors.
\textup{(c)} Charges of the scalars in the two Lagrangians, with gauge
groups $\SU(2n+2)$ and $\SU(2n+1)$; $\mathbf 3$ is the vector of
$\SO(3)_I$, and $R=\tfrac13r+\tfrac23(2I_3)$.}\label{fig:Bpage}\partlabel{a}{fig:B}\partlabel{b}{fig:Bprime}\partlabel{c}{tab:midcharge}
\end{figure}

In GHLS2 the equation of motion of $\phi$ removes $\det S$,
the constant coefficient of the Coulomb branch polynomial.
For $\SU(2n+1)$ the SCFT is $\Cc=R_{2,2n}$
\cite[eq.~(3.11)]{GHLS}. The charges in figure~\ref{tab:chend}
depend on the number of colors only through its inverse, suggesting
a continuation to even numbers of colors. The anomalies have the
$\cN=2$ form for both parities (section~\ref{sec:tdata}).
We propose that the $\SU(2n)$ quiver flows to $\Tc$, which
differs from $\Cc$ already at $n=1$. The antisymmetric tensor of $\SU(2)$
is a gauge singlet and supplies the Coulomb branch generator of dimension
$3/2$ of $H_2$. At $n=2$ the corresponding generator is the Pfaffian of
$A$, of dimension $5/2$, and the rank-two SCFT has the anomalies of entry
29 of the catalogue of \cite{MZ}. For general $n$ we compare with the
class $\mathcal S$ trinion of table~\ref{tab:classS}. Partially closing
one maximal twisted puncture removes $n$ quaternionic dimensions from the
Higgs branch of $\Cc$, so the partially closed trinion has Higgs branch
dimension $2n^2+1$. The proposed interacting SCFT has dimension
$n_h-n_v=2n^2-n+1$, consistent with $n$ additional free hypermultiplets in
the trinion. At $n=2$ these free hypermultiplets appear explicitly in
\cite[table~2]{DEtw}.

\begin{figure}[p]\centering
\scalebox{.92}{\begin{minipage}{\linewidth}
\renewcommand{\cardfived}{\fivedT{\SU(2n+1)_0+4n\,\mathrm F}}\theorycard{\textup{(a)}\enspace\Cc}{\TQ{0}{2n+1}{4n}}
{\wdisplay{eq:wa}{\wtlow}}
{\flines{\Sp(4n)\times \SO(2)_I\\{}\times\U(1)_t}}
{\flines{\Sp(4n)_{2n+2}\\{}\times \SO(2)_{I,4}}}
{\defline{\phi}{$\cN=2$ $\SO(2n{+}1)$--$[2n]$}}
{\mmrow{$Q^{\tens}SQ$ for $\usp(4n)$; $\phi$ for $\so(2)_I$.}\higgsrow{Baryon $\epsilon_c Q^{2n}Q_\star^u$, in $(\omega_{2n},\mathbf2)$, at $\Delta=2n+1$.}\casimirrow{\epsilon_c\epsilon_c S^{2n+1-2j}A^{2j}}{\Delta=2j+1,\quad 1\leq j\leq n}}
{\mqtw{2,dots,2n{-}2,2n{-}1}{2n}{0}}
\end{minipage}}
\par\vspace{5pt}
\scalebox{.92}{\begin{minipage}{\linewidth}
\renewcommand{\cardfived}{\fivedT{\SU(2n)_0+(4n-2)\mathrm F}}\theorycard{\textup{(b)}\enspace\Tc}{\TQ{0}{2n}{4n-2}}
{\wrepeat{eq:wa}{\wtlow}}
{\flines{\Sp(4n-2)\times \SO(2)_I\\{}\times\U(1)_t}}
{\flines{\Sp(4n-2)_{2n+1}\\{}\times \SO(2)_{I,4}}\rankone{\SU(3)_3}}
{\defline{\phi}{$\cN=2$ $\SO(2n)$--$[2n{-}1]$}}
{\mmrow{$Q^{\tens}SQ$ for $\usp(4n-2)$; $\phi$ for $\so(2)_I$.}\higgsrow{Baryon $\epsilon_c Q^{2n-1}Q_\star^u$, in $(\omega_{2n-1},\mathbf2)$, at $\Delta=2n$.}\casimirrow{\epsilon_c\epsilon_c S^{2n-2j}A^{2j}}{\Delta=2j+1,\quad 1\leq j<n}\ringrow{}{The independent Pfaffian $\Pf A$ has $\Delta=n+\tfrac12$.}}
{\mqtw{2,dots,2n{-}3,2n{-}2}{2n{-}1}{0}}
\end{minipage}}
\par\vspace{5pt}
{\cardhead{(c)\enspace Charges of the scalars}\par}\vspace{3pt}
{\footnotesize\renewcommand{\arraystretch}{1.12}
\begin{tabular}{@{}llcc@{}}\toprule
Field & Representation & $(r,2I_3)$ in $\Cc$ & $(r,2I_3)$ in $\Tc$\\\midrule
$A$ & $\wedge^2 c$ & $\big(\tfrac{4n+4}{2n+1},\,0\big)$ & $\big(\tfrac{2n+1}{n},\,0\big)$\\
$S$ & $\mathrm S^2 c$ & $\big(\tfrac{2}{2n+1},\,0\big)$ & $\big(\tfrac{1}{n},\,0\big)$\\
$Q$ & $\bar c\,s$ & $\big(-\tfrac{1}{2n+1},\,1\big)$ & $\big(-\tfrac{1}{2n},\,1\big)$\\
$Q_\star$ & $\bar c\,\mathbf 2$ & $\big(\tfrac{2n}{2n+1},\,1\big)$ & $\big(\tfrac{2n-1}{2n},\,1\big)$\\
$\phi$ & $\mathbf 1$ & $\big(0,\,2\big)$ & $\big(0,\,2\big)$\\
\bottomrule\end{tabular}}
\caption{\textup{(a)} GHLS2, the single-node GHLS quiver for $\Cc=R_{2,2n}$
\cite[eq.~(3.11)]{GHLS}, see also \cite{TWZ}. At $n=1$ the SCFT is the
Argyres--Wittig theory \cite{AW}. \textup{(b)} Our proposed extension
to $\SU(2n)$ for $\Tc$. At $n=1$ the SCFT is $H_2$.
\textup{(c)} Scalar charges in the two quivers, with gauge groups
$\SU(2n+1)$ and $\SU(2n)$; $\mathbf 2$ is the vector of $\SO(2)_I$, whose
components have charges $\pm1$, which fixes the normalization of the
abelian level, and $R=\tfrac13r+\tfrac23(2I_3)$.}\label{fig:Apage}\partlabel{a}{fig:A}\partlabel{b}{fig:Aprime}\partlabel{c}{tab:chend}
\end{figure}

\clearpage
\subsubsection{Higgs branch flows that remove the instanton symmetry}\label{sec:tslices}

A vev for the highest-weight component of the moment map $P_\star$ of
$\SO(3)_I$ gives a flow that removes the instanton symmetry and lowers
the four-dimensional rank by one, while keeping the gauge group of the
Lagrangian fixed:
\begin{equation}
 \cT_{n+1}[C_{2n+3}\,A_1]\longrightarrow\Ca,\qquad \cT_{n+1}[C_{2n+2}\,A_1]\longrightarrow\Ta.
 \label{eq:tslices}
\end{equation}
The Lagrangians on the left are those of figures~\ref{fig:B}
and~\ref{fig:Bprime} at rank $n+1$. Work in the basis
$Q_{\star\pm},Q_{\star0}$ of the triplet and set $P_{\star+}=1$. The
complexified $\SO(3)_I$ symmetry of the superpotential contains a
unipotent transformation that fixes $P_{\star+}$ and shifts $P_{\star0}$
by a multiple of $P_{\star+}$. With a field-dependent parameter it sets
$P_{\star0}=0$, so $P_{\star0}$ decouples. We write $P_{\star-}=\sigma$
for the remaining singlet. In section~\ref{sec:moment-slice} we relate
$\sigma$ to the quadratic invariant of the symplectic moment map.
The unbroken R-symmetry Cartan is
$I'_3=I_3-t_3^I$, where $t_3^I$ has weights $\pm\tfrac12$ on doublets. The
directions along the nilpotent orbit of $\su(2)_I$ give one free
hypermultiplet, and the rest is the interacting SCFT. Writing
$w=Q_{\star+}$, the terms of the superpotential that involve the massive
fields are
\[
 2Q_{\star-}^{\tens}S w+C^{\tens}(Q_{\star-}+PQ+\sigma w) ,
\]
and the equations of motion of $C$ and $Q_{\star-}$ give
\begin{equation}
   Q_{\star-}=-(PQ+\sigma w),\qquad C=-2Sw .\label{eq:elim}
\end{equation}
Substituting back, the superpotential contains $-2(PQ+\sigma w)^{\tens}Sw$
in the normalization of the original quiver. Rescaling the two surviving
singlets gives eq.~\eqref{eq:wc}, including the coupling of $P$. In particular the $\sigma$
equation sets $Q_{\star+}^\tens S Q_{\star+}=0$. In both
twisted sequences the effective numbers of the interacting SCFTs change by
$(\delta n_v,\delta n_h)=(7,8)$. For example, in
$\cT_2[C_{5}\,A_1]\to\cT_1[C_{5}]$ the gauge group is $\SU(6)$ on both
sides, the effective numbers change from $(18,35)$ to $(11,27)$, and the
Coulomb branch dimensions from $(4,6)$ to $(6)$. In class $\mathcal S$,
for the even twisted sequence, the flow is the partial closure
$[2n+1,1^3]\to[2n+1,3]$ of the untwisted puncture in type $D_{n+2}$, with
the two maximal twisted punctures unchanged \cite{OTZ,MQ}.

\subsubsection{The flows to GHLS2 and its extension}\label{sec:tghls}

We now follow the second deformation of the middle quivers. We
would like to remove one color while keeping the Coulomb rank fixed.
The flipper of $CQ_1$ gives a simple way to do this. A linear
source for the flipper forces a meson vev, and a second coupling
removes the extra matter left by the Higgs mechanism.
\par\smallskip\noindent\GHLSflow\par\smallskip

In figure~\ref{fig:B} we choose a symplectic pair
$Q_1,Q_{\bar1}$ among the ordinary flavors, and use a Cartesian basis
$Q_{\star0},Q_{\star1},Q_{\star2}$ for the instanton triplet. With
$P^1$ the flipper of $CQ_1$, the deformation is
\begin{equation}
 \delta W=-\nu P^1+\lambda\,Q_1^{\tens}SQ_{\star0},\qquad \nu\lambda\neq0 .
 \label{eq:dWghls}
\end{equation}
Both operators have $(r,2I_3)=(1,2)$ and the deformation preserves
$2I_3$, as an $\cN=2$ mass does \cite{CDIdef}.

The F-term of $P^1$ sets $CQ_1=\nu$. We can take
\begin{equation}
 C=c\,e_{2n+2},\qquad Q_1=d\,e_{2n+2}^{\tens},\qquad cd=\nu,\qquad |c|=|d| ,
\end{equation}
which is also D-flat. The gauge group is broken to $\SU(2n+1)$, and the
other flippers $P^i$ and $P_{\star u}$ give mass to the last component of
all the remaining antifundamentals. In blocks,
\begin{equation}
 S=\begin{pmatrix}s&b\\ b^{\tens}&\varphi\end{pmatrix},\qquad
 A=\begin{pmatrix}a&u\\ -u^{\tens}&0\end{pmatrix}.
\end{equation}
The cubic term $AQQJ$ gives mass to $u$ and $Q_{\bar1}$, and the new term
$\lambda Q_1^{\tens}SQ_{\star0}$ gives mass to $b$ and $Q_{\star0}$. The
determinant of the original Lagrangian is
$\det S=\varphi\det s-b^{\tens}\adj(s)\,b$. Integrating out the two
massive pairs at $s=0$, the local effective superpotential becomes
\begin{equation}
 W_{\rm eff}=aQQJ'+Q_{\star1}^{\tens}sQ_{\star1}+Q_{\star2}^{\tens}sQ_{\star2}+\varphi\det s ,
\end{equation}
where $Q$ collects the $4n$ remaining antifundamentals and $J'$ is their
symplectic form. This is precisely GHLS2, eq.~\eqref{eq:wa}, with gauge
group $\SU(2n+1)$, including the doublet $(Q_{\star1},Q_{\star2})$ of
$\SO(2)_I$ and the flip of $\det s$ by $\varphi$, which plays the role of
$\phi$: it is the original Lagrangian of $\Cc=R_{2,2n}$ \cite{GHLS}. For
$\Tb$ the same steps reduce $\SU(2n+1)$ to $\SU(2n)$ and give our
proposed Lagrangian for $\Tc$.

The abelian moment map gives a check. Let $P_{\star0}$ be the flipper of
$CQ_{\star0}$. On the light fields the F-term of the last component of
$Q_{\star0}$ gives
\begin{equation}
 c\,P_{\star0}+\lambda d\,\varphi=0 ,
\end{equation}
so $\varphi$ inherits exactly the component of the moment map of
$\SO(3)_I$ that generates the surviving $\SO(2)_I$, as the flipper $\phi$
of GHLS2 requires. The flow removes one color and keeps the
four-dimensional rank $n$, consistently with the $a$-theorem \cite{aThm}:
$a_{\Cb}-a_{\Cc}=(7n+1)/12>0$. At fixed gauge group the Coulomb rank
changes instead: $\Cb$ and $\cT_{n+1}[C_{2n+1}\,U_1]$ both have gauge
group $\SU(2n+2)$.

\paragraph{Which deformation of the isolated SCFT?}
The quiver calculation fixes the endpoint. To interpret the two
sources in the SCFT it is useful to change variables. At first order in $\lambda$ the mixed
meson is redundant. With the superpotential~\eqref{eq:wb},
\begin{equation}
 Q_1^{\tens}SQ_{\star0}=\tfrac12\,Q_1^{\tens}\frac{\partial W}{\partial Q_{\star0}}
 -\tfrac12\,P_{\star0}\,\frac{\partial W}{\partial P^1},
\end{equation}
a combination of equations of motion, where $P_{\star0}$ flips
$CQ_{\star0}$. To all orders, the redefinition
\begin{equation}
 Q'_{\star0}=Q_{\star0}+\tfrac{\lambda}{2}\,Q_1,\qquad
 P'^1=P^1-\tfrac{\lambda}{2}\,P_{\star0}
\end{equation}
turns $W+\delta W$ into the superpotential~\eqref{eq:wb} in the new
variables plus
\begin{equation}
 -\nu P'^1-\frac{\nu\lambda}{2}\,P_{\star0}-\frac{\lambda^2}{4}\,Q_1^{\tens}SQ_1 .
 \label{eq:dWredef}
\end{equation}
The last two terms are components of the moment maps, in the Cartan of
$\so(3)_I$ and along a long root of the symplectic flavor algebra, while
$P^1$, with $r=1$, is not a moment map of the SCFT. The unresolved step is to determine
the infrared image of $P'^1$. Without it we cannot identify the
combination of moment maps, if any, sourced by $\nu$ and $\lambda$.
Gauging $\SO(3)_I$ gives a partial check for $\lambda=0$
(appendix~\ref{app:nugauged}).

\subsubsection{Coulomb branch polynomials and Higgs branch baryons}\label{sec:toperators}

We can read off the spectra of all six quivers from the same
two polynomials. Transposition changes the sign of $A$ and leaves
$S$ fixed, so only even powers of the auxiliary variable $z$ occur.
In the notation of figures~\ref{fig:Cpage}--\ref{fig:Apage} we use
\begin{equation}
 \det(S+zA),\qquad \mathcal U(z)=C^{\tens}\adj(S+zA)C.
 \label{eq:cofactor}
\end{equation}
The Coulomb operators are the nonconstant coefficients of the
determinant in GHLS2 and of $\mathcal U$ in the middle row. The
F-terms set $\mathcal U(0)=0$ before gauging (section~\ref{sec:tconfgauging}).
For the top row the Higgs flow at rank $n+1$ sets $C=-2SQ_{\star+}$
in $\mathcal U$. The inherited dimension-four coefficient is absent
from the predicted spectrum of independent generators. Classically
it can equal $4(Q_{\star0}^{\tens}AQ_{\star+})^2\ne0$
(appendix~\ref{app:tchiral}), so its absence requires quantum input.

In the even twisted sequence the highest coefficient is a square.
The primitive generators are $\Pf A$, $\epsilon_c A^n C$ and
$\epsilon_c A^{n+1}(SQ_{\star+})$, of dimensions $n+\tfrac12$,
$n+1$ and $n+2$, respectively (appendix~\ref{app:twpoly}).
In particular $\cT_2[C_6]$ retains a primitive operator of dimension
four. It differs from the inherited coefficient just discussed.

On the Higgs branch, the $A$ equation sets $QJQ^{\tens}=0$, so the
baryons in the figures transform in primitive exterior powers.
At rank one this accounts for the enhancement to $\so(8)$ in $\Tb$
and to $\su(3)$ in $\Tc$. In $\Ta$ the $\mathbf{42}$ baryons combine
with the $\mathbf{36}$ mesons into the adjoint of $E_6$. The baryons
have dimension $2n$ and leave the current multiplet for $n>1$.
\FloatBarrier

\FloatBarrier
\section{Conformal gaugings}\label{sec:gauging}

The same $A_1$ that we close by Higgsing in sections~\ref{sec:uparent}
and~\ref{sec:tslices} can also be gauged. This gives three families of
conformal SQCD. A fourth arises from $\Eu$ with one extra doublet.
We derive two of these dualities directly from our $\cN=1$ quivers.

\subsection{Gauging and Higgsing in the eleven families}\label{sec:gaugeIR}

The adjoint chiral $\Phi$ of the $\cN=2$ gauge multiplet couples to
the moment maps of the SCFT and any extra hypermultiplets through
$\delta W=\Phi\cdot(\mu+\mu_{\rm hyp})$. For a simple gauge algebra
$\mathfrak g$ the one-loop exact beta function has coefficient
\begin{equation}
 b_0=2h^\vee_{\mathfrak g}-\tfrac12(k_{\mathfrak g}+k_{\rm hyp}),
 \qquad k_{\mathfrak g}=\sum_i I_{\mathfrak g\hookrightarrow\mathfrak f_i}
 \,k_{\mathfrak f_i}.
 \label{eq:gaugebeta}
\end{equation}
Here $I$ is the embedding index~\cite{AS}. A full fundamental of $\SU$
or $\Sp$ contributes two units to $k_{\rm hyp}$. For $A_1$ at level $k$,
conformality requires $N_{\mathbf 2}=4-k/2$ full doublets.

\begin{table}[!htbp]\centering\tabstyle
\setlength{\tabcolsep}{3pt}
\begin{tabular*}{\linewidth}{@{\extracolsep{\fill}}lccclc@{}}
\toprule
SCFT $\cT_n$ & $k$ & $N_{\mathbf 2}$ & SQCD dual & $A_1$ closure & $N_{1/2}$ \\
\midrule
$\Eu$ & $6$ & $1$ & $\SU(n+2)+(2n+4)\,\mathrm F$ & $\cT_{n-1}[A_{2n+3}]$ & $2n$\\
$\Eb$ & $8$ & $0$ & $\Sp(2n+2)+(2n+4)\,\mathrm F$ & $\cT_{n-1}[D_{2n+4}]$ & $0$\\
$\Cb$ & $8$ & $0$ & $\SO(2n+3)+(2n+1)\,\mathrm V$ & $\cT_{n-1}[C_{2n+1}]$ & $2n+1$\\
$\Tb$ & $8$ & $0$ & $\SO(2n+2)+2n\,\mathrm V$ & $\cT_{n-1}[C_{2n}]$ & $2n+2$\\
\bottomrule
\end{tabular*}
\caption{Gauging $A_1$ with $N_{\mathbf2}$ full doublets gives SQCD
with fundamentals $\mathrm F$ or vectors $\mathrm V$. Column five gives
the SCFT after closure in the ungauged theory ($n\geq2$). The last column counts
extra half-hypermultiplets for gauging $\Sp(2n)$ on either side of the flow.}
\label{tab:gaugeclose}
\end{table}

\paragraph{Four SQCD dualities.}
The first two rows of table~\ref{tab:gaugeclose} generalize the
Argyres--Seiberg dualities of the $E_6$ and $E_7$ MN theories
\cite{AS,Gaiotto,tink,GiacSQCD}. The last two give odd and even
orthogonal SQCD~\cite{GiacSQCD,Zafrir}. For example, gauging the
instanton symmetry of $\cT_1[C_3\,A_1]$ gives $\SO(5)$ with three
vectors. The last row at $n=1$ already has one marginal coupling.
Gauging adds a second one, as expected for $\so(4)=\su(2)\oplus\su(2)$.

For SQCD with gauge group $G$ and $N_f$ hypermultiplets in its defining
representation $R$, we recover the SCFT data by subtracting the $A_1$ vector
and the extra doublets.
\begin{equation}
 \{\Delta\}_{\cT_n}=\mathrm{Cas}(G)\setminus\{2\},\qquad
 n_v=\dim G-3,\qquad n_h=N_f\dim R-2N_{\mathbf2}.
 \label{eq:ungauge}
\end{equation}
Here $\mathrm{Cas}(G)$ is the multiset of Casimir degrees. Removing one
$2$ gives table~\ref{tab:summary}, while $n_v,n_h$ reproduce tables~\ref{tab:uAnoms} and~\ref{tab:tAnoms}.

\paragraph{Closing the same $A_1$.}
A nilpotent vev for $\mu$ gives the flows of
sections~\ref{sec:uparent} and~\ref{sec:tslices} or, for
$R_{0,n+2}=\Eu$, the puncture closure $[n,1^2]\to[n,2]$~\cite{oldE7}.
After decoupling one Goldstone hypermultiplet we find the SCFT in
column five. The main flavor algebra and level are unchanged, while
the dimension-$k/2$ Coulomb generator disappears (section~\ref{sec:schurvoa}).
For $\cT_2[D_8\,A_1]$ gauging adds a quadratic Casimir to $(4,6)$,
giving $\Sp(6)$ with eight flavors. Higgsing removes the quartic
generator, leaving the $E_8$ MN theory.

\paragraph{Symplectic gaugings.}
On either side of the flow we gauge an index-one $\Sp(2n)$ block
of the main flavor group. For the orthogonal series we use
$\Sp(2n)\subset\SU(2n)\subset\SO(4n)\subset\SO(4n+8)$.
By~\eqref{eq:gaugebeta} we need $N_{1/2}=4(n+1)-k_{\usp(2n)}$
extra fundamental half-hypermultiplets.

Witten's mod-two anomaly gives an independent constraint~\cite{TWZ,Witten82}.
Under a gauge transformation in the nontrivial class of
$\pi_4(\Sp(2n))=\mathbb Z_2$, the fermion measure in our quivers
acquires a sign $(-1)^{N_{\rm W}}$. Here $N_{\rm W}$ counts fundamental
Weyl fermions, including color multiplicities. A fundamental chiral
or half-hypermultiplet counts once and a full hypermultiplet twice.
An odd $N_{\rm W}$ therefore obstructs gauging even if $b_0=0$.

In row three of table~\ref{tab:gaugeclose} $Q$ and $P$ supply $2n+3$
fundamentals on either side of the flow. The extra $2n+1$ bring the
total to $4n+4$, so the anomaly cancels. Gauging $A_1$ as well gives
a check in both orthogonal SQCD frames. The $\SO(H+2)\times\Sp(2n)$
bifundamental half-hypermultiplet supplies $H+2$ of the required $4n+4$
fundamentals, leaving $2n+1$ for $H=2n+1$ and $2n+2$ for $H=2n$.

\paragraph{Residual $\U(1)$.}
For $N=2n+1$ two gaugings admit Lagrangian S-duals~\cite{tink,TWZ,CDTRtwo},
\begin{equation}
\begin{aligned}
 \Sp(2n)+ R_{2,2n+1}+\mathrm F
 &\quad\longleftrightarrow\quad \SU(N)+2\,\wedge^2\fund+4\,\mathrm F,\\
 \Sp(2n)+ R_{2,2n}
 &\quad\longleftrightarrow\quad \SU(N)+\wedge^2\fund+\Sym^2\fund .
\end{aligned}
\label{eq:rgauges}
\end{equation}
For $\Ec=R_{2,2n+1}$ the embedding $\Sp(2n)\subset\SU(2n)\subset
\SO(4n+6)$ gives level $4n+2$. For $\Cc=R_{2,2n}$ each $\Sp(2n)$
block in $\Sp(4n)$ sees $2n+1$ copies of $Q$. On the diagonal the levels
add to $4n+4$ and the two anomalies cancel~\cite{TWZ}. In both cases the
even Casimir degrees and odd SCFT dimensions give $2,3,\ldots,N$.

For $\Tc$ a block has level $2n+1$ and $2n$ fundamentals from $Q$.
The required $2n+3$ half-hypermultiplets would make the total odd.
Two copies gauged diagonally with one full fundamental give even parity
and level $2(2n+1)+2=4(n+1)$. Both dimension-$(n+\tfrac12)$ Coulomb
generators survive, ruling out a dual made
solely of weakly coupled $\cN=2$ vectors and hypermultiplets.

\subsection{Gauging \texorpdfstring{$\SO(3)_I$}{SO(3) I} in the folded quivers}\label{sec:tconfgauging}

Which $A_1$ gaugings in table~\ref{tab:gaugeclose} are manifest in
the quivers? In figure~\ref{fig:Rzero} the $\SU(2)_6$ moment map
contains two flippers and the baryon $\epsilon_L\epsilon_R \widehat{\Phi}^{n+2}$.
In figure~\ref{fig:E7} all three components $\Mpm$ are elementary,
but only the Cartan is manifest. In both quivers of figure~\ref{fig:Bpage},
$\SO(3)_I$ acts linearly on $Q_\star$ and $P_\star$. We compare local
operators and leave the choice of line operators open~\cite{AST}.

Sequences of dualities and deconfinements of the kind we use below are a
well-developed tool in four-dimensional $\cN=1$ gauge
theories~\cite{Berkooz,Pouliot,LST,BBconf,BHPS,BBseq,BB24,BBS,AMM,BCPS,BCP,AGMZ}.

\paragraph{Coupling to the moment map.}
Set $H=2n+1$ for $\Cb$ and $H=2n$ for $\Tb$. Both quivers have
color group $\SU(H+1)$ and flavor group $\Sp(2H)\times\SO(3)_I$
up to center quotients. The $H+1$ triplets $Q_\star$ have fermion
charge $r=-1/(H+1)$ and the triplet $P_\star$ has fermion charge
$r=-1$. With $T(\mathbf3)=2$ this gives
$k_I=-2T(\mathbf3)(-1-1)=8$. The adjoint chiral $\Phi_I$ couples
to the moment map $P_\star$, so that
\begin{equation}
 W\supset P_\star\cdot(CQ_\star+\Phi_I)
 \qquad\Longrightarrow\qquad
 P_\star=0,\qquad \Phi_I=-CQ_\star .
 \label{eq:gaugepair}
\end{equation}
The new node has $H+1$ vectors $Q_\star$ after we integrate out
this pair. Conformality refers to gauging the interacting fixed point.
At free-field values the $\cN=1$ coefficient of the new node after
this step would be $6-2(H+1)$.

\paragraph{Orthogonal duality.}
The tensor $S$ flips the meson $Q_\star Q_\star$. Dualizing
$\so(3)$ gives $\so(H+2)$ with a bifundamental $y$ and identifies
$S$ with $yy^{\tens}$. Both the original $\det S$ and the magnetic
superpotential~\cite[eq.~(5.2)]{IS} contribute to $\det(yy^{\tens})$.
We work at a generic coupling where their sum is nonzero.

\begin{figure}[!htbp]
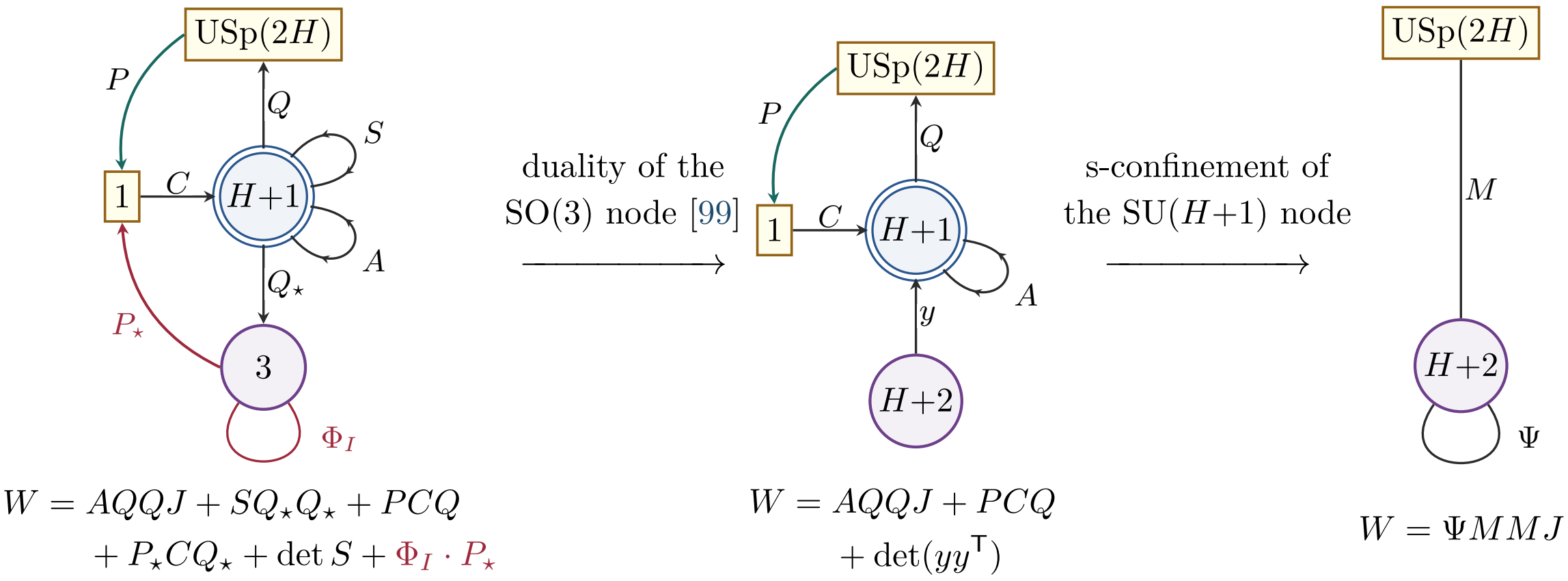
\centering
\adjustbox{max width=\linewidth}{\ConfGaugeFigure}
\caption{Gauging $\SO(3)_I$ in figure~\ref{fig:Bpage}.
Purple circles denote orthogonal gauge groups. The coupling in
red pairs $\Phi_I$ with $P_\star$. Orthogonal duality gives the
middle quiver. After s-confinement, $\Psi$ completes the $\cN=2$
vector multiplet and $M=yQ$ supplies the hypermultiplets.}\label{fig:conf}
\end{figure}

\paragraph{Confinement.}
The $\SU(H+1)$ node now has $H+3$ fundamentals $\Phi=(y,C)$,
an antisymmetric tensor $A$ and $2H$ antifundamentals $Q$.
With $AQQJ$ it s-confines~\cite{CEHT}, as we show in
section~\ref{sec:tsconf}. Its mesons are $M_i=yQ_i$ and $N_i=CQ_i$.
The baryons $\epsilon_c\Phi^{H+1}$ give an orthogonal adjoint
$\Psi=\epsilon_c y^H C$ and a vector $v=\epsilon_c y^{H+1}$.
With $a,b$ vector indices of $\SO(H+2)$ the confining interaction is
\begin{equation}
 W_{\rm conf}=\Psi^{ab}M_{ai}M_{bj}J^{ij}+2\,v^aM_{ai}N_jJ^{ij},
 \label{eq:wconf}
\end{equation}
up to normalizations. The inherited term $P^iN_i$ makes $P,N$
massive and sets $N=0$. Since $\det(yy^{\tens})=v\cdot v$, the
determinant interaction gives the vector baryon a mass. We are left
with precisely the $\cN=2$ matter content and superpotential,
\begin{equation}
 \SO(H+2)+H\,\mathrm V,\qquad W=\Psi^{ab}M_{ai}M_{bj}J^{ij}.
 \label{eq:soresult}
\end{equation}
\paragraph{The quadratic Casimir.}
Before gauging, $P_\star$ imposes $CQ_\star=0$, so $\mathcal U(0)=0$
in~\eqref{eq:cofactor}. Restoring the coefficient $\lambda_S$ of $\det S$
in the UV, the classical $S$ equation after gauging gives, by~\eqref{eq:gaugepair},
\begin{equation}
 \lambda_S\mathcal U(0)=\lambda_S C^\tens\adj(S)C
 =-(CQ_\star)\cdot(CQ_\star)=-\Phi_I\cdot\Phi_I .
 \label{eq:gaugedcofactor}
\end{equation}
With $v,\Psi$ normalized as signed maximal minors of $(y,C)$, Cauchy--Binet gives
\begin{equation}
 \det(yy^\tens+tCC^\tens)=v\cdot v+\tfrac{t}{2}\Psi_{ab}\Psi^{ab}.
 \label{eq:baryonminors}
\end{equation}
The constant term gives the mass of $v$. The coefficient of $t$ is
$C^\tens\adj(yy^\tens)C$, so $\mathcal U(0)$ maps to the quadratic
invariant of $\Psi$.

Removing one quadratic Casimir gives $4,6,\ldots,2n+2$ for $\Cb$.
For $\Tb$ we obtain $4,6,\ldots,2n$ and the Pfaffian of degree $n+1$,
corresponding to $\epsilon_c A^n C$ in section~\ref{sec:toperators}.
At $n=3$ both quartic invariants of $\so(8)$ survive ungauging.

\subsubsection{S-confinement of the special unitary node}\label{sec:tsconf}

To derive the confined superpotential~\eqref{eq:wconf} we need a duality
that keeps track of the baryons of $\SU(H+1)$. Deconfining the
antisymmetric tensor replaces it by fundamentals, so we can follow
these baryons through ordinary Seiberg duality. For $H\geq3$
the sequence in figure~\ref{fig:sconf} starts by writing $A=XX$
\cite{Berkooz,BBconf,CEHT} with
$\Sp(H+K-3)$, taking $K=2$ for odd $H$ and $K=1$ for even $H$.
The fields $U,V,T$ remove unwanted mesons, with $T$ absent at $K=1$.
Seiberg duality on $\SU(H+1)$ with $2H+K$ flavors gives $\SU(H+K-1)$
and makes $XQ,XU$ massive. The quantum constraint of the auxiliary
node forces $\Pf(xx)\ne0$, breaking $\SU(H+K-1)$ to $\Sp(H+K-1)$
and giving $q$ a mass. With $H+K+3$ fundamentals this last node
s-confines. The mesons $\Phi Q$ give $M,N$ and $\varphi\varphi$
gives $\Psi,v$. The pairs $(\mathcal M',\varphi u)$ and $(T,uu)$
are massive. The 't~Hooft anomalies agree for every mixing of the
R-symmetry with the abelian flavor symmetry.

\begin{figure}[!htbp]
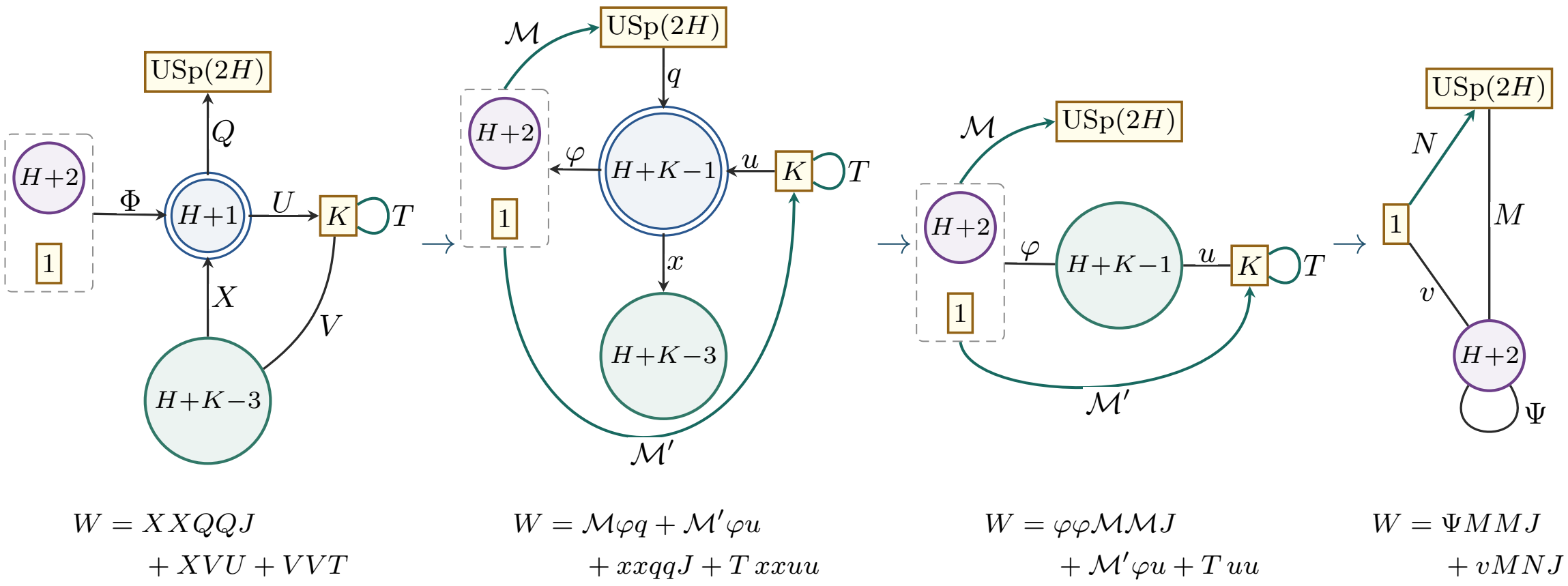
\centering
\adjustbox{max width=\linewidth}{\SconfSequence}
\caption{S-confinement of the $\SU(H+1)$ node in figure~\ref{fig:conf}.
The dashed frame groups $y$ and $C$ into $\Phi$. We deconfine $A$,
dualize $\SU(H+1)$ and confine the auxiliary node. The unbroken
$\Sp(H+K-1)$ then s-confines. We omit $PCQ$ and $\det(yy^{\tens})=v^2$.}\label{fig:sconf}
\end{figure}

\paragraph{The case $H=2$.}
The auxiliary group would be $\Sp(0)$. Here $A$ is an antifundamental
of $\SU(3)$, so we can dualize $\SU(3)$ with five flavors directly.
The antibaryon $AQQJ$ becomes $J^{ij}\tilde q_i\tilde q_j$, a rank-four
mass for the dual quarks of $Q$. Integrating them out leaves $\SU(2)$
with six doublets, which s-confines. Its mesons $q\tilde q_A$ pair
with $\Phi A$, while $qq$ gives the baryons $\epsilon_c\Phi^3$.
The resulting superpotential is~\eqref{eq:wconf} at $H=2$.

\FloatBarrier
\section{Tests of supersymmetry enhancement}\label{sec:udata}\label{sec:tdata}

Gauging projects the index onto singlets. To recover the flavor
representations lost in section~\ref{sec:gauging} we study the original
SCFTs directly. We check the anomalies, look for the extra supercurrent
and compare protected spectra in the Schur and Coulomb limits.
At rank one we also test nine quivers by $F$-maximization on $S^3$.
The $E_8$ quiver, both $E_7$ frames and all three $E_6$ frames reproduce the
respective mirror free energies (ref.~\cite[appendix~G]{letter} and appendix~\ref{app:e6sphere}).

\subsection{Anomalies and Coulomb spectra}
Do $r$ and $I_3$ give the R-symmetry of the proposed $\cN=2$ fixed
point? At arbitrary rank we can compare the central charges computed
in the UV with those obtained from the Coulomb and Higgs branches in
class $\mathcal S$. Summing over the elementary fermions, we find
\begin{align}
  \Tr r=\Tr r^3=2(n_v-n_h),\qquad &\Tr r I_3^2=\tfrac12 n_v,\\
  \Tr I_3=\Tr I_3^3=\Tr r^2 I_3=0,\qquad&
  k_F\delta^{ab}=-2\Tr(r T_F^aT_F^b),                        \label{eq:traces}
\end{align}
with the effective numbers $n_v$ and $n_h$ of vector and hypermultiplets and
the flavor central charges in tables~\ref{tab:uAnoms} and~\ref{tab:tAnoms}. The central charges
are $24a=5n_v+n_h$ and $12c=2n_v+n_h$. We use
$T(\fund)=\tfrac12$ for unitary and symplectic algebras and
$T(\mathbf{vec})=1$ for orthogonal algebras, and the traces run over the
Weyl fermions of the elementary fields and the gauginos.

These anomalies implement the $\cN=2$ solution to $a$-maximization
\cite{IW}. The results agree with the compactification data of
appendix~\ref{app:irdata} and the rank-one values
\cite{ALLMone,ALLMtwo,ALLM}.
\begin{table}[H]\centering\tabstyle\setlength{\tabcolsep}{4pt}
\begin{tabular}{@{}llll@{}}\toprule
Family & $n_v$ & $n_h$ & Flavor levels\\\midrule
$\Ea$ & $n(2n+9)$ & $(2n+2)(2n+8)$ & $\so(4n+12)_{4n+8}$\\
$\Eb$ & $n(2n+5)$ & $(2n+2)(2n+4)$ & $\so(4n+8)_{4n+4}\oplus\su(2)_8$\\
$\Ec$ & $n(2n+3)$ & $(2n+2)^2$ & $\so(4n+6)_{4n+2}\oplus\ue_{16}$\\\midrule
$\Et$ & $n(n+6)$ & $2(n+1)(n+5)$ & $\su(2n+6)_{2n+6}$\\
$\Eu$ & $n(n+4)$ & $2(n+1)(n+3)$ & $\su(2n+4)_{2n+4}\oplus\su(2)_6$\\\bottomrule
\end{tabular}
\caption{Untwisted anomalies. We normalize $z$ as in
table~\ref{tab:chEc}, so $\Tr(rz^2)=-8$.}\label{tab:uAnoms}
\end{table}
\begin{table}[H]\centering\tabstyle
\begin{tabular}{@{}lclll@{}}\toprule
Family & $N_c$ & $n_v$ & $n_h$ & In terms of $N_c$\\\midrule
$\Ca$ & $2n+4$ & $n(2n+9)$ & $4n^2+16n+7$ & \\
$\Ta$ & $2n+3$ & $2n^2+7n-4$ & $4n(n+3)$ & \multirow{-2}{*}{$\big(\tfrac12(N_c-4)(N_c+5),\,N_c^2-9\big)$}\\\midrule
$\Cb$ & $2n+2$ & $n(2n+5)$ & $(2n+1)(2n+3)$ & \\
$\Tb$ & $2n+1$ & $(2n+1)(n+1)-3$ & $4n(n+1)$ & \multirow{-2}{*}{$\big(\tfrac12(N_c-2)(N_c+3),\,N_c^2-1\big)$}\\\midrule
$\Cc$ & $2n+1$ & $n(2n+3)$ & $(2n+1)^2$ & \\
$\Tc$ & $2n$ & $(2n-1)(n+1)$ & $4n^2$ & \multirow{-2}{*}{$\big(\tfrac12(N_c-1)(N_c+2),\,N_c^2\big)$}\\\bottomrule
\end{tabular}
\caption{Twisted anomalies. Each pair has the same $(n_v,n_h)$ as a
function of the number of colors $N_c$. The symplectic mod-two anomalies
differ (section~\ref{sec:gaugeIR}). For the levels see
figures~\ref{fig:C}--\ref{fig:Aprime}. In GHLS2 the charges $\pm1$ of
$Q_{\star\pm}$ give $\Tr(rz^2)=-2$.}\label{tab:tAnoms}
\end{table}

\paragraph{Comparing the spectra.}
The repeated values of $n_v$ in the two tables have a simple origin.
Each orthogonal
family has the same Coulomb spectrum as the odd twisted family
in the corresponding row of figure~\ref{fig:introfamilies}. Hence
$n_v=\sum_u(2\Delta_u-1)$ agrees as well \cite{ST}. Here we count
multiplicities. For example, in $\cT_3[C_6\,A_1]$ both a primitive
baryon and a Casimir have dimension four.

The Higgs branch data can still distinguish theories with the same
Coulomb spectrum. At rank two, for example, $\cT_2[C_5\,A_1]$
and $\cT_2[C_6]$ both have spectrum $(4,6)$, yet their
$(24a,12c)$ are $(125,71)$ and $(130,76)$, respectively
\cite{MZ,Martone}. The S-fold identifications at
rank one \cite{AGS,Sfold,GMP} also require care. For
$G=E_6,D_4,H_2$ in order, the odd sequence gives
$\mathcal S_{G,2}^{(1)}$ and the even one gives the interacting part
of $\mathcal T_{G,2}^{(1)}$, with one free hypermultiplet removed.
At rank two $\mathcal S_{D_4,2}^{(2)}$ has dimensions $(4,8)$,
unlike $\cT_2[C_5\,A_1]$. For a geometric generalization see
ref.~\cite{Orbi}.

\subsection{The extra supercurrent}\label{sec:usupercurrent}\label{sec:tsupercurrent}
If supersymmetry enhances, the infrared theory has a second
supercurrent. How can we recognize it in an $\cN=1$ Lagrangian?
It is easier to look for the operator at the bottom of its multiplet.
This is a gauge-invariant spinor $K_\alpha$ of dimension $5/2$, with
$(r,2I_3)=(-1,1)$, hence $\rsc=1/3$ and $F_t=1$ \cite{CDImult}.
We first construct this spinor in the three series of quivers.
We then ask whether the index requires an extra supercurrent and
how we can test its identification with the operator we found.

\paragraph{Constructing the spinor.}
A useful starting point is a meson that contributes to a flavor
moment map. Acting on one of its constituents with a covariant
spinor derivative gives the desired charges. When we apply $\bar D^2$,
however, a gauge field strength appears. This suggests adding a
second term involving the same field strength and an antichiral
field whose equation of motion gives the required meson.

We denote the field strength of the symplectic gauge node
by $\mathcal W^{\Sp}_\alpha$. In the two-node unitary quivers we
label the gauge groups by $L$ and $R$, with color indices $a,b,\ldots$
and $a',b',\ldots$, respectively. Both bifundamentals carry one
upper index of each group, as in $\widehat{\Phi}^{a b'}$. For the eleven
Lagrangians we find three expressions for the spinor,
\begin{align}
 K^{\rm orth}_\alpha&=\sum_i(Q^i \widehat{\Phi})\nabla_\alpha S_i
       -\bar \Phi \widehat{\Phi}\mathcal W^{\Sp}_\alpha ,\label{eq:Korth}\\
 K^{\rm un}_\alpha&=\sum_i\big[(\nabla_\alpha Q_L^i)\widehat{\Phi} Q_{Ri}
       -Q_L^i \widehat{\Phi}(\nabla_\alpha Q_{Ri})\big]\nonumber\\
 &\quad +(\bar \Phi)_{a b'}\big[(\mathcal W_{L\alpha})^a{}_{c}\widehat{\Phi}^{c b'}
       -\widehat{\Phi}^{a c'}(\mathcal W_{R\alpha})^{b'}{}_{c'}\big],
       \label{eq:Kun}\\
 K^{\rm tw}_\alpha&=J^{ij}S^{ab}Q_{ai}\nabla_\alpha Q_{bj}
       +\bar A_{ac}S^{ab}(\mathcal W_\alpha)^c{}_b .
       \label{eq:Ktw}
\end{align}
In both untwisted series the field strength acts on
$\widehat{\Phi}$ and contracts with $\bar\Phi$.
The first expression reduces to that of ref.~\cite{letter} at rank
one. In the mass-deformed unitary quiver we sum over the ordinary
flavors, as in figure~\ref{fig:Rzero}. The relative minus signs in
\eqref{eq:Kun} make the spinor odd under the exchange $\tau$ of the two
nodes. Under the folding of section~\ref{sec:folding} this expression
becomes the twisted spinor~\eqref{eq:Ktw}.

\paragraph{Shortening.}
For a chiral field $X$ the two identities we need are
\begin{equation}
 \bar D^2\nabla_\alpha X=\mathcal W_\alpha\cdot X,\qquad
 \bar D^2\bar X=\partial_X W .
 \label{eq:spinoreom}
\end{equation}
For example, in the unitary quiver the two derivatives give
insertions of $\mathcal W_{L\alpha}$ and $\mathcal W_{R\alpha}$
with opposite signs. The $Q_LQ_R$ term in the equation of motion of
$\Phi$ cancels both. Its other term is the cofactor of $\widehat{\Phi}$ and gives
$\det \widehat{\Phi}\,\tr\mathcal W_{L\alpha}=0$, and similarly on the right.
In the orthogonal quiver the remaining term contracts the
antisymmetric $\widehat{\Phi}^\tens A \widehat{\Phi}$ with the symmetric
$J\mathcal W^{\Sp}_\alpha$. In the twisted quiver the only coupling
of $A$ is $AQQJ$, so the cancellation is immediate.
Thus $\bar D^2K_\alpha=0$ on shell in all three cases. The
coefficient of each antichiral field is independent of the
corresponding chiral field, so the generalized Konishi Jacobian
vanishes \cite{CDSW}.

Why does this give a conserved current? For a superconformal primary
of spin $(\tfrac12,0)$ and $\rsc=1/3$, the shortening condition fixes
$\Delta=5/2$. This saturates the other unitarity bound as well,
implying $D^\alpha K_\alpha=0$. The resulting multiplet
$A_1\bar A_2[1;0]^{(1/3)}_{5/2}$ contains a conserved spin-$3/2$
current \cite{CDImult}. The qualification about primaries is important.
For instance, taking a spinor derivative of the whole $\U(1)_O$
moment map $\sum_i(Q^i \widehat{\Phi})S_i$ gives a descendant with exactly
the charges of $K^{\rm orth}_\alpha$.

\paragraph{Counting extra supercurrents.}
The index lets us subtract descendants before counting. We use $p,q$
for the two holomorphic derivatives and $t$ for $F_t$, with the
conventions of~\eqref{eq:full-index}. A moment map contributes at $t$
and its derivatives at $pt$ and $qt$, precisely where the extra
supercurrent multiplet contributes. For example, in $\cT_2[C_7]$
the unrefined coefficient of $pt$ is $106$. The $105$ generators of
$\Sp(14)$ account for $105$ derivatives, leaving one contribution.

At arbitrary rank we remove total derivatives and project onto
singlets of the other manifest flavor symmetries. In all eleven
families we obtain
\begin{equation}
 \left.[pt]\,(1-p)(1-q)(\mathcal I-1)\right|_{\rm singlet}
 =\left.[qt]\,(1-p)(1-q)(\mathcal I-1)\right|_{\rm singlet}=1 .
 \label{eq:supercurrentindex}
\end{equation}
Assuming the stated exact R-symmetry and a single interacting unitary
fixed point with no free sector, the positive spin character at
$F_t=1$ requires at least one extra conserved spin-$3/2$ current
\cite{Evtikhiev}. We can apply the criterion at fixed $F_t$ because
this charge commutes with the manifest supercharges. This is a signed
count. Other short multiplets can contribute with the opposite sign,
so the coefficient by itself does not establish uniqueness.

\paragraph{Which operator accounts for the current?}
For the rank-one unitary quiver of $E_7$ we can use the exchange of
the two nodes to probe the relative sign in~\eqref{eq:Kun}. Comparing
the ordinary trace with the trace with an insertion of $\tau$, we find
\begin{equation}
 \underbrace{134-133}_{\text{ordinary trace}}=1,\qquad
 \underbrace{6-7}_{\text{trace with }\tau}=-1
 \qquad\text{at }pt .
 \label{eq:oddcurrent}
\end{equation}
The net contribution is odd, just as predicted by the quiver.

A more direct test works in all three series. In
appendix~\ref{app:complex} we compute the $\bar Q$ cohomology that
gives~\eqref{eq:supercurrentindex}. At tree level, after removing
derivatives, there is a single class in this sector. It is represented
by a descendant of the spinor we have written. To see how this class
is related to the flavor moment map $\mu_a$, we couple a manifest
nonabelian flavor current to a background vector multiplet. Only
the derivative term in $K_\alpha$ feels its field strength. Repeating
the cancellation in~\eqref{eq:spinoreom} now gives, at tree level,
\begin{equation}
 \bar D^2 K_\alpha^{\rm cov}
   =c\,\mathcal W^a_{F\alpha}\mu_a,\qquad c=1,2,1
 \label{eq:backgroundcurrent}
\end{equation}
in the order of eqs.~\eqref{eq:Korth}--\eqref{eq:Ktw}, with the
normalizations of~\eqref{eq:supercurrentflavormode}. In the unitary
quiver $Q_L$ and $Q_R$ are in conjugate flavor representations,
so their contributions add.

This relation gives a way to follow the explicit spinors to the IR.
If the mixed Ward identity holds for renormalized insertions, including
contact terms, and the meson has a nonzero image in the IR chiral ring,
the spinor must have a nonzero primary component. We explain the argument
and the classical check on the meson in appendix~\ref{app:complex}.
These two quantum questions concern the microscopic identification.
The index argument for the existence of the current is independent of them.

\subsection{Schur indices and operator tests}\label{sec:uindex}\label{sec:tschur}

We first check that the index of the $\cN=1$ quiver loses its
dependence on one angular fugacity in the Schur limit. This is a
test of supersymmetry enhancement. We then compare the remaining
series with an independent calculation in class $\mathcal S$.

\paragraph{Taking the Schur limit.}
Let $j_3,\bar j_3$ be the two Lorentz Cartans and $F$ the fermion
number. We use $p,q$ for the two angular fugacities, $t$ for the
symmetry generated by $F_t=I_3-r/2$ and $\mathbf x$ for the remaining
flavor fugacities, with charges $\mathbf f$. In these conventions
the $\cN=1$ index is
\begin{equation}
 \mathcal I(p,q,t,\mathbf x)=
 \Tr_{\Delta-2\bar j_3-\frac32\rsc=0}
 (-1)^F p^{j_3+\bar j_3+r/2}q^{-j_3+\bar j_3+r/2}
 t^{I_3-r/2}\mathbf x^{\mathbf f}.
 \label{eq:full-index}
\end{equation}
In the UV gauge integral a chiral scalar of flavor weight
$f=\mathbf x^{\mathbf f}$ thus carries the monomial
$u=(pq/t)^{r/2}t^{I_3}f$, in addition to its gauge weight.
At $t=q$ an extra supercharge of the $\cN=2$ algebra pairs states
with nonzero exponent of $p$. The surviving states are weighted by
$q^{\Delta-I_3}$. In particular a Higgs branch generator of dimension
$\Delta$ contributes at order $q^{\Delta/2}$.

To test this cancellation we set $p=q^b y$, keeping $y$ as a formal
variable. We choose $b>0$ so that every letter has positive degree
in $q$ (tables~\ref{tab:schurone} and~\ref{tab:schurtwo}).
For instance, at $t=q$ the $r=1$ fields of $\Eu$ contribute
$\sqrt p\,(q^{I_3}f-q^{1-I_3}f^{-1})$ to the numerator of the
single-letter index. At $p=0$ they would disappear before integration.
Keeping $y$ lets us test the cancellation after gauge projection.

For each of the eleven families at $n=1,2$ we find, at unit flavor
fugacities,
\begin{equation}
 \mathcal I_{\rm UV}(q^b y,q,q,\mathbf 1)
  =\mathcal I_{\rm Schur}^{\rm class\ \mathcal S}(q)
  \qquad\text{through }q^8 .
 \label{eq:schur-match}
\end{equation}
All nonzero powers of $y$ cancel, including at fractional orders
in $q$. On the right we use the punctures of table~\ref{tab:classS}
and remove any free hypermultiplets in the trinion. For $\Tb$ at $n=1$
we use $\SU(2)$ SQCD with four flavors. For $\Ea$ and $\Eb$ we also
keep the $\SU(2)_{\rm fake}$ fugacity. Its nonzero weights cancel
through $q^6$ at both ranks. For $\Eu$ we find that the $\U(1)_\star$
fugacity drops out through $q^8$ at both ranks (appendix~\ref{app:schur}).

\paragraph{Spinors and baryons at rank two.}
The coefficient of $q$ counts the moment maps. The next term in
the five untwisted theories comes from Higgs branch operators of
dimension three. Writing $\mathcal I_{\mathcal T}$ for the Schur
index of $\mathcal T$ at unit flavor fugacities, we find
\begin{equation}
\begin{aligned}
 \mathcal I_{\cT_2[D_{10}]}&=1+190q+512_{\rm spinor}\,q^{3/2}+18127q^2+\cdots,\\
 \mathcal I_{\cT_2[D_8\,A_1]}&=1+123q+(128\times2)_{\rm spinors}\,q^{3/2}+7614q^2+\cdots,\\
 \mathcal I_{\cT_2[D_7\,U_1]}&=1+92q+(64+64)_{\rm spinors}\,q^{3/2}+4266q^2+\cdots,\\
 \mathcal I_{\cT_2[A_9]}&=1+99q+252_{\rm baryons}\,q^{3/2}+4951q^2+\cdots,\\
 \mathcal I_{\cT_2[A_7\,A_1]}&=1+66q+(70\times2)_{\rm baryons}\,q^{3/2}+2214q^2+\cdots .
\end{aligned}
\label{eq:schur-spinors}
\end{equation}
In the orthogonal quivers the baryons and flippers of
section~\ref{sec:untwisted} fill out a chiral spinor of $\spin(20)$,
a doublet of chiral spinors of $\spin(16)$ and two conjugate spinors
of $\spin(14)$ with opposite $\U(1)$ charges, respectively. In the
last two lines the antibaryons of the two nodes give
$\wedge^5\mathbf{10}$ of $\SU(10)$ and $(\wedge^4\mathbf8,\mathbf2)$
of $\SU(8)\times\SU(2)$ (section~\ref{sec:unitary}).

\paragraph{The first baryons of the twisted theories.}
For the odd twisted sequence we can check the full flavor character
of the first half-integral term. The baryons in section~\ref{sec:toperators}
have dimension $2n+1$, so we expect them at order $q^{n+1/2}$.
For example, in $\Ca$ the operator $\epsilon_c Q^{2n+3}Q_{\star+}$
is an antisymmetric tensor of $\Sp(4n+6)$ with all symplectic traces
removed. At $n=1$ this gives $\binom{10}{5}-\binom{10}{3}=132$
components, and at $n=2$ it gives $\binom{14}{7}-\binom{14}{5}=1430$.
Table~\ref{tab:firstbaryon} shows the result of the gauge integrals.
\begin{table}[H]\centering\small
\renewcommand{\arraystretch}{1.35}\setlength{\tabcolsep}{3pt}
\begin{tabular*}{\linewidth}{@{\extracolsep{\fill}}lll@{}}\toprule
SCFT & $\mathcal I_{\rm Schur}(q,\mathbf 1)$
  & $[q^{n+1/2}]\,\mathcal I_{\rm Schur}(q,\mathbf x)$\\\midrule
$\cT_1[C_5]$ & $1+55q+132_{\rm baryons}\,q^{3/2}+1552q^2+\cdots$ & $\chi_{\omega_5}$\\
$\cT_1[C_3\,A_1]$ & $1+24q+42_{\rm baryons}\,q^{3/2}+310q^2+\cdots$ & $\chi_{\omega_3}\,\chi_{\mathbf3}$\\
$\cT_1[C_2\,U_1]$ & $1+11q+10_{\rm baryons}\,q^{3/2}+72q^2+\cdots$ & $(z+z^{-1})\,\chi_{\omega_2}$\\\midrule
$\cT_2[C_7]$ & $1+105q+5581q^2+1430_{\rm baryons}\,q^{5/2}+\cdots$ & $\chi_{\omega_7}$\\
$\cT_2[C_5\,A_1]$ & $1+58q+1725q^2+396_{\rm baryons}\,q^{5/2}+\cdots$ & $\chi_{\omega_5}\,\chi_{\mathbf3}$\\
$\cT_2[C_4\,U_1]$ & $1+37q+713q^2+84_{\rm baryons}\,q^{5/2}+\cdots$ & $(z+z^{-1})\,\chi_{\omega_4}$\\\bottomrule
\end{tabular*}
\caption{The first baryons at ranks one and two. The last column keeps
the flavor fugacities. Here $\chi_{\omega_j}$ is the character of the
traceless $j$-th exterior power of the symplectic fundamental.
The instanton symmetry contributes the triplet character $\chi_{\mathbf3}$
of $\SU(2)_I$ or the two weights $z^{\pm1}$ of the $\SO(2)_I$ doublet.}
\label{tab:firstbaryon}
\end{table}

In $\Ta$ the flavor groups at ranks one and two, $E_6$ and
$\Sp(12)$, both have dimension $78$. The two indices differ at the
very next order,
\begin{equation}
 \mathcal I_{\cT_1[C_4]}=1+78q+2509q^2+\cdots,\qquad
 \mathcal I_{\cT_2[C_6]}=1+78q+3524q^2+\cdots .
\end{equation}

\subsubsection{From the Schur index to the chiral algebra}\label{sec:schurvoa}
We can learn more from the flavor representations at order $q^2$.
At this order a natural question is whether the stress tensor can
be written as a product of flavor currents.

\paragraph{Currents and null relations.}
The Schur index is the graded vacuum character of the associated
vertex operator algebra (VOA), normalized to start at one~\cite{BLLPRR}.
For $\Ca$ at $n=1,2$ the weight-two states give
\begin{equation}
 [q^2]\,\mathcal I_{\rm Schur}(q,\mathbf x)
 =\chi_{\rm adj}+\chi_{\Sym^2{\rm adj}}-\chi_{\omega_2}+1 .
 \label{eq:q2}
\end{equation}
The first two terms count derivatives and normal-ordered products of
the currents $\mathcal J$. There is an extra singlet and $\omega_2$ is absent.
For $C_5$ the missing $\mathbf{44}$ reflects the null relation
$\mathcal J^2|_{\mathbf{44}}=0$
\cite{BDMMR}. For $C_7$ the missing representation is the $\mathbf{90}$.

In $\cT_2[A_9]$ the Higgs branch coefficient of $t^2$ is
$\Sym^2\mathbf{99}-\mathbf{99}$, while the Schur coefficient of $q^2$
is $\Sym^2\mathbf{99}+\mathbf1$. Derivatives of the moment maps
restore the $\mathbf{99}$, again leaving one extra singlet. In both
examples a natural candidate for this singlet is the stress tensor.

\paragraph{The Sugawara construction at arbitrary rank.}
Is the stress tensor independent of the Sugawara tensor of the
flavor currents? Let $\fk$ denote the main simple factor in the
family name, even when the symmetry enhances at low rank. For its
four-dimensional level $k$ and dual Coxeter number $h^\vee$ we have
\cite{BLLPRR}
\begin{equation}
 c_{2d}=-12c,\qquad
 c_{\rm Sug}=\frac{k_{2d}\dim\fk}{k_{2d}+h^\vee},\qquad k_{2d}=-\frac{k}{2}.
\end{equation}
For $\Ca$ and $\Et$, setting $m=2n+3$ and $M=2n+6$, respectively,
\begin{equation}
 \begin{aligned}
 \Ca\colon&\qquad c_{2d}=-(8n^2+34n+7),&\qquad c_{\rm Sug}&=-(m+2)(2m+1),\\
 \Et\colon&\qquad c_{2d}=26-M^2,& c_{\rm Sug}&=1-M^2 .
 \end{aligned}
 \label{eq:c28}
\end{equation}
For four families the difference is nonzero and independent of rank,
\begin{equation}
 c_{2d}-c_{\rm Sug}=
 \begin{cases}
  28 & \Ea,\ \Ca,\ \Ta,\\
  25 & \Et .
 \end{cases}
 \label{eq:residual-c}
\end{equation}
The field $T-T_{\rm Sug}$ commutes with the currents~\cite{Beem}.
At rank one we recover, for instance, the cosets of $\so(16)$ in
$\mathfrak e_8$ and of $\usp(8)$ in $\mathfrak e_6$. In the rank-one
$C_5$ theory the stress tensor is an additional strong generator
\cite{BDMMR}. In the other seven families, including the $\su(2)$ or
abelian factor gives $c_{\rm Sug}=c_{2d}$.

The values $28$ and $25$ are the central charges of the principal
Drinfeld--Sokolov reductions of the $\su(2)$ currents at levels $-4$
and $-3$, respectively. Why do these numbers appear? The four families
in~\eqref{eq:residual-c} are the endpoints of the Higgs branch flows of
sections~\ref{sec:uparent} and~\ref{sec:tslices} and of the unitary flow
$\cT_{n+1}[A_{2n+5}\,A_1]\to\cT_n[A_{2n+5}]$ (section~\ref{sec:gaugeIR}).
These flows start from a family with an $\su(2)$ factor at level $k_I=8$
or $6$ and keep the main flavor algebra and its level fixed. In the VOA
the $\su(2)$ currents have level $\kappa=-k_I/2$ and Sugawara central
charge $c_{\rm aff}=3\kappa/(\kappa+2)$. Suppose that the flow acts on the
VOA as the principal Drinfeld--Sokolov reduction of these
currents~\cite{SchurTQFT}. Then
\begin{equation}
 c_{2d}^{\rm closed}=c_{2d}^{\rm open}-6\kappa-2 ,
 \label{eq:DSshift}
\end{equation}
where open and closed refer to the families before and after the flow.
The central charges of tables~\ref{tab:uAnoms} and~\ref{tab:tAnoms}
satisfy this relation at every rank, with shifts $22$ and $16$. Since the
open families have $c_{2d}=c_{\rm Sug}+c_{\rm aff}$, the closed ones have
\begin{equation}
 c_{2d}-c_{\rm Sug}=c_{\rm aff}-6\kappa-2=1-\frac{6(\kappa+1)^2}{\kappa+2},
\end{equation}
which is $28$ for $\kappa=-4$ and $25$ for $\kappa=-3$.

The same relation tells us which Coulomb generator is lost. Along the
flow $\delta n_h-\delta n_v=1$, with
$\delta n=n^{\rm open}-n^{\rm closed}$. If a single Coulomb branch
generator of dimension $\Delta_*$ disappears, then
$\delta n_v=2\Delta_*-1$ and
$c_{2d}^{\rm closed}-c_{2d}^{\rm open}=2\delta n_v+\delta n_h=6\Delta_*-2$.
Comparing with~\eqref{eq:DSshift} gives
\begin{equation}
 \Delta_*=-\kappa=\tfrac12k_I ,
\end{equation}
that is $3$ for the unitary flow and $4$ for the other three, as we found
in the Lagrangians. Equal central charges do not fix the commutant of the
flavor currents, which could contain additional fields.

\paragraph{The singlets on the Higgs slices.}\label{sec:moment-slice}
What becomes of $M$ in figure~\ref{fig:E8} and $\sigma$ in
figure~\ref{fig:Cpage}? Before Higgsing, each is a component of the
$\su(2)_I$ moment map $\mu_I$. In all three theories at rank $n+1$,
the main flavor factor $\fk$ is subcritical and the two Sugawara
central charges add up to $c_{2d}$. For a single stress tensor
multiplet, saturation implies the Higgs chiral ring relation
\cite[eq.~(21)]{Beem}
\begin{equation}
 \frac{\mu_{\fk}^2}{2(k_{2d,\fk}+h_{\fk}^\vee)}
 -\frac{\mu_I^2}{4}=0 ,
 \label{eq:moment-slice}
\end{equation}
where the squares use the invariant forms of ref.~\cite{Beem} and
$k_{2d,I}=-4$. For $\fk=\so(4n+12)$ the first denominator is $4n+12$.
In the basis of section~\ref{sec:uhidden},
$\mu_I^2\propto M_+M_--M_0^2/4$. Setting $M_-=1$ and $M_0=0$ on the
transverse slice leaves $M=M_+$. In the two twisted theories the slice
$P_{\star+}=1$, $P_{\star0}=0$ similarly leaves $\sigma=P_{\star-}$.

Thus the proposed flows predict $M\propto\mu_{\so(4n+12)}^2$ and
$\sigma\propto\mu_{\usp(4n+6)}^2$ or $\mu_{\usp(4n+4)}^2$ in the
interacting IR theories. This explains why these singlets do not add
independent Higgs generators. These are quantum identifications.
For instance, in the twisted quivers the classical $A$ equation
$QJQ^\tens=0$ makes the quadratic invariant of $Q^\tens SQ$ vanish.

\subsubsection{Three descriptions of \texorpdfstring{$E_6$}{E6}}
At $n=1$ the three quivers in figures~\ref{fig:Cprime}, \ref{fig:E6}
and~\ref{fig:Rzero} flow to the $E_6$ MN theory, so we can compare
their full indices and the action of a discrete symmetry.
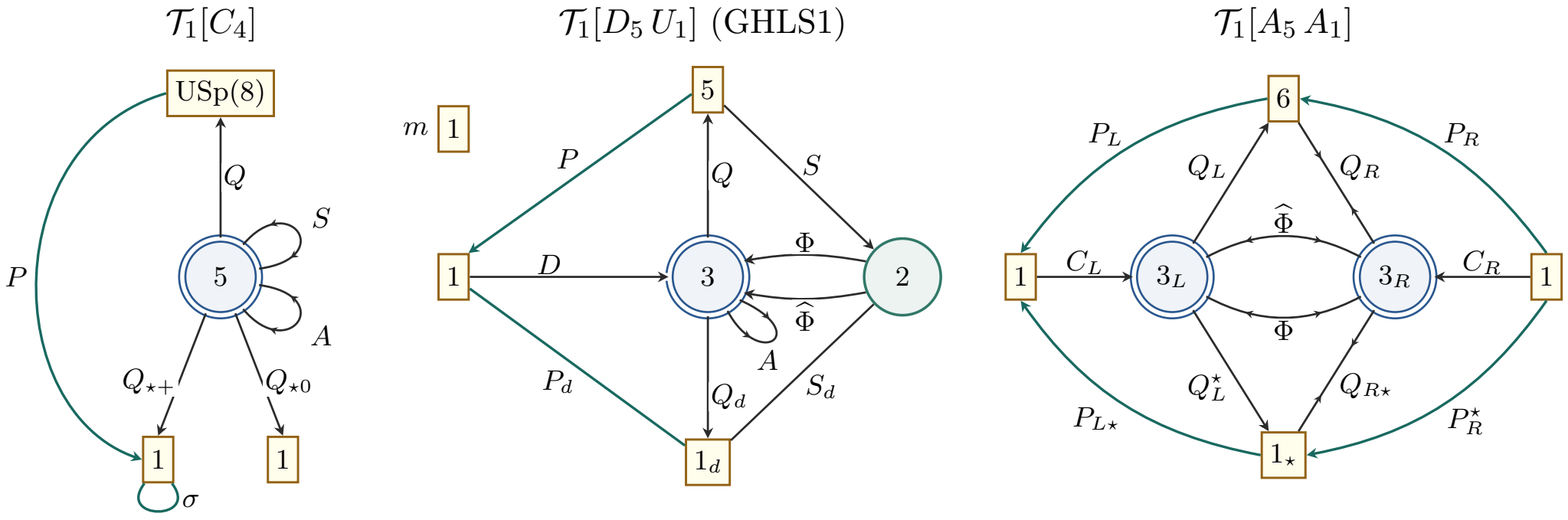
\begin{equation}
 \vcenter{\hbox{\resizebox{.895\linewidth}{!}{
\begin{tabular}{@{}c@{\hspace{7mm}}c@{\hspace{7mm}}c@{}}
\hspace{10mm}$\cT_1[C_4]$ & \hspace{7mm}$\cT_1[D_5\,U_1]\ \text{(GHLS1)}$ & $\cT_1[A_5\,A_1]$\\[2.3mm]
\begin{tikzpicture}[x=1cm,y=1cm,font=\footnotesize,baseline=(G.center)]
\node[suq](G) at (0,0){$5$};
\node[qbox](F) at (0,2.06){$\Sp(8)$};
\node[qbox](Yp) at (-.7,-2.05){$1$};
\node[qbox](Y) at (.7,-2.05){$1$};
\draw[ed](G)--node[labelq,right]{$Q$}(F);
\draw[e,intensor](G.55) .. controls +(.52,.62) and +(.88,.12) .. (G.12);
\node[labelq] at (1.13,.66){$S$};
\draw[e,intensor](G.348) .. controls +(.88,-.12) and +(.52,-.62) .. (G.305);
\node[labelq] at (1.13,-.66){$A$};
\draw[ed](G.248)--node[labelq,left,pos=.56]{$Q_{\star+}$}(Yp.north);
\draw[ed](G.292)--node[labelq,right,pos=.56]{$Q_{\star0}$}(Y.north);
\draw[fa](F.west) .. controls +(-1.9,-.55) and +(-1.6,.55) .. node[labelq,left=2pt]{$P$}(Yp.west);
\draw[ff](Yp.240) .. controls +(-.32,-.42) and +(.32,-.42) .. (Yp.300);
\node[labelq,anchor=west] at (-.46,-2.51){$\sigma$};
\end{tikzpicture} &
\begin{tikzpicture}[x=1.03cm,y=1cm,font=\footnotesize,baseline=(Z.center)]
\node[suq](Z) at (0,0){$3$};
\node[qbox](F) at (0,2.1){$5$};
\node[spq](H) at (2.12,0){$2$};
\node[qbox](o) at (-2.77,0){$1$};
\node[qbox](U) at (0,-2.08){$1_d$};
  \node[qbox](I) at (-2.77,1.66){$1$};
  \node[labelq,left=2pt of I]{$m$};
\draw[ed,preaction={draw=white,line width=2.5pt,-}](o)--node[labelq,above,pos=.40]{$D$}(Z);
\draw[ed](Z)--node[labelq,right]{$Q$}(F);
\draw[ed](Z)--node[labelq,right,pos=.66]{$Q_d$}(U);
\draw[ed](H.157) to[bend right=10]node[labelq,above]{$\Phi$}(Z.24);
\draw[ed](H.203) to[bend left=10]node[labelq,below]{$\widehat{\Phi}$}(Z.336);
\draw[e,outtensor](Z.300) .. controls +(.35,-.67) and +(.80,-.37) .. (Z.324);
\node[labelq] at (.65,-.94){$A$};
\draw[fa](F.195)--node[labelq,pos=.49,above left]{$P$}(o.58);
\draw[ed](F)--node[labelq,above right]{$S$}(H);
\draw[e](H)--node[labelq,below right]{$S_d$}(U);
\draw[ff](o)--node[labelq,below left]{$P_d$}(U);
\end{tikzpicture} &
\begin{tikzpicture}[x=1cm,y=1cm,font=\footnotesize,baseline=(N1.center)]
\node[suq](N1) at (-1.25,0){$3_L$};
\node[suq](N2) at (1.25,0){$3_R$};
\node[qbox](o1) at (-2.95,0){$1$};
\node[qbox](o2) at (2.95,0){$1$};
\draw[ed](o1)--node[labelq,above]{$C_L$}(N1);
\draw[ed](o2)--node[labelq,above]{$C_R$}(N2);
 \node[qbox](F) at (0,2.0){$6$};
 \node[qbox](S) at (0,-2.0){$1_\star$};
 \draw[e,intensor](N1.30) to[bend left=28]node[labelq,above]{$\widehat{\Phi}$}(N2.150);
 \draw[e,intensor](N1.330) to[bend right=28]node[labelq,below]{$\Phi$}(N2.210);
 \draw[ed](N1)--node[labelq,below left]{$Q_L^\star$}(S);
 \draw[e,outtensor](N2)--node[labelq,below right]{$Q_{R\star}$}(S);
 \draw[fa](S.west) to[bend left=22]node[labelq,below left]{$P_{L\star}$}(o1.south);
 \draw[fa](o2.south) to[bend left=22]node[labelq,below right]{$P_R^\star$}(S.east);
\draw[ed](N1)--node[labelq,above left]{$Q_L$}(F);
\draw[e,outtensor](N2)--node[labelq,above right]{$Q_R$}(F);
\draw[fa](F.west) to[bend right=22]node[labelq,above left]{$P_L$}(o1.north);
\draw[fa](o2.north) to[bend right=22]node[labelq,above right]{$P_R$}(F.east);
\end{tikzpicture}
\end{tabular}%
}}}
 \label{eq:e6-three}
\end{equation}
We expand in $\xi$, setting $p=\xi^3s$, $q=\xi^3/s$ and
$t=\xi^2/v$ with $s,v$ formal. At unit flavor fugacities the full
indices of the $\SU(5)$ and GHLS1 quivers agree through $\xi^{24}$
in all $252$ nonzero monomials.

The $\SU(5)$ quiver has a nonanomalous symmetry $\kappa$ that flips
the signs of $Q_{\star0},Q_{\star+}$ and $P$. The $36$ mesons
$Q^{\tens}SQ$ are even and the $42$ baryons $\epsilon_cQ^4Q_{\star+}$
are odd. On the moment maps $\kappa$ thus realizes the outer
involution of $\mathfrak e_6$ with fixed subalgebra $\usp(8)$.
In the quiver on the right of~\eqref{eq:e6-three} the same involution
is the node exchange $\tau$ combined with $e^{i\pi F_t}$.
The $\kappa$-twined index agrees through $\xi^{24}$ with the
$\tau$-twined index evaluated at $-v$.

\subsection{Coulomb limits}
We use the Coulomb limit of the index to read off the dimensions of
the Coulomb branch generators directly from the gauge integrals.
We do this at arbitrary rank for the unitary families and at low
rank for several twisted theories.

\paragraph{The unitary families.}
The two unitary integrals simplify in the same way. The main
point is to project onto gauge singlets before discarding positive
powers of $t$, since two elementary fields carry negative powers.
For figures~\ref{fig:tildeR} and~\ref{fig:Rzero} we write $d=n+1$ and $c=r(C_L)=r(C_R)$, with $c=2$ for $\Et$ and
$c=1$ for $\Eu$. We take $t\to0$ at fixed $\eta=pq/t$ and
$s=\sqrt{p/q}$. A scalar of charges $(r,2I_3)$ weighs
$\eta^{r/2}t^{I_3}$ and its conjugate fermion $-\eta^{1-r/2}t^{1-I_3}$.

The only letters with negative powers of $t$ are the
undifferentiated fundamentals $C_L,C_R$. At either node, a product of $k$ copies of its fundamental $C$ is completely
symmetric. To make a singlet the remaining letters must supply the
conjugate representation of highest weight $k\omega_d$ of
$\SU(d+1)$. We can select that component using the diagonal
generator $\operatorname{diag}(1,\ldots,1,-d)$. At order $t^0$
the weight bound is saturated, leaving an $\SU(d)$ projection
on the first $d$ colors. The same argument applies independently
to the other node.

This also makes the cancellations transparent.
The top components of the antifundamentals cancel against the
fermions of their flippers. For each coupling $P\,CQ$ the meson
$CQ$ weighs $\eta^{(c+r(Q))/2}$ and the fermion of $P$ weighs
$-\eta^{1-r(P)/2}$, with $r(P)=2-c-r(Q)$. In $\Eu$ the cancellation
holds separately for the ordinary flavors, with $r(Q)=0$, and the
starred flavor, with meson weight $\eta$, at both nodes.

The derivatives of $C_L,C_R$ cancel against the vector multiplets.
We are left with two bifundamentals $\widehat{\Phi},\Phi$ of $\SU(d)^2$ of
weights $\eta^{c/d},\eta^{1+c/d}$ and two fermionic singlets from
$\Phi,\widehat{\Phi}$ of weights $-\eta^c,-\eta^{c+1}$. The $d+1$ baryons
$\epsilon_L\epsilon_R\widehat{\Phi}^{d-i}\Phi^{\,i}$ freely generate the invariants
of the bifundamentals. Their weights are $\eta^{c+i}$, giving
\begin{equation}
 \mathcal I_C=(1-\eta^{c})(1-\eta^{c+1})\prod_{i=0}^{d}
 \frac{1}{1-\eta^{c+i}}=\prod_{i=2}^{d}\frac{1}{1-\eta^{c+i}},
\end{equation}
as expected for freely generated Coulomb branches of dimensions
$4,\ldots,n+3$ for $\Et$ and $3,\ldots,n+2$ for $\Eu$. The two
singlets implement the F-terms of $\Phi$ and $\widehat{\Phi}$ that remove $U_0$
and $U_1$. The derivation uses no infrared data.

\paragraph{Twisted families.}
For the twisted quivers we can test the first few dimensions by
expanding the single-node integrals. In particular, we can compare $\cT_2[C_5\,A_1]$ with
$\cT_1[C_5]$ across the Higgs flow. The last two examples distinguish this loss from the appearance of a
new primitive generator in the even sequence.
\[
 \begin{aligned}
 \mathcal I_C(\cT_1[C_3\,A_1])&=1+\eta^4+O(\eta^6),&
 \mathcal I_C(\cT_2[C_5\,A_1])&=1+\eta^4+\eta^6+O(\eta^7),\\
 \mathcal I_C(\cT_1[C_5])&=1+\eta^6+O(\eta^7),\\
 \mathcal I_C(\cT_1[C_4])&=1+\eta^3+\eta^6+O(\eta^7),&
 \mathcal I_C(\cT_2[C_6])&=1+\eta^4+\eta^6+\cdots .
 \end{aligned}
\]
In the $E_6$ theory $\cT_1[C_4]$, the term $\eta^6$ is the square of
the dimension-three generator. There is no term at dimension four.
At rank two there is one generator of dimension four, consistent
with the primitive baryon of section~\ref{sec:toperators}.
Identifying the operator itself requires information beyond its
multiplicity.

\acknowledgments
I used Astra 6.2 (OpenAI) and Claude Opus 5.5 and Claude Fable 5.2
(Anthropic) in the preparation of this work, and I take responsibility
for its content. I thank Anthropic for access to Claude through the
Claude Team plan for scientists.

\FloatBarrier
\appendix
\addtocontents{toc}{\protect\setcounter{tocdepth}{1}}
\pdfbookmark[0]{Appendices}{appendices-group}
\section{The \texorpdfstring{$\cN=2$}{N=2} SCFTs as trinions with regular punctures}\label{app:irdata}

To test the proposed Lagrangians in section~\ref{sec:udata} we need
independent values for the Coulomb dimensions and the effective
$n_v,n_h$. We obtain these from regular punctures, the dualities of
section~\ref{sec:gaugeIR} and magnetic quivers. We then
use Seiberg--Witten curves to fix the mass directions in
figures~\ref{fig:E7}, \ref{fig:E8} and~\ref{fig:Rzero}.

\subsection{Regular punctures and Coulomb spectra}\label{app:classS}\label{sec:fixtures}

Figure~\ref{fig:trinion} illustrates the punctures of table~\ref{tab:classS}~\cite{Gaiotto,GMN,CDTnil,tink,CDT,CDTtwD}.
For the Schur test in appendix~\ref{app:schur} we remove $2n+4$, $2n+2$ and $2n$
free half-hypermultiplets from the trinions for $\Ca$, $\Cb$ and $\Tc$, respectively.
\begin{figure}[H]
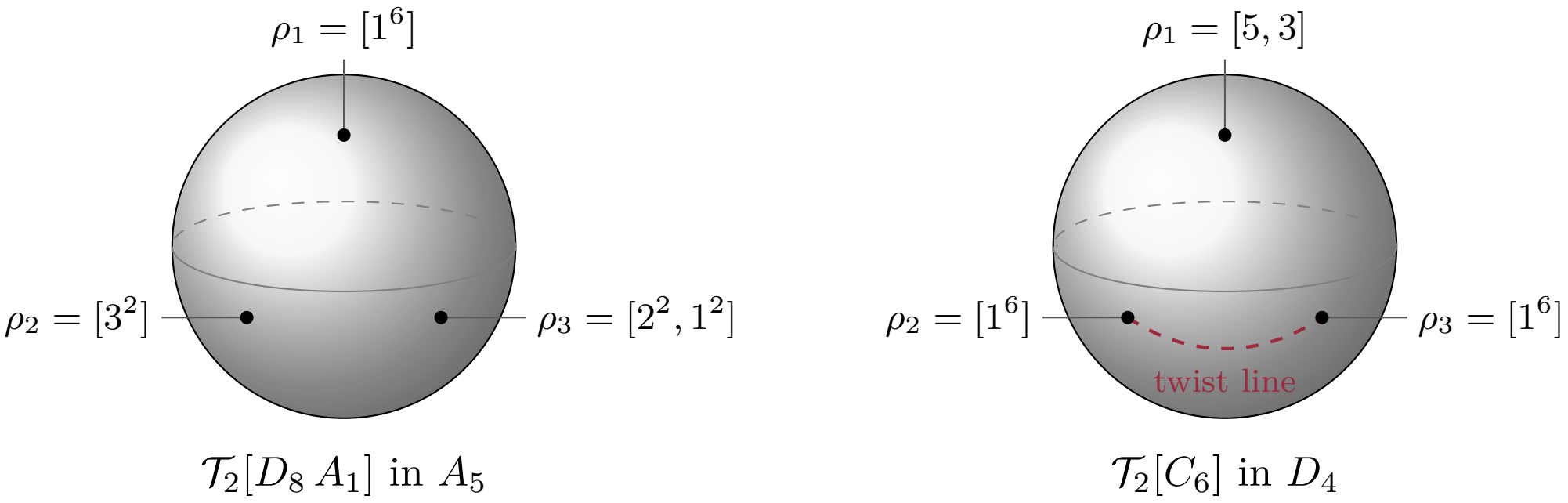
\centering
\begin{tabular}{@{}c@{\hspace{.36cm}}c@{}}
\TrinionSphere{0} & \TrinionSphere{1}\\[2pt]
\small $\cT_2[D_8\,A_1]$ in $A_5$ & \small $\cT_2[C_6]$ in $D_4$
\end{tabular}
\caption{Two rank-two examples with spectrum $(4,6)$. All three punctures
on the left are untwisted. On the right $\rho_1$ is untwisted and
the twist line joins $\rho_2$ and $\rho_3$.}
\label{fig:trinion}
\end{figure}
\begin{table}[!htbp]\centering\tabstyle
\begin{tabular}{@{}llll@{}}\toprule
Family & Type & Punctures & Remarks\\\midrule
$\Ea$ & $A_{2n+3}$ & $[1^{2n+4}]$, $[(n+2)^2]$, $[(n+1)^2,2]$ & \\
$\Eb$ & $A_{2n+1}$ & $[1^{2n+2}]$, $[(n+1)^2]$, $[n^2,1^2]$ & \\
$\Ec$ & $A_{2n}$ & $[1^{2n+1}]$, $[n^2,1]$, $[n^2,1]$ & \\
$\Et$ & $A_{n+2}$ & $[n+1,2]$, $[1^{n+3}]$, $[1^{n+3}]$ & \\
$\Eu$ & $A_{n+1}$ & $[n,1^2]$, $[1^{n+2}]$, $[1^{n+2}]$ & \\\midrule
$\Ca$ & $D_{n+3}$ & $[2n+3,3]$, $[1^{2n+4}]$, $[2,1^{2n+2}]$ & and $n+2$ free hypers \cite[sec.~3.1.2]{OTZ}\\
$\Cb$ & $D_{n+2}$ & $[2n+1,1^3]$, $[1^{2n+2}]$, $[2,1^{2n}]$ & and $n+1$ free hypers \cite{SpinSW}\\
$\Cc$ & $A_{2n}$ & $[2n,1]$, $[1^{2n}]$, $[1^{2n}]$ & \\
$\Ta$ & $D_{n+2}$ & $[2n+1,3]$, $[1^{2n+2}]$, $[1^{2n+2}]$ & at $n=1$ also $A_2$ with three $[1^3]$\\
$\Tb$ & $D_{n+1}$ & $[2n-1,1^3]$, $[1^{2n}]$, $[1^{2n}]$ & $n\geq2$; at $n=1$, $A_1$ with four $[1^2]$\\
$\Tc$ & $A_{2n}$ & $[2n,1]$, $[1^{2n}]$, $[2,1^{2n-2}]$ & proposed, with $n$ free hypers \cite{DEtw}\\\bottomrule
\end{tabular}
\caption{The 6d $(2,0)$ theory and Nahm partitions for each family.
Exponents denote repeated parts. In the lower block the last two
partitions in the third column label twisted punctures. For $\Ca$ the $n+2$ free hypers form a single
half-hypermultiplet in the fundamental of $\Sp(2n+4)$.}\label{tab:classS}
\end{table}

For the five untwisted families, let $h_d(\rho)$ be the row of the
$d$-th box of the transposed Nahm partition, read row by row. The
pole order of the degree-$d$ differential is $p_d=d-h_d$. Riemann--Roch
gives the multiplicity of Coulomb generators of dimension $d$,
\begin{equation}
 \operatorname{mult}(d)=\max\!\left(0,1-2d+\sum_{i=1}^3 p_d(\rho_i)\right).
 \label{eq:rr}
\end{equation}
For example, the puncture $[2^2,1^2]$ of $\cT_2[D_8\,A_1]$ transposes
to $[4,2]$. Boxes two through six lie in rows $(1,1,1,2,2)$, giving
$(p_2,\ldots,p_6)=(1,2,3,3,4)$. The other two punctures give
$(1,2,3,4,5)$ and $(1,1,2,2,3)$, so~\eqref{eq:rr} leaves generators
of dimensions four and six. Closing $[2^2,1^2]$ to $[2^3]$ lowers
only $p_4$, from three to two. At any rank the closure
$[(n+1)^2,1^2]\to[(n+1)^2,2]$ in~\eqref{eq:drop} moves only the
fourth box and removes the quartic generator. The analogous
closure $[n,1^2]\to[n,2]$ for $\Eu$, $n\geq2$, moves only the
third box, removing the cubic generator.

For the two twisted families with an $A_1$ factor the $\cN=2$
dualities of table~\ref{tab:gaugeclose} give the spectra by removing
one quadratic Casimir from those of orthogonal SQCD. Closing $A_1$ in
the ungauged theory removes one quartic generator for $n\geq2$.
For $\Cc$, eq.~\eqref{eq:rgauges} leaves the
odd degrees $3,5,\ldots,2n+1$. In the proposed fixture for $\Tc$,
partially closing a full twisted puncture of $\Cc$ at level $2n+2$
replaces $2n+1$ by $n+\tfrac12$~\cite[sec.~2.1]{DEtw}. This accounts
for the spectra in table~\ref{tab:summary}, including multiplicities.

\subsection{Higgs branch dimensions from the magnetic quivers}\label{app:magnetic}

The magnetic quivers in figures~\ref{fig:E6}--\ref{fig:Rzero} and
\ref{fig:Cpage}--\ref{fig:Apage} give the Higgs branches of the
interacting sectors. For the untwisted families the ranks on each
arm are the numbers of boxes remaining after successively deleting
rows of its Nahm partition~\cite{BTX,CFHM,FHMZ}. For the twisted
families the double edges prescribe relative magnetic charges in the
monopole formula~\cite{CHZ,MQ,SfoldMQ}. The box indicates where we
remove the overall $\U(1)$. If the rank next to the box on its left
is one, that tail has one node. If it is zero, we omit the tail and
its double edge.

Let $\mathfrak g$ be the main flavor algebra in table~\ref{tab:summary}
before any low-rank enhancement. Set $\delta=1$ for the four families
with a residual $A_1$ in table~\ref{tab:gaugeclose} and $\delta=0$
otherwise. Summing the node ranks $r_i$ gives
\begin{equation}
 d_H=\dim_{\mathbb H}\mathcal H=\sum_i r_i-1
 =1+\delta+
 \begin{cases}
 r^2 & \mathfrak g=A_{2r-1},\\
 M(M-1)/2 & \mathfrak g=D_M,\\
 M(M+1)/2 & \mathfrak g=C_M .
 \end{cases}
 \label{eq:magdim}
\end{equation}
For $A_{2r-1}$ the center and the two full arms contribute
$r^2$. For $C_M$ the ranks $1,\ldots,M$ sum to $M(M+1)/2$.
In either case the remaining nodes contribute $2+\delta$.
For $D_M$ the center and full arm give $(M-2)(M-1)/2$ and the
two short arms give $M+1+\delta$. Each closure in
table~\ref{tab:gaugeclose} lowers $d_H$ by one at fixed $\mathfrak g$.
For instance, in~\eqref{eq:drop} at $n=1$ the ranks of one arm change
from $(4,2,1)$ to $(4,2)$, taking $d_H$ from $30$ to $29$.
Together, $n_h-n_v=d_H$ and $n_v=\sum_u(2\Delta_u-1)$~\cite{ST}
reproduce the effective numbers in tables~\ref{tab:uAnoms} and~\ref{tab:tAnoms}.

\paragraph{Free sectors.}
The magnetic quiver gives $d_H$ directly. A Lagrangian mirror of
the full trinion on a circle can also contain free twisted
hypermultiplets~\cite{Beratto,Kang,GW}. For example, for $\Ca$ the
central $\SO(2n+5)$ node contributes $n+2$ to the rank. The full
twisted tail contributes $(n+2)^2$, the partially closed tail
$(n+2)^2-(n+2)$ and the untwisted tail one. Removing $n+2$ free
twisted hypermultiplets from the total $2(n+2)^2+1$ gives
$2n^2+7n+7$, as in~\eqref{eq:magdim}.

For the proposed $\Tc$ fixture, partially closing one twisted puncture
of $\Cc$ subtracts $n$ quaternionic dimensions from $2n^2+n+1$.
The difference between $2n^2+1$ and the interacting dimension
$2n^2-n+1$ in~\eqref{eq:magdim} accounts for the $n$ free hypers of
table~\ref{tab:classS}. They appear explicitly for $n=2,3$ in
ref.~\cite[tables~2, 5]{DEtw}.

\subsection{The special unitary gauge theory limit of \texorpdfstring{$\Eu$}{T\_n[A(2n+3) A1]}}\label{app:unitarygauge}
We want to identify the mass direction along which $\Eu$ develops
an infrared-free $\SU(n+1)$ description with $2n+3$ flavors.
The class $\mathcal S$ curve gives a useful way to determine the
relative normalization of the two masses. We use the type-$A_{n+1}$
trinion with two full punctures. In
coordinates in which the Seiberg--Witten differential is $x\,dz/z$, up to
fixed mass periods, the spectral curve can be written as
$P_\infty(x)z^2-Q(x)z+P_0(x)=0$. The monic polynomials $P_0$ and
$P_\infty$ have degree $n+2$, and their combined roots are the $2n+4$
flavor eigenvalues $m_i$, with $\sum_i m_i=0$. The discriminant and the
leading terms of the middle coefficient are
\begin{equation}
 Y^2=Q(x)^2-4\prod_{i=1}^{2n+4}(x-m_i),\qquad
 Q(x)=2x^{n+2}+(e_2+w^2)x^n+\cdots ,
 \label{eq:unitgaugecurve}
\end{equation}
where $e_2=\sum_{i<j}m_im_j$ and $\pm w$ are the masses of the doublet of
the small flavor $\su(2)$. The form of $Q$ follows from the pole at
$z=1$. If $L$ is the sum of the masses of the boundary at zero, the sum
at infinity is $-L$, and the two shifted residues at $z=1$ are $-L\pm w$.
The coefficient of $x^n$ in $P_0+P_\infty$ is $e_2+L^2$; subtracting the
product $L^2-w^2$ of the two residues gives $e_2+w^2$. The remaining $n$
coefficients are independent Coulomb branch parameters \cite{tink,oldE7}.

We now put the first $2n+3$ roots at $m$ and the last at $-(2n+3)m$. In terms
of $\xi=x-m$, the coefficient of $\xi^n$ in $Q$ is $w^2-(n+2)^2m^2$, which
vanishes on the rays $w=\pm(n+2)m$. The $n$ lower coefficients can then
be written as those of a traceless $\SU(n+1)$ Coulomb branch polynomial,
\[
 P_{n+1}(\xi)=\xi^{n+1}+\sum_{j=2}^{n+1}u_j\,\xi^{n+1-j},
\]
and the exact curve for these masses is
\begin{equation}
 Y^2=\big[2\xi^{n+2}+(2n+4)m\,P_{n+1}(\xi)\big]^2
       -4\,\xi^{2n+3}\big[\xi+(2n+4)m\big].             \label{eq:Rboundary}
\end{equation}
For $|\xi|\ll |m|$, we divide by the analytic unit $[2\xi+(2n+4)m]^2$. The
normalized Coulomb branch term starts with $P_{n+1}^2$, and the
coefficient of the quark factor starts with $-4/[(2n+4)m]$. Splitting the
coincident roots gives the individual quark masses, and the differential
has light part $\xi\,dz/z$. This is the local curve of $\SU(n+1)$ SQCD with
$2n+3$ flavors and $b_0=-1$. As a check, for $n=2$ the flavor polynomial
is $\xi^7(\xi+8m)$ and the doublet mass is $w=\pm4m$.

\subsection{Mass flows of the orthogonal families from the type-\texorpdfstring{$D$}{D} curve}\label{app:orthflows}
The mass deformations of $\Eb$ and $\Ea$ in figures~\ref{fig:E7}
and~\ref{fig:E8}, including the relative coefficients of the masses,
follow from a single Seiberg--Witten curve. We use the realization of type
$D_r$ with two full punctures at $z=0,\infty$ and a third puncture at
$z=1$, with Nahm partition $[2r-3,1^3]$ for $\Eb$, $r=n+2$, and $[2r-3,3]$
for $\Ea$, $r=n+3$ \cite{OSSTY,GiacSQCD}. The $\mu_i$, $i=1,\ldots,2r$,
are signed masses of the rotation planes of $\so(4r)$, and $m_I$ is the
mass of the instanton symmetry of $\Eb$, normalized as in
figure~\ref{fig:E7}. With $X=v^2$, split the $2r$ masses into two groups of
$r$, and let $A_L$ and $A_R$ be the monic polynomials whose roots are the
corresponding $\mu_i^2$. The curve and the differential are
\begin{equation}
 zA_L(X)+z^{-1}A_R(X)=2P(X),\qquad
 F=A_LA_R=\prod_{i=1}^{2r}(X-\mu_i^2),\qquad \lambda=v\,d\log z ,
\end{equation}
and the discriminant is $P^2-F=XY^2$. The polynomial $P$ is monic of
degree $r$. Its constant term is fixed by the Pfaffian, $P(0)=-\prod_i\mu_i$,
so that $P(0)^2=F(0)$; reversing the chirality convention reverses the
sign of one mass. Write $P=X^r+aX^{r-1}+bX^{r-2}+\cdots$ and
$S_k=e_k(\mu_1^2,\ldots,\mu_{2r}^2)$. The vector residues $\pm m_I$ of the
puncture $[2r-3,1^3]$, and the constraint on the quartic pole of
$[2r-3,3]$, fix
\begin{equation}
\begin{aligned}
 \Eb:&\quad a=\tfrac12\big(m_I^2-S_1\big),\\
 \Ea:&\quad a=-\tfrac12S_1,\quad b=\tfrac12S_2-\tfrac18S_1^2 .
\end{aligned}
\end{equation}
The coefficients of $X,\ldots,X^n$ are the Coulomb branch parameters. Their
dimensions are $4,6,\ldots,2n+2$ for $\Eb$, and $6,8,\ldots,2n+4$ for
$\Ea$.

\paragraph{Symplectic chambers.} Tune $P_*=X^{n+1}H(X)$, so that all
Coulomb branch parameters vanish. The fixed coefficients give
\begin{equation}
\begin{aligned}
 \Eb,\ \mu=0:&\quad H=X+\tfrac12m_I^2,\qquad
   Y_*^2=m_I^2X^{2n+1}\big(X+\tfrac14m_I^2\big),\\
 \Ea,\ \mu=(M,0^{2n+5}):&\quad H=X^2-\tfrac12M^2X-\tfrac18M^4,\\
   &\quad Y_*^2=\tfrac1{64}M^6X^{2n+1}\big(8X+M^2\big).
\end{aligned}
\end{equation}
Restore the Coulomb branch parameters as
$P=P_*+H(0)\,X\sum_{j=1}^nu_{2j}X^{n-j}$ and keep the leading terms for
$|X|$ much smaller than the square of the heavy mass. Then
\begin{equation}
 X\,(Y/H)^2\simeq\Big[X\Big(X^n+\sum_{j=1}^nu_{2j}X^{n-j}\Big)\Big]^2
   -\gamma\,X^{N_f},
\end{equation}
with $\gamma=4/m_I^4$ and $N_f=2n+4$ for $\Eb$, and $\gamma=-64/M^6$ and
$N_f=2n+5$ for $\Ea$. This is the curve of $\cN=2$ $\Sp(2n)$ with
$N_f$ flavors \cite{OSSTY}, with Casimirs of dimensions $2,4,\ldots,2n$
and $b_0=2n+2-N_f=-2,-3$; splitting the light masses replaces $X^{N_f}$ by
the product of the light factors $X-\mu_i^2$. The first case is the flow
of appendix~\ref{sec:symflow}.

\paragraph{Interacting rays.} Two flows between the families appear in
the same way. In $\Eb$ with $\mu=(M,0^{2n+3})$ and $m_I\neq0$,
\begin{equation}
 F=X^{2n+3}(X-M^2),\qquad H=X+\tfrac12\big(m_I^2-M^2\big),\qquad
 Y_*^2=X^{2n+1}\Big[m_I^2X+\tfrac14\big(m_I^2-M^2\big)^2\Big].
\end{equation}
For $m_I^2\neq M^2$ one finds $\Sp(2n)$ with $2n+3$ flavors. On the rays
$m_I=\pm M$, $H(0)$ vanishes and the term that balances $P$ is $MX^{n+3/2}$,
from $\sqrt F$. The deformations $X^k/M$ then have dimensions $2n+3-2k$,
that is $3,5,\ldots,2n+1$, the Coulomb branch spectrum of $\Ec$: these are
the rays $m_I=\pm m_H$ of figure~\ref{fig:E7}. In $\Ea$ with
$\mu=(M_1,M_2,0^{2n+4})$ one finds
$H=X^2-\frac12(M_1^2+M_2^2)X-\frac18(M_1^2-M_2^2)^2$. For
$M_1^2=M_2^2=M^2$ this is $X(X-M^2)$, and with one massive factor in each
group $A_L=A_R=P_*=X^{n+2}(X-M^2)$. Dividing the curve by $X-M^2$ for
$|X|\ll|M|^2$ gives the massless curve of $\Eb$. Each variation $X^k$ of $P$
survives, and the dimensions drop from $6,\ldots,2n+4$ to
$4,\ldots,2n+2$ at the same rank: this is the flow
$K^1{}_1-K^2{}_2$ of figure~\ref{fig:E8}.

\paragraph{Special unitary chambers.} Let $d=m^2\neq0$ and $s=X-d$. A
cluster of $n+1$ colors at $v=\pm m$ requires $P_*=s^{n+1}G(s)$ with
$G(0)\neq0$, and the Pfaffian condition $P_*(0)^2=F(0)$ then fixes the
ratios of the masses.
\begin{itemize}
\item In $\Eb$, take $\mu_i^2=d$ for all $i$. Then $F=s^{2n+4}$, the
coefficient $a$ fixes $G=s+\frac12m_I^2$, and the Pfaffian condition reads
$\big(\frac12m_I^2-d\big)^2=d^2$. The root $m_I=0$ gives $G(0)=0$, so
$m_I=\pm2m$, and the sign of $P_*(0)$ fixes the last mass to $(-1)^nm$ when
the first $2n+3$ are $m$. These are $m'_I=\pm2m_H$ and $\Sigma'$ in
figure~\ref{fig:E7}.
\item In $\Ea$, take $\mu=m(1^{2n+5},\rho)$ and $w=\rho^2-1$. Then
$F=s^{2n+5}(s-wd)$, the coefficients $a$ and $b$ fix
$G=s^2-\frac12wds-\frac18w^2d^2$, and the Pfaffian condition reads
\begin{equation}
 \Big(1+\frac w2-\frac{w^2}{8}\Big)^2-(1+w)=\frac{w^3(w-8)}{64}=0 .
\end{equation}
The root $w=0$ gives $G(0)=0$, so $\rho^2=9$, and the sign of $P_*(0)$
gives $\rho=3(-1)^{n+1}$. This is $\Sigma'$ in figure~\ref{fig:E8}.
\end{itemize}
The exact curves at these points are
\begin{equation}
\begin{aligned}
 \Eb:&\quad P_*=s^{n+1}(s+2d),\qquad Y_*^2=4m^2s^{2n+2},\\
 \Ea:&\quad P_*=s^{n+1}\big(s^2-4ds-8d^2\big),\qquad Y_*^2=64m^6s^{2n+2}.
\end{aligned}
\end{equation}
Put $\xi=s/(2m)$, so that $v=m+\xi+O(\xi^2/m)$ on the positive branch,
subtract the fixed mass period $m\,d\log z$ from $\lambda$, and change
coordinates on the Coulomb branch as
$P=P_*+\frac{G(0)}{d}\,X\sum_{j=2}^{n+1}(2m)^ju_js^{n+1-j}$, which keeps
$P(0)$ fixed. The rescaled discriminant
$y^2=(P^2-F)/[G(s)^2(2m)^{2n+2}]$ becomes
\begin{equation}
 y^2\simeq\Big[\xi^{n+1}+\sum_{j=2}^{n+1}u_j\xi^{n+1-j}\Big]^2
   -\gamma\,\xi^{N_f},
\end{equation}
with $\gamma=1/m^2$ for $\Eb$ and $\gamma=-1/m^3$ for $\Ea$. This is the curve of $\cN=2$ $\SU(n+1)$ with $N_f=2n+4$ and $2n+5$ flavors, with
$b_0=-2$ and $-3$. Together with the chamber of $\Eu$
in~\eqref{eq:Rboundary}, with $b_0=-1$, this accounts for the three special
unitary chambers of the untwisted families.

The excluded roots also have a meaning. At $m_I=0$ in $\Eb$, or $w=0$ in
$\Ea$, one has $P_*=s^r$ and $P_*^2-F$ vanishes identically, so all $r$
colors collide at $v=\pm m$. The sign of $P_*(0)$ then fixes the last mass
to $(-1)^{n+1}m$ in $\Eb$ and to $(-1)^nm$ in $\Ea$. These are the masses
of the deformations $\tr(\Sigma K)$ toward the unitary families $\Eu$ and
$\Et$ in figures~\ref{fig:E7} and~\ref{fig:E8}.

\FloatBarrier
\section{Superconformal indices}\label{app:index}

The unrefined Schur test is common to all eleven families through
$q^8$ at $n=1,2$ (appendix~\ref{app:schur}). Table~\ref{tab:tests}
summarizes further tests. The last part of this appendix derives the
coefficient of the extra supercurrent at general rank.

\begin{table}[H]\centering\small
\newcommand{\untested}{\textcolor{black!60}{\textendash}}
\renewcommand{\arraystretch}{1.26}\setlength{\tabcolsep}{2pt}
\begin{tabular*}{\linewidth}{@{\extracolsep{\fill}}lccccccc@{}}
\toprule
& \multicolumn{3}{c}{Flavored Schur} & Full index &
\multicolumn{2}{c}{Coulomb} & Higgs\\
\cmidrule(lr){2-4}\cmidrule(lr){5-5}\cmidrule(lr){6-7}\cmidrule(l){8-8}
Family & $n=1$ & $n=2$ & $n=3$ & $n=1$ & $n=1$ & $n=2$ & $n=1$\\
\midrule
$\Ea$ & $q^6$ & $q^6$ & \untested & $\xi^{14}$ & $6$ & \untested & $\tau^4$\\
$\Eb$ & $q^6$ & $q^6$ & \untested & $x^{20}$ & \untested & \untested & \untested\\
$\Ec$ & \untested & \untested & \untested & $x^{20}$ & \untested & \untested & \untested\\
\midrule
$\Et$ & \untested & $q^5$ & $q^4$ & $x^{11}$ & \multicolumn{2}{c}{Exact for all $n$} & \untested\\
$\Eu$ & $q^8$ & $q^8$ & \untested & \untested & \multicolumn{2}{c}{Exact for all $n$} & \untested\\
\midrule
$\Ca$ & $[q^{3/2}], [q^2]$ & $[q^2], [q^{5/2}]$ & \untested & \untested & $6$ & \untested & \untested\\
$\Cb$ & $[q^{3/2}]$ & $[q^{5/2}]$ & \untested & \untested & $5$ & $6$ & \untested\\
$\Cc$ & $[q^{3/2}]$ & $[q^{5/2}]$ & \untested & \untested & \untested & \untested & \untested\\
\midrule
$\Ta$ & \untested & \untested & \untested & $\xi^{24}$ & $6$ & $1+\eta^4+\eta^6+\cdots$ & $\tau^{24},\,\tau^{12}$\\
$\Tb$ & \untested & \untested & \untested & \untested & \untested & \untested & \untested\\
$\Tc$ & \untested & \untested & \untested & \untested & \untested & \untested & \untested\\
\bottomrule
\end{tabular*}
\caption{Additional tests by rank $n$. Coulomb bounds give the highest
$\Delta$ checked. Powers of $q,x,\xi,\tau$ give the order reached,
$[q^a]$ a single coefficient and a dash an untested case.}\label{tab:tests}
\par\vspace{4pt}
\begin{minipage}{\linewidth}\small
\textit{Flavored Schur.} The fugacity $\ell$ cancels for $\Ea,\Eb$ and
$x_\star$ for $\Eu$. For $\Et$ we test three flavor points at $p=0$.
The bracketed coefficients are full flavor characters.\par
\textit{Full index.} We test one flavor point for $\Ea$ and three each for $\Eb,\Ec$.
For $\Et$ we compare with ref.~\cite{oldE7} and for $\Ta$ with GHLS1.\par
\textit{Higgs limit.} With $t=\tau^2$, the two bounds for $\Ta$ correspond
to unit flavor fugacities and three regular points on the flavor torus, respectively.
\end{minipage}
\end{table}

We use different expansions of the same trace~\eqref{eq:full-index}
to separate the protected sectors. For the full index $s=\sqrt{p/q}$
keeps track of spin and $v$ resolves the remaining R-charge dependence.
Table~\ref{tab:gradings} collects our choices of variables.
\begin{table}[H]\centering\small\renewcommand{\arraystretch}{1.2}
\begin{tabular}{@{}lll@{}}\toprule
Quantity & Variables & Specialization or grading\\\midrule
Full index & $x,s,v$ & $p=x^3s,\ q=x^3/s,\ t=x^4/v$\\
Full index & $\xi,s,v$ & $p=\xi^3s,\ q=\xi^3/s,\ t=\xi^2/v$\\
Schur & $q,y$ & $t=q,\ p=q^b y$\\
Higgs & $\tau$ & $p,q\to0,\ t=\tau^2$\\
Coulomb & $\eta,s$ & $t\to0,\ pq/t=\eta,\ p/q=s^2$\\
Extra supercurrent & $z,w,s$ & $z^2=pq/t,\ w^2=t,\ p=zws,\ q=zw/s$\\\bottomrule
\end{tabular}
\caption{Index variables, specializations and expansion parameters.}\label{tab:gradings}
\end{table}

\subsection{The gauge integrals of the untwisted quivers}\label{app:uintegrals}
We take limits and project onto flavor representations directly in the UV.
A chiral field of flavor weight $f$ contributes one elliptic gamma function
per gauge weight $z^\lambda$, with $u=(pq/t)^{r/2}t^{I_3}f\,z^\lambda$.
Our conventions are
\begin{align}
 \Gamma(u;p,q)&=\prod_{i,j\geq0}
            \frac{1-p^{i+1}q^{j+1}/u}{1-p^iq^ju},\\
 d\nu_G(z)&=\frac{\kappa^{\rank G}}{|W_G|}
       \prod_{a=1}^{\rank G}\frac{dz_a}{2\pi\mi z_a}
       \prod_{\alpha\in\Phi(G)}\frac{1}{\Gamma(z^\alpha;p,q)},\qquad
 \kappa=(p;p)_\infty(q;q)_\infty .                             \label{eq:measure}
\end{align}
We separate the poles by contours in a domain of convergence and
continue meromorphically elsewhere. For negative trial charges the
integrated product may have a regular expansion even when the
individual gamma functions do not.

For the two unitary quivers the measure is the product of two
$\SU(n+2)$ measures. Tables~\ref{tab:chTwo} and~\ref{tab:chTwoDef}
give the weights. For $\Eu$ we include $x_\star^{X_\star}$ in $f$.

For the three-node quivers $Z,H,U,F,L$ are the weight sets of the
defining representations of the color, symplectic, bottom, unitary flavor
and $2_{\rm fake}$ nodes, respectively, with $L=\{\ell,\ell^{-1}\}$.
Products of sets are pairwise. In the common factors below $u_X$
contains only R-symmetry and abelian flavor fugacities.
\begin{align}
 K_{\rm ind}={}&\Gamma(u_A\wedge^2 Z^{-1},u_\Phi ZH,u_{\widehat{\Phi}}ZH,
      u_Q Z^{-1}F,u_{Q_d}Z^{-1}U,u_D Z)\nonumber\\
 &{}\times\Gamma(u_S HF^{-1},u_{S_d}HU,u_PF^{-1},u_{P_d}U),\\
 L_{\rm ind}={}&\Gamma(u_C ZL,u_{C_d} ZL,u_RF^{-1}L),
\end{align}
where $\Gamma$ of a list denotes the product over all entries. Keeping the
fugacity $c$ of $\U(1)_I$, with weights $\pm1$ on doublets, the integrals
for the middle and the top families are
\begin{align}
 {\cal I}_{\Eb}&=\Gamma(tc^2,t,t/c^2)
      \int d\nu_Z\,d\nu_H\,d\nu_U\ K_{\rm ind} L_{\rm ind}
                    \Gamma(u_{R_d}UL),\\
 {\cal I}_{\Ea}&=\Gamma(t^2)
      \int d\nu_Z\,d\nu_H\,d\nu_U\ K_{\rm ind} L_{\rm ind}
                    \Gamma(u_{R_d}UL),
\end{align}
with the ranks and the charges appropriate to each line. The second
line is obtained on the $M_-$ locus, where $R_d$ stays light and the
flipper $M=M_+$, with $2I_3=4$, contributes $\Gamma(t^2)$. For $\Ec$, set $U=\{1\}$,
drop $L_{\rm ind}$ and the bottom integration, and multiply by the
contribution of the baryon flipper, with the charges of
table~\ref{tab:chEc}. The weight of the flipper is $t$ at trivial
flavor holonomy.

\subsection{The single-node integrals}\label{app:tintegrals}
We use the $x$ grading of table~\ref{tab:gradings} and include the gauge
weights in $u$ as above. For both parities the top row uses the shifted
charges after Higgsing, the middle and bottom rows those of
figures~\ref{tab:midcharge} and~\ref{tab:chend}, respectively.
Writing $f$ for the sum of the single-letter indices, we factor out
the Haar measure and obtain the integrand
\begin{equation}
 \PE[f]=\exp\!\left[\sum_{j=1}^\infty \frac{f(p^j,q^j,\ldots)}{j}\right],
 \qquad f_\chi(u)=\frac{u-pq/u}{(1-p)(1-q)} ,
\end{equation}
and the vector multiplet contributes
$[-p/(1-p)-q/(1-q)]\chi_{\rm adj}$. We use a positive grading (for
example, the substitution $v\mapsto xv$ for $\cT_1[C_{3}\,A_1]$) and keep
the independent $v$ weight, so that the original degree can be recovered.
We then project onto the trivial color character, keeping the characters
of the symplectic flavor, instanton and spin groups. Inserting the formal
tag on $A$ before the plethystic exponential gives the polynomials of
table~\ref{tab:pftag}. A direct expansion of the constant term with the $\SU(4)$
Weyl measure, with the physical fugacities set to one, also gives zero for
the coefficient of $x^7v^2$.

\subsection{Independent computations for the SCFTs}\label{app:independent}
For an untwisted sphere of type $A$ the Schur index is a sum over dominant
weights \cite{SchurTQFT}. Decompose the adjoint under the $\su(2)$
embedding of the puncture as $\bigoplus_j V_j\otimes R_j$, where $V_j$ has
spin $j$. For puncture fugacities $a$ one can take the wave functions
\begin{equation}
 \psi_{\lambda,\rho}(a)=
   \chi_\lambda(aq^{\rho(\sigma_3)/2})\,
   \PE\!\left[\sum_j\frac{q^{j+1}}{1-q}\chi_{R_j}(a)\right].
\end{equation}
Multiply the three wave functions, divide by the wave function of the
principal puncture, and sum over $\lambda$; the vacuum term fixes the
overall normalization. For the exceptional rank-one SCFTs, a
complementary determination of the full index couples each trinion to a
conformal vector multiplet \cite{AS,AW,oldE7,E6index}. The Lagrangian
sides of these dualities include $\SU(3)$ with six fundamentals for $E_6$
and $\Sp(4)$ with six fundamentals for $E_7$. For $E_8$ one duality frame
uses $\Sp(6)$ with eleven fundamental half-hypermultiplets and one
half-hypermultiplet in $\wedge^3_0\mathbf6$; the dual gauges an $\Sp(4)$
subgroup of $E_8$. A second comparison gauges $\SU(5)$ and uses the
independent $\SU(6)$ frame. In each case the index of the gauged SCFT is
the projection onto invariants of the gauged subgroup of the product of
the unknown $E_8$ index with the contribution of the vector multiplet, and
it equals the gauge integral of the Lagrangian side. Writing the unknown
index order by order as a combination of $E_8$ characters with
undetermined coefficients, the comparison fixes the coefficients, as was
done for $E_6$ in ref.~\cite{E6index}. Table~\ref{tab:extent} distinguishes the
reconstruction of truncated characters from the direct integration.

\begin{table}[H]\centering\tabstyle
\begin{tabularx}{\linewidth}{@{}lL L@{}}\toprule
Rank-one SCFT & Computation & Extent of the comparison\\\midrule
$E_6,E_7$ & Direct integral of the Lagrangian against the SCFT & Through
$x^{20}$ at three specializations, including two nontrivial values of
$\ell$ for $E_7$\\
$E_8$ & Exceptional characters from conformal gaugings & Through
$x^{20}$. The second gauging tests the coefficients at trivial commuting
flavor holonomy\\
$E_8$ & Direct integral of the Lagrangian & Through
$\xi^{14}$ at one flavored point. Further sampled monomials $x^k v^b$
satisfy $k\le20$ and $k+2b\le16$\\
$E_6,E_7,E_8$ & Unflavored Schur index against the modular differential
equation \cite{MLDE} & Through $q^6$\\\bottomrule
\end{tabularx}
\caption{Orders and refinements of the rank-one exceptional checks.
Evaluations at finitely many values of the fugacities are polynomial tests
at those points.}
\label{tab:extent}
\end{table}

The Schur and Higgs gradings distinguish two familiar $E_8$ coefficients:
at order $q^2$ the Schur index gives $27249$, while the Higgs branch
coefficient at dimension four is $27000$, see eq.~\eqref{eq:joseph}.

The twisted class $\mathcal S$ trinions give independent Schur indices for
the SCFTs. For the middle and top rows of the even twisted sequence,
the sum involves two maximal twisted punctures and the untwisted puncture
described in section~\ref{sec:tslices}.

\subsection{Comparisons at finite order and the Higgs limit}\label{app:compare}
The full index lets us check the flavor representations of
the Higgs branch operators and the dimensions of the Coulomb
branch generators in the same expansion. For the rank-one
exceptional theories we can compare the gauge integrals with a
reconstruction from conformal gaugings \cite{AS,AW}. We use
\begin{equation}
       p=x^3s,\qquad q=x^3/s,\qquad t=x^4/v ,
\end{equation}
with the monomial $u=(pq/t)^{r/2}t^{I_3}f$ for a scalar of flavor weight
$f$. At rank one, the index reconstructed in exceptional characters
through $x^{20}$ has its first moment map at $x^4/v$. The Coulomb branch
primaries of the $E_6$, $E_7$ and $E_8$ SCFTs appear at $x^6v^3$, $x^8v^4$
and $x^{12}v^6$, respectively. 

For $\cT_1[D_{5}\,U_1]$ and for the three-node quiver $\cT_1[D_{6}\,A_1]$, the
direct integrals agree with the reconstructed coefficients through
$x^{20}$, at three choices of flavor and angular fugacities.
We evaluate the coefficients modulo the prime $10^9+7$ to keep
intermediate expressions small and avoid rounding errors. These
are checks at selected points over a finite field. In the second
computation two points have a nontrivial $\xsu$ fugacity, probing
its predicted cancellation. A comparison of the full characters
would be stronger. For $\cT_1[D_{8}]$ the direct
comparison uses the Lagrangian of figure~\ref{fig:E8} and the grading
$t=\xi^2/v$, $p=\xi^3s$, $q=\xi^3/s$, and agrees through $\xi^{14}$ at one
flavored point. The full $x^{20}$ result for the $E_8$ SCFT comes from
conformal gaugings.

The $E_8$ integral fixes the entry left open by Imamura and Murayama
\cite[table~4]{IM}. At $q_{\rm IM}^5u_z^{-1}=x^{10}/v$ the correction
to their holographic index is $-1-\chi^F_4$ in their notation, as for
$E_6$ and $E_7$~\cite[appendix~F]{letter}.

At rank two a comparison of the full index at generic fugacities
remains open. For $\Et$ at rank one the
full index, with $p=x^3s$, $q=x^3/s$, $t=x^4/v$ and all the flavor
fugacities of $\SU(7)\times\U(1)_G$ kept, agrees through $x^{11}$ with the
index of the $E_7$ theory of ref.~\cite[eq.~(3.18)]{oldE7}, which provides
an independent check.

For the rank-one MN theories the Higgs branch is the reduced moduli
space of one instanton of the corresponding exceptional group
\cite{GNT,OneInst}. The operators at degree $2j$ form the irreducible
representation $V_{j\theta}$, where $\theta$ is the highest root
\cite{OneInst}. For $\Ta$ at rank one the Higgs integral reproduces
the dimensions of these $E_6$ representations through $j=12$.
For the rank-one $E_8$ theory we can make a more selective comparison.
The expected Hilbert series and the symmetric square of the adjoint are
\begin{equation}
 H_{E_8}(\tau)=1+248\,\tau^2+27000\,\tau^4+\cdots,\qquad
 \Sym^2\mathbf{248}=\mathbf1\oplus\mathbf{3875}\oplus\mathbf{27000}.
                                                               \label{eq:joseph}
\end{equation}
The singlet and the $\mathbf{3875}$ are the quadratic Joseph relations.
This gives a check of the identification of $M$ in
section~\ref{sec:moment-slice}. Under $\so(16)$ the $\mathbf{248}$
splits as $\mathbf{120}\oplus\mathbf{128}$, so its symmetric square
has two singlets. The $\mathbf{3875}$ branches as
$\mathbf{135}\oplus\mathbf{1820}\oplus\mathbf{1920}$~\cite{Slansky}.
Removing the Joseph relations leaves exactly one $\so(16)$ singlet
in the $\mathbf{27000}$, as expected for $M\propto\mu_{\so(16)}^2$.

In
the grading of the full index these Higgs branch coefficients appear at
$x^4/v$ and $x^8/v^2$. The microscopic check has been carried out in the
companion letter \cite{letter}. In the Higgs limit, $p,q\to0$ with
$t=\tau^2$ fixed, the Haar projection of the integral for $\Ea$,
with the complete $\SU(8)\times\U(1)_O$ torus of the same rank as $E_8$,
reproduces eq.~\eqref{eq:joseph} through $\tau^4$ coefficient by
coefficient. The singlet and the $\mathbf{3875}$ are therefore absent, and
the subtraction at the identity reads $30876-1-3875=27000$. This limit does
not test the decoupling of $\SU(2)_{\rm fake}$: all the elementary fields
charged under $\SU(2)_{\rm fake}$ have $r=1$ and drop out of it. The
cancellation of the $\SU(2)_{\rm fake}$ weights is a separate test, which
requires a limit in which charged letters survive. It holds through order
$x^3$ in the full index \cite{letter} and through order $q^6$ in the Schur
limit (appendix~\ref{app:schur}).

\subsection{Schur indices at ranks one and two}\label{app:schur}
We compare each of the 22 gauge integrals with an independent infrared
calculation in class $\mathcal S$. Tables~\ref{tab:schurone}
and~\ref{tab:schurtwo} display the first coefficients.
\paragraph{The gauge integrals.} We set $t=q$ and $p=q^by$ in the
integrals of appendices~\ref{app:uintegrals} and~\ref{app:tintegrals}, with
$b>0$ and $y$ a formal variable. A scalar of charges $(r,I_3)$ and flavor
weight $f$ contributes the letter $q^{br/2+I_3}y^{r/2}f$, and its conjugate
fermion the letter $-q^{b(1-r/2)+1-I_3}y^{1-r/2}f^{-1}$, both multiplied by
the derivative factor $1/[(1-q^by)(1-q)]$. The vector multiplet contributes
$-[q^by/(1-q^by)+q/(1-q)]\chi_{\rm adj}$. For a value of $b$ such that
all these letters have positive degree, each order in $q$ is a finite
computation. Clear the denominators of the exponents with $X=q^{1/L}$.
For the signed letter index $\sum_a L_a X^a$ and its plethystic
exponential $\sum_m P_m X^m$, logarithmic differentiation gives
\begin{equation}
 P_0=1,\qquad mP_m=\sum_{d=1}^m P_{m-d}
 \sum_{a\mid d}a\,\psi_{d/a}(L_a),
\end{equation}
where $\psi_j$ raises every torus variable, including $y$, to power
$j$. We multiply in gauge characters by adding each weight to
$\lambda+\rho$, discarding singular weights and returning to the
dominant chamber with the Weyl sign before subtracting $\rho$.
The trivial character gives the Haar projection. At unit flavor
fugacities all powers of $y$ except the constant cancel through $q^8$.
Besides the values of $b$ in the tables we checked $b=1$ for $\Eu$
at both ranks and $b=5$ for $\Ea,\Eb$ at rank two through the same order.
At $b=2$ we also kept $y$ and the fake fugacity $\ell$ formal
simultaneously for $\Ea,\Eb$ through $q^6$ at both ranks. For $\Eu$
we kept $y$ and $x_\star$ formal at $b=2$, weighting each scalar by
$x_\star^{X_\star}$ with the charges of table~\ref{tab:chTwoDef}
and its conjugate fermion by the inverse. With all other flavor
fugacities set to one we find at $n=1,2$
\begin{equation}
 \mathcal I_{\Eu}^{\rm UV}(q^2y,q,q,x_\star)
 =\mathcal I_{\Eu}^{\rm class\ \mathcal S}(q,\mathbf1)
 \qquad\text{through }q^8 .
 \label{eq:starSchur}
\end{equation}
All nonconstant powers of $x_\star$ and $y$ cancel. Setting $p=0$
from the outset would lose this test, since every charged field has
$r=1$.

\paragraph{The infrared side.} The Schur indices of the SCFTs follow from
the class $\mathcal S$ trinions of table~\ref{tab:classS}. We use the
TQFT wave functions of refs.~\cite{GRRY1,GRRY2} for the untwisted punctures
of type $A$, of ref.~\cite{LPR} for type $D$ with twisted punctures, and of
ref.~\cite{BeemPeelaers} for twisted $A_{2n}$. The contribution of a
dominant weight starts at an order that is linear in its Dynkin labels,
which bounds the sum at each order. The realizations of $\Ca$, $\Cb$ and
$\Tc$ contain free hypermultiplets, and we divide by
$\PE[h\,q^{1/2}/(1-q)]$, where $h$ counts their half-hypermultiplets:
$h=2n+4$, $2n+2$ and $2n$, respectively. For $\Tc$ at $n=2$ this is the
mixed twisted $A_4$ trinion of ref.~\cite[table~2]{DEtw}. For
$\cT_2[C_4\,U_1]=R_{2,4}$ the series agrees through $q^4$ with eq.~(2) of
the same reference. For $\Tb$ at $n=1$ we use the Schur
integral of $\SU(2)$ with four flavors. At rank one the exceptional
series agree with the vacuum characters of the affine algebras
\cite{MLDE}.

\begin{table}[htbp]\centering\tabstyle\setlength{\tabcolsep}{4.5pt}
\begin{tabular}{@{}llrrrrrrrc@{}}\toprule
Family & SCFT & $q$ & $q^{3/2}$ & $q^2$ & $q^{5/2}$ & $q^3$ & $q^{7/2}$ & $q^4$ & $b$\\\midrule
$\Ea$ & $E_8$ & 248 & 0 & 27249 & 0 & 1821002 & 0 & 85118126 & $2$\\
$\Eb$, $\Et$ & $E_7$ & 133 & 0 & 7505 & 0 & 254885 & 0 & 6093490 & $2$\\
$\Ec$, $\Eu$ & $E_6$ & 78 & 0 & 2509 & 0 & 49270 & 0 & 698425 & $2$\\\midrule
$\Ca$ & $C_5$ & 55 & 132 & 1552 & 5984 & 34695 & 143296 & 636957 & $2$\\
$\Cb$ & $C_3A_1$ & 24 & 42 & 310 & 802 & 3284 & 8896 & 28704 & $1$\\
$\Cc$ & $C_2U_1$ & 11 & 10 & 72 & 90 & 391 & 550 & 1778 & $1$\\
$\Ta$ & $E_6$ & 78 & 0 & 2509 & 0 & 49270 & 0 & 698425 & $2$\\
$\Tb$ & $D_4$ & 28 & 0 & 329 & 0 & 2632 & 0 & 16380 & $1$\\
$\Tc$ & $H_2$ & 8 & 0 & 36 & 0 & 128 & 0 & 394 & $1$\\\bottomrule
\end{tabular}
\caption{Schur coefficients at $n=1$ with unit flavor fugacities.
Both frames of $E_7$ and all three of $E_6$ give the same series for
each theory. The last column gives $b$ in $p=q^by$.}\label{tab:schurone}
\end{table}
\begin{table}[htbp]\centering\tabstyle\setlength{\tabcolsep}{3.2pt}
\begin{tabular}{@{}llrrrrrrrc@{}}\toprule
Family & SCFT & $q$ & $q^{3/2}$ & $q^2$ & $q^{5/2}$ & $q^3$ & $q^{7/2}$ & $q^4$ & $b$\\\midrule
$\Ea$ & $D_{10}$ & 190 & 512 & 18127 & 88064 & 1250429 & 7627264 & 70337318 & $2$\\
$\Eb$ & $D_8A_1$ & 123 & 256 & 7614 & 27648 & 335702 & 1511424 & 11814405 & $2$\\
$\Ec$ & $D_7U_1$ & 92 & 128 & 4266 & 10112 & 136464 & 406272 & 3383268 & $2$\\
$\Et$ & $A_9$ & 99 & 252 & 4951 & 21504 & 186253 & 937452 & 5748635 & $2$\\
$\Eu$ & $A_7A_1$ & 66 & 140 & 2214 & 7728 & 55672 & 221508 & 1136571 & $2$\\\midrule
$\Ca$ & $C_7$ & 105 & 0 & 5581 & 1430 & 200271 & 126620 & 5459402 & $2$\\
$\Cb$ & $C_5A_1$ & 58 & 0 & 1725 & 396 & 35090 & 18612 & 549281 & $2$\\
$\Cc$ & $C_4U_1$ & 37 & 0 & 713 & 84 & 9546 & 2478 & 99845 & $2$\\
$\Ta$ & $C_6$ & 78 & 0 & 3524 & 0 & 111216 & 0 & 2693693 & $2$\\
$\Tb$ & $C_4A_1$ & 39 & 0 & 918 & 0 & 15094 & 0 & 192660 & $2$\\
$\Tc$ & $C_3U_1$ & 22 & 0 & 289 & 0 & 2710 & 0 & 20359 & $2$\\\bottomrule
\end{tabular}
\caption{Schur coefficients at $n=2$ with the conventions of
table~\ref{tab:schurone}.}\label{tab:schurtwo}
\end{table}

As a separate check, at rank one and $p=q^2$ we compared $\Cb$ with
a twisted $A_3$ trinion after removing one free hypermultiplet through
$q^7$ \cite{CDT,Beratto}. For $\Ca$ the $D_4$ trinion with punctures
$[3,2,2,1]$, $[3,2,2,1]$ and $[2,2,1^4]$ gives agreement through
$q^6$ after removing three free hypermultiplets
\cite[sec.~3.3.2]{CDtinkerD}.

For example, the last coefficient compared, $[q^8]\mathcal I$,
is $40655908880933$ for $\cT_1[D_8]$ and $136856882870289$
for $\cT_2[D_{10}]$.

At rank three the Schur integrals for $\Ta$ and $\Tb$ agree with
independent series through $q^5$. For $\Tc$ we checked independence
of $p$ at two values. The respective coefficients of $q,q^2,q^3$
are $(136,9334,435983)$, $(81,3337,94545)$ and $(56,1608,31848)$.
For $\Et$ the rank-three test at $p=0$ reaches $q^4$.
For $\cT_1[C_{1}\,U_1]$ the Schur index of $H_2$ is $\PE[8q/(1-q^2)]$
\cite{H2}, whose first nontrivial coefficient counts the eight $\su(3)$
currents. Appendix~\ref{app:pfaffian} uses a refinement of the
single-node integral to isolate the contribution of the even-color
Pfaffian.

\subsection{The supercurrent complex at arbitrary rank}\label{app:complex}
We explain the count in~\eqref{eq:supercurrentindex} and how to
identify the operator that contributes to it at tree level. Fix a spin
component $\alpha$ and take $\mathcal Q=\bar Q_{\dot-}$. The on-shell
relation $\bar D^2K_\alpha=0$ makes
$\Omega_\alpha=\bar Q_{\dot+}K_\alpha|$ a $\mathcal Q$-closed operator.
We want to know whether it survives after we divide out both
$\mathcal Q$-exact operators and total holomorphic derivatives.

\paragraph{The ingredients.}
We work with gauge-invariant local operators in the relative
holomorphic complex of ref.~\cite{SemiChiralBGK}, omitting the
constant ghost. Besides the scalar $\chi$ of each chiral multiplet we
need its fermionic partner $\beta_\chi=\bar\psi_{\chi,\dot+}$,
a covariant spacetime derivative $D=D_{\alpha\dot+}$ and the gaugino
$\lambda=\lambda_\alpha$ (the first derivative of the ghost).
We will see below that a term at $pt$ contains either one $D$ or one
$\lambda$. At this order $\mathcal Q$ acts at tree level by
$d=d_g+d_W$, where
\[
 d_g(D\chi)=\lambda\cdot\chi,\quad d_g(D\beta)=\lambda\cdot\beta,
 \qquad d_W\beta_\chi=W_\chi,\quad d_W(D\beta_\chi)=D W_\chi .
\]
Here $W_\chi=\partial_\chi W$. The dot includes the action of
each gauge node on the field. The other actions vanish in this
sector and gauge covariance implies $\{d_g,d_W\}=0$.
Both operations raise $h=\#\lambda-\#\beta$ by one. We call the space
at degree $h$, modulo total derivatives, $C^h$.

\paragraph{The two-node quiver for $E_7$.}
Consider the $\SU(3)_L\times\SU(3)_R$ quiver of
figure~\ref{fig:tildeR} and keep flavor singlets. The only matter
products that can contribute after removing total derivatives are
$Q_L \widehat{\Phi} Q_R$ and $\beta_\Phi \widehat{\Phi}$, with the indices contracted. For
instance, $\det \widehat{\Phi}$ gives only $D\det \widehat{\Phi}$ since a gaugino inserted
in the determinant would give a trace. We justify the list below.

In $Q_L \widehat{\Phi} Q_R$ we can differentiate any of the three factors.
The sum gives a total derivative, so we keep two choices,
$X_L=(D Q_L) \widehat{\Phi} Q_R$ and $X_R=Q_L \widehat{\Phi}(D Q_R)$. Acting with $d_g$
produces the two independent gaugino insertions
$Y_L=d_g X_L$ and $Y_R=d_g X_R$. In $\beta_\Phi\widehat{\Phi}$ we can keep
just one derivative, $Z=\beta_\Phi D \widehat{\Phi}$, and there are two insertions,
\[
 V_L=\beta_\Phi(\lambda_L \widehat{\Phi}),\qquad
 V_R=\beta_\Phi(\widehat{\Phi}\lambda_R^\tens).
\]
The contraction here is the one in~\eqref{eq:Kun}. Thus the entire
reduced complex has the form
\[
 \underbrace{\langle Z\rangle}_{C^{-1}}
 \ \xrightarrow{\ d\ }\
 \underbrace{\langle X_L,X_R,V_L,V_R\rangle}_{C^0}
 \ \xrightarrow{\ d\ }\
 \underbrace{\langle Y_L,Y_R\rangle}_{C^1}.
\]
The first map has rank one since $d_g Z$ contains $V_L+V_R$ up to
an overall sign. The second map has rank two already on $X_L,X_R$.
Consequently
\[
 \dim H^0=4-1-2=1,\qquad H^{-1}=H^1=0 .
\]
We can also see which combination survives. The only boundary
in degree zero contains the sum of the insertions. The difference
$V_L-V_R$ is odd under exchange of the gauge nodes and cannot
appear in this boundary. Its $d_W$ variation is cancelled by the
variation of $X_L-X_R$, with the sign fixed by~\eqref{eq:Kun}.
The cofactor term vanishes by tracelessness, exactly as in
section~\ref{sec:usupercurrent}. The resulting closed combination
is $\Omega_\alpha^{\rm un}$. This explains the sign in~\eqref{eq:oddcurrent}.

\paragraph{Why one derivative or one gaugino suffices.}
We now establish the restriction used in the example, including for
quivers with negative elementary R-charges. Let $K$ be the dimension
of the fundamental of the special unitary gauge group (either one in
the two-node unitary quivers). Write $j=2I_3$ and introduce
$z=\sqrt{pq/t}$, $w=\sqrt t$, so $p=zws$ and $q=zw/s$.
The two matter weights are
\[
 \chi:\ z^{r}w^{j},\qquad \beta_\chi:\ z^{2-r}w^{2-j}.
\]
A derivative or a gaugino contributes $p$ or $q$. The bosonic gauge
letter of weight $pq$ counts twice. Let $k$ count these powers of
$p$ and $q$ before the change of variables, excluding the matter
weights. The power of $s$ at $pt=zw^3s$ forces $k$ to be odd.
The matter must then supply powers $(1-k,3-k)$ of $(z,w)$.

For every family one can choose $\gamma>0$ so that every matter
letter has strictly positive degree $\gamma r+j$, where $r,j$ here
are its two exponents. We take $\gamma$ large for the untwisted
families. For the twisted ones we take $\gamma=2$ for $K\ge4$,
$3/2$ for the middle family at $K=3$ and $1$ for the bottom row at $K=2,3$.
This excludes $k\ge3$ and leaves precisely one derivative or gaugino
and matter of weight $t$. It also excludes higher spin characters
at this order. The other spin component follows by rotation.
At weight $t=w^2$ the same argument gives $k=0$.

At $pt$ we take singlets under all manifest flavor symmetries other
than $\U(1)_t$. At $t$ we will also need the adjoint of a chosen
nonabelian flavor factor, neutral under the remaining factors.
We remove derivatives of all gauge-invariant products at $t$
before computing the cohomology. The derivative is injective on
these nonconstant products since the differentiated fields are
independent variables.

\paragraph{The contributions common to all ranks.}
As in the example, we first keep the terms in $d$ that preserve the
number of $\beta$'s, namely $d_g$. We group operators by their
matter content. The labels $D,A,C$ in table~\ref{tab:dg} stand
for the orthogonal, unitary and twisted series. A mark on a factor means that we
differentiate that factor. The column $D'$ counts independent
placements of the derivative modulo the total derivative and $V$ counts
independent gaugino insertions. The map in each row is $d_g:D'\to V$.

\begin{table}[H]\centering\small\renewcommand{\arraystretch}{1.16}
\begin{tabular}{@{}llrrrl@{}}\toprule
Sector & Matter & $D'$ & $V$ & $\rank d_g$ & Independent marks or insertions\\\midrule
$D$ & $Q\widehat{\Phi}S$ &2&2&2& Mark $Q,S$ for the $\SU$ and $\Sp$ nodes\\
 & $A\widehat{\Phi}\widehat{\Phi}$ &1&1&1& Mark $A$ for the color node\\
 & $\beta_\Phi \widehat{\Phi}$ &1&2&1& Mark $\widehat{\Phi}$ for the sum of both actions\\\midrule
$A$ & $Q_L \widehat{\Phi} Q_R$ &2&2&2& Mark $Q_L,Q_R$ for nodes $L,R$\\
 & $\beta_\Phi \widehat{\Phi}$ &1&2&1& Mark $\widehat{\Phi}$ for the sum of both actions\\\midrule
$C$ & $SQQ$ &1&1&1& Mark one $Q$, contracting flavors with $J$\\
 & $\beta_A S$ &0&1&0& Opposite color symmetries\\\bottomrule
\end{tabular}
\caption{Independent derivatives and gaugino insertions at $pt$ modulo total derivatives.}\label{tab:dg}
\end{table}

For example, the orthogonal representative is, up to conventions
for the symplectic index,
\[
 \Omega^{\rm orth}_\alpha=
 \sum_i (Q^i \widehat{\Phi})D_\alpha S_i-\beta_\Phi \widehat{\Phi}\lambda^{\Sp}_\alpha .
\]
Its two terms come from the first and third rows. For $A\widehat{\Phi}\widehat{\Phi}$,
the contraction $\widehat{\Phi}J\widehat{\Phi}^\tens$ is antisymmetric and the variation
of $A$ against it is nonzero. An insertion on the $\Sp$ node
vanishes by symmetry. A different simplification occurs in the
twisted quivers. In $SQQ$ the flavor singlet vanishes because
$J$ is antisymmetric. Once a derivative distinguishes one $Q$
from the other, the singlet is nonzero and its variation gives the
unique adjoint contraction. For $\beta_A S$ that contraction is
available without a derivative. This remains true at $K=2$ in
figure~\ref{fig:Aprime}.

\paragraph{The surviving combination.} The last row of each group in table~\ref{tab:dg} has one more
gaugino insertion than independent derivatives. In the orthogonal
and unitary cases the image contains the sum of the two gauge
actions on $\widehat{\Phi}$. We may represent the remaining
direction by the $\Sp$ insertion in the orthogonal theory and by
the odd difference in the unitary theory. For the twisted quiver
$\beta_A S=0$ by symmetry, so the single insertion survives. The $d_W$ image is cancelled by the derivative term in $\Omega_\alpha$. In particular $\widehat{\Phi}^\tens A\widehat{\Phi}$ is antisymmetric and $(\mathrm{cof}\,\widehat{\Phi})_{a b'}(\lambda_L)^a{}_c \widehat{\Phi}^{c b'}=\det \widehat{\Phi}\,\tr\lambda_L=0$,
with the same identity on the right. The completed expressions are precisely the descendants of the proposed spinors.

\paragraph{Completeness for the unitary families.}
We now check that table~\ref{tab:dg} exhausts the possibilities.
We can ignore an elementary gauge-singlet flipper appearing on its
own, since only its total derivative can contribute. In the unitary
families $K=n+2$. All matter letters have $r\ge0$, so a product
at $t$ can use only letters with $r=0$. In $\Eu$ all these letters
are neutral under $X_\star$. Apart from the single
flippers, the letters with $j\leq2$ are listed in table~\ref{tab:unitletters}.
\begin{table}[H]\centering\tabstyle
\begin{tabular}{@{}lcccc@{}}\toprule
Letter & $\widehat{\Phi}$ & $\beta_\Phi$ & $Q_L$ & $Q_R$\\\midrule
$Kj$ & $2$ & $2K-2$ & $K-1$ & $K-1$\\\bottomrule
\end{tabular}
\caption{Unitary families. Weights of the $r=0$ letters for $K=n+2$.}
\label{tab:unitletters}
\end{table}
If $N_\chi$ counts occurrences of a letter $\chi$, invariance under
the centers of the two gauge groups requires
$N_{\widehat{\Phi}}-N_{\beta_\Phi}\equiv N_{Q_L}\equiv N_{Q_R}\pmod K$.
The total $Kj$ must be $2K$. With one $\beta_\Phi$ there is
room only for one $\widehat{\Phi}$ consistent with both centers. Without it
we obtain $Q_L \widehat{\Phi} Q_R$, $\det \widehat{\Phi}$ and, at $K=3$, cubic antibaryons.
The latter have no flavor singlet, while $\det \widehat{\Phi}$ drops out as
in the rank-one example. The flavor adjoint at $t$ is the
traceless meson. In the mass-deformed quiver $\Phi$ couples only
to the ordinary flavors, so $d_W\beta_\Phi$ has no contribution
from the starred flavor.

\paragraph{Orthogonal families.}
For $\Ea$, $\Eb$ and $\Ec$, respectively, let $K=2n+5,2n+3,2n+1$ and $a=(n+1)/K$. Table~\ref{tab:orthletters} lists the $r=0$ letters
with $j\leq2$ after excluding single flippers.
\begin{table}[H]\centering\tabstyle
\begin{tabular}{@{}lccccccc@{}}\toprule
Letter & $Q$ & $A$ & $\widehat{\Phi}$ & $b=\beta_\Phi$ & $S$ & $T=Q_d$ & $b_d=\beta_{S_d}$\\\midrule
$j$ & $a$ & $2a$ & $1-a$ & $1+a$ & $1$ & $a+\delta$ & $1+\delta$\\\bottomrule
\end{tabular}
\caption{Orthogonal families. Weights of the $r=0$ letters for $a=(n+1)/K$.}
\label{tab:orthletters}
\end{table}
Here $\delta=1$ for $\Ea$ and zero otherwise. The remaining
letters have positive $r$. The color center fixes the net number
of fundamental indices modulo $K$. Combining this constraint with
$j=2$ gives, for some integer $\ell$,
\[
 N_{\widehat{\Phi}}-N_b-N_Q-N_T-2N_A=\ell K,\qquad
 2=N_{\widehat{\Phi}}+N_b+N_S+N_{b_d}+\delta(N_T+N_{b_d})-\ell(n+1).
\]
For $\ell<0$ the second equation requires $n=1$. For $\ell>0$
the first equation gives $N_{\widehat{\Phi}}\ge\ell K$, hence
$\ell(K-n-1)\le2$. This leaves only $\Ec$ at $n=1,2$.
At $n=2$ the candidate $\widehat{\Phi}^5$ is odd under the symplectic center.
At $n=1$ direct enumeration of gauge invariants rules
out additional neutral singlets with a derivative or gaugino,
and additional neutral adjoints at $t$.

For $\ell=0$ the remaining abelian charges are particularly useful.
They are $q_I=N_T+N_{b_d}$ for $\Eb$ and
$q_z=-2(N_T+N_{b_d})$ for $\Ec$, excluding both $T$ and $b_d$.
In $\Ea$ these letters are doublets of the bottom gauge group
and cannot give a singlet or adjoint of that group at this degree.
Imposing flavor neutrality then gives the three orthogonal rows
of the table. The unique flavor adjoint at $t$ is the traceless
part of $Q\widehat{\Phi}S$.

\paragraph{Twisted families.}
Here $Q$ and $a_0=\beta_A$ have negative $r$. Their $(r,j)$ weights are
$(-1/K,1-e/K)$ and twice this, with $e=0$ in the bottom row and $e=1$
otherwise. For $K\ge6$ a unit of negative $r$ costs at least $K-3$
units of the positive degree $2r+j$. The available degree is two,
so the total positive $r$ needed to balance these letters is at
most $2/(K-3)$. Only $S$ can contribute, since all other positive
$r$ are at least $1-1/K$.
After excluding single flippers we are left with $S^lQ^ma_0^p$,
where $2l=m+2p$ and $2l=2$. This gives the two universal rows
and a single flavor adjoint at $t$.

\paragraph{The two low-rank exceptions.}
For $K<6$ we can enumerate the possibilities directly.
One additional set occurs in $\cT_1[C_4]$ and one in
$\cT_1[C_2\,A_1]$. We keep only instanton singlets in the
second case. With $U=Q_{\star+}$ and $b_0=\beta_P$ the extra
products are
\[
\begin{array}{ll}
 K=5\ \text{top}:& Q^4 U,\ Q^2a_0 U,\ a_0^2 U,\\
 K=3\ \text{middle}:& C Q^4,\ C Q^2a_0,\ C a_0^2,\ Q^3 b_0,\ Q a_0 b_0 .
\end{array}
\]
These products enlarge the spaces of operators but give no extra
cohomology. To see the cancellations we first group terms by the
number of differentiated fields and then by the number of $b_0$'s.
Neither number can increase under $d$. The part $d_0$ preserving both
numbers pairs $a_0$ with $u=QJQ^\tens$ and $Da_0$ with $Du$.
For the singlets we can treat the symplectic contractions as
independent. At most four flavor vectors occur, whereas the first
relation already for $\Sp(4)$ requires six. With one derivative,
the symmetric part of $QJ(DQ)^\tens$ is unchanged by the pairing.

Every contraction, even one containing $b_0$, contains at least one
member of a pair. Define the reverse operation by
$\mathsf H(u)=a_0$, $\mathsf H(Du)=Da_0$ and zero on the remaining
variables, extending by the graded product rule. Then
$\{d_0,\mathsf H\}=N$, where $N>0$ counts factors belonging to
these pairs. A closed term $X$ of fixed $N$ is therefore
$d_0(\mathsf H X/N)$. This argument respects color projection and
the quotient by total derivatives. The two sets contribute no
cohomology already at the first step.

At $K=3$ the extra scalar adjoints are the four choices in $Q_{a(i}Y^a Z_{j)}$ with $Y$ the color dual of $a_0$ or $u$, and $Z=b_0$ or $CQ$. The same homotopy removes them.

\paragraph{Counting at arbitrary rank.}
Combining the gauge and superpotential actions gives the dimensions
and ranks in table~\ref{tab:chains}.
\begin{table}[H]\centering\small\renewcommand{\arraystretch}{1.2}
\begin{tabular}{@{}lrrrrl@{}}\toprule
Reduced flavor singlets & $C^{-2}$&$C^{-1}$&$C^0$&$C^1$ & Ranks of successive maps\\\midrule
Three orthogonal families &0&1&5&3& $0,1,3$\\
Two unitary families &0&1&4&2& $0,1,2$\\
Twisted, universal part &0&0&2&1& $0,0,1$\\
Twisted top, $K=5$ (total)&1&3&5&2& $1,2,2$\\
Twisted middle, $K=3$ (total)&3&7&7&2& $3,4,2$\\\bottomrule
\end{tabular}
\caption{Dimensions and differential ranks of the reduced singlet complex at $pt$. The last two rows include the universal terms.}\label{tab:chains}
\end{table}

In every row the kernel at degree zero has dimension one more
than the image of the previous map. All other cohomology groups
vanish. Thus $[\Omega_\alpha]$ spans $H^0$ at tree level, and the
Euler characteristic gives~\eqref{eq:supercurrentindex}.
As an independent check, we counted singlets at fixed $h$ by Haar
projection for $n=1,\ldots,10$. This reproduces the dimensions of
$C^h$ in table~\ref{tab:chains}, including both exceptions.

\paragraph{Formal perturbation theory.} We work in the relative complex of local operators with a symmetry-preserving regulator \cite{SemiChiralBGK,BudzikKulpLoops}. We organize the quantum differential by loop order, assuming that it preserves the commuting charges. The cohomology above has only degree zero. Every further differential is odd and preserves the commuting charges, so there is no class to pair with it. Equivalently, at each order the obstruction to correcting $\Omega$ lies in $H^1=0$ and the leading term cannot be a boundary. This proves existence of a formal lift, possibly with mixing. The same applies to the single adjoint at $t$. This argument allows corrections to the action of $\mathcal Q$ on products.

\paragraph{Acting with a flavor current.}
There is a useful way to probe the class without a choice of basis.
The background-field equation~\eqref{eq:backgroundcurrent} can be
expressed as the action of a linear mode of a flavor current
\cite{BomansWuTwist}. In this paragraph $z^\beta$ denotes a
holomorphic spacetime coordinate and $T$ a flavor generator.
At tree level a parameter $f(z)T$ with
$f(0)=0$ acts on $D_\alpha\chi$ at the origin by
$(\partial_\alpha f)T\chi$. Hence
\begin{equation}
 \mathsf J_T[z^\beta][\Omega_\alpha]=\delta_\alpha{}^\beta
 \begin{cases}
  [(Q^i \widehat{\Phi})(T S)_i] & \text{orthogonal},\\
  2[(T Q_L)^i \widehat{\Phi} Q_{Ri}] & \text{unitary},\\
  [S^{ab}Q_a^{\tens}JTQ_b] & \text{twisted}.
 \end{cases}\label{eq:supercurrentflavormode}
\end{equation}
These are adjoint mesons. The factor of two follows from the difference
in~\eqref{eq:Kun}, and $JT$ in the last line is symmetric. The mode
annihilates derivatives of singlets modulo derivatives, since its
commutator with a translation is a constant flavor transformation.

At weight $t$ in the adjoint sector, a harmonic state has $\rsc+2\bar j_3=4/3$ and
$\Delta=2-\bar j_3$. In the absence of a free sector unitarity
requires $\bar j_3=0$. The coefficient $+1$ therefore counts one
chiral adjoint of dimension two. The UV complex also contains a
single adjoint, and in all eleven families the meson is nonzero
on a classical F-flat configuration, as we show below.

If the mixed Ward identity extends to renormalized insertions and
a meson on the right of~\eqref{eq:supercurrentflavormode} has a
nonzero image in the IR chiral ring, then $[\Omega_\alpha]$ must
survive. Its harmonic representative has dimension three, spin
$(\tfrac12,\tfrac12)$ and $\rsc=4/3$. After removing derivatives
we obtain a nonzero primary projection of $K_\alpha$ in
$A_1\bar A_2[1;0]^{(1/3)}_{5/2}$ \cite{CDImult}. The absence of a
generalized Konishi anomaly does not by itself determine the
contact terms in the mixed Ward identity.

\paragraph{Classical test of the flavor mesons.}
One can check independently that the mesons in
eq.~\eqref{eq:supercurrentflavormode} are nonzero in the classical
chiral ring. It suffices to find F-flat configurations on which
the adjoint projections are nonzero. We set all unspecified fields
to zero.

In the orthogonal quivers write $h$ for the dimension of the defining
representation of the $\Sp$ node. Take the first $K$ rows of the flavor-by-color
matrix $Q$ and the first $h$ rows of $\widehat{\Phi}$ to be identity matrices.
Choose $S_{K+1}$ to pair nontrivially with the first row of $\widehat{\Phi}$.
There are more than $K$ flavors. Hence $QS=0$ in the $\Phi$ equation,
while the off-diagonal meson $(Q^1\widehat{\Phi})S_{K+1}$ is nonzero.

In the unitary quivers take $\widehat{\Phi}=\mathbf1_K$ and let $Q_L$ and $Q_R$ be
opposite unit frames supported on the first $K$ ordinary flavors.
The color contraction in the $\Phi$ equation cancels $\operatorname{cof} \widehat{\Phi}$,
using the normalization in section~\ref{sec:twonodemass}.
The flavor meson is proportional to a rank-$K$ projector on a larger
space and has a nonzero traceless part.

In the twisted quivers set $S=\operatorname{diag}(\mathbf1_{K-1},0)$
and let the first $K-1$ rows of $Q$ span a Lagrangian subspace in
flavor space. Then $QJQ^\tens=0$ and $Q^\tens S Q\ne0$. At the
top and in the middle choose $Q_{\star0}$ or one triplet component
to be $\mi e_K$ to cancel $\operatorname{cof} S$ in the $S$ equation.
In the bottom row $\phi=\det S=0$ suffices. These examples test the
classical F-term ideal. They leave open the infrared matching of
the renormalized mesons.

\FloatBarrier
\section{The orientifold sector \texorpdfstring{$\mathfrak q_{SO}$}{qSO}}\label{app:qso}

The fields $A$, $\Phi$, $\widehat{\Phi}$, $Q$ and $S$ of the quivers of
section~\ref{sec:untwisted} appear, with the same superpotential
couplings, in the Lagrangian of an $\cN=1$ SCFT introduced by Garc\'ia Etxebarria and Heidenreich
\cite{qSO}. It describes four NS5-branes that meet at an orientifold
fixed point of a brane tiling. We use the notation $\mathfrak q_{SO}$
of Garc\'ia Etxebarria, Heidenreich, Lotito and Sorout
(GHLS) \cite{GHLS}. In this appendix we write its deconfined Lagrangian in the
notation of this paper, show that the holomorphic shifts of
section~\ref{sec:uhidden} are symmetries of its superpotential, and
write explicitly the dualities that relate Lagrangians with different $F$. The fixed point has only $\cN=1$ supersymmetry,
so the argument for the hidden flavor currents does not rely on the
enhancement of supersymmetry.

\subsection{Lagrangian and charges}\label{app:qsolag}

\begin{figure}[!htbp]\centering
{\color{ruleink}\hrule height .55pt}\vspace{5pt}
\begin{tabular}{@{}c@{\hspace{.065\linewidth}}c@{}}
 $\mathfrak q_{SO}$ & GHLS1 for $\Ec$\\[4pt]
 \raisebox{-.5\height}{\resizebox{.422\linewidth}{!}{\QSO}}&
 \raisebox{-.5\height}{\resizebox{.393\linewidth}{!}{\EQ{0}}}
\end{tabular}\par\smallskip
{\color{ruleink}\hrule height .35pt}\vspace{4pt}
\begin{minipage}[t]{.49\linewidth}\centering\footnotesize
 \wdisplay{eq:wqso}{\begin{aligned}W={}&A\widehat{\Phi}\Phi+Q\Phi S\\&+PDQ+GDDA .\end{aligned}}
\end{minipage}\hfill
\begin{minipage}[t]{.49\linewidth}\centering\footnotesize
 \wrepeat{eq:w6}{\welow}
\end{minipage}\par\vspace{4pt}
{\color{ruleink}\hrule height .35pt}\vspace{4pt}
\begin{minipage}[t]{.49\linewidth}\centering\footnotesize
 \renewcommand{\irsusy}{\mathcal N=1}
 \symflow{\flines{\SU(M)\times\SU(M{+}4)_f\times\SU(F)_{\rm fake}\\{}\times\U(1)_B\times\U(1)_X\times\U(1)_O}}
 {\flines{\SU(M)\times\spin(2M{+}8)\\{}\times\U(1)_B\times\U(1)_X}}
\end{minipage}\hfill
\begin{minipage}[t]{.49\linewidth}\centering\footnotesize
 \symflow{\flines{\SU(2n+3)_f\times\U(1)_O\\{}\times\U(1)_z\times\U(1)_t}}
 {\flines{\spin(4n+6)_{4n+2}\\{}\times\U(1)_{z,16}}}
\end{minipage}\par\vspace{4pt}
{\color{ruleink}\hrule height .35pt}\vspace{3pt}
\begin{minipage}{.99\linewidth}
\cardhead{Chiral-ring generators of $\mathfrak q_{SO}$}\par\vspace{2pt}
\ringrow{Mesons}{$Q^i\widehat{\Phi}$ and $S_i$ give the vector of $\spin(2M+8)$ in the $\overline{\mathbf M}$ of $\SU(M)$.}
\ringrow{Spinor}{$\epsilon_c A^{(F+k-4)/2}Q^{M+4-k}$, with $P$ for $F=1$ or $G$ for $F=2$, form a chiral spinor of $\spin(2M+8)$.}
\ringrow{Singlets}{$\epsilon_c\epsilon_\ell \Phi^k\widehat{\Phi}^{M-k}D^F$, $0\leq k\leq M$, are neutral under $\U(1)_O$.}
\end{minipage}\par\vspace{2pt}
{\color{ruleink}\hrule height .55pt}
\caption{The orientifold sector \cite{qSO,GHLS} and its use in GHLS1.
To obtain the quiver on the right we set $M=2n$, $F=1$ and gauge
$\Sp(2n)\subset\SU(2n)$. The field $G$ is absent. We replace
$Q_d\Phi S_d$ by $Q_d\widehat{\Phi} S_d$ for one flavor and flip
$\mathcal A_0=\epsilon_c \widehat{\Phi}^{2n}D$ with $m$.}\label{fig:qso}
\end{figure}

The theory is labeled by two positive integers $M$ and $F$; its matter
content is given in table~\ref{tab:qso}.

\begin{table}[htbp]\centering\tabstyle
\begin{tabular}{@{}llccccl@{}}\toprule
Field & Representation & $R_0$ & $q_B$ & $q_X$ & $q_O$ & \cite{GHLS}\\\midrule
$A$ & $\wedge^2\bar c$ & $\tfrac{M+4}{2(M+F)}$ & $\tfrac{2}{M+F}$ & $0$ & $-\tfrac{M+4}{M+F}$ & $Z$\\
$\Phi$ & $c\,m$ & $1-\tfrac{M+4}{4(M+F)}$ & $-\tfrac{1}{M+F}$ & $-1$ & $\tfrac{M+4}{2(M+F)}$ & $A_2$\\
$\widehat{\Phi}$ & $c\,\bar m$ & $1-\tfrac{M+4}{4(M+F)}$ & $-\tfrac{1}{M+F}$ & $1$ & $\tfrac{M+4}{2(M+F)}$ & $A_1$\\
$Q$ & $\bar c\,f$ & $\tfrac{M+4}{4(M+F)}$ & $\tfrac{1}{M+F}$ & $0$ & $1-\tfrac{M+4}{2(M+F)}$ & $Y$\\
$S$ & $\bar m\,\bar f$ & $1$ & $0$ & $1$ & $-1$ & $\tilde\Phi_2$\\
$D$ & $c\,\bar\ell$ & $-\tfrac{M-4}{4F}-\tfrac{M+4}{4(M+F)}$ & $-\tfrac1F-\tfrac{1}{M+F}$ & $0$ & $-\tfrac{M(M+4)}{2F(M+F)}$ & $Q$\\
$P$ & $\bar f\,\ell$ & $2+\tfrac{M-4}{4F}$ & $\tfrac1F$ & $0$ & $\tfrac{M+4}{2F}-1$ & $P$\\
$G$ & $\wedge^2\ell$ & $2+\tfrac{M-4}{2F}$ & $\tfrac2F$ & $0$ & $\tfrac{M+4}{F}$ & $T$\\
\bottomrule\end{tabular}
\caption{Matter content of the deconfined Lagrangian of $\mathfrak
q_{SO}$. Here $c$, $m$, $f$ and $\ell$ denote the defining
representations of $\SU(M+F)_c$, $\SU(M)$, $\SU(M+4)_f$ and $\SU(F)_{\rm fake}$, and
$R_0$ is a trial R-symmetry. The last column gives the name of the field
in ref.~\cite{GHLS}.}\label{tab:qso}
\end{table}

The following properties are argued in refs.~\cite{qSO,GHLS}. In the
infrared $\SU(M+4)_f\times\U(1)_O$ enhances to $\spin(2M+8)$, embedded as
$\mathfrak u(M+4)\subset\so(2M+8)$. The symmetry $\SU(F)_{\rm fake}$ acts trivially,
and the parity of $F$ fixes the chirality of the spinor of
$\spin(2M+8)$ that contains the baryons. The two parities give
isomorphic fixed points, related by the outer automorphism of
$\spin(2M+8)$ \cite{GHLS}; appendix~\ref{app:qsoF} writes the
corresponding dualities explicitly. The
superconformal R-symmetry is
\begin{equation}
 \rsc=R_0+x_M\,q_X-\Big(\frac{M}{4}\,x_M^2+\frac13\Big)q_B ,     \label{eq:Rqso}
\end{equation}
where $x_M$ is the middle root of
$9Mx^3+9(M+4)x^2-3(3M+8)x-(M+4)=0$; for instance $x_2\simeq-0.124$. It
does not involve $q_O$.

We checked the statements about $\U(1)_O$ as follows. With the charges of
table~\ref{tab:qso} all 't~Hooft anomalies that are odd in $q_O$ vanish
for every $M$ and $F$:
\begin{equation}
 \Tr q_O=\Tr q_O^3=\Tr q_O\,U\,U'=0,\qquad U,U'\in\{R_0,q_X,q_B\},
\end{equation}
where the traces are over the fermions. This is necessary for $\U(1)_O$
to be a Cartan generator of a simple flavor group that commutes with the
other abelian factors, and it implies that $a$-maximization does not mix
the R-symmetry with $\U(1)_O$.

\paragraph{The role of the symplectic gauging.}
In figure~\ref{fig:qso} the fields $\widehat{\Phi}$ and $S_d$ transform in
the same representation of $\SU(M)$. The coupling $Q_d\widehat{\Phi} S_d$
becomes available once we gauge the symplectic subgroup, whose
invariant tensor $J$ contracts their indices. In GHLS1 this breaks
$\so(2M+8)$ to $\so(2M+6)\oplus\ue$ \cite{GHLS}.
For $\Eb$ and $\Ea$ we use $F=1$ and $M=2n+2,2n+4$, respectively.
The fields $\Phi,C$ form the fundamental of
$\SU(M)\supset\Sp(M-2)\times\xsu$. Here $Q_d$ is a doublet of the
additional $\SU(2)_g\subset\SU(M+4)_f$ and couples to both $\widehat{\Phi}$
and $C_d$, as explained in section~\ref{sec:umid}.

\subsection{Holomorphic symmetries and the currents of \texorpdfstring{$\so(2M+8)$}{so(2M+8)}}

With color indices $a,b$ and indices $m$, $i$, $x$ of $\SU(M)$,
$\SU(M+4)_f$ and $\SU(F)_{\rm fake}$, the superpotential~\eqref{eq:wqso} is
invariant under the shifts
\begin{equation}
 \delta A_{ab}=\epsilon_{ij}\,Q^i_aQ^j_b,\qquad
 \delta S_i^m=-\epsilon_{ij}\,Q^j_a\widehat{\Phi}^{a\,m},\qquad
 \delta P_i^x=-\epsilon_{ij}\,G^{xy}\,Q^j_aD^a_y ,              \label{eq:shiftqso}
\end{equation}
with $\epsilon_{ij}$ antisymmetric, off shell: the variation of $A\widehat{\Phi}\Phi$
cancels that of $Q\Phi S$, and that of $GDDA$ that of $PDQ$. These are the
shifts~\eqref{eq:shift}, with $\delta P=-\epsilon\,G(QD)$ in place of
$\delta R=-\epsilon\,(QC_d)$; they are not symmetries of the K\"ahler
potential. The parameter $\epsilon_{ij}$ has $q_O=-2$ and is neutral under
the superconformal R-symmetry~\eqref{eq:Rqso}. Each shift is independent
of the field on which it acts, so there is no generalized Konishi anomaly
\cite{CDSW}, and
\begin{equation}
 \mathcal J^{ij}=\bar A^{ab}Q^i_aQ^j_b
 -\bar S^{[i}_m\,Q^{j]}_a\widehat{\Phi}^{a\,m}
 -\bar P^{[i}_x\,G^{xy}\,Q^{j]}_aD^a_y                         \label{eq:Jqso}
\end{equation}
obeys $\bar D^2\mathcal J^{ij}=0$ on shell. At the fixed point it has
$\rsc=0$, $q_O=2$ and is in $\wedge^2f$; a scalar primary with $\rsc=0$
and this shortening has $\Delta=2$ and is the bottom component of a
conserved current multiplet. With the $(M+4)^2$ manifest currents these
operators and their conjugates add up to $(M+4)(2M+7)=\dim\so(2M+8)$. As
in section~\ref{sec:uhidden}, the ultraviolet theory contains
operators with the quantum numbers and the shortening of the missing
currents, and the enhancement requires that they do not vanish at the
fixed point. The holomorphic symmetries of $W_{\mathfrak q}$ form the
parabolic subalgebra $\mathfrak u(M+4)\ltimes\wedge^2$ of $\so(2M+8)$, and
the smallest reductive algebra that contains it is $\so(2M+8)$. The
argument of ref.~\cite{qSO} uses instead the dualities of
appendix~\ref{app:qsoF}, which embed $\U(M+4)_f$ in different ways.

\subsection{Dualities between different values of \texorpdfstring{$F$}{F}}\label{app:qsoF}

The orthogonal quivers use $\mathfrak q_{SO}$ with $F=1$.
To obtain other descriptions while keeping the symplectic and
$\SU(2)_g$ gauge groups as spectators, we need to track the flavor
charges as $F$ changes.

Refs.~\cite{qSO,GHqSO2,GHLS} relate the Lagrangians of
$\mathfrak q_{SO}$ with different $F$ by deconfinement dualities: shifts
of $F$ by even numbers give the same fixed point, and the two parities
give isomorphic fixed points, related by the outer automorphism of
$\spin(2M+8)$ \cite{GHLS}. Here we write the duality explicitly for any
$F\to F'$ at fixed $M$, as a chain of deconfinement, Seiberg duality and
reconfinement that generalizes the construction in figure~30 of
ref.~\cite{qSO}, and we give its action on all the abelian symmetries. To follow all the abelian symmetries we use a trial charge $q$
with $q(W)=2\rho$ and gaugino charge $\rho$,
\begin{equation}
 q(A)=2\zeta,\quad q(\Phi_m)=\rho-\zeta+\tau_m,\quad
 q(\widehat{\Phi}^m)=\rho-\zeta-\tau_m,\quad q(Q^i)=\zeta+w_i,\quad
 q(D_x)=d+z_x ,                                              \label{eq:qsotrial}
\end{equation}
where $\tau_m$, $w_i$ and $z_x$, with $\sum_xz_x=0$, are weights of
$\U(M)$, $\U(M+4)_f$ and $\SU(F)_{\rm fake}$. The charges of $S$, $P$ and $G$
follow from~\eqref{eq:wqso}, and the anomaly of the color group fixes
$Fd=2\rho-(M+2F)\zeta-\sum_iw_i$.

\paragraph{The chain.} Split the $M+4$ columns of $Q$ into a set $J$ that
stays elementary and a set $I$ that is composed. The chain is drawn in
figure~\ref{fig:qsochain}. One deconfines $A$ and $Q_I$ with a node
$\Sp(s)$, $s=2M+F+F'-|J|$, which requires $s>0$ and $F'-F\equiv|J|\bmod2$.
In frame~(c) this node has $s+4$ fundamentals and confines
\cite{IntPou}; the rows of $V$ in the Pfaffian vanish by the equations of
$\Psi$, $\xi$ and $\chi$, and one recovers~(a). The color group of~(c) has
$N_f=2M+F+F'$ flavors, and its Seiberg dual is~(d), after the massive pairs
$(\Phi Z,\widehat{\Phi} Z)$, $(\Phi Q_J,S_J)$, $(DQ_J,P_J)$ and $(\Psi Z,V)$ are integrated
out. In~(d) the symplectic node again has $s+4$ fundamentals; the fields
$\tilde D$, $P_I$, $G$ and $\eta$ pair with $zE$, $YE$, $EE$ and $YY$, the
Pfaffian has $F$ vanishing rows, and confinement gives~(b), with
\begin{equation}
 A'=zz,\quad Q'_I=zY,\quad S'_I=S_I,\quad P'_I=\xi,\quad G'=\chi ,
\end{equation}
while $Q'_J$, $D'$, $\Phi'$ and $\widehat{\Phi}'$ are the dual quarks of $Q_J$, $\Psi$,
$\widehat{\Phi}$ and $\Phi$, and $S'_J=\widehat{\Phi} Q_J$ and $P'_J=\Psi Q_J$ are mesons.

\begin{figure}[!htbp]
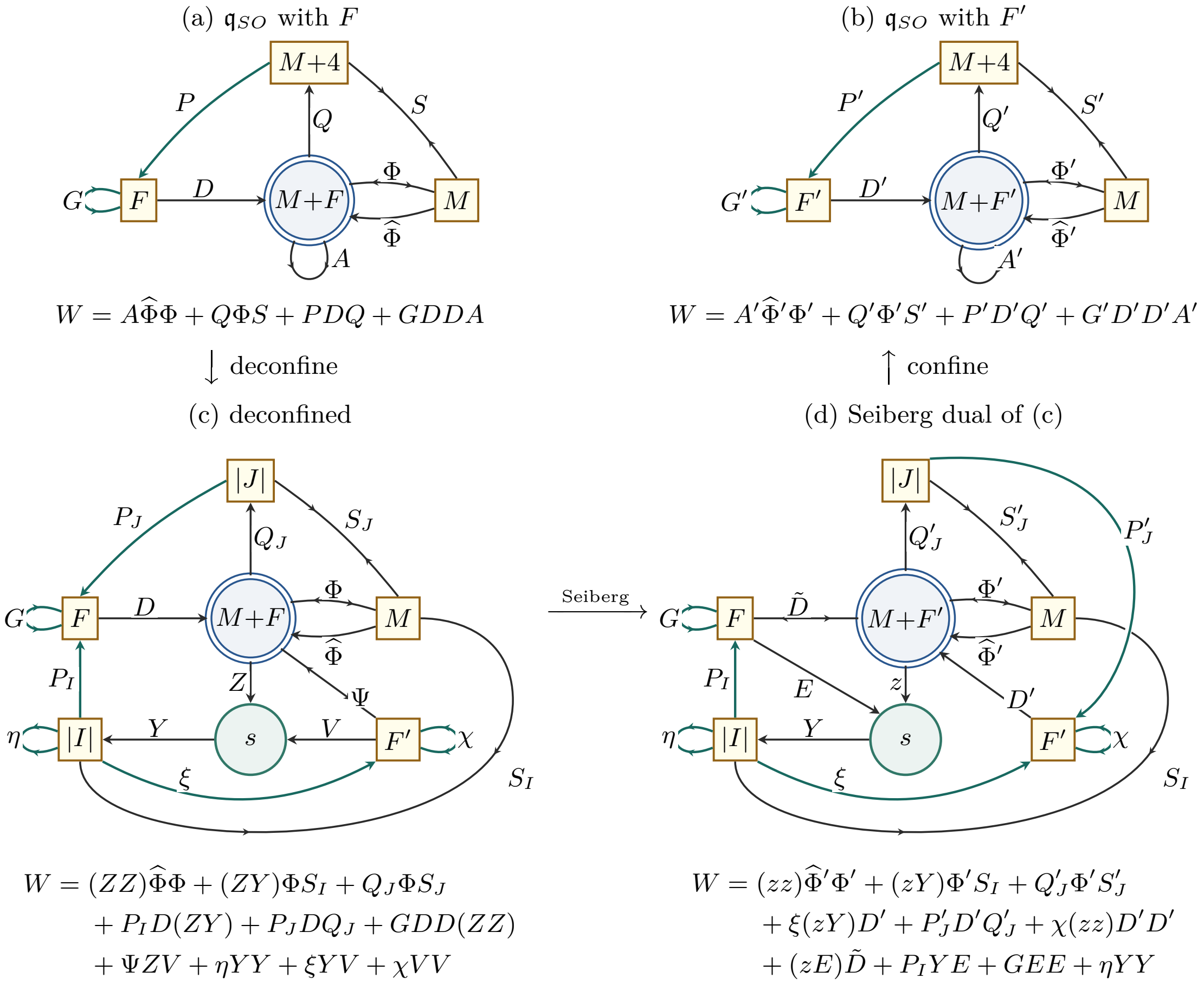
\centering
{\footnotesize
\begin{tabular}{@{}c@{\hspace{1mm}}c@{\hspace{1mm}}c@{}}
(a) $\mathfrak q_{SO}$ with $F$ & & (b) $\mathfrak q_{SO}$ with $F'$\\[2pt]
\QSOchain{0} & & \QSOchain{1}\\[2pt]
$W=A\widehat{\Phi}\Phi+Q\Phi S+PDQ+GDDA$ & & $W=A'\widehat{\Phi}'\Phi'+Q'\Phi'S'+P'D'Q'+G'D'D'A'$\\[6pt]
$\big\downarrow$ deconfine & & $\big\uparrow$ confine\\[6pt]
(c) deconfined & & (d) Seiberg dual of (c)\\[2pt]
\QSOchain{2} & $\xrightarrow{\ \text{Seiberg}\ }$ & \QSOchain{3}\\[2pt]
$\begin{aligned}W={}&(ZZ)\widehat{\Phi}\Phi+(ZY)\Phi S_I+Q_J\Phi S_J\\&+P_ID(ZY)+P_JDQ_J+GDD(ZZ)\\&+\Psi ZV+\eta YY+\xi YV+\chi VV\end{aligned}$ & &
$\begin{aligned}W={}&(zz)\widehat{\Phi}'\Phi'+(zY)\Phi'S_I+Q'_J\Phi'S'_J\\&+\xi(zY)D'+P'_JD'Q'_J+\chi(zz)D'D'\\&+(zE)\tilde D+P_IYE+GEE+\eta YY\end{aligned}$
\end{tabular}}
\caption{The duality chain between $\mathfrak q_{SO}$ with $F$ and with
$F'$, with $s=2M+F+F'-|J|$. The columns of $Q$ are
split into the elementary set $J$ and the composed set $I$, so that the
box $M+4$ of~(a) and~(b) becomes the two boxes $|J|$ and $|I|$ of~(c)
and~(d). The green node is $\Sp(s)$, and the flippers are drawn as in
figure~\ref{fig:qso}. In~(d), $z$, $Q'_J$, $\tilde D$, $D'$, $\Phi'$ and $\widehat{\Phi}'$ are
the dual quarks of $Z$, $Q_J$, $D$, $\Psi$, $\widehat{\Phi}$ and $\Phi$, and $E=DZ$,
$S'_J=\widehat{\Phi} Q_J$, $P'_J=\Psi Q_J$; on $Q'_J$, $S'_J$ and $P'_J$ the group
$\U(|J|)$ acts in the conjugate representation, and the box $F'$ is the
fake group of~(b).}\label{fig:qsochain}
\end{figure}

In terms of~\eqref{eq:qsotrial} the charges map as
\begin{equation}
 (M+F')\zeta'=(M+F)\zeta+\sum_{i\in J}w_i,\qquad
 w'_i=\begin{cases}-w_i, & i\in J,\\ \phantom{-}w_i, & i\in I,\end{cases}
 \qquad \tau'_m=\tau_m ,                                    \label{eq:qsomap}
\end{equation}
and the weights of $\SU(F')_{\rm fake}$ on $D'$ are those of the flavor
symmetry of $V$. We checked that every term of the final superpotential
has charge $2\rho$ and that all gauge anomalies vanish along the chain.

\paragraph{Elementary steps.} Table~\ref{tab:qsosteps} gives two elementary changes of $F$.
\begin{table}[H]\centering\tabstyle
\begin{tabular}{@{}lcccl@{}}\toprule
Step & $|J|$ & $s$ & $N_f$ & Action on the weights of $\U(M+4)_f$\\\midrule
$F\to F+1$ & $1$ & $2M+2F$ & $2M+2F+1$ & one weight $w_i$ changes sign\\
$F\to F+2$ & $0$ & $2M+2F+2$ & $2M+2F+2$ & all weights are preserved\\
\bottomrule\end{tabular}
\caption{Changes of $F$ by one or two and their action on the flavor weights.}
\label{tab:qsosteps}
\end{table}
In the first step the one-loop coefficients of the two color groups of
the Seiberg pair are $M+F-1$ and $M+F+2$, both positive; for a direct
jump they are $M+2F-F'$ and $M+2F'-F$, and iterating the first step
avoids jumps in which one of them is not positive. The second step has
vanishing one-loop coefficient at $M=F=1$, but the same map is obtained by applying the first
step twice to the same column. Different choices of $J$ for the same
$F\to F'$ give maps that differ by an element of the Weyl group of
$D_{M+4}$.

\paragraph{Operators.} The vector of $\spin(2M+8)$ is made of $S_i$ and
$Q^i\widehat{\Phi}$, and in the duality from~(c) to~(d) these are exchanged, up to
signs, exactly for
$i\in J$: on the weights the map acts as the reflections $w_i\to-w_i$,
$i\in J$. The spinor is made of the baryons \cite{qSO,GHLS}
\begin{equation}
 \mathcal O_U=\epsilon_cA^{(M+F-|U|)/2}\prod_{i\in U}Q^i,\qquad
 |U|\equiv M+F\bmod2,\qquad |U|\leq M+F ,
\end{equation}
with $U\subseteq\{1,\ldots,M+4\}$. For $F=1$ the
component with $|U|=M+3$ is $P$, for $F=2$ the component with $|U|=M+4$ is
$G$, and for $F\geq3$ all exponents are nonnegative. The chain maps
$\mathcal O_U$ to $\mathcal O'_{U\triangle J}$, where $\triangle$ is the
symmetric difference, and~\eqref{eq:qsomap} preserves the charges. The
product of two distinct reflections is an element of the Weyl group of
$D_{M+4}$, while a single reflection exchanges the two chiral spinors.
This reproduces the statement of ref.~\cite{GHLS} that the two parities
of $F$ give isomorphic fixed points: the parity of $F$ only fixes which
chiral spinor contains the baryons in the frame in which $\U(M+4)_f$ is
manifest.

\paragraph{Anomalies.} With~\eqref{eq:qsotrial}, define
\begin{equation}
 b=(M+F)\zeta+\tfrac12\sum_iw_i,\qquad T_a=\sum_{m=1}^M\tau_m^a,\qquad
 W_2=\sum_{i=1}^{M+4}w_i^2,\qquad c_M=\tfrac12\big(M^2+7M+14\big).
\end{equation}
The traces over the fermions, gaugini included, are
\begin{equation}
\begin{aligned}
 \Tr q={}&-c_M\rho-(M+4)T_1+6b,\\
 \Tr q^3={}&-c_M\rho^3-(M+4)T_3+6(M+3)b\rho^2-12b^2\rho-6bT_2
   -3W_2\big[(M+2)\rho+T_1-2b\big] .
\end{aligned}                                               \label{eq:qsoanom}
\end{equation}
They do not depend on $F$ or on the weights $z_x$ of the fake group, as
expected if $\SU(F)_{\rm fake}$ acts trivially and the fixed point does not
depend on $F$. The weights of $\U(M+4)_f$ enter only through $b$ and the
quadratic invariant $W_2$, so there is no cubic anomaly of $\SU(M+4)_f$,
as required by $\so(2M+8)$. Since $(M+F')\zeta'+\frac12\sum_iw'_i=b$, the
traces are invariant under~\eqref{eq:qsomap}. We verified~\eqref{eq:qsoanom}
by summing over the fermions with independent weights for several values
of $M$ and $F$. Since $R_0$, $q_X$ and $q_B$ have $w_i=0$, while $q_O$ has
$w_i=1$, $\rho=\tau_m=0$ and $b=0$, it reproduces the vanishing of the
traces odd in $q_O$ found above.

\paragraph{The quivers with spectator gauge groups.} In the quivers for
$\Eb$ and $\Ea$, which contain $\mathfrak q_{SO}$ with $F=1$
(appendix~\ref{app:qsolag}), $(S,R)$ and $(S_d,R_d)$ are the columns of
$S$ for $Q$ and $Q_d$, and the charges of tables~\ref{tab:chEa}
and~\ref{tab:Echarge} have the form~\eqref{eq:qsotrial}, with
$q(\Phi)+q(\widehat{\Phi})=q(C)+q(C_d)=2-q(A)$. The chain can be run with the two gauge
groups as spectators: one composes the whole doublet $Q_d$, so that its
couplings are not transformed, and keeps one ordinary column of $Q$
elementary. A smaller auxiliary node also works: for $F'=F+1$ and
$I=\{Q_{\rm last},Q_d\}$ one has $|I|=3$ and $s=M+2F$. With color group
$\SU(M+F)$, the one-loop coefficients of the spectators are
\begin{equation}
 b_0\big(\Sp(M-2)\big)=-F-2,\qquad
 b_0\big(\SU(2)_g\big)=6-M-F ,
\end{equation}
and at $F=1$ they reproduce the values of the quivers of
section~\ref{sec:untwisted}. The
spectator nodes remain dynamical, and the chain is a duality of effective
descriptions in the usual hierarchy of scales. The case $F=0$ is
different, since the Pfaffian of the reconfined node can survive.

\subsection{Singlets in the three-node quiver}\label{app:singlets}
\paragraph{Turning on the flips.}
The couplings of the flippers
$M_\pm,M_0$ can be reached from free fields as follows. We first turn on the
color gauge coupling and all superpotential terms that do not involve
$M_\pm,M_0$, and then the symplectic and the bottom gauge couplings. If
the intermediate fixed points exist, the three bilinears flipped by
$M_\pm,M_0$ have $R=2/3$ there, so that the couplings to the three
singlets are relevant.

\paragraph{The two choices of vev.}\label{app:oppvev}
Giving $M_+$ a vev in place of $M_-$ in section~\ref{sec:uparent}
shifts $2I_3\to 2I_3-q_I$. Integrating out $R_d$ through $Q_dC_dR_d$
leaves the gauge group unchanged and gives
\[
 \begin{aligned}
 W={}&A(\widehat{\Phi}\Phi+C_dC)+Q\Phi S+QCR+Q_d\widehat{\Phi} S_d\\
     &+PDQ+P_dDQ_d+(Q_dC_d)^2+M_-(Q_dC)^2 .
 \end{aligned}
\]
The shift~\eqref{eq:shiftI} with $\epsilon=-M_0/(2M_+)$ removes $M_0$
from $W$ and replaces $M_-$ by $M_--M_0^2/(4M_+)$. The Weyl reflection
exchanging the vevs belongs to the emergent $\SU(2)_I$.

With the $M_-$ vev in figure~\ref{fig:E8}, $W$ is at most quartic,
the spinor consists entirely of baryons and every field with $r=0$ has
$2I_3>0$. With the $M_+$ vev, $Q_d$ has $r=0$ and $2I_3=-(n+2)/(2n+5)$.
For $E_8$ its letter $q^{-3/14}$ obstructs a direct expansion for every Schur grading $b$.

\paragraph{The operator coupled to $M_0$.}
For the $M_-$ vev we have no field redefinition that decouples $M_0$.
In figure~\ref{fig:E8}, with $M_0$ omitted, $\mathcal O=R_d\cdot Y$,
$Y=Q_dC$, has $(r,2I_3)=(2,0)$. Contracting the $C_d$ equation with $C$
gives $Y^\tens\epsilon R_d=-C^\tens AC$, with $\epsilon$ contracting
the gauge doublets. This antisymmetric matrix has off-diagonal entry
proportional to $\mathcal O$. Its determinant $\det Y\det R_d$ vanishes
by the $M$ equation, so $\mathcal O^2=0$.

Yet $\mathcal O$ is nonzero in the classical chiral ring.
On two colors set $C=c\mathbf1_2$, $Q_d=q\mathbf1_2$, $R_d=d\mathbf1_2$,
$A=a\epsilon$ and all other fields to zero. The full F-terms then generate
$(ac+qd,d^2,c^2q,cq^2)$ up to rescalings. The image of $\mathcal O$
is proportional to $cqd$, outside this ideal since $cqd$ occurs only
paired with $ac^2$ at degree three. A surviving chiral primary would be free
with dimension one. At rank one the coefficient of $\eta$ in the Coulomb
index vanishes~\cite[appendix~F]{letter}, leaving the microscopic mechanism open.

\paragraph{Flat directions charged under $\xsu$.}\label{app:flatfake}
For the quiver of figure~\ref{fig:E7}, two classical flat directions
carry $\xsu$ charge, both with $(r,2I_3)=(1,2)$. The first is a
nonzero singlet $R$, with all other chirals set to zero. It is gauge
neutral and a doublet of $\xsu$. The second is the meson $QC_d$.
Conjugate values of equal magnitude for one component of $Q$ and one
of $C_d$ on the same color line, with all other fields zero, solve
the F-terms of~\eqref{eq:w7}. The fundamental and antifundamental
cancel in the traceless color D-term. Understanding the quantum fate
of these directions is important for excluding accidental abelian mixing.

\FloatBarrier
\begingroup
\linespread{0.975}\selectfont
\section{The full Coulomb supermultiplets in the \texorpdfstring{$\cN=1$}{N=1} Lagrangians}\label{app:coulomb}

Supersymmetry enhancement requires the quiver to supply all the
$\cN=1$ chiral primaries in each $\cN=2$ Coulomb multiplet.
We identify candidates in the orthogonal, unitary and twisted quivers.

\paragraph{The $\cN=1$ content of a Coulomb branch multiplet.} Let
$\widetilde Q_\alpha$ be the supercharge of the infrared $\cN=2$
algebra that is not manifest in the Lagrangian. It maps $\cN=1$ chiral
operators to $\cN=1$ chiral operators and, in our conventions, shifts
$(r,2I_3)$ by $(-1,+1)$. The Coulomb branch multiplet of a generator $u$
of dimension $\Delta$ contains three $\cN=1$ chiral primaries:
\begin{equation}
{\arraycolsep=9pt\begin{array}{lcccc}
 & \Delta & (r,2I_3) & \rsc & F_t\\[2pt]
 u & \Delta & (2\Delta,0) & \tfrac23\Delta & -\Delta\\[2pt]
 \psi_\alpha=\widetilde Q_\alpha u & \Delta+\tfrac12 & (2\Delta-1,1) & \tfrac23\Delta+\tfrac13 & 1-\Delta\\[2pt]
 u'=\widetilde Q^2u & \Delta+1 & (2\Delta-2,2) & \tfrac23\Delta+\tfrac23 & 2-\Delta
\end{array}}                                                   \label{eq:partners}
\end{equation}
All three are flavor singlets. As $\widetilde Q$-descendants, $\psi_\alpha$
and $u'$ have zero expectation value in every supersymmetric vacuum
of the SCFT, including on the Higgs and mixed branches.
How can the $\cN=1$ Lagrangian enforce this for the chiral scalar $u'$?
In the Lagrangians for Argyres--Douglas theories of
refs.~\cite{BGstab,BGseq,BG} it is a flipping field, whose classical flat
direction is lifted by quantum effects, or a meson, which is nilpotent
because of the F-terms.

\paragraph{Representatives with and without gaugini.} The chiral ring of
an $\cN=1$ gauge theory is generated by the chiral fields and by the field
strengths $\mathcal W_\alpha$. The fermion $\psi_\alpha$ requires an odd
number of $\mathcal W_\alpha$, while $u'$ can be represented by an
operator with two of them or with none. Representatives of the first kind
follow from a holomorphic variation $\delta_\alpha X$ of an elementary
field $X$, linear in the field strengths, that shifts $(r,2I_3)$ by
$(-1,+1)$, as $\widetilde Q_\alpha$ does. Replacing one $X$ in $u$ by
$\delta_\alpha X$ gives a candidate for $\psi_\alpha$, and replacing two
gives a representative $u'^{\,\mathcal W}=\delta^\alpha\delta_\alpha u$ of
$u'$ with two field strengths. In our Lagrangians such a variation appears
in the candidate for the extra supercurrent. Representatives of the
second kind exist when two fields, or two composites, with the same gauge
and flavor quantum numbers have charges that differ by $(r,2I_3)=(-2,+2)$:
replacing the first by the second in $u$ gives a gauge-invariant
polynomial in the elementary fields with the quantum numbers of $u'$.
In the quantum chiral ring the distinction between the
two kinds is not sharp: the generalized Konishi anomaly \cite{CDSW},
\begin{equation}
 \bar D^2\big(\bar X\,e^V\delta X\big)=\delta X\,\frac{\partial
 W}{\partial X}+\frac{1}{32\pi^2}\tr\Big(\mathcal W^\alpha\mathcal
 W_\alpha\,\frac{\partial\,\delta X}{\partial X}\Big),
\end{equation}
equates operators with two gaugini to operators without. The
distinction matters for a classical test. An operator without gaugini is
a holomorphic function on the classical moduli space. It can vanish there
while being nonzero in the chiral ring, as the meson of ref.~\cite{BG}, or
it can be nonzero along classical flat directions, which must then be
lifted by quantum effects, as the flipping field of
ref.~\cite{BGstab}. A gaugino bilinear has no classical expectation
value, so for such a representative the test is entirely quantum.

\subsection{Orthogonal families}

The Coulomb branch generators of $\Eb$ are the baryons
\begin{equation}
 u_j=\epsilon_c\,D\,C^2\,(\Phi\Phi)^j\,(\widehat{\Phi}\widehat{\Phi})^{n-j},\qquad
 \Delta(u_j)=2j+2,\qquad 1\leq j\leq n ,                       \label{eq:uj}
\end{equation}
where the two fields $C$ are contracted into a singlet of $\xsu$. The
generators of $\Ea$ and $\Ec$ in figures~\ref{fig:E8} and~\ref{fig:E6}
have the same structure, with $(\Phi\Phi)^{j+1}$ in place of $(\Phi\Phi)^j$ and
without $C^2$, respectively. The operator $u_0$ would have $\Delta=2$,
and must be absent from the chiral ring of the SCFT. The quantum
constraint of the bottom gauge group excludes a branch with
$\langle u_0\rangle\neq0$. This still allows a nilpotent $u_0$ in the chiral ring.

\paragraph{The quantum constraint.}\label{app:u0} Where $u_0\neq0$, the
color vectors in the determinant span the color space. The couplings
$Q_d\widehat{\Phi} S_d$ and $P_dDQ_d$ then give mass to $2n+1$ pairs of doublets of the
bottom gauge group $\SU(2)_g$, and four doublets remain light: the two
components of $R_d$ and the two components of $Q_dC$, where the components
refer to the $\SU(2)_{\rm fake}$ index. The low-energy $\SU(2)$ gauge
theory with four doublets has an antisymmetric meson matrix $\mathcal M$
with a quantum-modified Pfaffian constraint \cite{Seiberg}, which in
holomorphic coordinates on this patch reads
\begin{equation}
 \Pf\mathcal M\ \propto\ \Lambda_g^{3-2n}u_0 .
 \label{eq:bottom-pf}
\end{equation}
The factor $u_0$ comes from matching across the $2n+1$ massive pairs
and using the composite doublets $Q_d C$. The microscopic node has
$4n+6$ doublets, hence $b_0=3-2n$. For $n\geq2$, $\Lambda_g$ denotes
its Landau pole scale. Below the masses the four-doublet theory is
asymptotically free.
The equations of motion of $M_+$ and $M_-$ set to zero the two pure
bilinears, while the equation of motion of $C_d$, contracted with $C$, and
the equation of motion of $M_0$ constrain the mixed bilinears. Together
they set the Pfaffian to zero, so the quantum constraint excludes a branch
with $\langle u_0\rangle\neq0$ whenever the matched scale is nonzero.

\paragraph{The dimension-four operator.} A similar phenomenon
occurs along the Higgs flow~\eqref{eq:drop} to $\Ea$: the generator $u_1$
of $\cT_{n+1}[D_{2n+6}\,A_1]$, of dimension four, is absent from the
Coulomb branch of $\Ea$. For the class $\mathcal S$ SCFTs this follows from
the partial closure of a puncture (appendix~\ref{sec:fixtures}). In the
Lagrangian, the Coulomb limit of the index of the rank-one $E_8$ quiver is
$1+\eta^6$ through $\Delta=6$ \cite{letter}: the net contribution at
$\Delta=4$ vanishes, although the operator
$\epsilon_cDC^2(\Phi\Phi)(\widehat{\Phi}\widehat{\Phi})$, which is $u_1$ of the rank-two theory before Higgsing,
$\cT_2[D_8\,A_1]$, still exists. A microscopic explanation of its absence
from the chiral ring is missing.

\paragraph{Partners with gaugini.} The variation
$\delta_\alpha \Phi=-\widehat{\Phi}\mathcal W^{\Sp}_\alpha$ that appears in the candidate
for the extra supercurrent, eq.~\eqref{eq:Korth} of
section~\ref{sec:usupercurrent}, gives representatives of the first
kind. Replacing one $\Phi$ in a pair $\Phi\Phi$ by $\widehat{\Phi}$ lowers $r$ by two and
leaves $2I_3$ unchanged, and the field strength raises both charges by
one. For each $u_j$ in~\eqref{eq:uj} this gives
\begin{equation}
 \psi_{j,\alpha}=\epsilon_c DC^2(\Phi\Phi)^{j-1}(\widehat{\Phi}\widehat{\Phi})^{n-j}
                    (\widehat{\Phi}\mathcal W^{\Sp}_\alpha \Phi),\qquad
 u'^{\,\mathcal W}_j=\delta^\alpha\delta_\alpha u_j ,          \label{eq:upsi}
\end{equation}
where $u'^{\,\mathcal W}_j$ contains two field strengths of the
symplectic node.

\paragraph{The partners in $\Ea$ and $\Eb$.} In the three-node quivers
$u'$ has a representative without gaugini. The fields $C$ and $C_d$
transform in the same representation and have the same charges, except
for $2I_3(C_d)-2I_3(C)=2$, while $\Phi$ and $\widehat{\Phi}$ differ only by
$r(\Phi)-r(\widehat{\Phi})=2$. Replacing one $C$ by $C_d$ and one $\Phi$ by $\widehat{\Phi}$ in the
generators of $\Eb$ gives
\begin{equation}
 u'_j=\epsilon_c D\,(CC_d)\,(\Phi\widehat{\Phi})\,(\Phi\Phi)^{j-1}(\widehat{\Phi}\widehat{\Phi})^{n-j},
                                                               \label{eq:uprime}
\end{equation}
and for $\Ea$ the same expression with $(\Phi\Phi)^{j}$ in place of
$(\Phi\Phi)^{j-1}$. Here $(CC_d)$ is contracted with the epsilon tensor of
$\xsu$. With the charges of tables~\ref{tab:chEa} and~\ref{tab:Echarge},
$u'_j$ has $(r,2I_3)=(2\Delta-2,2)$ and is neutral under $\U(1)_O$ and
$\U(1)_I$ for every $n$. The equation of motion of $A$,
$(\widehat{\Phi}\Phi+C_dC)^{[ab]}=0$, relates it to $\epsilon_c D(\Phi\widehat{\Phi})^2\cdots$ and to
$\epsilon_c D(CC_d)^2\cdots$. These operators are not set to zero by the
F-terms: at $n=1$, and for $\Eb$ also at $n=2$, they take nonzero values
on F-flat points of the classical moduli space. For instance, in
$\cT_1[D_6\,A_1]$ the point with $\widehat{\Phi}=(C_1,C_2)$ and $\Phi=(C_{d,1},C_{d,2})$,
up to signs fixed by the equation of motion of $A$, with generic $C$,
$C_d$, $D$ and all other fields zero, is F-flat and has $u'_1\neq0$.
Since $u'$ cannot take an expectation value in the SCFT, these flat
directions must be lifted by quantum effects, as in
ref.~\cite{BGstab}. Along the direction above, the couplings
$Q_d\widehat{\Phi} S_d$, $Q_dC_dR_d$ and $P_dDQ_d$ give mass to all ten doublets of
$\SU(2)_g$, with mass determinant proportional to
$\epsilon_cD\widehat{\Phi}^2C_d^2$, and gaugino condensation of the remaining pure
$\SU(2)_g$ gauge theory generates
$W_{\rm eff}\propto(\epsilon_cD\widehat{\Phi}^2C_d^2)^{1/2}$. This indicates the
mechanism, but a complete analysis, which must include the other fields
that can adjust, is left open.

\paragraph{The partners in $\Ec$.} GHLS1 has no field $C$. For
the generator of dimension three the partner is the meson
$u'_1=A_{ab}\Phi^a\Phi^b\simeq-Q_d\Phi S_d$, where the two forms differ by
equations of motion. It is a nilpotent element of the classical chiral
ring, as the meson of ref.~\cite{BG}: it is nonzero in the ring defined by
the F-terms, but vanishes on the classical moduli space, as we checked at
$n=1,2$. For the higher generators we found only representatives with
gaugini, as in an $\cN=2$ gauge theory.

\subsection{Unitary families}

In the two-node quivers the Coulomb branch generators are the mixed
baryons $U_j=\epsilon_L\epsilon_RC_LC_R\widehat{\Phi}^{n+1-j}\Phi^{\,j}$,
$2\leq j\leq n+1$ (section~\ref{sec:unitary}). The variation
$\delta_\alpha \Phi=\mathcal W_{L\alpha}\widehat{\Phi}-\widehat{\Phi}\mathcal W^{\tens}_{R\alpha}$ of
the candidate~\eqref{eq:Kun} shifts $(r,2I_3)$ by $(-1,+1)$. Since every
generator contains at least two fields $\Phi$, replacing one or two of them
by $\delta_\alpha \Phi$ gives the fermions $\psi_{j,\alpha}$ and
representatives of $u'_j$ with two gaugini.

\paragraph{Partners without gaugini.} In $\Et$ the pair $C_LC_R$ has
$(r,2I_3)=\big(4,-\tfrac{2(n+1)}{n+2}\big)$ and $\Phi$ has
$\big(2,\tfrac{2}{n+2}\big)$ (table~\ref{tab:chTwo}). In $\Eu$, where $C_L$
and $C_R$ have $r=1$, the pair $C_LC_R$ has
$\big(2,-\tfrac{2(n+1)}{n+2}\big)$ and $\widehat{\Phi}$ has $\big(0,\tfrac{2}{n+2}\big)$
(table~\ref{tab:chTwoDef}). In both cases the difference is $(-2,+2)$, and
replacing $C_LC_R$ by one more $\Phi$, or by one more $\widehat{\Phi}$, gives
\begin{equation}
 u'_j=\epsilon_L\epsilon_R\,\widehat{\Phi}^{n+1-j}\Phi^{\,j+1}\quad(\Et),\qquad
 u'_j=\epsilon_L\epsilon_R\,\widehat{\Phi}^{n+2-j}\Phi^{\,j}\quad(\Eu),       \label{eq:uprimeun}
\end{equation}
baryons of the two bifundamentals alone, which are flavor singlets. These
operators are not set to zero by the F-terms. In $\Et$ the point
$\Phi=v\,\mathbf 1$, with all other fields zero, is F-flat and D-flat,
breaks $\SU(n+2)\times\SU(n+2)$ to its diagonal subgroup, and has
$u'_{n+1}\propto\det \Phi\neq0$. In $\Eu$, for $n\geq2$, the point
$\widehat{\Phi}=v\operatorname{diag}(0,\ldots,0,1)$, $\Phi=v\operatorname{diag}(1,\ldots,1,0)$,
with all other fields zero, is F-flat and D-flat and has
$u'_{n+1}\neq0$; at $n=1$ the F-term of $\widehat{\Phi}$ does not vanish there. As in
the other families, these flat directions must be lifted by quantum
effects, which we have not analyzed.

\subsection{Twisted families}\label{app:twpoly}
\paragraph{Bottom row.} For $\Cc$ and $\Tc$ the Coulomb branch
generators are
\begin{equation}
 u_{2j+1}=\epsilon_c\epsilon_c\,S^{N_c-2j}A^{2j},\qquad
 \Delta(u_{2j+1})=2j+1 ,                                       \label{eq:det}
\end{equation}
with the convention for $\epsilon_c\epsilon_c$ of section~\ref{sec:twisted}.
Up to normalization, $\epsilon_c\epsilon_cS^{N_c-k}A^k$ is the
coefficient of $z^k$ in $\det(S+zA)$, and $\det(S+zA)=\det(S-zA)$ by
transposition, so only even powers of $A$ survive. The operator with no
$A$, $\det S$, vanishes by the equation of motion of $\phi$. With an even
number of colors the operator with $2j=N_c$ is $(\Pf A)^2$, up to
normalization, so the primitive generator is the Pfaffian itself, of
dimension $n+\tfrac12$. Selecting the primitive generator is essential to
obtain the half-integral dimension of figure~\ref{fig:Aprime}.

\paragraph{Middle row.} In $\Cb$ and $\Tb$ the fundamental $C$
fills one slot of each epsilon tensor, and the Coulomb branch generators
are
\begin{equation}
 u_{2j+2}=\epsilon_c\epsilon_c\,C^2S^{N_c-2j-1}A^{2j},\qquad
 \Delta(u_{2j+2})=2j+2 .                                       \label{eq:umid}
\end{equation}
These are the coefficients of $\mathcal U(z)$
in eq.~\eqref{eq:cofactor}, up to normalization.
The equation of motion of $S$ in~\eqref{eq:wb} fixes
$\adj(S)=-\sum_uQ_\star^uQ_\star^{u\tens}$. Since $C^{\tens}Q_\star^u=0$ by the
equations of motion of the three $P_\star$'s, the operator with $j=0$ vanishes,
$\mathcal U(0)=0$. Upon gauging, this relation becomes
eq.~\eqref{eq:gaugedcofactor}. For $\Cb$ the remaining $n$ generators are
algebraically independent already on a classical F-flat locus. To see
this, align $C$ with the last color, take the complementary minor block
diagonal, with one scalar block and $n$ two-by-two blocks, set to zero the
symmetric part of the first two-by-two block, and set to zero the last row
and column of $S$. Then $\adj S=0$, and the generating function becomes
\begin{equation}
 c\,z^2\prod_{i=2}^{n}(s_i^2+a_i^2 z^2).
\end{equation}
The parameters vary independently on a dense subset of the space of
coefficients. Independence in the quantum chiral ring is a stronger
statement.

For $\Tb$ the operator with $j=n$ is instead $(\epsilon_c A^n C)^2$, up to
normalization, so the primitive generator is $\epsilon_c A^n C$, of
dimension $n+1$.

\paragraph{Top row.} For $\Ca$ and $\Ta$ we start from the corresponding middle-row theory
of rank $n+1$ and substitute $C=-2SQ_{\star+}$, eq.~\eqref{eq:elim}. The Coulomb
branch generators are
\begin{equation}
 u_{2j+4}=\epsilon_c\epsilon_c\,(SQ_{\star+})^2S^{N_c-2j-3}A^{2j+2},\qquad
 \Delta(u_{2j+4})=2j+4 .                                       \label{eq:upar}
\end{equation}
The operator with $j=0$, of dimension four, is inherited from the middle
row but is not a generator of the SCFT. On the classical Higgs locus it
is proportional to the square of $Q_{\star0}^{\tens} A Q_{\star+}$. The top-row theory $\Ta$
of the even twisted sequence has the additional primitive generator
$\epsilon_c A^{n+1}(SQ_{\star+})$, of dimension $n+2$. In particular
$\cT_2[C_{6}]$ retains a generator of dimension four, even though the
quartic operator inherited from the rank-three theory is absent from the
spectrum of the SCFT.

\paragraph{Partners with gaugini.}

Each Coulomb branch generator of the twisted families comes with the
fermion $\psi_\alpha$ and the scalar $u'$ of~\eqref{eq:partners}. In the
twisted quivers the variation $\delta_\alpha A=S\mathcal W_\alpha$ of the candidate
supercurrent~\eqref{eq:Ktw}, with
$(S\mathcal W_\alpha)^{ac}=S^{ab}(\mathcal W_\alpha)^{c}{}_{b}$
antisymmetrized, shifts $(r,2I_3)$ by $(-1,+1)$. Replacing one $A$ in
the generators~\eqref{eq:det}, \eqref{eq:umid} and~\eqref{eq:upar} by
$S\mathcal W_\alpha$ gives the fermions, for instance
\begin{equation}
 \psi_{2j+2,\alpha}=\epsilon_c\epsilon_c\,C^2S^{N_c-2j-1}A^{2j-1}(S\mathcal W_\alpha)
\end{equation}
in the middle row, and replacing two of them gives
representatives of $u'$ with two gaugini.

\paragraph{Middle and top rows.} Here $u'$ has a representative
without gaugini. The charges of figures~\ref{tab:chpar}
and~\ref{tab:midcharge} give $S-2C=S-2(SQ_{\star+})=(-2,2)$ in $(r,2I_3)$, so
replacing $C^2$ or $(SQ_{\star+})^2$ by one more $S$ gives the partners
\begin{equation}
 u'_{2j+2}=\epsilon_c\epsilon_c\,S^{N_c-2j}A^{2j}\quad\text{(middle)},\qquad
 u'_{2j+4}=\epsilon_c\epsilon_c\,S^{N_c-2j-2}A^{2j+2}\quad\text{(top)},
                                                               \label{eq:tuprime}
\end{equation}
for every $n$. They have the same form as the Coulomb branch generators
of GHLS2, where $\det S$ is flipped. These operators are
not set to zero by the F-terms: at $n=1$, and for the middle row
also at $n=2$, they take nonzero values on F-flat points of the
classical moduli space. In $\cT_1[C_3\,A_1]$, with $N_c=4$, an example is
\begin{equation}
 S=\operatorname{diag}(s_1,s_2,0,0),\qquad A\propto e_3\wedge e_4,\qquad
 Q_\star=C=P_\star=0,
\end{equation}
with $Q$ of rank two, with isotropic rows supported on the first two
colors, and $P$ orthogonal to them. This point is F-flat, has $u_4=0$ and
$u'_4\neq0$, and leaves unbroken the $\SU(2)$ subgroup that acts on the
plane of $A$. As for the three-node quivers, these flat directions must
be lifted by quantum effects, here by the dynamics of the unbroken
gauge group, and a complete analysis is left open.

Appendix~\ref{app:partners} treats the bottom row and additional
primitive generators.

\FloatBarrier
\section{Quantum chiral rings of the twisted families}\label{app:chiral}

The Coulomb multiplets of appendix~\ref{app:coulomb} pose a
chiral ring problem. Their scalar partners $u'$ should be present as
operators, yet have zero expectation value in every vacuum. Other
classical operators have no counterpart among the proposed infrared
generators. An equality of signed indices alone need not distinguish
these possibilities.

Three questions remain after matching the quantum numbers of the
twisted generators. Can their $\cN=2$ partners have nonzero
expectation values? What removes the inherited dimension-four
cofactor? Does the vanishing signed coefficient of the bare Pfaffian
mean that the operator vanishes? We address them in turn. Related
untwisted examples appear in appendices~\ref{app:flatfake} and~\ref{app:coulomb}.

\subsection{\texorpdfstring{$\cN=2$}{N=2} partners in GHLS2 and of the additional primitive generators}\label{app:partners}
Appendix~\ref{app:coulomb} discusses the partners $u'$ of the Coulomb
branch generators of the top and middle twisted families. Here we treat
the remaining cases.

\paragraph{The partners in GHLS2.} For the generator of dimension three
the partner is
\begin{equation}
 u'_3=\epsilon_{uv}\,A^{ab}Q^u_{\star a}Q^v_{\star b} ,                       \label{eq:tuprimeGHLS}
\end{equation}
with $\epsilon_{uv}$ the invariant tensor of $\SO(2)_I$, the analog of the
meson $u'_1$ of GHLS1 (appendix~\ref{app:coulomb}). It has $(r,2I_3)=(4,2)$ and zero $\SO(2)_I$
charge, and it is again nilpotent in the classical chiral ring. Setting
$Q=S=\phi=0$ maps the ideal of the F-terms to the ideal generated by
$\sum_uQ^u_{\star a}Q^u_{\star b}$, which is symmetric in $a,b$ while
$u'_3$ is antisymmetric; on the classical moduli space $u'_3$ vanishes, by
the F-terms at $n=1$ and by an explicit check at $n=2$. For the generators
with $j\ge2$ we found no representative without gaugini: the
contractions $\epsilon_c\epsilon_c$ of $A$ and $S$ with
$Q_\star^uQ_\star^v$ antisymmetric in $u,v$ vanish identically, as we
checked for $N_c=5,7$, and the symmetric ones are reduced by the equation
of motion of $S$ to $\phi\adj S$. The partners are then represented by
$\epsilon_c\epsilon_c\,S^{N_c-2j}A^{2j-2}(S\mathcal W^\alpha)(S\mathcal
W_\alpha)$.

\paragraph{The additional primitive generators.} In the even twisted
sequence the additional generators are $\epsilon_c A^{n+1}(SQ_{\star+})$
in $\Ta$, $\epsilon_cA^nC$ in $\Tb$ and $\Pf A$ in $\Tc$. Their partners
have representatives without gaugini only at low rank.
At $n=1$, the partner of $\epsilon_cAC$
in $\cT_1[C_2\,A_1]$, that is in $\SU(2)$ with four flavors, is
$\epsilon_{uvw}\epsilon^{abc}Q^u_{\star a}Q^v_{\star b}Q^w_{\star c}$, and
the partner of $\Pf A$ in $\cT_1[C_1\,U_1]=H_2$ is
$\epsilon_{uv}\epsilon^{ab}Q^u_{\star a}Q^v_{\star b}$. At $n=2$ the
partner of $\epsilon_cA^3(SQ_{\star+})$ is $\epsilon_c\epsilon_cS^5A^2$.
In $\cT_1[C_4]$ the only candidate, $A^{ab}(PQ)_aQ_{\star+b}$, vanishes by
the equation of motion of $Q$. For the other values of $n\leq4$ we found
no representative without gaugini, except when the dimension of the
primitive generator coincides with that of one of the
generators~\eqref{eq:umid} or~\eqref{eq:upar}: then only one combination
of the two partners has a representative~\eqref{eq:tuprime} without
gaugini.

\subsection{The cofactor of dimension four on the Higgs locus}\label{app:tchiral}
Along the Higgs flows to $\Ca$ and $\Ta$ the quiver inherits the
coefficient of $z^2$ in the cofactor polynomial~\eqref{eq:cofactor}, of
dimension four, which is not a Coulomb branch generator of the infrared
SCFT. We show that it does not vanish classically.

On the locus~\eqref{eq:elim}, set $b=PQ+\sigma w$ and
$O_2=Q_{\star0}^{\tens}Aw$. The equations of motion of $S$, $\sigma$ and
$Q_{\star0}$ give $w^{\tens}Sw=0$, $SQ_{\star0}=0$ and
$\adj(S)=-Q_{\star0}Q_{\star0}^{\tens}+wb^{\tens}+bw^{\tens}$, for either
parity. With $C=-2Sw$ the coefficient of $z^2$ in~\eqref{eq:cofactor}
becomes, including the normalization,
\begin{equation}
 u_4\big|_{\rm Higgs\ locus}
   =-4(Aw)^{\tens}\adj(S)(Aw)
   =4\,O_2^2 ,                             \label{eq:square}
\end{equation}
where the terms with $b$ drop out because $w^{\tens}Aw=0$. Classical
solutions with $O_2\neq0$ exist in both parities. Set $P=Q=\sigma=0$,
$S=\operatorname{diag}(1,\ldots,1,0)$, $Q_{\star0}=\mi e_{\rm last}$ and
$w=e_1+\mi e_2$, and give $A$ only the entries
$A^{\mathrm{last},1}=-A^{1,\mathrm{last}}=1$. All F-terms vanish, and
$O_2=\mi$, $u_4=-4$. A relation that removes this operator from the chiral
ring must therefore come from quantum dynamics. On this locus $S$ has
corank one and the gauge symmetry is broken, so this is where a
microscopic quantum test could be performed. The independent primitive
generator of $\Ta$ does not enter~\eqref{eq:square}.

\subsection{The Pfaffian at even color and a signed index coefficient}\label{app:pfaffian}
In the quivers for $\Cb$ and $\Ca$, which have an even number of colors,
give $A$ a nondegenerate antisymmetric vev and set all other fields to
zero. The F-terms vanish. For $A$ proportional to the standard symplectic
form, $AA^\dagger$ is proportional to the identity, so the traceless
color D-term vanishes as well. Hence the bare $\Pf A$ is a classical
chiral operator. Its charges are $(r,2I_3)=(2n+3,1)$ in $\Cb$ and
$(2n+5,1)$ in $\Ca$, so it does not belong to the pure Coulomb limit,
despite its large $r$-charge.

To resolve its contribution to the signed index, we introduce a formal
tag $a_A$ on the letter of the chiral $A$, and its inverse on the
corresponding conjugate fermion letter, while all other letters have tag
one. The tag is only a device to separate terms in the evaluation of the
constant term; in particular it need not be a symmetry of the
superpotential. The physical specialization is $a_A=1$. Table~\ref{tab:pftag} gives the result.
\begin{table}[H]\centering\tabstyle
\begin{tabular}{@{}llll@{}}\toprule
Theory & Coefficient & Projection & Tagged result\\\midrule
$\cT_1[C_{3}\,A_1]$ & $x^7v^2$ & full flavor and spin character & $a_A^2-1$\\
$\cT_2[C_{5}\,A_1]$ & $x^9v^3$ & flavor and spin singlet & $a_A^3-a_A$\\
$\cT_1[C_{5}]$ & $x^9v^3$ & flavor and spin singlet & $a_A^3-a_A$\\\bottomrule
\end{tabular}
\caption{Index coefficients containing the even-color Pfaffian, with the letter of $A$ tagged by $a_A$. The integrals are those of appendix~\ref{app:tintegrals}.}\label{tab:pftag}
\end{table}
In each row the positive term with the highest power of the tag is the
Pfaffian. All three signed coefficients vanish at $a_A=1$: the positive
contribution of the Pfaffian cancels against a negative term. The first
equality holds in the representation ring of
$\Sp(6)\times\SO(3)_I\times\SU(2)_{\rm spin}$, while for the other two
cases the statement concerns the singlet projection. The fate of the
individual chiral operator in the chiral ring requires information beyond
this signed coefficient.

\par\endgroup
\FloatBarrier
\section{Mass flows to infrared-free gauge theories}\label{app:massvacua}
\subsection{The diagonal \texorpdfstring{$\SU(n+1)$}{SU(n+1)} vacuum}\label{sec:twonodeflow}

Figures~\ref{fig:flowUV} and~\ref{fig:flowIR} show the second mass flow of figure~\ref{fig:tildeR}.
A vev of $\widehat{\Phi}$ identifies the two gauge nodes and
$\Phi$ supplies the adjoint of the diagonal $\SU(n+1)$.

\paragraph{The mass.} The flippers $P_{L\star},P_R^\star$ are off-diagonal
moment maps for a flavor $\star$ of $\SU(2n+5)$ and the extra direction
of $\SU(2n+6)$ (section~\ref{sec:twonode}). The deformation
\begin{equation}
 \delta W=\lambda_LP_{L\star}+\lambda_RP_R^\star,\qquad
 \lambda_L\lambda_R\neq0,\label{eq:mass-offdiag}
\end{equation}
gives the mass matrix $\left(\begin{smallmatrix}0&\lambda_L\\
\lambda_R&0\end{smallmatrix}\right)$ with eigenvalues $\pm\sqrt{\lambda_L\lambda_R}$.
Its centralizer $\su(2n+4)\oplus\ue\oplus\ue$ contains the flavor
algebra $\mathfrak u(2n+4)$ of the infrared-free theory.
\begin{figure}[!htbp]\centering
\TwoNodeFlow{0}\\[6pt]
{\small$\begin{aligned}
 W={}&\Phi\big(Q_LQ_R+Q_L^\star Q_{R\star}\big)+\epsilon_L\epsilon_R\,\Phi\widehat{\Phi}^{n+1}
   +P_LC_LQ_L+P_{L\star}C_LQ_L^\star+P_RC_RQ_R+P_R^\star C_RQ_{R\star}\\
 &+\textcolor{irred}{\lambda_LP_{L\star}+\lambda_RP_R^\star}
\end{aligned}$}
\caption{The two sources in~\eqref{eq:mass-offdiag} single out the flavor $\star$ in figure~\ref{fig:tildeR}.}\label{fig:flowUV}
\end{figure}

\paragraph{Breaking of the two nodes.} The F-terms of the flippers are
\begin{equation}
 C_LQ_L^\star=-\lambda_L,\qquad
 C_RQ_{R\star}=-\lambda_R,\qquad
 C_LQ_L^a=C_RQ_{Ra}=0\quad(a\neq\star).
\end{equation}
In a holomorphic gauge take $C_i=q_i e_{n+2}$ and the starred
antifundamentals $-(\lambda_i/q_i)e_{n+2}^{\tens}$, $i=L,R$.
This breaks each node to $\SU(n+1)$ and restricts the other flavors
to the first $n+1$ colors.

\paragraph{The diagonal group.}
Write $\widehat{\Phi}_\perp,\Phi_\perp$ for the blocks on these
$n+1$ colors. The baryonic coupling in figure~\ref{fig:flowUV}
is linear in $\Phi$ with coefficient $\operatorname{cof}\widehat{\Phi}$.
Its last diagonal entry gives
\begin{equation}
 0=\frac{\partial W}{\partial \Phi^{n+2,n+2}}
 =\det\widehat{\Phi}_\perp+Q^\star_{L,n+2}Q_{R\star,n+2}
 =\det\widehat{\Phi}_\perp+\frac{\lambda_L\lambda_R}{q_Lq_R}.
\end{equation}
Thus $\widehat{\Phi}_\perp$ is invertible. Its vev locks the two
nodes to a diagonal $\SU(n+1)$ with complex conjugation on the right,
since $\widehat{\Phi}$ is fundamental under both. All F-terms hold
with $\widehat{\Phi}_\perp=v\mathbf1_{n+1}$,
$v^{n+1}=-\lambda_L\lambda_R/(q_Lq_R)$ and all unspecified fields zero.
The D-terms require $|v|^2=|q_i|^2-|\lambda_i|^2/|q_i|^2$ for
$i=L,R$. Together these equations fix the three magnitudes uniquely
at finite distance.

\begin{figure}[!htbp]
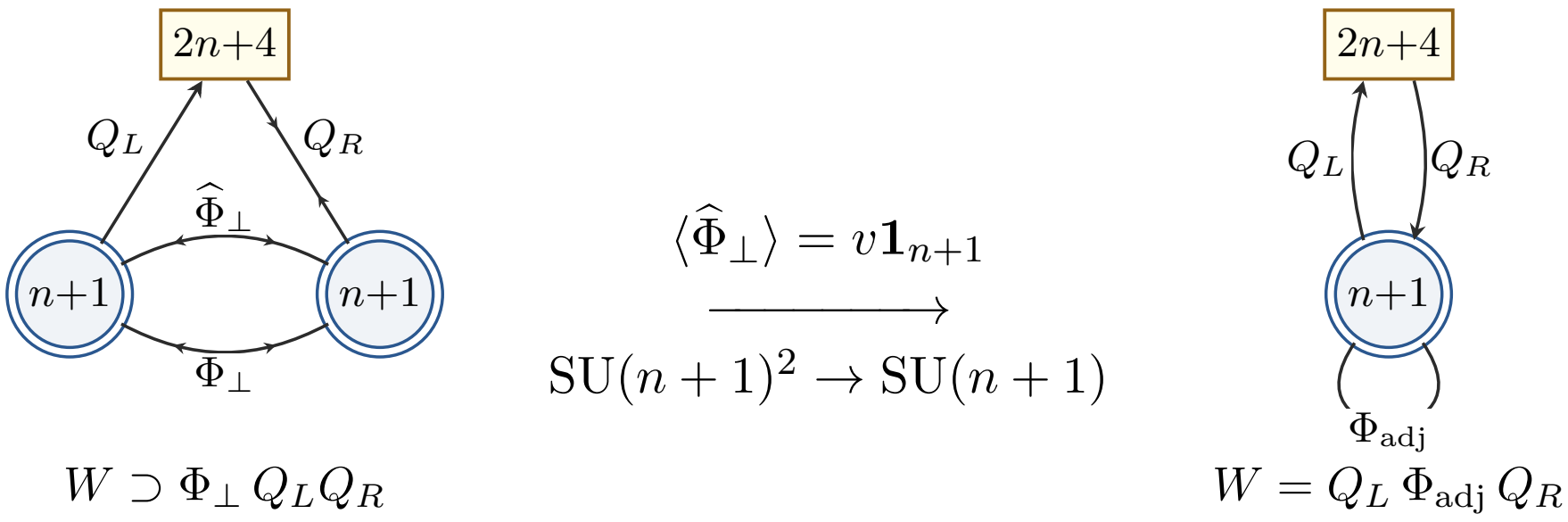
\centering
\begin{tabular}{@{}c@{\qquad}c@{\qquad}c@{}}
\TwoNodeFlow{1} & \raisebox{-.2cm}{\begin{tabular}{@{}c@{}}$\langle\widehat{\Phi}_\perp\rangle=v\mathbf1_{n+1}$\\[1pt]$\xrightarrow{\hspace{1.6cm}}$\\[1pt]$\SU(n+1)^2\to\SU(n+1)$\end{tabular}} & \TwoNodeFlow{2}\\[8pt]
\small $W\supset\Phi_\perp\,Q_LQ_R$ & & \small $W=Q_L\,\Phi_{\rm adj}\,Q_R$
\end{tabular}
\caption{The vev of $\widehat{\Phi}_\perp$ breaks $\SU(n+1)^2$ to the diagonal $\SU(n+1)$.}\label{fig:flowIR}
\end{figure}

\paragraph{Light fields.} The broken generators eat the traceless
fluctuations of $\widehat{\Phi}_\perp$. Its determinant pairs with
$\Phi^{n+2,n+2}$. To quadratic order the baryonic coupling contains
\begin{equation}
 \widehat{\Phi}^{n+2,n+2}\det\widehat{\Phi}_\perp\,\tr(\widehat{\Phi}_\perp^{-1}\Phi_\perp)=v^n\,\widehat{\Phi}^{n+2,n+2}\tr\Phi_\perp,
\end{equation}
lifting $\tr\Phi_\perp$. The same coupling pairs the off-diagonal
blocks. The flippers lift their mesons. This leaves the traceless
part $\Phi_{\rm adj}$ of $\Phi_\perp$ and $2n+4$ pairs of antifundamentals
$Q_L^a$ and fundamentals $Q_{Ra}$, with
\begin{equation}
 W_{\rm light}=\sum_{a=1}^{2n+4}Q_L^a\,\Phi_{\rm adj}\,Q_{Ra} .
\end{equation}
This is $\cN=2$ SQCD with $b_0=2(n+1)-(2n+4)=-2$ and Coulomb
generators $\tr\Phi_{\rm adj}^k$ for $k=2,\ldots,n+1$.
The diagonal gauge coupling is
$g^{-2}=g_L^{-2}+g_R^{-2}$ at the scale $|v|$.

\FloatBarrier
\clearpage
\subsection{The instanton mass and a candidate \texorpdfstring{$\Sp(2n)$}{USp(2n)} vacuum}\label{sec:symflow}

The instanton mass $\delta W=m_I M_0$ in figure~\ref{fig:E7} leads to
infrared-free $\cN=2$ $\Sp(2n)$ with $2n+4$ flavors (appendix~\ref{app:orthflows}).
Treating the bottom node exactly and the two upper nodes classically,
we find this spectrum and two extra fundamentals (figure~\ref{fig:symIR}).

\paragraph{How the mass opens the patch.}
Consider the patch $u_0=\det(\widehat{\Phi},C,D)\ne0$ excluded
at zero mass in appendix~\ref{app:u0}. The first $2n$ columns identify
the $\Sp(2n)$ gauge node with a subgroup of $\SU(2n+3)$, leaving
$\Sp(2n)_{\rm diag}$. The four light doublets of $\SU(2)_g$ are
$X_i=Q_dC_i$ and $Z_i=R_{d,i}$, with $i=1,2$ an $\xsu$ index.
Writing a dot for the $\SU(2)_g$ contraction, the $M_\pm$ and $C_d$
equations still give
$X_1\cdot X_2=Z_1\cdot Z_2=X_{(i}\cdot Z_{j)}=0$.
Only the $M_0$ equation changes. It fixes $X_i\cdot Z_j\propto
m_I\epsilon_{ij}$, so the quantum constraint~\eqref{eq:bottom-pf} gives
\begin{equation}
 \Pf\mathcal M\ \propto\ m_I^2
 \qquad\Longrightarrow\qquad
 \Lambda_g^{3-2n}u_0\ \propto\ m_I^2 .
 \label{eq:symvac}
\end{equation}
The mass thus fixes $u_0\ne0$. The classical constraint $\Pf\mathcal M=0$ would exclude this vacuum.

\begin{figure}[H]\centering
\renewcommand{\instantonMzero}{\textcolor{irred}{M_0}}
\begin{minipage}[c]{.465\linewidth}\centering
 \resizebox*{!}{129pt}{\EQ{1}}\par\vspace{5pt}
 {\footnotesize$\begin{aligned}
 W={}&A(\widehat{\Phi}\Phi+C_dC)+Q\Phi S+QCR\\
 &+Q_d\widehat{\Phi}S_d+Q_dC_dR_d+PDQ+P_dDQ_d\\
 &+M_+R_d^2+M_0R_d(Q_dC)\\
 &+M_-(Q_dC)^2+\textcolor{irred}{m_I M_0}
 \end{aligned}$}
\end{minipage}%
\begin{minipage}[c]{.22\linewidth}\centering
 \vspace*{-46pt}
 {\footnotesize$\Pf\mathcal M\propto m_I^2$\par}
 \vspace{2pt}
 \textcolor{linkink}{$\xrightarrow{\hspace{2.6cm}}$}\par
 \vspace{2pt}
 {\footnotesize$\SU(2n+3)\times\Sp(2n)$\par$\to\Sp(2n)_{\rm diag}$}
\end{minipage}%
\begin{minipage}[c]{.315\linewidth}\centering
 \SymLightQuiver\par\vspace{12pt}
 {\footnotesize$\displaystyle W_{\rm light}=\sum_{i=1}^{2n+4}q^i\Phi_{\rm adj}S_i$\par
 \vspace{4pt}$q^i=Q^i\widehat{\Phi}$}
\end{minipage}
\caption{Red marks the instanton mass term $m_I M_0$ (left) and the extra fundamentals $L$ (right).}
\label{fig:symIR}
\end{figure}

\paragraph{The adjoint and the quarks.}
In the basis $(\widehat{\Phi},C,D)$ the $A$ equation in~\eqref{eq:w7}
gives
\begin{equation}
 \Phi=\widehat{\Phi}\,\Phi_{\rm adj}+C L,\qquad
 \Phi_{\rm adj}\in\usp(2n),\qquad
 L\in(\mathbf{2n},\mathbf2_{\rm fake}).
 \label{eq:symframe}
\end{equation}
The first $2n$ rows and columns of this equation impose
$\Phi_{\rm adj}^{\tens}J+J\Phi_{\rm adj}=0$. The other blocks fix the
first $2n$ rows of $C_d$ in terms of $L$ and set its last row to zero. The remaining traceless $2\times2$ block
pairs with the symmetric mesons $X_{(i}\cdot Z_{j)}$, while the
three singlet mesons pair with $M_\pm,M_0$.
The terms $QCR$ and $PDQ$ lift $QC$ and $QD$, so $Q\Phi S$
reduces to the Yukawa coupling in figure~\ref{fig:symIR}.
The factor $C^2$ in~\eqref{eq:uj} projects out $CL$, so
$u_j/u_0\propto[z^{2j}]\det(1+z\Phi_{\rm adj})$ gives precisely the
Casimirs of degrees $2,4,\ldots,2n$.

\paragraph{What remains open.}
The two fundamentals $L$ have no tree-level coupling to $\Phi_{\rm adj}$.
They remain massless and charged at a generic Coulomb branch point,
shifting $b_0$ from $-2$ to $-3$.
Matching the curve requires lifting them. Whether the dynamics
of the upper nodes generates their mass remains open.

For the unitary flow of figure~\ref{fig:E7}, adding $\sum_i\mu_i K^i{}_i$
shifts $\Phi_{\rm adj}$ by $\mu_i\mathbf1$ in each Yukawa coupling.
For $\mu_i=\pm m$, an adjoint vev with eigenvalues $+m,-m$ of
multiplicity $n$ leaves $\U(n)$. For $n>1$ no Higgsing of
$\Sp(2n)$ can give $\SU(n+1)$, which has no faithful symplectic
representation of dimension $2n$.

\FloatBarrier
\section{Details of the twisted Lagrangians}\label{app:twistedextra}

\subsection{Odd terms in the two-node superpotential}\label{app:foldodd}
The mismatch of F-terms in section~\ref{sec:folding} raises a
natural question. Could we leave out the terms odd under the
involution from the outset? Let $W$ be the superpotential
of figure~\ref{fig:tildeR}. The deformed superpotential $W+\delta W$ is
not invariant under the folding involution. Its odd part is
\begin{equation}
 W_{\rm odd}=\Phi\,Q_L^\star Q_{R\star}+\frac{d}{dz}\det(\widehat{\Phi}+z\Phi)\Big|_{z=0},
\end{equation}
the coupling of $\Phi$ to the three flavors $\star$ and the baryonic term
$\epsilon_L\epsilon_R\Phi\widehat{\Phi}^{2n+3}$. Both vanish on the fields
of~\eqref{eq:foldmap}, the second one because
$\tr\big(\adj(S)A\big)=0$, while~\eqref{eq:hmass} is even.
The odd part thus drops out after restriction. Removing it
before restriction changes the possible fixed points. The two-node quiver with
superpotential $W+\delta W-W_{\rm odd}$ has the same matter, and its
superpotential restricts to~\eqref{eq:wbrestr} as well. However, it has
no unitary fixed point with its manifest flavor symmetry
$\SU(4n+6)\times\SU(3)$. The cubic couplings and the cancellation of
the gauge anomalies fix $\Tr R\,\SU(4n+6)^2$ and $\Tr R\,\SU(3)^2$ to be
proportional to $-(2n+1)\big((2n+4)R(\Phi)-2\big)$ and to
$(2n+4)R(\Phi)-2$, with positive coefficients, for every R-symmetry, so the
two flavor central charges cannot both be positive. For the even twisted
sequence the same holds with $2n+4\to2n+3$ and $2n+1\to2n$, for $n\geq1$.

\subsection{Relevance of the interactions}\label{app:foldrelevance}
For both Lagrangians, figures~\ref{fig:B}
and~\ref{fig:Bprime}, the superpotential~\eqref{eq:wb} can be reached from
free fields by a sequence of relevant deformations. The gauge theory with
$W=0$ is asymptotically free, with $b_0=2n+1$ and $2n$. At its fixed point
the coupling $SQ_\star Q_\star$ is relevant, at the next fixed point
$AQQJ$ is relevant, and then $PCQ$. With $W=SQ_\star Q_\star+AQQJ+PCQ$,
$a$-maximization over the two remaining abelian symmetries gives
$R(\det S)<2$ for every $n$, approaching $2-\sqrt5/3$ at large $n$. After
$\det S$ is turned on, the R-charges are those of
figure~\ref{tab:midcharge}, and $CQ_\star$ has $R=2/3$, so the coupling
$P_\star CQ_\star$ is relevant. Along this sequence none of the
gauge-invariant operators that we checked violates the unitarity bound.
Turning on $AQQJ$ before $SQ_\star Q_\star$ would instead push
$R(CQ_\star)$ below $2/3$ from gauge group $\SU(30)$ on.

\subsection{The source \texorpdfstring{$\nu$}{nu} after conformal gauging}\label{app:nugauged}
In section~\ref{sec:tghls} both deformations have a simple
interpretation before folding. The source for $P^1$ descends from
a flipper $P_L$ or $P_R$, while the mixed meson comes from
$Q_L^1 \widehat{\Phi} Q_{R\star0}$. These operators are components of the
unitary moment map. We can probe the fate of the first operator
after folding using the duality of section~\ref{sec:tconfgauging}.

The term $-\nu P^1$ of
eq.~\eqref{eq:dWghls} is a singlet of $\SO(3)_I$, so it can be added in
the gauged frame with the explicit source $\lambda$ of $\SO(3)_I$
breaking turned off. Its F-term sets $N_1=\nu$. Let $g$ and $\alpha$ be the
coefficients of the cubic coupling $v^aM_{ai}N_jJ^{ij}$ and of $v\cdot v$.
The vector $v$ then appears linearly, through $g\nu\,v^aM_{a\bar1}$ with
$M_{a\bar1}=M_{ai}J^{i1}$, and eliminating $P$, $N$ and $v$ can produce
\begin{equation}
 -\frac{g^2\nu^2}{4\alpha}\,M_{\bar1}\cdot M_{\bar1},
\end{equation}
a mass for one flavor component of the vector hypermultiplets, along a
nilpotent direction of $\usp(2H)$. The relative normalization of
$g$, $\alpha$ and $\nu$ is undetermined. It remains to understand
whether this mass survives when $\SO(3)_I$ is ungauged and how the
two sources in~\eqref{eq:dWghls} act in the isolated SCFT.

\FloatBarrier
\section{A Lagrangian for the \texorpdfstring{$\SU(3)$}{SU(3)} flux tube}\label{app:tube}

The $E_6$ MN theory is the $T_3$ theory of class $\mathcal S$, a sphere
with three maximal punctures, each with an $\SU(3)$ flavor symmetry.
Closing one puncture gives a tube with two maximal punctures and one unit
of flux~\cite{LRSW}. Can we find a Lagrangian for the tube in which both
puncture symmetries are manifest? They could then be gauged in the UV.

The quiver of figure~\ref{fig:Rzero} at $n=1$ makes this possible, because
its manifest $\SU(6)$ contains two of the three puncture symmetries of
$T_3$. In this appendix we close the third puncture and obtain such a
Lagrangian. We then test it with the 't~Hooft anomalies, a duality that
exchanges the two punctures, the index and the reduction to three
dimensions.

\paragraph{The third puncture.}
We first locate the third puncture symmetry $\SU(3)_C$. We split the six
flavors into two triples, $A$ and $B$, with symmetry
$\SU(3)_A\times\SU(3)_B\times\U(1)_f\subset\SU(6)$. Under
$\SU(6)\times\SU(2)\subset E_6$ and under this splitting we have
\begin{equation}
 \mathbf{78}=(\mathbf{35},\mathbf1)+(\mathbf1,\mathbf3)+(\wedge^3\mathbf6,\mathbf2),
 \qquad
 \mathbf6=(\mathbf3,\mathbf1)_{1/3}+(\mathbf1,\mathbf3)_{-1/3}.
 \label{eq:tubeBranch}
\end{equation}
Which generators are singlets under both triples? One comes from the
$\mathbf{35}$ and generates $\U(1)_f$. Three are the adjoint of $\SU(2)$.
Four come from $(\wedge^3\mathbf6,\mathbf2)$, because $\wedge^3\mathbf6$
contains two singlets. These $1+3+4$ generators form the adjoint of
$\SU(3)_C$.

The six roots of $\SU(3)_C$ are therefore the two roots of $\SU(2)$ and the
four singlets in $(\wedge^3\mathbf6,\mathbf2)$. In the Lagrangian the
corresponding moment maps are the two $\star$ flippers and the four baryons
$B_{s,i}=\det Q_{s,i}$, with $s=L,R$ and $i=A,B$. The charges of
table~\ref{tab:chTwoDef} identify the root components of the moment map
$\mu_C$ up to normalization,
\begin{equation}
 \begin{array}{c|cccccc}
   ij  &13&32&12&31&23&21\\ \hline
 (\mu_C)_{ij}&P_{L\star}&B_{R,B}&B_{L,A}&P_R^\star&B_{L,B}&B_{R,A}
 \end{array}\,.
 \label{eq:tubeRoots}
\end{equation}

\paragraph{Closing the puncture.}
To close the puncture we flip $\mu_C$ with an adjoint of gauge singlets
$M$, through the coupling $\Tr M\mu_C$, and give $M$ a nilpotent vev
$\langle M\rangle\propto e^\tens$ with $e=E_{13}+E_{32}$. Since $e^2=E_{12}$
and $e^3=0$, the vev is principal and breaks $\SU(3)_C$ completely.

The vev turns two components of $\mu_C$ into superpotential terms. After
removing the Goldstone directions, the fluctuations of $M$ leave one singlet
for each summand in $\mathbf8=\mathbf3+\mathbf5$. We call them $S_2$ and
$S_3$. The deformation is
\begin{equation}
 \delta W=-v^2 P_{L\star}+B_{R,B}+S_2(P_R^\star+\kappa B_{L,B})+S_3B_{R,A},
 \qquad v,\kappa\ne0 .
 \label{eq:tubeDelta}
\end{equation}
In class $\mathcal S$ terms, the flip reverses the sign of the puncture and
closing it raises the flux from $1/2$ to $1$.

Which symmetries survive? The first two terms of~\eqref{eq:tubeDelta} are
charged under the symmetries of table~\ref{tab:chTwoDef}. Both have weight
one under $H=T_3+\tfrac32 H_f$, where $T_3$ is the generator in the table
and $H_f$ generates $\U(1)_f$. The R-symmetry and the flavor symmetry that
they preserve are
\begin{equation*}
 R_0=\tfrac12 r+I_3+H,\qquad \mathcal F=F_t-H,
\end{equation*}
up to gauge transformations and $X_\star$.

We now solve the F-terms. The $P_{L\star}$ equation fixes
$C_LQ_L^\star=v^2$. We choose the third color for both vevs, which breaks
$\SU(3)_L$ to $\SU(2)_L$. Through $P_LC_LQ_L$ the flippers $P_L$ give a mass
to the third components of $Q_L$, so $B_{L,i}=0$. We keep the names $\Phi$
and $\widehat\Phi$ for the doublets of $\SU(2)_L$ and call the third rows
$\Phi_3$ and $\widehat\Phi_3$. Figure~\ref{fig:tubeIntermediate} shows the
quiver before the deformation and at this intermediate stage.
\begin{figure}[H]\centering
\TubeIntermediate
\caption{The quiver of figure~\ref{fig:Rzero} at $n=1$ and the intermediate quiver
after~\eqref{eq:tubeDelta}. Red marks the massive pairs
$(\widehat\Phi_3,Q_{R\star})$ and $(P_R^\star,S_2)$.}\label{fig:tubeIntermediate}
\end{figure}
Two pairs of fields are still massive. Their F-terms set
$\widehat\Phi_3=P_R^\star=0$, $Q_{R\star}=-\Phi\widehat\Phi/v$
and $S_2=-C_R Q_{R\star}$. Integrating them out gives the quiver of
figure~\ref{fig:tubeFinal}, with gauge group $\SU(2)_L\times\SU(3)_R$ and
with both $\SU(3)_A$ and $\SU(3)_B$ manifest. The Coulomb branch generator
of $E_6$ becomes $U_2\sim C_R\Phi^2$. It has the same manifest charges as
$S_3$, so the two can mix.

\begin{figure}[tp]\centering
\TubeFinal
\caption{The tube with two positive punctures. A subscript $0$ removes the
trace. The numbers next to the generators and the last row of the table
are the superconformal R-charges that follow from~\eqref{eq:tubeAmax},
to three significant figures. For the fields they are given at zero mixing
with $Z$. The mirror nodes are unitary and each link consists of
$q_{\alpha,j}:\mathbb C^j\to\mathbb C^{j+1}$ and its reverse $\widetilde q_{\alpha,j}$.}\label{fig:tubeFinal}
\end{figure}

\paragraph{Anomalies and $a$-maximization.}
We first compare the 't~Hooft anomalies with those of the tube of
ref.~\cite{LRSW}. The manifest abelian symmetries are $R_0$, $\mathcal F$
and a symmetry $Z$ inherited from $X_\star$. For $K=aR_0+b\mathcal F+cZ$
we find
\begin{equation}
 \Tr K=-8a+6b,\quad \Tr K^3=-8a^3+24a^2b-18b^3,\quad
 \Tr K\,\su(3)_i^2=\tfrac32(b-a).
 \label{eq:tubeAnomaly}
\end{equation}
The $\su(3)^3$ anomalies vanish. The coefficient $c$ does not appear, so
$Z$ has no anomalies, like $X_\star$ in section~\ref{sec:twonodemass}.

The tube has one more symmetry, $\mathcal J$, whose mixed anomalies with
the two punctures are $\mp1/4$. The anomalies
in~\eqref{eq:tubeAnomaly} are the same for the two punctures, so no manifest
symmetry can be $\mathcal J$. It is emergent in our Lagrangian.

To find the superconformal R-symmetry we use the trial combination
$R_0+t\mathcal F+s\mathcal J$, for which eq.~(3.5) of~\cite{LRSW} gives
\mbox{$32a_{\rm trial}/3=-16+66t-54t^3-\tfrac92ts^2$}. At $s=0$ this is
the function that follows from~\eqref{eq:tubeAnomaly}. Maximizing for the
isolated tube, without further accidental mixing, gives $s=0$ and
\begin{equation}
 \rsc=R_0+\frac{\sqrt{33}}9\mathcal F,\qquad
 a=\frac{11\sqrt{33}}{24}-\frac32,\qquad c=\frac{5\sqrt{33}}{12}-1 .
 \label{eq:tubeAmax}
\end{equation}
Figure~\ref{fig:tubeFinal} lists the resulting R-charges of the fields
and of the chiral ring generators. The moment maps have
$\rsc=1+\sqrt{33}/9\simeq1.64$. Among the generators the lightest is
$S_2$, with $\rsc\simeq0.723$. Two gauge invariants, $C_R Q_{R,A}$ and
$C_R\widehat\Phi^2$, have $\rsc\simeq0.426$ and $0.362$, below the
unitarity bound. The F-terms of $P_{R,A}$ and $\Phi_3$ remove both from
the chiral ring.

\paragraph{Exchanging the punctures.}
The superpotential in figure~\ref{fig:tubeFinal} treats the two punctures
differently: $\det Q_{R,B}$ appears by itself, while $\det Q_{R,A}$ is
flipped by $S_3$. Is the tube nevertheless symmetric? A Seiberg duality
shows that it is.

The node $\SU(3)_R$ has six flavors, so its dual is again
$\SU(3)$~\cite{SeibergDual}. We split its six quarks into
$F=(\Phi_1,\Phi_2,C_R)$ and $G=(\widehat\Phi_1,\widehat\Phi_2,\Phi_3)$.
The mesons $FQ_{R,i}$ are massive with $(Q_{L,i},P_{R,i})$, and the light
mesons $GQ_{R,i}$ take their place. Baryons map to complementary baryons.
This exchanges $\det Q_{R,A}$ with $\det Q_{R,B}$ and sends $\det G$ to the
baryon of the dual quarks of $F$. We recover the superpotential $W$ with
$A$ and $B$ exchanged and all representations conjugated.

\paragraph{Indices and circle reduction.}
Finally we compare the index. In four dimensions we keep the fugacities of
both punctures and set the $\mathcal J$ fugacity to one. The index agrees
with~\cite[table~4]{LRSW} for all terms $p^\alpha q^\beta f^\gamma$ with
$5(\alpha+\beta)+3\gamma\le27$, where $f$ counts $\mathcal F$.

On a circle the tube has a mirror description~\cite{RWflux}, which we
derive from the star-shaped mirror of $T_3$~\cite{BTX}, with one
$T[\SU(3)]$ tail for each puncture. What happens to the tail of the closed
puncture? The sources in~\eqref{eq:tubeDelta} induce simple monopole terms
on it. Together with the flips they confine the
tail~\cite{BGseq,GiacTail}. Its adjoint pairs up with the adjoint of the
central node, which is left with an $\cN=2$ vector multiplet. The result
is the mirror at the bottom of figure~\ref{fig:tubeFinal}. The symmetry $\mathcal J$
is the relative axial symmetry of the two remaining tails.

As a test, the 3d index of the mirror agrees with that of the $\SU(2)^2$
frame~\cite[eq.~(3.4)]{LRSW} through $x^5$. We computed both with the
R-symmetry $R_0+\mathcal F/2$ and with fugacities for the two punctures,
$\mathcal F$ and $\mathcal J$.

\FloatBarrier
\section{The \texorpdfstring{$E_6$}{E6} theory on the three-sphere}\label{app:e6sphere}

The three Lagrangians in~\eqref{eq:e6-three} should give the same SCFT
on a circle. Ref.~\cite[appendix~G]{letter} studied the first two.
Here we test the $\SU(3)\times\SU(3)$ quiver of figure~\ref{fig:Rzero}
at $n=1$. It has an additional abelian symmetry $\U(1)_\star$ whose
current should disappear in the infrared (section~\ref{sec:twonodemass}).
Does the sphere free energy detect this symmetry?

\paragraph{The integral.}
With the charges of table~\ref{tab:chTwoDef}, we vary the trial R-symmetry
\begin{equation}
 R_{\rm trial}=\tfrac12 r+I_3+u F_t+v T_3+sX_\star .
 \label{eq:sphereTrial}
\end{equation}
The first two terms give the R-charge predicted by $\cN=4$ supersymmetry
in three dimensions. On a round sphere of unit radius we compute
$F=-\log|Z_{S^3}|$ by localization~\cite{Jafferis},
\begin{equation}
 \begin{aligned}
 Z_{S^3}&=\int d\mu(x)\,d\mu(y)\prod_{\chi}\prod_{\rho\in{\cal R}_\chi}
 \exp\!\left[\ell\big(1-R_{\rm trial}(\chi)+\mi\rho(x,y)\big)\right],\\
 d\mu(x)&=\frac{1}{3!}\,\delta\Big(\sum_i x_i\Big)
 \prod_{i=1}^3 dx_i\prod_{i<j}4\sinh^2\!\big(\pi(x_i-x_j)\big).
 \end{aligned}
 \label{eq:sphereIntegral}
\end{equation}
Here $\chi$ runs over the chirals including all flavor copies and flippers,
$\rho$ over their gauge weights, and $\ell'(z)=-\pi z\cot(\pi z)$ with
$\ell(0)=0$. All trial charges are positive near the origin. We used the
gaps $x_2-x_1,x_3-x_2$ between ordered eigenvalues and similarly for $y$.
Ordering cancels the Weyl factor and the Jacobian on the traceless
hyperplane gives $1/3$ per node. We differentiated the integrand before
integration and checked the derivatives by finite differences in the
original traceless variables.

\paragraph{Two physical directions and one flat direction.}
At $u=v=s=0$ we find
\begin{equation}
 F\simeq 12.067786519713,\qquad
 \operatorname{Hess}_{(u,v,s)} F\simeq-\operatorname{diag}(32.94922573,\,9.11040406,\,0).
 \label{eq:sphereHessian}
\end{equation}
Exchanging the nodes sends $(v,s)$ to $(-v,-s)$, so $F_v,F_s,F_{uv},F_{us}$
vanish at the origin. The remaining derivatives $F_u,F_{vs},F_{ss}$ are
below $10^{-10}$ in magnitude on two uniform grids in the gaps, with
(spacing, maximum eigenvalue span) equal to $(0.04,5.6)$ and $(0.03,6)$. The value of $F$ agrees with
$\log(55440\pi)$ from the mirror, and the curvature along $F_t$ agrees
with that of the $\SU(5)$ quiver~\cite[appendix~G]{letter}.
We find a local maximum in the two physical directions. At $u=v=0$,
varying $s$ to $\pm0.04$ or turning on a real mass $m_\star=0.1,0.3,0.5$
by setting $s=-\mi m_\star$ changes $F$ by less than $10^{-10}$. This
supports the decoupling of $\U(1)_\star$.

\paragraph{Central charges.}
The Hessian measures current two-point functions~\cite{CDFKS}.
In the $\cN=4$ theory $F_t$ is the difference of the two R-symmetry
Cartans, so its current belongs to the stress tensor multiplet.
The $\SU(2)$ factor of $\SU(6)\times\SU(2)\subset E_6$ has embedding
index one, with $T_3=\pm\tfrac12$ on a doublet. In the conventions of
ref.~\cite{CFLSW} we obtain
\begin{equation}
 C_T=-\frac{48}{\pi^2}F_{uu}\simeq160.24582,\qquad
 C_J^{E_6}=-\frac{16}{\pi^2}F_{vv}\simeq14.76923077 .
 \label{eq:sphereCJ}
\end{equation}
A free hypermultiplet fixes both normalizations. It has $C_T=12$,
$C_J^{\SU(2)}=4$ and $F_{uu}=F_{vv}=-\pi^2/4$. Our results for $E_6$
agree with $C_T\simeq160.246$ and $C_J^{E_6}=192/13$ from the
mirror~\cite[table~1]{CFLSW}.

\FloatBarrier
\endgroup
\clearpage
\pdfbookmark[0]{References}{references-group}
\end{document}